\pdfoutput=1   %
\documentclass[journal]{IEEEtran}
\usepackage{amsmath}
\usepackage{amsfonts}
\usepackage{amssymb}
\usepackage{amsthm}
\usepackage{newtxtext,newtxmath}
\usepackage{bm}  %
\usepackage{algorithm}
\usepackage{algpseudocode}
\usepackage{graphicx}
\usepackage{booktabs}
\usepackage{array}
\usepackage{cite}
\usepackage[table]{xcolor}
\usepackage{tikz}
\usepackage{url}
\usepackage[colorlinks=true, linkcolor=blue, citecolor=blue, urlcolor=blue]{hyperref}
\DeclareMathOperator{\tr}{tr}
\DeclareMathOperator{\diag}{diag}

\DeclareMathOperator{\E}{\mathbb{E}}

\definecolor{breed}{RGB}{214,230,248}
\theoremstyle{plain}
\newtheorem{proposition}{Proposition}
\theoremstyle{definition}
\newtheorem{definition}{Definition}
\newtheorem{assumption}{Assumption}
\graphicspath{{figures/}}
\space
\usepackage{placeins}   %
\usetikzlibrary{arrows.meta, calc, patterns, decorations.markings, decorations.pathreplacing}
\newcommand{\fusew}{\pi_{\mathrm{T}}}  %
\definecolor{cELSTR}{RGB}{42,120,214}
\definecolor{cLSTR}{RGB}{235,104,52}
\definecolor{cSTR}{RGB}{27,175,122}
\definecolor{ink2}{RGB}{82,81,78}
\definecolor{muted}{RGB}{137,135,129}
\tikzset{
  lnode/.style={circle, fill=ink2, inner sep=0pt, minimum size=4.2pt},
  lnodehi/.style={circle, draw=black, line width=0.7pt, fill=white, inner sep=0pt, minimum size=7.5pt},
  strarr/.style={draw=cSTR, line width=0.9pt, -{Latex[length=1.6mm]}, shorten <=2.4pt, shorten >=2.4pt},
  lstrarr/.style={draw=cLSTR, line width=0.9pt, -{Latex[length=1.6mm]}, shorten <=2.4pt, shorten >=2.4pt},
  elstrarr/.style={draw=cELSTR, line width=0.9pt, -{Latex[length=1.6mm]}},
  wrap/.style={draw=cSTR, line width=0.6pt, dashed, rounded corners=3pt, -{Latex[length=1.4mm]}, shorten >=2.4pt},
  ctrl/.style={draw=black, line width=0.7pt, densely dashed, -{Latex[length=1.6mm]}, shorten <=3.5pt, shorten >=4.5pt},
  axlab/.style={font=\scriptsize, text=ink2},
  init/.style={rectangle, draw=cSTR!70!black, fill=white, line width=0.5pt, inner sep=0pt, minimum size=4.5pt},
  fnode/.style={circle, fill=cELSTR, inner sep=0pt, minimum size=4.6pt},
  stub/.style={draw=cSTR, line width=0.7pt, densely dashed, -{Latex[length=1.4mm]}, shorten >=2.4pt},
}
\providecommand{\latticegrid}{%
  \foreach \x in {0,1,3,4,6} \foreach \y in {0,1,2} \node[lnode] at (\x,\y) {};
  \foreach \y in {0,1,2} {\node[text=ink2] at (2,\y) {$\cdots$}; \node[text=ink2] at (5,\y) {$\cdots$};}
  \foreach \x/\l in {0/1, 1/2, 3/k, 4/k{+}1, 6/N} \node[axlab] at (\x,-0.48) {$\l$};
  \foreach \y/\l in {0/j{-}1, 1/j, 2/j{+}1} \node[axlab, anchor=east] at (-0.62,\y) {$\l$};
  \draw[ink2, line width=0.4pt, -{Latex[length=1.2mm]}] (-0.2,-0.82) -- (6.3,-0.82) node[axlab, right] {time $k$};
  \draw[ink2, line width=0.4pt, -{Latex[length=1.2mm]}] (-1.3,-0.3) -- (-1.3,2.35);
  \node[axlab, rotate=90, anchor=south] at (-1.35,1) {repetition $j$};
  \foreach \x/\l in {0/1, 1/2, 3/k, 4/k{+}1, 6/N} \node[font=\scriptsize, text=muted] at (\x,2.62) {$\boldsymbol{\Theta}(\l)$};
}

\providecommand{\fusew}{\omega}
\space
\theoremstyle{plain}
\newtheorem{theorem}{Theorem}
\newtheorem{lemma}{Lemma}
\newtheorem{corollary}{Corollary}
\def\lambdacirc{{\mathrel{\vcenter{\offinterlineskip\hbox{$\lambda$}\vskip-1.2ex\hbox{\hskip.2ex$\circ$}}}}}

\begin{document}

\title{The Learning Self-Tuning Regulator Revived and Extended for Robot Tasks That Repeat but Not Exactly}

\author{Homayoon~Beigi,~\IEEEmembership{Senior~Member,~IEEE}%
\thanks{Part of this work, in a preliminary form, was submitted to the 2027 American Control Conference~\cite{r-m:beigi-2027}.}%
\thanks{The author is with the Department of Mechanical Engineering and the Department of Electrical Engineering, Columbia University, New York, NY, USA, and with Recognition Technologies, Inc., South Salem, NY, USA (e-mail: hb87@columbia.edu).}\\[0.8em]%
{\small Columbia University Nonlinear Control Laboratory\\
Technical Report CUNLC-20261209-01\par}}

\maketitle

\begin{abstract}
Robots repeat their tasks, but rarely identically.  The Learning Self-Tuning Regulator (LSTR) of Li, Beigi, et al. (1990, 1993) learns a local model of the robot at every sampling instant across the repetitions.  It was tested then on a piezoelectric actuator, when computers allowed only limited simulation.  This paper revives it, with simulations at scale and bounds.  It introduces the Extended LSTR (ELSTR), which also learns along the sampling instants, fusing the two priors by covariance intersection, and its hybrid start, the H-ELSTR.  Every regulator sets its own gain.  %
Qualitative bounds, under assumed bounded signals, show that beyond the first samples of a trip the information of the ELSTR stays bounded below if each trip excites its regressor.  With exact data, the information of the LSTR decays in the directions that a converging identical task stops exciting.  %
The simulations cover six-link chains and three robots with unmodeled friction, under small variations of one motion, task families, payloads, and drifting friction.  Specified before the runs, the LSTR and the ELSTR tracked significantly better than the strongest classical iterative learning control (ILC) in 45 and 44 of 48 conditions (46 and 48 at 240 repetitions).  Of the three regulators, the LSTR was the most accurate in 33 (38 at 240).  %
Against the baseline hardest for it to beat, a self-tuning regulator that keeps its model and learns a reference offset, the ELSTR was better in 24, worse in 17, and level in 7.  %
While the plant or the task changed, the ELSTR's error over the first 20 repetitions and its worst repetition were significantly lower than the LSTR's in 33 and 31 of 38 conditions.  At a payload step on the one robot where the LSTR exhibited a burst, the ELSTR and the H-ELSTR did not.  At convergence the LSTR ended significantly lower in 22 of the 48 conditions, the ELSTR in 6.  %
\end{abstract}


\section{Introduction}
\label{sec:intro}

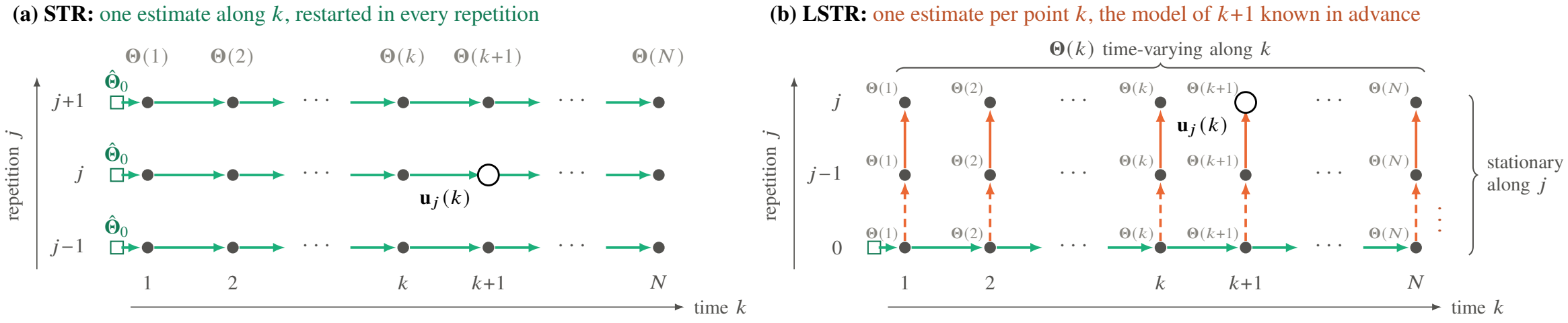
\begin{figure*}[t]
\centering
\resizebox{0.86\textwidth}{!}{%
\begin{tikzpicture}[x=1.08cm, y=0.92cm, font=\footnotesize]
  \begin{scope}
    \latticegrid
    \foreach \y in {0,1,2} {
      \draw[strarr] (0,\y) -- (1,\y);
      \draw[strarr, shorten >=0pt] (1,\y) -- (1.62,\y);
      \draw[strarr, shorten <=0pt] (2.38,\y) -- (3,\y);
      \draw[strarr] (3,\y) -- (4,\y);
      \draw[strarr, shorten >=0pt] (4,\y) -- (4.62,\y);
      \draw[strarr, shorten <=0pt] (5.38,\y) -- (6,\y);
    }
    \foreach \y in {0,1,2} {
      \node[init] at (-0.36,\y) {};
      \draw[strarr, shorten <=1.6pt] (-0.36,\y) -- (0,\y);
    }
    \foreach \y in {0,1,2} \node[font=\scriptsize, text=cSTR!70!black, anchor=south, inner sep=1pt] at (-0.36,\y+0.1) {$\hat{\boldsymbol{\Theta}}_0$};
    \node[lnodehi] at (4,1) {};
    \node[font=\scriptsize, fill=white, inner sep=0.8pt] at (3.5,0.66) {$\mathbf{u}_j(k)$};
    \node[anchor=west] at (-1.7,3.2) {\textbf{(a) STR:} {\color{cSTR!70!black}one estimate along $k$, restarted in every repetition}};
  \end{scope}
  \begin{scope}[xshift=9.6cm]
    \foreach \x in {0,1,3,4,6} \foreach \y in {0,1,2} \node[lnode] at (\x,\y) {};
    \foreach \y in {0,1,2} {\node[text=ink2] at (2,\y) {$\cdots$}; \node[text=ink2] at (5,\y) {$\cdots$};}
    \foreach \x/\l in {0/1, 1/2, 3/k, 4/k{+}1, 6/N} \node[axlab] at (\x,-0.48) {$\l$};
    \foreach \y/\l in {0/0, 1/j{-}1, 2/j} \node[axlab, anchor=east] at (-0.62,\y) {$\l$};
    \draw[ink2, line width=0.4pt, -{Latex[length=1.2mm]}] (-0.2,-0.82) -- (6.3,-0.82) node[axlab, right] {time $k$};
    \draw[ink2, line width=0.4pt, -{Latex[length=1.2mm]}] (-1.3,-0.3) -- (-1.3,2.35);
    \node[axlab, rotate=90, anchor=south] at (-1.35,1) {repetition $j$};
    \foreach \x/\l in {0/1, 1/2, 3/k, 4/k{+}1, 6/N} \foreach \y in {0,1,2}
      \node[font=\tiny, text=muted, anchor=south east, inner sep=0.5pt] at (\x-0.04,\y+0.06) {$\boldsymbol{\Theta}(\l)$};
    \node[init] at (-0.36,0) {};
    \draw[strarr, shorten <=1.6pt] (-0.36,0) -- (0,0);
    \draw[strarr] (0,0) -- (1,0);
    \draw[strarr, shorten >=0pt] (1,0) -- (1.62,0);
    \draw[strarr, shorten <=0pt] (2.38,0) -- (3,0);
    \draw[strarr] (3,0) -- (4,0);
    \draw[strarr, shorten >=0pt] (4,0) -- (4.62,0);
    \draw[strarr, shorten <=0pt] (5.38,0) -- (6,0);
    \foreach \x in {0,1,3,4,6} {
      \draw[lstrarr, densely dashed] (\x,0) -- (\x,1);
      \draw[lstrarr] (\x,1) -- (\x,2);
    }
    \node[text=cLSTR!80!black, font=\scriptsize] at (6.28,0.5) {$\vdots$};
    \node[lnodehi] at (4,2) {};
    \node[font=\scriptsize, fill=white, inner sep=0.8pt] at (3.5,1.66) {$\mathbf{u}_j(k)$};
    \draw[decorate, decoration={brace, amplitude=3pt}, line width=0.5pt, ink2] (-0.1,2.42) -- (6.1,2.42);
    \node[axlab] at (3,2.72) {$\boldsymbol{\Theta}(k)$ time-varying along $k$};
    \draw[decorate, decoration={brace, amplitude=3pt}, line width=0.5pt, ink2] (6.62,2.1) -- (6.62,-0.1);
    \node[axlab, anchor=west, align=left] at (6.72,1) {stationary\\along $j$};
    \node[anchor=west] at (-1.7,3.2) {\textbf{(b) LSTR:} {\color{cLSTR!80!black}one estimate per point $k$, the model of $k{+}1$ known in advance}};
  \end{scope}
\end{tikzpicture}
}
\caption{The lattice of repetitions, $j$, and sampling instants, $k$, and the prior that each estimator corrects at a node.  The true parameters $\bm{\Theta}(k)$ change along the trajectory, and they are nearly the same in every repetition when the repetitions are of the same kind.  The ring marks node $(j,k+1)$, and the arrows into it yield the model with which the law computes $\mathbf{u}_j(k)$.  (a) The STR carries one estimate along the time axis and restarts it from the same initial estimate $\hat{\bm{\Theta}}_0$ in every repetition.  Its model of point $k+1$ is therefore $\hat{\bm{\Theta}}_j(k)$, that of the point the robot is leaving.  (b) The LSTR runs repetition 0 with the STR, whose estimate at each point seeds one estimator per point.  From then on, each estimator is updated across the repetitions only, and the model of point $k+1$, $\hat{\bm{\Theta}}_{j-1}(k+1)$, is known in advance.}
\label{fig:lattice}
\end{figure*}

Robots in manufacturing and in service repeat their tasks many times, but they rarely repeat them identically.  A robot that picks parts reaches for each part where it happens to lie.  A robot that places them moves to a different slot every time, and a packaging robot cycles among a few variants of one motion.  For a long time, no matter how sophisticated the controllers of such robots became, no corrective action was taken based on the information contained in the previous cycles of the repetitive process~\cite{r:beigi-cl-editorial-2002}.  {\it Learning control}~\cite{r-m:arimoto-1984,r-m:bristow-2006} changed this by carrying information from one repetition to the next, along a conceptual time line between every time point of a repetition and the corresponding point one repetition away~\cite{r:beigi-cl-editorial-2002}.  This is the lattice of repetitions and sampling instants of Figure~\ref{fig:lattice}, also treated as a two-dimensional system, or a repetitive process~\cite{r-m:ahn-2007,r-m:rogers-2007}.  The formulation of learning control as an optimization problem in the repetition domain~\cite{r:beigi-cl-conf-1989,r:beigi-cl-conf-1991} led to the generalized secant learning-adaptive controller~\cite{r:beigi-thesis-1991,r:beigi-nn-conf-1992,r:beigi-cl-journal-1997}.  It identifies in the repetition domain, by a generalized secant method, the system model relating the control history of a repetition to its output history, and it computes the next control history from it.  This is a route to learning-adaptive control different from that of the LSTR.  It has an adaptive counterpart along time~\cite{r:beigi-cl-conf-1992,r:beigi-cl-journal-1997} and an extension to continuous-time systems in Hilbert space, with Broyden's update and a proof of convergence~\cite{r:beigi-cl-conf-1999,r:beigi-cl-journal-2002}.  Adaptive iterative learning control estimates parameters along the iteration axis~\cite{r-m:tayebi-2004,r-m:xu-2002,r-m:messner-1991,r-m:chi-2007,r-m:chi-2008,r-m:hou-2017}, and Kalman filters have been run along the iteration axis~\cite{r-m:ahn-2006} and, for images, in two dimensions~\cite{r-m:woods-1977}.

Classical {\it iterative learning control} (ILC), as practiced by {\it Longman}~\cite{r-m:longman-2000}, adds to a stabilizing feedback a command learned from the tracking errors of the previous repetitions.  Its update has a learning gain, a phase lead, and a zero-phase cutoff filter designed around the nominal task.  Its premise is that the task repeats exactly.  When the reference changes from one execution to the next, what it has learned belongs to another motion.  {\it Self-tuning regulators} (STR)~\cite{r-m:astrom-1973,r-m:astrom-1991} take the other route.  They estimate a local model on line and compute the control from it, so they adapt along the time axis, whatever the task, and they were applied to manipulators with multivariable difference-equation models~\cite{r-m:koivo-1980,r-m:koivo-1983}.  They have, however, no notion of a repetition.  The {\it Learning Self-Tuning Regulator} (LSTR) of {\it Li, Beigi, et al.}~\cite{r:beigi-cl-conf-1990,r:beigi-thesis-1991,r:beigi-cl-journal-1993} was presented in 1990 and published in 1993, with experiments on the nonlinear piezoelectric actuator of the tool positioning system of a diamond-turning lathe.  It keeps one estimator per sampling instant and updates it across the repetitions, so the model of the next point of the trajectory is known before the robot reaches it.

This paper has two aims.  The first is to revive the LSTR, which the computers of 1990 allowed to be simulated only sparingly.  This paper simulates it at scale, on aggressive motions of two six-link chains and three robots with unmodeled friction and on tasks that change, and it bounds what the LSTR knows.  Simulated so, it was the most accurate member of its family in most conditions at convergence, in the sense of Section~\ref{sec:measure}.  The second is to introduce the {\it Extended LSTR} (ELSTR) and its hybrid start, the H-ELSTR, for three improvements while the plant or the task changes, where the LSTR is weakest.  The ELSTR learns significantly faster than the LSTR in 33 of the 38 conditions where the plant or the task changes, and its worst repetition is significantly lower in 31.  At a change of the plant on the one robot where the LSTR exhibited a burst, neither the ELSTR nor the H-ELSTR did.  Beyond the first samples of a trip, the covariance of the ELSTR stays bounded while each trip excites its regressor, whereas with exact data that of the LSTR winds up on a converging identical task.  The first two improvements hold also against an LSTR given an anti-windup, which avoids the burst but not the slow start.  %

The LSTR learns a model of the dynamics at every point of the task, not a command, and this difference matters when the task does not repeat exactly.  When a trip is scaled or its center moved, the robot passes, at the same instant, through operating points near those of the earlier trips.  The local model at that instant then changes only as much as the dynamics between those points.  In contrast, the command that the new reference needs changes with the reference itself.  A learner of the model may therefore carry what it learned from one trip to the next better than a learner of the command.  This is only an argument, since the model is a local linearization that holds near the trajectories from which it was learned.  The same fact makes the speed of learning a matter of safety.  A regulator that needs many repetitions to learn spends them with a poor model, and a disturbance then may carry the robot out of the region where its linearization holds.

The structure of the LSTR, a model at every instant estimated across the repetitions and used by a law within the repetition, was presented at the ASME Winter Annual Meeting of November 1990~\cite{r:beigi-cl-conf-1990}.  It was part of a doctoral thesis of 1991~\cite{r:beigi-thesis-1991}, and it appears in the survey of {\it Moore}~\cite{r-m:moore-1999}.  Later works, in 2004 and 2008, estimate a model at every instant across the iterations and control with it within the iteration.  They treat a plant whose model has a known structure, without reference to the LSTR~\cite{r-m:xu-2004-1,r-m:chi-2008}.  Others estimate at every instant, across the iterations, the gains of a learning law or a pseudo-partial derivative and update the command with them~\cite{r-m:geng-1991,r-m:chi-2007}.  Some adapt the parameters of a plant of known structure along the iteration axis, as adaptive ILC does~\cite{r-m:french-1999,r-m:choi-2000,r-m:xu-2003,r-m:chien-2004}.  Others only identify a model at every instant~\cite{r-m:liu-2016-1,r-m:lin-2019-1,r-m:cao-2013,r-m:cao-2014-1,r-m:xu-2021}.  The argument above was made before as well~\cite{r-m:gorinevsky-1992,r-m:xu-2004-1}.  The two-dimensional estimators of batch processes use both directions of the lattice.  That of {\it Cao, et al.}~\cite{r-m:cao-2013,r-m:cao-2014-1} fits a model at every instant to all past batches and pulls it toward the estimate of the previous instant with a fixed penalty, and that of {\it Xu, et al.}~\cite{r-m:xu-2021} adds to the estimate of the previous instant a change of the parameters estimated across the batches with forgetting, both for identification.  %

Adaptation along time and along the iterations has been combined in earlier work.  {\it Chien and Tayebi}~\cite{r-m:chien-2008} combine time-domain and iteration-domain adaptation in an adaptive ILC of robot manipulators, with a weighting gain that reduces the law to either pure form.  {\it Chien}~\cite{r-m:chien-2008-2} presents a combined adaptive law for fuzzy ILC of nonlinear systems with varying control tasks.  %
ILC for tasks that change learns a command made of basis functions~\cite{r-m:vandewijdeven-2010}.  The command may be rational in the reference so that it extrapolates to new references~\cite{r-m:bolder-2015}, or it may be designed for optimality and flexibility for varying tasks~\cite{r-m:vanzundert-2016}.  Another approach builds the command of a new task from those of basis tasks~\cite{r-m:hoelzle-2011}.  {\it Arif, et al.}~\cite{r-m:arif-2001} start ILC on a new trajectory from a command predicted by locally weighted regression on past states and commands, and {\it Meng and Moore}~\cite{r-m:meng-2017} present a robust ILC for nonrepetitive uncertain systems.  %
Learning a model of the robot rather than a command is also the route of feedback-error learning for the trajectory control of a manipulator~\cite{r-m:miyamoto-1988} and of model learning for robot control~\cite{r-m:nguyentuong-2011}.  Adaptive feedback has been joined with ILC for transfer learning in high-precision trajectory tracking~\cite{r-m:pereida-2019}, and adaptive and repetitive controllers of manipulators were designed in one approach by {\it Sadegh, et al.}~\cite{r-m:sadegh-1990-2}.  ILC has been synthesized on two-dimensional system theory~\cite{r-m:kurek-1993}, and higher-order ILC~\cite{r-m:bien-1989} draws on several past iterations, as the kernel of Proposition~\ref{prop:kernel} draws on several past repetitions and samples.  %
What the ELSTR adds is narrower than learning in both directions.  At every node of the lattice it fuses two priors of a black-box local model, one along time and one across the repetitions, by covariance intersection.  The weight is set from their normalized innovations.  The ELSTR\textquotesingle s one-step-ahead law, the law of the LSTR, inverts the fused model with a position gain that the regulator sets itself.  The bounds on the lattice and the black-box protocol of the evaluation are the rest of what is new.  %

Two observations about the LSTR lead to the ELSTR.  The LSTR learns each point of the trajectory from that point alone, although its neighbors along the trajectory also carry information about it.  In addition, as we show for exact data, once the task converges each repetition teaches it less, so that its covariance winds up over the repetitions.  The first costs it the start of a task that changes, and the second its response to a change of the plant.  This paper makes five contributions,
\begin{enumerate}
\item{{\it The LSTR revived:} The LSTR of 1990~\cite{r:beigi-cl-conf-1990,r:beigi-thesis-1991,r:beigi-cl-journal-1993} is simulated here at scale for the first time, on the conditions below, and the bounds of the fourth contribution describe what it knows.  Specified before the runs, it tracked better than the strongest classical ILC in 45 of the 48 conditions.  It was also the most accurate member of the family at convergence, in the sense of Section~\ref{sec:measure}, in 33.}  %
\item{{\it The ELSTR estimator:} At every node of the lattice it fuses the time prior and the repetition prior of a black-box local model by covariance intersection~\cite{r-m:julier-1997}, with a weight set from their normalized innovations.  So it spans the range between a regulator that learns along time only and the LSTR, as combined time-domain and iteration-domain adaptive laws do~\cite{r-m:chien-2008}.  With a constant weight and without its inflations, it is a weighted least-squares fit with a binomial kernel over the lattice.  A hybrid start, the H-ELSTR, controls with the time-domain model over the first repetitions.}
\item{{\it A regulator that sets its own gain:} The one-step-ahead law carries a weight on the increment of the input, chosen by a design rule.  The rule keeps the regulator's own recursion stable against the sampling zero of differenced velocities, whatever the coupling of the joints and the damping.  This holds when its model shares that zero, which is assumed and not enforced.  Take a rigid robot driven by its torques, with a common delay, an exact model, and the backward difference of the reference.  For such a robot, as the damping tends to zero, the rule also makes the nominal closed loop of every joint stable at every position gain up to 1.  Its position gain is set by heuristic rules in every repetition.  One damping and, where the velocity is differenced, the velocity of the reference are commissioned per robot and sensor, so that the regulators run as black boxes.}  %
\item{{\it Bounds on what the estimators know, and a conditional corridor:} The bounds are qualitative, with full proofs, and they assume bounded signals in closed loop.  What they add to the known results of least squares with forgetting is the convex combination of two priors at every node of the lattice.  The information of the ELSTR at a node is bounded above, as that of the LSTR is.  Beyond the first samples of a trip, it is also bounded below, uniformly in the repetition, under closed-loop excitation along each trip or over a window that spans the trips as well as the samples.  This excitation is assumed and not derived.  At the first samples it can decay as that of the LSTR does.  The information of the LSTR can use only the repetitions at one node, and with exact data it decays in every direction that a converging identical task stops exciting.  An error quadratic on the lattice, which the fusion never raises above the mix of its priors, is bounded at every node.  Beyond the first samples of a trip, under excitation along each trip, it bounds the prediction error of the model of the law.  The bound keeps the change of the plant along the task apart from that across the trips.  It is set beside the bound of the LSTR, which rests on excitation across the repetitions instead, so the two bounds do not rank the regulators.  On the setups with differenced velocities, a theorem keeps the robot in a corridor around its reference while two conditions hold.  A certificate that the run computes must hold, and a condition on constants of the plant, which the run cannot evaluate, must be met.  That condition is not met in any reported run.  For a plant linear and time invariant within the model class, an identity yields the prediction error.  Without forgetting, learning never makes the corridor worse than the initial model allows, but the parameter error need not vanish, so the ELSTR needs its forgetting.}  %
\item{{\it An evaluation in simulation} on six-link chains and models of the Pelican direct-drive arm~\cite{r-m:kelly-2005,r-m:campa-2004}, the PUMA 560~\cite{r-m:armstrong-1986,r-m:corke-1994}, and a Delta robot~\cite{r-m:wu-2024}, on aggressive motions with unmodeled friction.  The reference changes from trip to trip, by small variations of one motion of fixed duration or by a draw from a family of variants.  The evaluation also covers a changing payload, a drifting friction, and runs of 600 repetitions.  Classical ILC is commissioned on the nominal task and, as stronger baselines on the changing trips and the task families, on that task itself and as a bank of one ILC per variant.  The STR also runs with its model carried from trip to trip, alone and with a learned reference offset.  Every controller of a condition runs to the same number of repetitions, set by a rule of convergence.  The LSTR and the ELSTR, specified before the runs, tracked better than the strongest of these classical ILCs in 45 and 44 of the 48 conditions.  The only loss, of the LSTR, and the ties are all on the serial six-link chain (Section~\ref{sec:res_final}).  Against the warm STR with a learned reference offset, the baseline hardest for the ELSTR to beat, the ELSTR was better in 24 conditions, worse in 17, and level in 7.  That baseline adds a learned command, which removes a repeatable part of the error that the ELSTR leaves~\cite{r-m:beigi-2026-3}.  While the plant or the task changed, the ELSTR improved on the LSTR in three ways.  Its error summed over the first 20 repetitions was lower in 34 of the 38 conditions, significantly in 33, and its worst repetition was lower in 35, significantly in 31.  At a payload step on the one robot where the LSTR exhibited a burst, neither the ELSTR nor the H-ELSTR did.  The control effort of six controllers is reported as well, that of classical ILC in 35 of the 48 conditions.}  %
\end{enumerate}

A conference paper under review~\cite{r-m:beigi-2027} presents a preliminary form of the ELSTR and the H-ELSTR.  This paper adds the closed form of the estimator, the self-set gain, the bounds with their proofs, a conditional closed-loop statement, the strengthened baselines, the tasks that change, the control effort, and the long runs.  Every condition of this paper is given in full in Appendix~\ref{app:res-every}.  A companion paper adds a learned command to remove the error that the ELSTR leaves repeating~\cite{r-m:beigi-2026-3}.  %

\section{Lattice Learning Self-Tuning Regulation}
\label{sec:lattice}

\subsection{Setting and Modeling}
\label{sec:model}

A robot with $n$ joints executes a task of $N$ samples of period $T_s$ repeatedly.  The executions, which we also call {\it trips}, are indexed by the repetition $j$, and the data by the node $(j,k)$ of the lattice, with the repetition as a subscript.  The first execution is repetition 0, since no execution precedes it.  The reference of repetition $j$, $\mathbf{q}_{d,j}(k)$ and $\dot{\mathbf{q}}_{d,j}(k)$, is known at its start, and every repetition starts at rest at the first point of its own reference.  On the changing trips and the task families, 22 of the 48 conditions, it changes from trip to trip within a family of motions of the same kind and duration.  The instant $k$ of every trip therefore lies at a comparable phase of the motion (Section~\ref{sec:tasks}).  Under the changing payload and the drifting friction, 16 more, the plant changes from trip to trip instead.  The joint states are measured with additive noise,
\begin{equation}
\hat{\mathbf{q}}_j(k) = \mathbf{q}_j(k) + \mathbf{n}_{q,j}(k), \quad
\hat{\mathbf{v}}_j(k) = \dot{\mathbf{q}}_j(k) + \mathbf{n}_{v,j}(k).
\label{eq:meas}
\end{equation}

We model the noise as zero-mean, white in time, and independent across the repetitions, with the variances $\sigma_q^2$ and $\sigma_v^2$ known from the specification of the sensors.  This is a modeling statement, which sets the variance $\sigma^2$ of the estimator below, and no result of Section~\ref{sec:bounds} uses it.  On the realistic robots it holds only approximately.  A velocity differenced from the encoder carries a moving average of the quantization, so that the equation error below is a moving average of order two, and a gyro has a bias.  A single $\sigma^2$ for all joints assumes that their noise is alike.  %
Along the reference, the dynamics at the instant $k$ are described by the velocity model of {\it Koivo and Guo}~\cite{r-m:koivo-1983}, derived from the dynamics in Appendix~\ref{app:th-iomodel},
\begin{multline}
\mathbf{v}_j(k) = \sum_{i=1}^{2} \mathbf{A}_i(k) \mathbf{v}_j(k-i) + \sum_{i=1}^{2} \mathbf{B}_i(k) \mathbf{u}_{\mathrm{sc},j}(k-i) \\
+ \mathbf{h}(k) + \mathbf{w}_j(k),
\label{eq:arx}
\end{multline}
written as $\mathbf{v}_j(k) = \bm{\Theta}^T(k) \bm{\psi}_j(k) + \mathbf{w}_j(k)$, where $\mathbf{v}$ is the measured velocity $\hat{\mathbf{v}}$ of Equation~\ref{eq:meas}, written without its hat in the model, the estimator, and the prediction error.  The input $\mathbf{u}_{\mathrm{sc}}$ is the torque scaled by the torque limits, $\mathbf{h}(k)$ absorbs gravity and friction, and $\mathbf{w}$ is the equation error.  The regressor $\bm{\psi}$ stacks the two past velocities, the two past scaled torques, and a unit entry, $n_\psi = 4n+1$ entries shared by the $n$ outputs~\cite{r-m:koivo-1980}, so a six-link robot has 150 parameters per point.  Every trip starts at rest, and the regulators set the past velocities and inputs of the regressor to zero at its start.  So $\bm{\psi}_j(1)$ holds the unit entry alone in every trip, noise included, and $\bm{\psi}_j(2)$ holds zeros in the places of $\mathbf{v}_j(k-2)$ and $\mathbf{u}_{\mathrm{sc},j}(k-2)$.  %
When the repetitions follow references of the same kind closely, they visit nearby operating points at the same instant, so the coefficients depend on $k$ and only weakly on $j$.  The model has no position states, so a trip far from the others, or a repetition far from its reference, has other coefficients.  The method needs no parameter of the robot.  Beyond the model order, it needs the sign of the input gain, the type of the input, the sample period, the torque limits, and the noise of its sensors.  Where the velocity is differenced, it also needs the computation delay.

\subsection{Three Estimators on the Lattice}
\label{sec:estimators}

The three estimators differ only in the prior $(\hat{\bm{\Theta}}_p, \bm{\Sigma}_p)$ that the measurement of node $(j,k)$ corrects.  Each applies the recursive least-squares update,
\begin{align}
\bm{\kappa} &= \bm{\Sigma}_p \bm{\psi} \left(\sigma^2 + \bm{\psi}^T \bm{\Sigma}_p \bm{\psi}\right)^{-1}, \nonumber\\
\hat{\bm{\Theta}}_j(k) &= \hat{\bm{\Theta}}_p + \bm{\kappa} \left[\mathbf{v}_j(k) - \hat{\bm{\Theta}}_p^T \bm{\psi}\right]^T, \label{eq:rls}\\
\bm{\Sigma}_j(k) &= \bm{\Sigma}_p - \bm{\kappa} \bm{\psi}^T \bm{\Sigma}_p, \nonumber
\end{align}
where $\bm{\psi} = \bm{\psi}_j(k)$ and $\sigma^2$ is the variance of the equation error, $3\sigma_v^2$, plus, on the realistic robots, that of the velocity change that the torque noise causes in one sample.  The factor 3 is exact for a velocity differenced from the encoder with $\mathbf{A}_1 = \mathbf{I}$ and $\mathbf{A}_2 = \mathbf{0}$, whose equation error then holds $(\mathbf{n}_q(k) - 2\mathbf{n}_q(k-1) + \mathbf{n}_q(k-2))/T_s$, and conservative for white velocity noise.  %
The past velocities are also regressors, so the estimates are biased by the noise.  The initial estimate, $\hat{\bm{\Theta}}_0$, has $\mathbf{A}_1 = \mathbf{B}_1 = \mathbf{I}$ and zeros elsewhere, with the covariance $p_0\mathbf{I}$, $p_0 = 1$, so it starts with positive diagonal entries of the input gain.  The projection of the law (Section~\ref{sec:law}) keeps those entries positive in the model that the law inverts.  For $n > 1$ that does not keep a sign of the matrix, such as eigenvalues of $\mathbf{B}_1\hat{\mathbf{B}}_1^{-1}$ with positive real parts, on which a law that inverts $\hat{\mathbf{B}}_1$ relies, and such a condition is assumed.  %

{\it STR:} The prior is that of the previous instant, $\hat{\bm{\Theta}}_p = \hat{\bm{\Theta}}_j(k-1)$ and $\bm{\Sigma}_p = \bm{\Sigma}_j(k-1)/\bar{\lambda}$, with the forgetting factor $\bar{\lambda}$.  At $k = 1$ of every repetition it restarts from $(\hat{\bm{\Theta}}_0, p_0 \mathbf{I})$, so it measures what the adaptation along the time axis achieves within one trip (Figure~\ref{fig:lattice}a).  Since $\bm{\Theta}(k)$ changes along the trajectory, the estimate chases a moving target and lags it.  The {\it warm STR}, a baseline of Section~\ref{sec:protocol}, carries its estimate from the end of one trip into the next instead.

{\it LSTR:} In the LSTR as introduced in 1990~\cite{r:beigi-cl-conf-1990,r:beigi-thesis-1991,r:beigi-cl-journal-1993}, repetition 0 is run by the STR, whose estimate and covariance at each instant seed one estimator per instant.  %
From then on, the prior is that of the same instant in the previous repetition, $\hat{\bm{\Theta}}_p = \hat{\bm{\Theta}}_{j-1}(k)$ and $\bm{\Sigma}_p = \bm{\Sigma}_{j-1}(k)/\bar{\lambda}_{\mathrm{r}}$, so each estimate has a nearly stationary target (Figure~\ref{fig:lattice}b).  The model of the next point, $\hat{\bm{\Theta}}_{j-1}(k+1)$, was learned in the previous repetition.  Along the time axis it is non-causal, and it is available because the repetition domain learned it in advance, which is what makes time-dependent parameters usable for control.  The LSTR of 1990 controlled with a one-step-ahead law, as every member here does (Section~\ref{sec:law}).  The position gain that the law sets itself (Section~\ref{sec:gain}) is new, and every member, the LSTR included, runs with it.  %

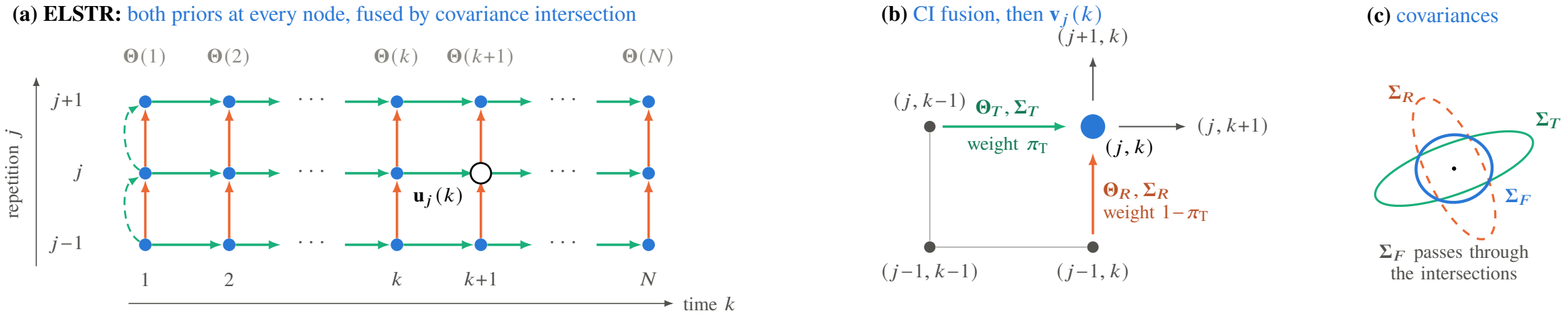
\begin{figure*}[t]
\centering
\resizebox{0.86\textwidth}{!}{%
\begin{tikzpicture}[x=1.08cm, y=0.92cm, font=\footnotesize]
  \begin{scope}[yshift=0.18cm]
    \latticegrid
    \foreach \y in {0,1,2} {
      \draw[strarr] (0,\y) -- (1,\y);
      \draw[strarr, shorten >=0pt] (1,\y) -- (1.62,\y);
      \draw[strarr, shorten <=0pt] (2.38,\y) -- (3,\y);
      \draw[strarr] (3,\y) -- (4,\y);
      \draw[strarr, shorten >=0pt] (4,\y) -- (4.62,\y);
      \draw[strarr, shorten <=0pt] (5.38,\y) -- (6,\y);
    }
    \foreach \x in {0,1,3,4,6} \foreach \y in {0,1} \draw[lstrarr] (\x,\y) -- (\x,\y+1);
    \foreach \x in {0,1,3,4,6} \foreach \y in {0,1,2} \node[fnode] at (\x,\y) {};
    \foreach \y in {1,2} \draw[stub, shorten <=2.4pt] (0,\y-1) to[out=150, in=210] (0,\y);
    \node[lnodehi] at (4,1) {};
    \node[font=\scriptsize, fill=white, inner sep=0.8pt] at (3.5,0.66) {$\mathbf{u}_j(k)$};
    \node[anchor=west] at (-1.7,3.2) {\textbf{(a) ELSTR:} {\color{cELSTR}both priors at every node, fused by covariance intersection}};
  \end{scope}
  \begin{scope}[xshift=10.1cm, yshift=0.15cm, x=1cm, y=1cm]
    \node[lnode] (a) at (0,0) {};
    \node[lnode] (b) at (2.1,0) {};
    \node[lnode] (c) at (0,1.55) {};
    \node[circle, fill=cELSTR, inner sep=0pt, minimum size=9pt] (n) at (2.1,1.55) {};
    \node[axlab, below] at (a.south) {$(j{-}1,k{-}1)$};
    \node[axlab, below] at (b.south) {$(j{-}1,k)$};
    \node[axlab, above] at (c.north) {$(j,k{-}1)$};
    \node[font=\scriptsize, anchor=north west, inner sep=1pt] at (2.2,1.43) {$(j,k)$};
    \draw[ink2!50, line width=0.4pt] (a) -- (b) (a) -- (c);
    \draw[strarr, shorten >=4.8pt] (c) -- (n)
      node[midway, above, text=cSTR!70!black, font=\scriptsize] {$\boldsymbol{\Theta}_T, \bm{\Sigma}_T$}
      node[midway, below, text=cSTR!70!black, font=\scriptsize] {weight $\fusew$};
    \draw[lstrarr, shorten >=4.8pt] (b) -- (n)
      node[pos=0.38, right, text=cLSTR!80!black, font=\scriptsize, align=left] {$\boldsymbol{\Theta}_R, \bm{\Sigma}_R$\\weight $1{-}\fusew$};
    \draw[ink2, line width=0.5pt, -{Latex[length=1.3mm]}, shorten <=4.8pt] (n) -- (3.3,1.55) node[axlab, right] {$(j,k{+}1)$};
    \draw[ink2, line width=0.5pt, -{Latex[length=1.3mm]}, shorten <=4.8pt] (n) -- (2.1,2.45) node[axlab, above] {$(j{+}1,k)$};
    \node[anchor=west] at (-0.75,2.97) {\textbf{(b)} {\color{cELSTR}CI fusion, then $\mathbf{v}_j(k)$}};
  \end{scope}
  \begin{scope}[xshift=16.85cm, yshift=1.16cm, x=1cm, y=1cm, scale=0.86]
    \draw[cSTR, line width=0.8pt] (0,0) ellipse[x radius=1.25, y radius=0.38, rotate=20];
    \draw[cLSTR, line width=0.8pt, dashed] (0,0) ellipse[x radius=1.15, y radius=0.42, rotate=115];
    \draw[cELSTR, line width=1.1pt] (0,0) ellipse[x radius=0.57, y radius=0.505, rotate=4.7];
    \fill[black] (0,0) circle (0.9pt);
    \node[text=cSTR!70!black, font=\scriptsize] at (1.42,0.72) {$\bm{\Sigma}_T$};
    \node[text=cLSTR!80!black, font=\scriptsize] at (-0.78,1.12) {$\bm{\Sigma}_R$};
    \node[text=cELSTR, font=\scriptsize, anchor=west] at (0.62,-0.42) {$\bm{\Sigma}_F$};
    \node[axlab, align=center] at (0,-1.4) {$\bm{\Sigma}_F$ passes through\\the intersections};
    \node[anchor=west] at (-1.45,2.28) {\textbf{(c)} {\color{cELSTR}covariances}};
  \end{scope}
\end{tikzpicture}
}
\caption{The ELSTR.  (a) Every node has two priors, the time prior from $(j,k-1)$, as in the STR, and the repetition prior from $(j-1,k)$, as in the LSTR, fused by covariance intersection (CI).  Every repetition starts at rest, so the time prior of the first node of a repetition is the first node of the previous one (dashed).  The prior of node $(j,k+1)$, the fusion of $\hat{\bm{\Theta}}_j(k)$ and $\hat{\bm{\Theta}}_{j-1}(k+1)$, is the model with which the law computes $\mathbf{u}_j(k)$.  (b) At node $(j,k)$ the priors are fused with the weights $\pi_{\mathrm{T}}$ and $1-\pi_{\mathrm{T}}$, and the update with the measurement $\mathbf{v}_j(k)$ starts from the fusion.  (c) The covariance of the fusion passes through the intersections of those of the two priors, so it does not claim more confidence than consistent priors support.}
\label{fig:elstr}
\end{figure*}

{\it ELSTR:} At node $(j,k)$ the ELSTR has both priors (Figure~\ref{fig:elstr}),
\begin{align}
\hat{\bm{\Theta}}_T &= \hat{\bm{\Theta}}_j(k-1), & \bm{\Sigma}_T &= \bm{\Sigma}_j(k-1)/\bar{\lambda} + q_t\mathbf{I}, \label{eq:prior_t}\\
\hat{\bm{\Theta}}_R &= \hat{\bm{\Theta}}_{j-1}(k), & \bm{\Sigma}_R &= \bm{\Sigma}_{j-1}(k)/\bar{\lambda}_{\mathrm{r}} + q_r\mathbf{I}, \label{eq:prior_r}
\end{align}
where the inflations $q_t \mathbf{I}$ and $q_r \mathbf{I}$ allow for the variation of the parameters along the trajectory and across the repetitions.  At $k = 1$ the time prior is node $(j-1,1)$.  The two priors share measurement history, so they are correlated with an unknown cross-covariance.  {\it Covariance intersection}~\cite{r-m:julier-1997} fuses them consistently for any correlation,  %
\begin{align}
\bm{\Sigma}_F^{-1} &= \pi_{\mathrm{T}} \bm{\Sigma}_T^{-1} + (1-\pi_{\mathrm{T}}) \bm{\Sigma}_R^{-1}, \label{eq:ci}\\
\hat{\bm{\Theta}}_F &= \bm{\Sigma}_F \left[\pi_{\mathrm{T}} \bm{\Sigma}_T^{-1} \hat{\bm{\Theta}}_T + (1-\pi_{\mathrm{T}}) \bm{\Sigma}_R^{-1} \hat{\bm{\Theta}}_R\right], \label{eq:ci_theta}
\end{align}
and the update of Equation~\ref{eq:rls} starts from the fused prior.  If both priors are consistent, the fused covariance is never smaller than the true covariance of the fused estimate~\cite{r-m:julier-1997}.  The fusion is the log-linear pooling of the two Gaussian priors~\cite[Eq.~(9)]{r-m:hurley-2002}.  The weight that minimizes the determinant of $\bm{\Sigma}_F$ would minimize the entropy of the pooled density, which {\it Hurley} calls its Shannon information~\cite[Sec.~3.1, Eq.~(15)]{r-m:hurley-2002}.  %
Here the two priors are consistent only approximately, for three reasons.  The noisy regressors bias the estimates, and the time prior is biased by the change of $\bm{\Theta}$ from $k-1$ to $k$.  Also, the weight depends on the current measurement, whereas the guarantee holds for a weight chosen before it.  The ELSTR sets the weight instead from a normalized-innovation score of each prior.  For $X \in \{T, R\}$,
\begin{equation}
\nu_X = \frac{\left\|\mathbf{v}_j(k) - \hat{\bm{\Theta}}_X^T \bm{\psi}\right\|^2}{\sigma^2 + \bm{\psi}^T \bm{\Sigma}_X \bm{\psi}}, \qquad
\bar{\omega}_X \leftarrow \alpha\, e^{-\nu_X/2} + (1-\alpha)\, \bar{\omega}_X,
\label{eq:conf}
\end{equation}
and $\pi_{\mathrm{T}} = \bar{\omega}_T / (\bar{\omega}_T + \bar{\omega}_R)$, kept in $[\pi_{\min}, 1-\pi_{\min}]$, where $\alpha$ smooths the confidences along the trajectory, and they restart from 1 at the first node of every repetition.  With $\pi_{\mathrm{T}} = 1$ the estimator would follow the time axis like the STR, except that each repetition would start from the estimate of node $(j-1,1)$ rather than from $\hat{\bm{\Theta}}_0$.  With $\pi_{\mathrm{T}} = 0$ it would be the LSTR with the inflation $q_r$.  For the first node of a repetition the time prior is the first node of the previous one, $(j-1,1)$, with the forgetting $\bar{\lambda}$ and the inflation $q_t$ of the time prior.  The repetition prior is the same node with $\bar{\lambda}_{\mathrm{r}}$ and $q_r$.  In repetition 0 only the time prior exists, so $\pi_{\mathrm{T}} = 1$ and the inflation $q_t\mathbf{I}$ is left out, and the STR, the LSTR, and the ELSTR are identical there.  To control the robot from $k$ to $k+1$, the regulator uses the fused prior of node $(j,k+1)$.  It combines the newest estimate along the time axis, $\hat{\bm{\Theta}}_j(k)$, which already reflects the current trip, with the model of point $k+1$ from the previous repetition.  It fuses them with the weight $\pi_{\mathrm{T}}$ that the confidences reached after the measurement of node $(j,k)$, so the input does not depend on $\mathbf{v}_j(k+1)$.  At node $(j,k+1)$ the estimator fuses the same two priors again, with the weight updated from $\mathbf{v}_j(k+1)$, so the model of the law and the prior that the update corrects differ in their weight only.  The guarantee of covariance intersection, which needs a weight chosen before the measurement, thus covers the model of the law but not the prior of the update.  No result of Section~\ref{sec:bounds} relies on that guarantee.  %

{\it What the ELSTR computes:} Covariance intersection is linear in information form, so the ELSTR has a closed form.  The proofs of the results of this paper are in Appendix~\ref{ap:proofs}.

\begin{proposition}[Lattice Kernel]
\label{prop:kernel}
Hold $\pi_{\mathrm{T}}$ constant and leave out the inflations.  Let $\mathbf{Y} = \bm{\Sigma}^{-1}$.  Then, for $j \ge 1$ and $k \ge 2$,
\begin{equation}
\mathbf{Y}_j(k) = \pi_{\mathrm{T}}\bar{\lambda}\,\mathbf{Y}_j(k-1) + (1-\pi_{\mathrm{T}})\bar{\lambda}_{\mathrm{r}}\,\mathbf{Y}_{j-1}(k) + \bm{\psi}\bm{\psi}^T/\sigma^2,
\label{eq:kernel_rec}
\end{equation}
and $\mathbf{Y}\hat{\bm{\Theta}}$ obeys the same recursion with $\bm{\psi}\mathbf{v}_j^T(k)/\sigma^2$.  So $\hat{\bm{\Theta}}_j(k)$ is the weighted least-squares fit to the data of the nodes $(j-b,k-a)$, $a, b \ge 0$, with the weights, exact for the nodes with $j - b \ge 1$ and $k - a \ge 2$, which the boundaries $j = 0$ and $k = 1$ do not reach,
\begin{equation}
\varsigma(a,b) = \binom{a+b}{a} x^a y^b, \quad x = \pi_{\mathrm{T}}\bar{\lambda}, \quad y = (1-\pi_{\mathrm{T}})\bar{\lambda}_{\mathrm{r}},
\label{eq:kernel}
\end{equation}
which on a lattice without boundaries sum to $1/(1-x-y)$, with the mean time offset $x/(1-x-y)$.
\end{proposition}

For $\bar{\lambda} = \bar{\lambda}_{\mathrm{r}} = 0.98$ and $\pi_{\mathrm{T}} = 0.5$, the weights sum to 50, and the mean time offset is 24.5 samples.  The time share of the kernel thus centers the model of point $k$ somewhat earlier along the trajectory.  Early in the learning, the data along time reduce the variance quickly, and later, where the measurements are precise, the lag may cost more than it saves.  The inflation $q_t\mathbf{I}$ caps the information of the time prior at $1/q_t$, so the effective lag is shorter.  On a task that changes from trip to trip, the time direction also carries the information of the current trip, which the repetition direction, built from earlier trips, does not have.

{\it H-ELSTR:} The H-ELSTR runs the STR and the ELSTR side by side on the same data and controls with the blend of their models of the next point, $\hat{\bm{\Theta}}_{\mathrm{H}} = (1-\beta)\,\hat{\bm{\Theta}}_{\mathrm{STR}} + \beta\,\hat{\bm{\Theta}}_{\mathrm{ELSTR}}$.  Here $\beta$ is 0 in repetitions 0 and 1, 0.25, 0.5, and 0.75 in repetitions 2 to 4, and 1 from repetition 5 onward, a schedule set by hand and varied in Section~\ref{sec:res_ablations}.

{\it Implementation:} All estimators propagate Cholesky factors, with Potter's update~\cite{r-m:bierman-1977} and the inflation and the fusion as QR factorizations in square-root information form, so no covariance is inverted (Appendix~\ref{app:th-est}).  All runs use $\bar{\lambda} = \bar{\lambda}_{\mathrm{r}} = 0.98$, $q_t = 10^{-4}$, $q_r = 10^{-6}$, $\alpha = 0.05$, and $\pi_{\min} = 0.05$, which were never searched.  Section~\ref{sec:res_ablations} changes each of them.  When the measured position error of a repetition, the root mean square over its joints and samples, exceeds 0.5 rad, we consider the arm {\it lost}.  No repetition is discarded, so every lost repetition counts against the regulator that lost it.

\section{One-Step-Ahead Control with a Self-Set Gain}
\label{sec:osa}

\subsection{The Law}
\label{sec:law}

The regulator uses the model of node $(j,k+1)$ and chooses the scaled input that makes the predicted velocity equal to the target,
\begin{equation}
\mathbf{v}_{\mathrm{des},j}(k+1) = \dot{\mathbf{q}}_{d,j}(k+1) + \frac{1}{T_s}\,\mathbf{C}_{\mathrm{p}}(j)\left[\mathbf{q}_{d,j}(k) - \hat{\mathbf{q}}_j(k)\right],
\label{eq:vdes}
\end{equation}
where the reference is that of the current trip and $\mathbf{C}_{\mathrm{p}}(j) = \diag(c_1(j), \ldots, c_n(j))$ holds the dimensionless position gains, which remove a position error with the time constant $T_s/c_l$.  With $\bm{\chi}_j(k)$ the predicted contribution of the past velocities, the past inputs, and the bias to $\mathbf{v}_j(k+1)$, indexed by the sample at which it is computed, the plain law solves $\hat{\mathbf{B}}_1 \mathbf{u}_{\mathrm{sc},j}(k) = \mathbf{v}_{\mathrm{des},j}(k+1) - \bm{\chi}_j(k)$.  It is nearly deadbeat, so it passes the measurement noise to the input through the inverse of $\hat{\mathbf{B}}_1$.  The law instead minimizes,
\begin{multline}
\left\|\hat{\mathbf{B}}_1 \mathbf{u}_{\mathrm{sc}} - (\mathbf{v}_{\mathrm{des}} - \bm{\chi})\right\|^2 + \varepsilon\, \bar{g}\, \|\mathbf{u}_{\mathrm{sc}}\|^2 \\
+ \rho \left\|\hat{\mathbf{B}}_1 \left[\mathbf{u}_{\mathrm{sc}} - \mathbf{u}_{\mathrm{sc},j}(k-1)\right]\right\|^2,
\label{eq:gmv}
\end{multline}
where $\bar{g} = \tr(\bm{\Xi})/n$, with $\bm{\Xi} = \hat{\mathbf{B}}_1^T \hat{\mathbf{B}}_1$, makes the damping relative to the scale of $\hat{\mathbf{B}}_1$.  The last term weighs the change of the next velocity that the increment of the input causes.  It is the generalized minimum variance idea of~\cite{r-m:clarke-1975} made multivariable as in~\cite{r-m:koivo-1980}.  Setting the gradient to zero yields,
\begin{multline}
\mathbf{u}_{\mathrm{sc},j}(k) = \mathbf{M}_{\mathrm{v}} \left[\mathbf{v}_{\mathrm{des},j}(k+1) - \bm{\chi}_j(k)\right] \\
+ \left(\bm{\Xi} + \mathbf{R} + \mathbf{W}\right)^{-1} \mathbf{W}\, \mathbf{u}_{\mathrm{sc},j}(k-1),
\label{eq:law}
\end{multline}
with $\mathbf{M}_{\mathrm{v}} = (\bm{\Xi} + \mathbf{R} + \mathbf{W})^{-1}\hat{\mathbf{B}}_1^T$, the damping $\mathbf{R} = \varepsilon\, \bar{g}\, \mathbf{I}$, and the weight $\mathbf{W} = \rho\,\bm{\Xi}$.  The input is clipped to its limits, and the estimators, the regressor, and the law at the next sample are given the applied input, so $\mathbf{u}_{\mathrm{sc},j}(k-1)$ in Equations~\ref{eq:gmv} and~\ref{eq:law} is the applied one.

{\it Two safeguards:} The law inverts $\hat{\mathbf{B}}_1$, so it keeps each diagonal entry of the $\hat{\mathbf{B}}_1$ that it inverts at or above 0.2 of the median of that entry over repetition 0.  It also adds $10^{-6}\|\hat{\mathbf{B}}_1\|\mathbf{I}$ where its reciprocal condition number falls below $10^{-6}$.  This is a projection of the model that the law uses, and it leaves the estimators as they are~\cite[Thm.~4.4]{r-m:egardt-1979}.  The law forms $\bm{\Xi}$, $\bar{g}$, $\mathbf{M}_{\mathrm{v}}$, and $\mathbf{W}$ from the projected input gain, and Section~\ref{sec:bounds_cert} counts what the projection changes in the shortfall of the law.  The velocity of the reference in Equation~\ref{eq:vdes}, $\dot{\mathbf{q}}_{d,j}(k+1)$, is its derivative.  Where the velocity is differenced, it may instead be its backward difference, $(\mathbf{q}_{d,j}(k+1) - \mathbf{q}_{d,j}(k))/T_s$, which makes the sampling term of Equation~\ref{eq:pos_rec} zero.  Which of the two yields the smaller error depends on the lag of the loop, so the choice is commissioned once per robot and sensor, with the damping.  %

{\it The sampling zero and coupled joints:} Let the velocity be the backward difference of the encoder positions, and let the input be applied after a computation time of a share $\delta$ of the sample.  Over one sample the acceleration is then held at the previous input for the share $\delta$ and at the new one for the rest.  Integrating it twice and differencing puts the input into the sampled velocity as $b_1 u(k-1) + b_2 u(k-2) + b_3 u(k-3)$, with $b_1 = (1-\delta)^2/2$, $b_2 = 1/2 + \delta - \delta^2$, and $b_3 = \delta^2/2$.  We neglect $b_3$, 0.5\% of $b_1 + b_2$ at $\delta = 0.1$, which leaves a zero at $-z_{\mathrm{s}}$, $z_{\mathrm{s}} = b_2/b_1 = 1.457$, outside the unit circle~\cite{r-m:astrom-1984-1} (Appendix~\ref{app:th-zero}).  %
The plain law cancels it.  For a single joint, the coefficient of $u(k-1)$ in the law, the pole of the regulator itself, is $z_{\mathrm{u}} = (\rho - z_{\mathrm{s}})/(1 + \rho + \varepsilon)$.  For the plain law, $\rho = \varepsilon = 0$, it is $-z_{\mathrm{s}} = -1.457$, so the input diverges with alternating sign.  %
The pole is stable for $\rho > (z_{\mathrm{s}} - 1 - \varepsilon)/2$, and so for every damping if $\rho > (z_{\mathrm{s}} - 1)/2 = 0.23$.  This matters because a saturating input opens the loop, and an unstable regulator then drives the input from one limit to the other.

The stability of the regulator itself is not that of the closed loop.  Let the model equal the plant, with $a_1 = 1$ and $a_2 = 0$, as for a rigid joint driven by its torque, and let the law use the backward difference of the reference.  The state of the loop of the joint is then its position error, its velocity, and its last input, and eliminating them yields the characteristic polynomial,
\begin{equation}
D(z) = (z-1)^2\left[(1+\rho+\varepsilon)z + z_{\mathrm{s}} - \rho\right] + \left[(1+c)z - 1\right](z + z_{\mathrm{s}}),
\label{eq:clpoly}
\end{equation}
where $c$ is the position gain of the joint.  Without the position term, $c = 0$, it is $(z-1)$ times $(1+\rho+\varepsilon)z^2 + (z_{\mathrm{s}} - 2\rho - \varepsilon)z + \rho$, so the velocity loop is stable for $\rho > (z_{\mathrm{s}} - 1 - 2\varepsilon)/4$.  For $\varepsilon \to 0$ and $0 < c \le 1$, the Jury conditions make the loop stable if and only if
\begin{equation}
\max\Big\{\frac{(z_{\mathrm{s}}-1)(2-c)}{8}, \frac{(1-c)z_{\mathrm{s}} - 1}{4 + c(1+z_{\mathrm{s}})}\Big\} < \rho < \frac{(1-c)z_{\mathrm{s}} + 1}{c(1+z_{\mathrm{s}})},
\label{eq:clcond}
\end{equation}
which $(z_{\mathrm{s}} - 1)/4 < \rho < 1/(1+z_{\mathrm{s}})$ ensures for every such $c$.  On a grid of $\rho \le 1.5$, $c \le 1$, and $\varepsilon \le 10$, no damping made a stable loop of a single joint unstable.  At $z_{\mathrm{s}} = 1.457$ the sufficient range is $0.11 < \rho < 0.41$.  At the gains near 0.4 that the cap of Section~\ref{sec:gain} allows, the upper bound of Equation~\ref{eq:clcond} is 1.9, so the bound for the regulator itself, $\rho > 0.23$, is the binding one.  %
For a rigid robot with a common delay, $\mathbf{B}_2 = z_{\mathrm{s}}\mathbf{B}_1$, and for $\varepsilon \to 0$ the coefficient of $\mathbf{u}_{\mathrm{sc}}(k-1)$ in the law is $\bm{\Phi} = (\bm{\Xi} + \mathbf{W})^{-1}(\mathbf{W} - z_{\mathrm{s}}\bm{\Xi})$.  With a weight on the diagonal alone, $\mathbf{W} = \rho\diag(\bm{\Xi})$, the regulator is stable only for $\rho > (z_{\mathrm{s}} - 1)\lambdacirc_{\max}/2$, with $\lambdacirc_{\max} \ge 1$ the largest eigenvalue of the input Gramian normalized to a unit diagonal.  It reaches 1.92 on the Pelican, 1.60 on the PUMA 560, and 2.13 on the Delta robot along their tasks, so the coupling raises the bound to 0.36 to 0.49.  %
With the full weight $\mathbf{W} = \rho\bm{\Xi}$, $\bm{\Phi} = (\rho - z_{\mathrm{s}})\mathbf{I}/(1+\rho)$, stable for $\rho > 0.23$ whatever the coupling, as long as the model shares the zero, $\hat{\mathbf{B}}_2 = z_{\mathrm{s}}\hat{\mathbf{B}}_1$.  With the damping, the eigenvalues of $\bm{\Phi}$ are $(\rho - z_{\mathrm{s}})\lambdacirc/((1+\rho)\lambdacirc + \varepsilon\bar{g})$, with $\lambdacirc$ an eigenvalue of $\bm{\Xi}$, so the regulator's own recursion is stable for every $\varepsilon \ge 0$ when $\rho > 0.23$.  With $\mathbf{A}_1 = \mathbf{I}$, $\mathbf{A}_2 = \mathbf{0}$, the model equal to the plant, and $\varepsilon = 0$, the nominal closed loop then splits, in the coordinates $\mathbf{B}_1\mathbf{u}_{\mathrm{sc}}$, into the loops of the joints.  Each has the polynomial of Equation~\ref{eq:clpoly} at $\varepsilon = 0$ and its own gain.  For $\varepsilon > 0$ the damping enters these coordinates as $\varepsilon\bar{g}(\mathbf{B}_1\mathbf{B}_1^T)^{-1}$, which couples the joints.  The grid above covers a single joint, so the nominal loop of the coupled joints at the commissioned damping, up to 1 on the Delta robot (Table~\ref{tab:pA_settings}), is not covered.  %
In general $\bm{\Phi} = (\rho\mathbf{I} - \hat{\mathbf{B}}_1^{-1}\hat{\mathbf{B}}_2)/(1+\rho)$, which is stable when every eigenvalue $\lambdacirc$ of $\hat{\mathbf{B}}_1^{-1}\hat{\mathbf{B}}_2$ lies in the disc $|\lambdacirc - \rho| < 1 + \rho$.  This condition is assumed.  The estimator leaves $\hat{\mathbf{B}}_2$ free, and the projection floors the diagonal of $\hat{\mathbf{B}}_1$ without enforcing it, so the regulator is stable only while its learned model shares the zero closely enough.  The bound on $\rho$ also grows with the computation time, $(z_{\mathrm{s}} - 1)/2 = 0.37$ at $\delta = 0.15$, so $\rho = 0.3$ belongs to $\delta = 0.1$.  %
We use $\rho = 0.3$ wherever the velocity is differenced and $\rho = 0$ elsewhere.  The weight thus belongs to the sensor and the computer, which the implementer of the controller knows, not to the condition.  It is a design rule with a nominal guarantee, for an exact model and as the damping tends to zero, and the closed loop with a learned model is the subject of Section~\ref{sec:bounds_cert}.  %

\subsection{The Gain the Regulator Sets Itself}
\label{sec:gain}

The gains $c_l$ are not tuned, and Appendix~\ref{app:th-gain} presents their rule in full.  At the start of every repetition the regulator sets the gain of every joint as the least of three bounds, $c_l(j) = \min\{c_{\mathrm{Kh},l}(j), c_{\mathrm{cap},l}(j)\}$.  Here $c_{\mathrm{Kh},l}$ is a Kalman bound capped by the headroom of the actuators, and $c_{\mathrm{cap},l}$ is a damping cap.

{\it The Kalman bound:} When the law meets its velocity target of one joint up to an error $w(k)$, the position error obeys $e(k+1) = (1 - c)\, e(k) + c\, n_q(k) - T_s\, w(k)$.  For white $n_q$ and $w$, of variances $\sigma_q^2$ and $\sigma_w^2$, the gain that minimizes the stationary variance of $e$ is,
\begin{equation}
c_K(r_{\mathrm{K}}) = \frac{-r_{\mathrm{K}} + \sqrt{r_{\mathrm{K}}^2 + 4r_{\mathrm{K}}}}{2}, \qquad r_{\mathrm{K}} = \frac{T_s^2 \sigma_w^2}{\sigma_q^2},
\label{eq:auto_c}
\end{equation}
the steady-state gain of a Kalman filter that tracks a random walk with the increments $T_s w$ through measurements with the noise $n_q$~\cite{r-m:astrom-1997}, which is the role of the position term.  The variance $\sigma_{q,l}^2$ is that of the sensor, $\Delta_{q,l}^2/12$ for an encoder of resolution $\Delta_{q,l}$, and the regulator measures $\sigma_{w,l}^2$ from the one-step prediction error of its own model, $p_l(k) = \hat{v}_l(k) - \hat{\bm{\theta}}_l^T\bm{\psi}(k)$, over the previous repetition,
\begin{multline}
\hat\sigma_{w,l}^2(j) = \max\Big\{\frac{1}{N}\sum_{k} p_{j-1,l}^2(k) - \sigma_{v,l}^2, \\
\frac{1}{N}\sum_{k}\sum_{i=1}^{2}\sum_{m=1}^{n} \hat{A}_{j-1,i,lm}^2(k)\,\sigma_{v,m}^2\Big\},
\label{eq:auto_sigw}
\end{multline}
where the subtraction removes the noise of the measured velocity, which does not move the velocity itself, and the second term is a floor for the noise that the law passes on through $\hat{\mathbf{A}}_i$.  The measured velocities enter the law through $\hat{\mathbf{A}}_i$.  Their noise therefore moves the input, and with it the velocity of joint $l$, by about that much in every sample, whatever the prediction error of the model.  The first term already holds this noise where the model does not predict it, so the second is a floor and not an added term, which would count the noise twice.  %
Where the velocity is differenced, its noise is correlated in time and the model learns to predict part of it.  Without the floor, the gain of a joint of the PUMA 560 fell to zero after 23 repetitions and its position drifted.  %
The gain is thus large while the model is poor and small once the noise of the sensor dominates.

{\it The headroom:} Through $\mathbf{M}_{\mathrm{v}}$ the position term puts the variance $\sum_m (c_m/T_s)^2\sigma_{q,m}^2 [\mathbf{M}_{\mathrm{v}}]_{lm}^2$ into the scaled input of joint $l$.  To assign every joint a bound of its own, we take it as $(c_l/T_s)^2\sigma_{q,l}^2\|\mathbf{m}_l\|^2$, with $\mathbf{m}_l$ the row $l$ of $\mathbf{M}_{\mathrm{v}}$, which is exact when the products $c_m\sigma_{q,m}$ are the same for all joints.  %
We keep it, at $n_\sigma = 2$ standard deviations, inside the room that the input of the task, the law without its position term, leaves below the limit, which bounds the gain at sample $k$ by $c_{h,l}(k) = T_s(1 - |u_{\mathrm{task},l}(k)|)/(n_\sigma\sigma_{q,l}\|\mathbf{m}_l(k)\|)$.  Without it, on an idealized arm, the noise of the position term filled the room below the limits, and the clipped input of the task left a systematic error.  %
A gain that moves from sample to sample is itself harmful where the law reaches its target over several samples, so the gain of repetition $j$ is set at its start and held,
\begin{equation}
c_{\mathrm{Kh},l}(j) = \frac{1}{N}\sum_{k=1}^{N} \min\big\{c_K(T_s^2\hat\sigma_{w,l}^2(j)/\sigma_{q,l}^2),\; c_{h,j-1,l}(k)\big\}.
\label{eq:auto_avg}
\end{equation}
On the Pelican with differenced velocities, without the damping cap, a gain moving around 0.8 led to 12.1 mrad, and 0.82 held fixed led to 1.2 mrad, on one tuning seed.  %

{\it The damping cap:} Neither bound looks at the dynamics of the loop that the gain closes.  On one joint, the law of Equation~\ref{eq:law} meets the share $\mu_l = (\hat{\mathbf{B}}_1\mathbf{M}_{\mathrm{v}})_{ll}$ of a change of its target in one sample and keeps the share $\vartheta_l = (\hat{\mathbf{B}}_1(\bm{\Xi} + \mathbf{R} + \mathbf{W})^{-1}\mathbf{W}\hat{\mathbf{B}}_1^{-1})_{ll}$ of its last input, in units of the velocity.  If the velocity had no memory and the input acted within one sample, as behind a velocity servo, the position loop would be a first-order lag under a position gain, critically damped at $c_{\mathrm{crit}}(\mu) = (1 - \sqrt{1 - \mu})^2/\mu$.  In that case, its spectral radius would not fall for larger gains.  For a torque input with a differenced velocity, however, the loop of the joint is of the third order.  Its state is the position, the velocity, and the last input, its velocity coefficient is $a_1 = 1$, and it has the zero $z_{\mathrm{s}}$.  Its characteristic polynomial is $(z - \vartheta_l + \mu_l z_{\mathrm{s}})(z-1)^2 + \mu_l(z + z_{\mathrm{s}})[(1+c)z - 1]$, which for a single joint with $\varepsilon \to 0$, $\mu_l = 1/(1+\rho)$, and $\vartheta_l = \rho/(1+\rho)$ is $D(z)/(1+\rho)$ of Equation~\ref{eq:clpoly}.  Its spectral radius $r(c)$, the largest modulus of its roots, has a minimum near $c = 0.40$ at $\rho = 0.3$, where $c_{\mathrm{crit}}$ equals 0.351.  %
The cap is therefore
\begin{equation}
c_{\mathrm{cap},l}(j) =
\begin{cases}
\min\{c : r(c) \le 1.005 \min_{c'} r(c')\}, & \text{(S)},\\
c_{\mathrm{crit}}\big(\mu_l(j)\big), & \text{otherwise},
\end{cases}
\label{eq:caprule}
\end{equation}
where (S) is a torque input with a differenced velocity.  The first case is the smallest gain whose radius comes within 0.5\% of the smallest possible.  It is computed on a grid of $c$ at the start of every repetition from the shares of the previous one.  For a first-order lag the first case reduces to $c_{\mathrm{crit}}$.  It needs one fact more than the weight, whether the input is a torque, which the implementer knows.  In a pilot on eight tuning seeds, the cap from the loop cut the error of the ELSTR by 10\% to 20\% on every seed.  This held on the Pelican, the PUMA 560, and the Delta robot with differenced velocities.  %
The first repetition takes $\min\{c_K(T_s^2\sigma_{v,l}^2/\sigma_{q,l}^2), c_{\mathrm{crit}}(1/(1+\rho))\}$.  These bounds are heuristics: a stationary Kalman gain for a random walk, a room for the noise below the limits, and the damping of a nominal loop of one joint.  No result of this paper ties them to the stability of the closed loop.  The certificate of Section~\ref{sec:bounds_cert} monitors their floor instead.  Algorithm~\ref{alg:family} gathers the STR and the members of the family, the LSTR, the ELSTR, and the H-ELSTR.  %

\begin{algorithm}[t]
\caption{The STR and the members of the ELSTR family, the LSTR, the ELSTR, and the H-ELSTR, with the gain they set themselves}
\label{alg:family}
\begin{algorithmic}[1]
\Require the model order, the sign of the input gain, $T_s$, the torque limits, $\sigma_q$, $\sigma_v$, $\delta$ where the velocity is differenced, the type of the input, $\rho$, the constants of Section~\ref{sec:estimators}, and the member
\Statex {\it Commissioned once per robot and sensor on its nominal repeated task, on the tuning seeds:} the damping $\varepsilon$ and, where the velocity is differenced, the velocity of the reference in Equation~\ref{eq:vdes}
\State $\hat{\bm{\Theta}} \gets \hat{\bm{\Theta}}_0$ and $\bm{\Sigma} \gets p_0\mathbf{I}$, for the STR and at every node of the member
\For{$j = 0, 1, 2, \ldots$}
    \State receive the reference of trip $j$, set $c_l(j)$ by Equations~\ref{eq:auto_c} to~\ref{eq:caprule}, and, for the H-ELSTR, set $\beta$
    \For{$k = 1, \ldots, N$}
        \State measure $\hat{\mathbf{q}}_j(k)$ and $\hat{\mathbf{v}}_j(k)$, and form $\bm{\psi}_j(k)$
        \State STR: update its estimate along time by Equation~\ref{eq:rls}, restarted from $\hat{\bm{\Theta}}_0$ at $k = 1$
        \If{$j = 0$}
            \State the member's estimate and covariance of node $(0,k)$ are those of the STR (the seeding of 1990)
        \Else
            \State LSTR: update the estimate of node $(j-1,k)$, its prior, into that of node $(j,k)$ by Equation~\ref{eq:rls}, with the forgetting $\bar{\lambda}_{\mathrm{r}}$
            \State ELSTR: update the weight by Equation~\ref{eq:conf} from $\mathbf{v}_j(k)$, fuse the priors of node $(j,k)$ by Equations~\ref{eq:prior_t} to~\ref{eq:ci_theta}, then update by Equation~\ref{eq:rls}
        \EndIf
        \State form the model of node $(j,k+1)$: the STR's estimate, the LSTR's of node $(j-1,k+1)$, or the ELSTR's priors of node $(j,k+1)$ fused with the weight of node $(j,k)$.  H-ELSTR: blend the ELSTR's and the STR's with $\beta$
        \State project: raise each diagonal entry of its $\hat{\mathbf{B}}_1$ to at least 0.2 of its median over repetition 0, and keep $\hat{\mathbf{B}}_1$ invertible
        \State $\mathbf{u}_{\mathrm{sc},j}(k) \gets$ Equation~\ref{eq:law} with the target of Equation~\ref{eq:vdes}, clipped to the limits
        \State store $p_l^2(k)$, $c_{h,l}(k)$, and the shares $\mu_l(k)$ and $\vartheta_l(k)$ for the gain of trip $j+1$
    \EndFor
\EndFor
\end{algorithmic}
\end{algorithm}

{\it The damping, commissioned once:} The cautious law of {\it {\AA}str\"{o}m and Wittenmark}~\cite{r-m:astrom-1995} would set the damping from the uncertainty of $\hat{\mathbf{B}}_1$.  On the Pelican, the PUMA 560, and the Delta robot with differenced velocities, it set the damping from 0.37 to 541 times the commissioned value.  It was level with the commissioned damping on the Pelican, at a ratio of 0.99.  However, it raised the error of the ELSTR by 24\% on the PUMA 560 and by 26\% on the Delta robot, over repetitions 21 to 30 on the seeds of the commissioning.  A rule from the uncertainty alone thus did not serve every robot.  %
No fixed value serves every robot either.  The damping is therefore commissioned once per robot and sensor on the nominal task, as classical ILC is (Appendix~\ref{app:th-comm}).  The ELSTR runs 30 repetitions on the commissioning seeds at $\varepsilon \in \{10^{-4}, \ldots, 1\}$, a decade apart and extended by a decade past an edge that wins.  Among the dampings that lose no more repetitions than $\varepsilon = 10^{-3}$, the one with the smallest median error of repetitions 21 to 30 is kept.  It serves every regulator, task, and noise level of that robot and sensor (Table~\ref{tab:pA_settings}).

\section{What the Estimators Know}
\label{sec:bounds}

The models are local linearizations, so how fast an estimator acquires a usable model, and whether it keeps it, is a question of safety as much as of performance.  This section bounds what the estimators know, the error of the model with which the law computes its input (Section~\ref{sec:bounds_track}), and the position error in closed loop (Section~\ref{sec:bounds_cert}).  Section~\ref{sec:bounds_weak} weakens the assumptions.  The bounds are qualitative.  Their worst-case constants are far too small to guarantee the accuracy of a robot, and they describe mechanisms rather than rank the regulators.  The proofs are in Appendix~\ref{ap:proofs}.  We work in information form, $\mathbf{Y} = \bm{\Sigma}^{-1}$, write $\bar{\lambda}_{\max} = \max(\bar{\lambda}, \bar{\lambda}_{\mathrm{r}})$, $\|\cdot\|$ for the spectral norm, $\lambdacirc_{\min}(\mathbf{Y})$ for the smallest eigenvalue of $\mathbf{Y}$, and $\mathbf{M} \succeq \mathbf{N}$ when $\mathbf{M} - \mathbf{N}$ is positive semidefinite.  The robots are nonlinear, so the parameters of a node are not unique.  We take $\bm{\Theta}_j(k)$ to be those of the linearization of the plant along the reference of trip $j$ at instant $k$.  They depend on $j$ only through a change of the trip.  The term $\mathbf{w}_j(k)$ in Equation~\ref{eq:arx} then holds the noise and the error of that linearization at the actual state, which grows with the distance from the reference.  It also holds the friction that the bias $\mathbf{h}(k)$ does not capture, such as the jump of Coulomb friction at a reversal of the velocity.

Several results assume {\it exact data and constant parameters}, $\mathbf{w} = \mathbf{0}$ and $\bm{\Theta}_j(k) = \bm{\Theta}$ at every node.  This is a plant that is linear and time invariant within the model class, where one STR with forgetting along time would serve and the lattice is not needed.  These results isolate the mechanisms of the estimators, and they do not describe the robots of Section~\ref{sec:setup}.  Proposition~\ref{prop:kernel}, parts (c) and (d) of Theorem~\ref{th:elstr_bounds}, the identity of Proposition~\ref{prop:exact}, and Proposition~\ref{prop:noforget} also leave out the inflations, which every run uses.  An inflation acts on the information as a forgetting that depends on the direction, so it breaks the linearity of the information recursion.  The other results hold with the inflations, the bound of Proposition~\ref{prop:exact}b included.

\begin{assumption}[Bounded Signals]
\label{ass:bounded}
For every node, $\|\bm{\psi}_j(k)\| \le \bar{\psi}$ and $\|\mathbf{w}_j(k)\| \le \bar{w}$.
\end{assumption}

\begin{assumption}[Excitation Along Time]
\label{ass:pe_time}
There are a window $N_0 \ge n_\psi$ and a level $\alpha_0 > 0$ such that $\sum_{a=0}^{N_0-1} \bm{\psi}_j(k-a)\bm{\psi}_j^T(k-a) \succeq \alpha_0 \mathbf{I}$ for every repetition $j \ge 0$ and every $k \ge N_0$.
\end{assumption}

The first bounds signals of the closed loop, which a closed-loop proof would have to deliver.  Theorems~\ref{th:elstr_bounds}, \ref{th:track}, and~\ref{th:window}, Lemma~\ref{lem:lyap}c, Corollaries~\ref{cor:helstr} and~\ref{cor:cert_exact}, and Propositions~\ref{prop:exact}b and~\ref{prop:noforget}b,c assume it.  Proposition~\ref{prop:ms} assumes its bound on the regressors.  Only Theorem~\ref{th:cert} derives it, by induction, from hypotheses of its own.  Over a finite number of repetitions a Gaussian noise meets it with a probability that grows to one with $\bar{w}$, and over infinitely many it exceeds every $\bar{w}$ almost surely.  %
The second concerns the samples of one repetition only, so the motion of a single trip must supply it.  It is a property of the regressor in closed loop, which we assume and do not derive.

\begin{proposition}[Information of the LSTR]
\label{prop:lstr_info}
Consider node $k$ of the LSTR, seeded in repetition 0 with an information $\mathbf{Y}_0(k) \succ \mathbf{0}$, that of the STR at the node, or $\mathbf{I}/p_0$ if the covariance is reset.
\begin{enumerate}
\item[(a)] Its information is  %
\begin{equation*}
\mathbf{Y}_{\mathrm{L},j}(k) = \bar{\lambda}_{\mathrm{r}}^{\,j}\mathbf{Y}_0(k) + \sigma^{-2}\sum_{i=1}^{j} \bar{\lambda}_{\mathrm{r}}^{\,j-i}\, \bm{\psi}_i(k)\bm{\psi}_i^T(k).
\end{equation*}
\item[(b)] If $j < n_\psi$, there is a unit $\bm{\xi}$ with $\bm{\xi}^T\bm{\psi}_i(k) = 0$ for $i = 1, \ldots, j$.  Along every such $\bm{\xi}$, $\bm{\xi}^T\mathbf{Y}_{\mathrm{L},j}(k)\,\bm{\xi} = \bar{\lambda}_{\mathrm{r}}^{\,j}\,\bm{\xi}^T\mathbf{Y}_0(k)\,\bm{\xi}$, and the estimate keeps its seed along $\mathbf{Y}_0(k)\bm{\xi}$, $\bm{\xi}^T\mathbf{Y}_0(k)\hat{\bm{\Theta}}_{\mathrm{L},j}(k) = \bm{\xi}^T\mathbf{Y}_0(k)\hat{\bm{\Theta}}_{\mathrm{L},0}(k)$.  With $\mathbf{Y}_0(k) = \mathbf{I}/p_0$, the smallest eigenvalue of $\mathbf{Y}_{\mathrm{L},j}(k)$ is $\bar{\lambda}_{\mathrm{r}}^{\,j}/p_0$, and the estimate keeps its seed along $\bm{\xi}$ itself.
\item[(c)] (Exact regressors.)  Let the regressors of an identical task converge at node $k$ without noise, $\bm{\psi}_j(k) \to \bm{\psi}^*(k)$, whatever the equation error.  Then $\bm{\xi}^T\mathbf{Y}_{\mathrm{L},j}(k)\,\bm{\xi} \to 0$ for every unit vector $\bm{\xi}$ orthogonal to $\bm{\psi}^*(k)$, so the covariance grows without bound in every direction but one.  %
\end{enumerate}
\end{proposition}

Part (b) is a count.  Before $n_\psi$ repetitions, 25 on a six-link arm, the LSTR cannot know the model of a node in every direction from its own data.  Until then, it lives on the seed that the STR left there while chasing a moving target.  Part (c) is the windup of exponential forgetting without excitation, and here the repetition itself causes it.  The better the task repeats, the less a new repetition teaches the LSTR at node $k$.  When a trip then differs, its regressor has a component along a wound-up direction, the gain of Equation~\ref{eq:rls} is large there, and a single measurement, noise included, sets the estimate in that direction.  This is the bursting of adaptive systems that lack excitation.

Part (c) is a result for exact data.  It needs regressors that converge to a limit, which measured velocities exclude, since their noise is independent across the repetitions, and every run of Section~\ref{sec:results} has them.  With a regressor noise of covariance $\mathbf{C}_\psi$ at the node in every repetition, $\E[\bm{\psi}\bm{\psi}^T] \succeq \mathbf{C}_\psi$, so by part (a) the expected information of the LSTR tends to at least $\mathbf{C}_\psi/(\sigma^2(1-\bar{\lambda}_{\mathrm{r}}))$.  The noise thus supplies, in expectation, excitation across the repetitions along every direction that it reaches, and the windup of part (c) does not occur there.  It does not reach the entries that the regulators hold at zero at the first two samples of a trip (Section~\ref{sec:model}).  Along the rest of a trip it reaches every direction in which the regressor carries noise.  It does so only at a level set by the noise, far below the information along the regressor of the motion itself, by the ratio of their squared norms.  %
So the covariance of the LSTR along those directions is bounded but large, and a trip that moves the regressor there still meets a large gain.  That this explains the growth of its covariance in the long runs, which was finite, and its burst at a payload step (Section~\ref{sec:res_long}) is a hypothesis, which we have not shown.  Directional forgetting~\cite{r-m:kulhavy-1984,r-m:bittanti-1990,r-m:cao-2000}, forgetting toward a reference density~\cite{r-m:kulhavy-1993}, and exponential resetting~\cite{r-m:salgado-1988} keep the covariance of least squares from winding up when the data stop exciting it.  Any of them would stop this windup.  None of them, however, brings the samples of the current trip to node $k$, as the time prior of the ELSTR does.

\begin{theorem}[Bounds on the ELSTR]
\label{th:elstr_bounds}
Let the weights $\pi_{\mathrm{T},j}(k)$ be set by any rule, with $\pi_{\mathrm{T}} = 1$ in repetition 0, and let Assumption~\ref{ass:bounded} hold.
\begin{enumerate}
\item[(a)] With or without the inflations, $\mathbf{Y}_j(k) \preceq \bar{Y}\,\mathbf{I}$ at every node, with $\bar{Y} = 1/p_0 + \bar{\psi}^2/(\sigma^2(1-\bar{\lambda}_{\max}))$.
\item[(b)] If, in addition, $\pi_{\mathrm{T},j}(k) \ge \underline{\pi}_{\mathrm{T}} > 0$ at every node and Assumption~\ref{ass:pe_time} holds, then $\mathbf{Y}_j(k) \succeq \underline{Y}\,\mathbf{I}$ for every $j \ge 0$ and $k \ge N_0$, with $\underline{Y} = \alpha_0 (\underline{\pi}_{\mathrm{T}}\,\bar{\lambda}')^{N_0-1}/\sigma^2$, where $\bar{\lambda}' = \bar{\lambda}$ without the inflations and $\bar{\lambda}/(1 + \bar{\lambda} q_t \bar{Y})$ with them.
\item[(c)] Without the inflations,
\begin{multline}
\|\hat{\bm{\Theta}}_j(k) - \bm{\Theta}_j(k)\| \le \|\mathbf{Y}_j^{-1}(k)\|\Big(\frac{\varpi_j(k)}{p_0}\,\|\hat{\bm{\Theta}}_0 - \bm{\Theta}_j(k)\| \\
+ \frac{\bar{\psi}^2}{\sigma^2}\sum_{(i,m)} \varsigma_{jk}(i,m)\,\|\Delta\bm{\Theta}_{im}\| + \frac{\bar{\psi}\,\bar{w}}{\sigma^2(1-\bar{\lambda}_{\max})}\Big),
\label{eq:err_bound}
\end{multline}
where $\Delta\bm{\Theta}_{im} = \bm{\Theta}_j(k) - \bm{\Theta}_i(m)$, $\varsigma_{jk}(i,m) \ge 0$ is the weight of the data of node $(i,m)$ in the estimate of node $(j,k)$, the node's own datum included, with $\varsigma_{jk}(j,k) = 1$ and $\sum_{(i,m)} \varsigma_{jk}(i,m) \le 1/(1-\bar{\lambda}_{\max})$.  The weight of the initial estimate is $\varpi_j(k) \le \bar{\lambda}_{\max}^{\,j+k-1}$, with $\mathbf{Y}_j(k) \succeq \varpi_j(k)\mathbf{I}/p_0$.
\item[(d)] Let the assumptions of Proposition~\ref{prop:kernel} hold on a lattice without boundaries, and let $\bm{\Theta}$ change by at most $\Delta_t$ per sample and $\Delta_r$ per repetition.  Then the sum in the lag term of Equation~\ref{eq:err_bound} is at most $(\Delta_t x + \Delta_r y)/(1-x-y)^2$.
\end{enumerate}
\end{theorem}

Part (a) holds whatever the weight and the data, so the ELSTR never claims more than the information of about $1/(1-\bar{\lambda}_{\max}) = 50$ samples, and it never stops learning.  It holds for the LSTR as well, whose information is that of least squares with forgetting and bounded regressors.  Only the lower bound distinguishes the two.  Part (b) bounds the information from below at the nodes $k \ge N_0$, uniformly in the repetition, from the samples of the current repetition alone.  So beyond the first $N_0$ samples the covariance of the ELSTR cannot wind up in any trip that excites its regressor along time.  This holds also in repetition 0 and in a trip that differs from all before it.  A lower bound for the LSTR needs excitation across the repetitions at each node instead (the excitation across the repetitions of Theorem~\ref{th:track}c).  With exact data, a converging identical task removes it (Proposition~\ref{prop:lstr_info}c).  Part (b) cannot be extended to the first samples of a trip.  There the ELSTR has only the samples $1$ to $k$ of each trip, and column 1 of the lattice is updated across the repetitions only.  %

\begin{corollary}[The First Samples of a Trip]
\label{cor:early}
Let the weights be set by any rule, with or without the inflations, and let $k < n_\psi$.  Let the regressors of the first $k$ samples converge across the repetitions as in Proposition~\ref{prop:lstr_info}c, $\bm{\psi}_j(m) \to \bm{\psi}^*(m)$ for $m = 1, \ldots, k$.  Then $\bm{\xi}^T\mathbf{Y}_j(k)\,\bm{\xi} \to 0$ as $j \to \infty$ for every unit $\bm{\xi}$ orthogonal to $\bm{\psi}^*(1), \ldots, \bm{\psi}^*(k)$, so the covariance of the ELSTR at node $k$ grows without bound in at least $n_\psi - k$ directions, as that of the LSTR does.  %
\end{corollary}

Like Proposition~\ref{prop:lstr_info}c, the corollary is a result for exact data.  In the runs, however, the regressors of the first two samples hold zeros whatever the noise (Section~\ref{sec:model}).  So the information of the ELSTR at node 1 decays along the $4n$ directions other than that of the unit entry, and at node 2 along the $2n$ directions of $\mathbf{v}_j(k-2)$ and $\mathbf{u}_{\mathrm{sc},j}(k-2)$.  The regressors of these nodes hold zeros along those directions, so the predictions of the law there do not depend on them.  They reach the later nodes through the time prior, and there the fused information is at least $1-\pi_{\mathrm{T}}$ times that of the repetition prior, by Equation~\ref{eq:ci}.  %

Part (c) splits the error into the start-up, the lag, which is the price of the time direction, and the noise.  What decays as $\bar{\lambda}_{\max}^{\,j+k-1}$ in the start-up is the weight $\varpi_j(k)$ of the initial estimate, not the error.  The information holds that weight, $\mathbf{Y}_j(k) \succeq \varpi_j(k)\mathbf{I}/p_0$, so the start-up term is at most $\|\hat{\bm{\Theta}}_0 - \bm{\Theta}_j(k)\|$, and it falls below 1\% of it only where the information has grown to a hundred times $\varpi_j(k)/p_0$ in every direction.  Corollary~\ref{cor:cert_exact} below provides that term with the information that a run realizes.  Part (d) provides the lag for a constant weight.  At $\pi_{\mathrm{T}} = 0.5$ its bound is a mean offset of 24.5 samples and 24.5 repetitions, against 49 repetitions and none along time for the LSTR, with $x = 0$ and $y = \bar{\lambda}_{\mathrm{r}}$.  %
These are properties of the bound of part (d), which covers one term of Equation~\ref{eq:err_bound}, a constant weight, no inflations, and a lattice without boundaries.  In that bound, the weight 0.5 halves the offset across the repetitions and adds one along the trajectory, and with $\Delta_r = 0$ the term of the LSTR vanishes.  The bound does not compare the errors of the two regulators.  %

The weak point is Assumption~\ref{ass:pe_time}.  Under the one-step-ahead law the input is an affine function of $\mathbf{v}_j(k)$, $\mathbf{v}_j(k-1)$, $\mathbf{u}_{\mathrm{sc},j}(k-1)$, the bias, and the target.  So the regressor lies close to a subspace that the law fixes, and the excitation must come from the variation of the target along the trip.  At 5~ms two successive velocities differ by only about the acceleration times 5~ms, so $\alpha_0$ is small and the bound of part (b), although uniform, is small too.  This is the classical difficulty of identification in closed loop~\cite[Ex.~2.2]{r-m:gustavsson-1977}.  A common adaptive law works against the excitation, and noise fed back linearly does not supply it~\cite[Sec.~IV]{r-m:bitmead-1984}.  An extra input, a change of the set point included, or a switch between regulators removes the difficulty~\cite[Sec.~6]{r-m:gustavsson-1977}.  A condition on the reference under which Assumption~\ref{ass:pe_time} holds in closed loop is open.  A regulator needs its model only along the directions that the closed loop visits, and its tracking can converge while its parameters do not.  The rest of this section bounds the error of the model with which the law computes its input, and then the position error, the latter without any assumption of excitation.

\subsection{The Prediction Error}
\label{sec:bounds_track}

The classical proofs of adaptive control~\cite{r-m:goodwin-1980,r-m:goodwin-1984} use a quadratic form of the parameter error that the least-squares update lowers by the normalized squared prediction error (Lemma~3.3.6 of~\cite{r-m:goodwin-1984}).  We call $V = \tr(\tilde{\bm{\Theta}}^T\mathbf{Y}\tilde{\bm{\Theta}})$, with $\tilde{\bm{\Theta}} = \bm{\Theta} - \hat{\bm{\Theta}}$, the {\it error quadratic} of an estimate or a prior against the parameters $\bm{\Theta}$.  The error quadratic of node $(j,k)$ against $\bm{\Theta}_j(k)$ is $V_j(k)$, and that of the initial estimate is $V_{\mathrm{init}} = \|\bm{\Theta}_0(1) - \hat{\bm{\Theta}}_0\|_F^2/p_0$, with $\|\cdot\|_F$ the Frobenius norm.  The law computes $\mathbf{u}_{\mathrm{sc},j}(k)$ with the fused prior of node $(j,k+1)$ (Figure~\ref{fig:elstr}), the {\it model of the law}, with the estimate $\hat{\bm{\Theta}}_{\mathrm{c}}$, the covariance $\bm{\Sigma}_{\mathrm{c}}$, and the information $\mathbf{Y}_{\mathrm{c}} = \bm{\Sigma}_{\mathrm{c}}^{-1}$.  We write $\mathbf{p}_j(k+1) = \mathbf{v}_j(k+1) - \hat{\bm{\Theta}}_{\mathrm{c}}^T\bm{\psi}_j(k+1)$ for its prediction error and $\tilde{\mathbf{p}}_j(k+1) = \tilde{\bm{\Theta}}_{\mathrm{c}}^T\bm{\psi}_j(k+1)$ for the part that the model causes, so that $\mathbf{p} = \tilde{\mathbf{p}} + \mathbf{w}$.  The law inverts the input gain of this model after the projection of Section~\ref{sec:law}, and Section~\ref{sec:bounds_cert} accounts for the difference.  The model of the LSTR at node $(j,k+1)$ is its repetition prior, the estimate $\hat{\bm{\Theta}}_{\mathrm{L},j-1}(k+1)$ with the information $\bar{\lambda}_{\mathrm{r}}\mathbf{Y}_{\mathrm{L},j-1}(k+1)$.  Its seed at node $k$ has the covariance $\bm{\Sigma}_0(k) = \mathbf{Y}_0^{-1}(k)$, $p_0\mathbf{I}$ if it is reset, and the error quadratic $V_{\mathrm{s}}(k) = \tr(\tilde{\bm{\Theta}}_{\mathrm{s}}^T(k)\mathbf{Y}_0(k)\tilde{\bm{\Theta}}_{\mathrm{s}}(k))$, with $\tilde{\bm{\Theta}}_{\mathrm{s}}(k) = \bm{\Theta}_0(k) - \hat{\bm{\Theta}}_{\mathrm{L},0}(k)$.

\begin{assumption}[Slowly Changing Parameters]
\label{ass:slow}
$\|\bm{\Theta}_j(k) - \bm{\Theta}_j(k-1)\|_F \le \Delta_t$ for $k \ge 2$, and $\|\bm{\Theta}_j(k) - \bm{\Theta}_{j-1}(k)\|_F \le \Delta_r$ for $j \ge 1$.
\end{assumption}

\begin{lemma}[The Steps of a Node]
\label{lem:lyap}
Measure every error at node $(j,k)$ from its parameters $\bm{\Theta}_j(k)$.
\begin{enumerate}
\item[(a)] For any weight, the fusion of Equations~\ref{eq:ci} and~\ref{eq:ci_theta} yields $V_F = \pi_{\mathrm{T}}V_T + (1-\pi_{\mathrm{T}})V_R - G$, where $G \ge 0$ is the weighted sum of $\tr(\mathbf{D}_X^T\mathbf{Y}_X\mathbf{D}_X)$, $\mathbf{D}_X = \hat{\bm{\Theta}}_F - \hat{\bm{\Theta}}_X$, over the two priors.
\item[(b)] With exact data the update of Equation~\ref{eq:rls} from the prior $(\hat{\bm{\Theta}}_p, \bm{\Sigma}_p)$ yields $V = V_p - \|\mathbf{v} - \hat{\bm{\Theta}}_p^T\bm{\psi}\|^2/(\sigma^2 + \bm{\psi}^T\bm{\Sigma}_p\bm{\psi})$, with the prediction error of the prior in the numerator, and with $\|\mathbf{w}\| \le \bar{w}$, $V \le (1+\zeta)V_p + (1+1/\zeta)\bar{w}^2/\sigma^2$ for every $\zeta > 0$.
\item[(c)] Let a prior be formed from the estimate of node $(i,m)$ with the forgetting $\bar{\lambda}_X$ and any inflation, let $V'$ be the error quadratic of that estimate against $\bm{\Theta}_i(m)$, and let $\Delta\bm{\Theta} = \bm{\Theta}_j(k) - \bm{\Theta}_i(m)$.  Under Assumption~\ref{ass:bounded}, for every $\eta > 0$,
\begin{equation}
V_X \le \bar{\lambda}_X\left[(1+\eta)V' + (1+1/\eta)\bar{Y}\|\Delta\bm{\Theta}\|_F^2\right],
\label{eq:lyap_forget}
\end{equation}
and $V_X \le \bar{\lambda}_X V'$ if $\Delta\bm{\Theta} = \mathbf{0}$.
\item[(d)] For any prior and any regressor, $\|\tilde{\bm{\Theta}}_p^T\bm{\psi}\|^2 \le V_p\,\bm{\psi}^T\bm{\Sigma}_p\bm{\psi}$.
\end{enumerate}
\end{lemma}

Part (a) is the property that the lattice needs.  Covariance intersection is a convex combination in information form, and the error quadratic is jointly convex in the information vector and the information.  The fusion therefore never raises the error quadratic above the mix of those of its priors, for any weight and any correlation between them.  It gains, in addition, the weighted distances $G$ of the priors from the fused estimate.  The weight need not be fixed or computed from earlier data, so the confidence rule of Equation~\ref{eq:conf} is covered, and so is a model of the law fused with another weight than the update.

\begin{theorem}[The Prediction Error on the Lattice]
\label{th:track}
Let Assumption~\ref{ass:bounded} hold, and let the inflations be present or not.  For $j \ge 1$, let every weight of the ELSTR, in its updates and in the models of the law, lie in $[\underline{\pi}_{\mathrm{T}}, \bar{\pi}_{\mathrm{T}}]$ with $0 < \underline{\pi}_{\mathrm{T}} \le \bar{\pi}_{\mathrm{T}} < 1$.  In repetition 0, let $\pi_{\mathrm{T}} = 1$.  Let $\bar{\Gamma} = \bar{\psi}^2/(\underline{\pi}_{\mathrm{T}}\bar{\lambda}'\underline{Y})$, $\bar{\lambda}_w = (3+\bar{\lambda}_{\max})/4$, $\gamma_\Delta = 4\bar{\lambda}_{\max}(1+\bar{\lambda}_{\max})/(1-\bar{\lambda}_{\max})^2$, and $\gamma_w = 2(1+\bar{\lambda}_{\max})(3+\bar{\lambda}_{\max})/(1-\bar{\lambda}_{\max})^2$.
\begin{enumerate}
\item[(a)] With exact data and constant parameters, the model of the law of node $(j,k+1)$ has $V_{\mathrm{c}} \le \bar{\lambda}_{\max}^{\,j+k}V_{\mathrm{init}}$ at every node, and under Assumption~\ref{ass:pe_time}, $\|\mathbf{p}_j(k+1)\|^2 \le \bar{\Gamma}\,\bar{\lambda}_{\max}^{\,j+k}V_{\mathrm{init}}$ for every $j \ge 0$ and $k \ge N_0$.
\item[(b)] Under Assumption~\ref{ass:slow}, the model of the law of node $(j,k+1)$ has, at every node and with no excitation,
\begin{multline}
V_{\mathrm{c}} \le \bar{V}_{\mathrm{c},j}(k) = \bar{\lambda}_w^{\,j+k}V_{\mathrm{init}} + \gamma_\Delta\bar{Y}\Big[\big(\bar{\pi}_{\mathrm{T}} + (1-\bar{\pi}_{\mathrm{T}})\bar{\lambda}_w^{\,j}\big)\Delta_t^2 \\
+ \big(1-\underline{\pi}_{\mathrm{T}} + \underline{\pi}_{\mathrm{T}}\bar{\lambda}_w^{\,k}\big)\Delta_r^2\Big] + \gamma_w\frac{\bar{w}^2}{\sigma^2},
\label{eq:track_b}
\end{multline}
and under Assumption~\ref{ass:pe_time}, $\|\mathbf{p}_j(k+1)\| \le \bar{w} + (\bar{\Gamma}\,\bar{V}_{\mathrm{c},j}(k))^{1/2}$ for $k \ge N_0$.
\item[(c)] For the LSTR under the same assumptions, with $\bar{\lambda}_w$, $\gamma_\Delta$, and $\gamma_w$ evaluated at $\bar{\lambda}_{\mathrm{r}}$ in place of $\bar{\lambda}_{\max}$, let the regressors of node $k+1$ in the repetitions $j-N_{\mathrm{r}}$ to $j-1$, $1 \le N_{\mathrm{r}} < j$, obey $\sum_{b=1}^{N_{\mathrm{r}}}\bm{\psi}_{j-b}(k+1)\bm{\psi}_{j-b}^T(k+1) \succeq \alpha_{\mathrm{r}}\mathbf{I}$.  Then
\begin{equation}
\|\mathbf{p}_j(k+1)\| \le \bar{w} + \Big[\bar{\Gamma}_{\mathrm{L}}\Big(\bar{\lambda}_w^{\,j}V_{\mathrm{s}}(k+1) + \gamma_\Delta\bar{Y}\Delta_r^2 + \gamma_w\frac{\bar{w}^2}{\sigma^2}\Big)\Big]^{1/2},
\label{eq:track_lstr}
\end{equation}
with $\bar{\Gamma}_{\mathrm{L}} = \sigma^2\bar{\psi}^2/(\alpha_{\mathrm{r}}\bar{\lambda}_{\mathrm{r}}^{\,N_{\mathrm{r}}})$.
\item[(d)] For the LSTR with exact data and constant parameters, $\|\mathbf{p}_j(k+1)\|^2 \le \|\bm{\Sigma}_0(k+1)\|\,\bar{\psi}^2\,V_{\mathrm{s}}(k+1)$ for every $j \ge 1$, a bound that does not fall with $j$.  Under the same conditions, with the seed $\mathbf{I}/p_0$, along every direction orthogonal to its past regressors at $k+1$, the error of its model is that of its seed.  %
\end{enumerate}
\end{theorem}

The theorem counts the steps of the lattice, $j + k$, not the samples.  Parts (b) and (c) bound the two regulators under different excitation, part (b) along each trip (Assumption~\ref{ass:pe_time}) and part (c) across the repetitions at the node.  Their factors differ by $\bar{\Gamma}/\bar{\Gamma}_{\mathrm{L}} = \alpha_{\mathrm{r}}\bar{\lambda}_{\mathrm{r}}^{\,N_{\mathrm{r}}}/(\alpha_0(\underline{\pi}_{\mathrm{T}}\bar{\lambda}')^{N_0})$, more than $5 \times 10^{32}\,\alpha_{\mathrm{r}}\bar{\lambda}_{\mathrm{r}}^{\,N_{\mathrm{r}}}/\alpha_0$ at $\underline{\pi}_{\mathrm{T}} = 0.05$ and $N_0 = n_\psi = 25$, so no ranking of the two prediction errors follows from them.  %
In the bound of the ELSTR the floor adds the changes along the task and across the trips, $\bar{\pi}_{\mathrm{T}}\Delta_t^2 + (1-\underline{\pi}_{\mathrm{T}})\Delta_r^2$ once the transients have decayed, or $\pi_{\mathrm{T}}\Delta_t^2 + (1-\pi_{\mathrm{T}})\Delta_r^2$ with a constant weight.  The floor of the LSTR holds $\Delta_r^2$ alone.  On an identically repeated task, $\Delta_r = 0$, the bound of the LSTR has no floor from the change, and that of the ELSTR keeps $\pi_{\mathrm{T}}\Delta_t^2$, which is the case that motivates the LSTR.  These are properties of the bounds.  On the changing trips, where $\Delta_r > 0$, the LSTR was level with the ELSTR or ahead of it at convergence in most conditions (Section~\ref{sec:res_lstr}).  What separates the two parts is the factor of the information, $\bar{\Gamma}$ or $\bar{\Gamma}_{\mathrm{L}}$.  That of the ELSTR rests on the excitation along each trip, and that of the LSTR on the excitation across the repetitions at the node.  With exact data a converging identical task removes the latter (Proposition~\ref{prop:lstr_info}c), so part (d) is all that remains of the theorem for the LSTR there.  Both kinds of excitation are assumed.  The start-up term of the ELSTR falls with $j + k$ from the initial estimate, and that of the LSTR with $j$ from the error that the STR left at the node in repetition 0.  %

The bound of part (d) does not fall with $j$.  Along a direction that its repetitions did not excite, the estimate of the LSTR keeps its seed (Proposition~\ref{prop:lstr_info}b), so its error there is the one that the STR left in repetition 0.  Keeping that error is not bursting, which is a wound-up covariance meeting new excitation~\cite{r-m:anderson-1985}.  %
Part (a) is, on the lattice, the exponential convergence of least squares with forgetting under persistent excitation~\cite{r-m:johnstone-1982,r-m:bittanti-1990}, and part (b) is a deterministic counterpart of the tracking bounds of~\cite{r-m:guo-1990,r-m:guo-1995,r-m:guo-1995-1,r-m:campi-1994}.  Theorem~\ref{th:elstr_bounds}a and Proposition~\ref{prop:lstr_info} are the known bounds of least squares with exponential forgetting and bounded regressors.  What Theorems~\ref{th:elstr_bounds} and~\ref{th:track} add to these results is the convex combination of two priors at every node of the lattice.  It provides Theorem~\ref{th:elstr_bounds}b with a lower bound from the time direction alone, whatever the repetition prior, for weights at least $\underline{\pi}_{\mathrm{T}} > 0$.  Lemma~\ref{lem:lyap}a carries the error quadratic through the fusion, for any weight and any correlation of the priors.  This lets the induction of Theorem~\ref{th:track}b keep the change along the task apart from that across the trips.  %
At $\bar{\lambda}_{\max} = 0.98$, $\gamma_\Delta$ and $\gamma_w$ are near $2 \times 10^4$ and $4 \times 10^4$, and $\bar{\Gamma}$ carries the small constant of Theorem~\ref{th:elstr_bounds}b, so the bounds are qualitative.  %

{\it The H-ELSTR:} Its model blends two models, so no information matrix of its own enters the theorem.  Its prediction error, however, is the same blend of theirs.

\begin{corollary}[The H-ELSTR]
\label{cor:helstr}
The model of the H-ELSTR blends those of the restarted STR and of the ELSTR, both run on its data, so its prediction error is $\mathbf{p}_{\mathrm{H}} = (1-\beta)\mathbf{p}_{\mathrm{S}} + \beta\,\mathbf{p}_{\mathrm{E}}$, the same blend of theirs.  Let the assumptions of Theorem~\ref{th:track}b and Assumption~\ref{ass:pe_time} hold on the data of its run, and let $\|\bm{\Theta}_j(1) - \hat{\bm{\Theta}}_0\|_F^2/p_0 \le \bar{V}_{\mathrm{init}}$ for every trip.  Then, for $k \ge N_0$,
\begin{equation}
\|\mathbf{p}_{\mathrm{S},j}(k+1)\| \le \bar{w} + \Big[\bar{\Gamma}\Big(\bar{\lambda}_w^{\,k}\bar{V}_{\mathrm{init}} + \gamma_\Delta\bar{Y}\Delta_t^2 + \gamma_w\frac{\bar{w}^2}{\sigma^2}\Big)\Big]^{1/2},
\label{eq:track_str}
\end{equation}
$\|\mathbf{p}_{\mathrm{H}}\|$ is at most the larger of this bound and that of Theorem~\ref{th:track}b, and from repetition 5 on, where $\beta = 1$, it obeys the bound of Theorem~\ref{th:track}b.
\end{corollary}

The prediction error of the H-ELSTR is thus bounded uniformly in the repetition, as that of the ELSTR is, under the excitation along each trip.  A change of the plant at any repetition enters the bound of the ELSTR only through $\Delta_r$ and that of the STR only through $\bar{V}_{\mathrm{init}}$, whatever the number of repetitions before it.  This is a bound on the prediction error, however, not a proof that the H-ELSTR exhibits no burst, and that it exhibited no burst at the payload step of Section~\ref{sec:res_long} is an observation.  %

{\it The exact error:} With exact data and constant parameters, the unrolling in the proof of Theorem~\ref{th:elstr_bounds}c yields more than a bound on the error.  It yields the error itself.

\begin{proposition}[The Exact Error]
\label{prop:exact}
Let the data be exact and the parameters constant, $\bm{\Theta}_j(k) = \bm{\Theta}$, a plant linear and time invariant within the model class, let the weights be set by any rule, and let $\tilde{\bm{\Theta}}_{\mathrm{init}} = \bm{\Theta} - \hat{\bm{\Theta}}_0$.  The weight $\varpi_j(k)$ of the initial estimate obeys $\varpi_j(k) = \pi_{\mathrm{T}}\bar{\lambda}\,\varpi_j(k-1) + (1-\pi_{\mathrm{T}})\bar{\lambda}_{\mathrm{r}}\,\varpi_{j-1}(k)$ from $\varpi_0(1) = 1$, with both priors from node $(j-1,1)$ at $k = 1$, so $\varpi_j(k) \le \bar{\lambda}_{\max}^{\,j+k-1}$, and $\varpi_j(k) = \bar{\lambda}^{\,j+k-1}$ whatever the weights if $\bar{\lambda} = \bar{\lambda}_{\mathrm{r}}$.
\begin{enumerate}
\item[(a)] Without the inflations, $\mathbf{Y}_j(k)\tilde{\bm{\Theta}}_j(k) = \varpi_j(k)\,\tilde{\bm{\Theta}}_{\mathrm{init}}/p_0$ at every node.  With them, $\|\mathbf{Y}_j(k)\tilde{\bm{\Theta}}_j(k)\|_F \le \varpi_j(k)\,\|\tilde{\bm{\Theta}}_{\mathrm{init}}\|_F/p_0$.
\item[(b)] The model of the law at node $(j,k+1)$, with the weight $\varpi_{\mathrm{c}} \le \bar{\lambda}_{\max}^{\,j+k}$ of the initial estimate, has, without the inflations, the prediction error
\begin{equation}
\mathbf{p}_j(k+1) = \frac{\varpi_{\mathrm{c}}}{p_0}\,\tilde{\bm{\Theta}}_{\mathrm{init}}^T\bm{\Sigma}_{\mathrm{c}}\bm{\psi}_j(k+1),
\label{eq:exact_p}
\end{equation}
and with or without them, $\|\mathbf{p}_j(k+1)\| \le (\varpi_{\mathrm{c}}/p_0)\|\tilde{\bm{\Theta}}_{\mathrm{init}}\|_F\|\bm{\Sigma}_{\mathrm{c}}\bm{\psi}_j(k+1)\|$.  Under Assumptions~\ref{ass:bounded} and~\ref{ass:pe_time}, and with every weight at least $\underline{\pi}_{\mathrm{T}} > 0$, $\|\mathbf{p}_j(k+1)\| \le \bar{\psi}\,\bar{\lambda}_{\max}^{\,j+k}\|\tilde{\bm{\Theta}}_{\mathrm{init}}\|_F/(p_0\underline{\pi}_{\mathrm{T}}\bar{\lambda}'\underline{Y})$ for $k \ge N_0$.  %
\item[(c)] For the LSTR, $\mathbf{Y}_{\mathrm{L},j}(k)\tilde{\bm{\Theta}}_{\mathrm{L},j}(k) = \bar{\lambda}_{\mathrm{r}}^{\,j}\mathbf{Y}_0(k)\tilde{\bm{\Theta}}_{\mathrm{s}}(k)$.
\end{enumerate}
\end{proposition}

Part (b) is a bound that the regulator can evaluate as it runs, up to the norm of the initial error, which it does not know, since $\bm{\Sigma}_{\mathrm{c}}\bm{\psi}$ is the direction of its gain.  We checked the statements of this section on two plants with one output, $n = 1$, that follow the model of Equation~\ref{eq:arx} exactly.  Most were checked on one whose five parameters are constant or, where stated, change along the task, the input gain by $\pm 16$\%.  The law of Equation~\ref{eq:law} ran with a position gain of 0.3, on a smooth reference of 160 samples over 60 repetitions.  The weight was $\pi_{\mathrm{T}} = 0.5$, and, where stated, a dither of 0.05 was added to the input.  Its full description is in Appendix~\ref{app:th-numchecks}.  %
Without the inflations, with constant parameters, and with a dither in every trip, the prediction error stayed below the first bound of part (b).  That bound follows from the identity by the Cauchy--Schwarz inequality, so it holds at every node.  At the nodes beyond the first 12 samples of a trip, where the check recorded their ratio, the error was at a median of 0.39 of the bound and never above 0.98 of it.  This held for fixed, random, and unequal weights and forgettings, so on that plant the bound was nearly tight.  %
At mid-task of the last repetition the bound was $1.65 \times 10^{-2}$ against an error of $1.07 \times 10^{-2}$, where the bound of Theorem~\ref{th:track}a was $1.5 \times 10^{3}$.  The plant whose parameters change along the task served the other checks, since it lies outside Proposition~\ref{prop:exact}.  %

With exact data and constant parameters, part (a) also yields the rate at which the ELSTR learns.  At a fixed point of the task its weight $\varpi$ falls by $\bar{\lambda}$ per repetition, as that of the seed of the LSTR does by part (c).  The time direction therefore does not make the error fall faster in the exponent.  What differs is the covariance that multiplies it.  For $k \ge N_0$, that of the ELSTR stays bounded under the excitation along time, also in the direction of a regressor that no repetition has met.  With exact data, that of the LSTR grows as $\bar{\lambda}_{\mathrm{r}}^{-j}$ in every direction that its repetitions do not excite (Proposition~\ref{prop:lstr_info}b).  In those directions its error does not fall at all.  Along the directions that its repetitions do excite, the LSTR may well be the faster.  On identical trips with the dither, the prediction error at mid-task fell by a factor of 0.974 per repetition for the LSTR and 0.984 for the ELSTR, with $\bar{\lambda} = \bar{\lambda}_{\mathrm{r}} = 0.98$.  The reason is that the covariance of the ELSTR still grew in the directions that the dither excited weakly.  %

\subsection{A Conditional Corridor}
\label{sec:bounds_cert}

The local models hold near the reference, so the question is whether the closed loop stays there.  On the setups with differenced velocities, an exact recursion turns the error of the measured velocity into the position error.  This subsection presents conditions under which the robot stays in a corridor around its reference at every sample.  Part of them, a certificate, the run checks as it goes, and the rest involves constants of the plant that the run cannot evaluate.  The statement covers the first samples of every trip, it assumes no excitation, and it holds for the S setup only.  Its condition is not met in any reported run, so it is a conditional statement, and the run-time check on the data is not an instance of it.  %

{\it The shortfall:} We call the velocity that the model of the law predicts for the applied input, less the target, the {\it shortfall}, $\mathbf{s}_j(k+1) = \hat{\bm{\Theta}}_{\mathrm{c}}^T\bm{\psi}_j(k+1) - \mathbf{v}_{\mathrm{des},j}(k+1)$, so that $\mathbf{v}_j(k+1) - \mathbf{v}_{\mathrm{des},j}(k+1) = \mathbf{p}_j(k+1) + \mathbf{s}_j(k+1)$ exactly.  The law knows it when it applies the input, since $\bm{\psi}_j(k+1)$ stacks the velocities and the applied inputs up to sample $k$.  The law itself inverts $\hat{\mathbf{B}}_{1,\mathrm{p}}$, the input gain $\hat{\mathbf{B}}_1$ of the model of the law after the projection of Section~\ref{sec:law}, and forms $\bm{\Xi}$, $\bar{g}$, and $\mathbf{W}$ from it.

\begin{lemma}[The Shortfall]
\label{lem:shortfall}
Let $\hat{\mathbf{B}}_{1,\mathrm{p}}$ be invertible, with the spectral condition number $\kappa(\hat{\mathbf{B}}_{1,\mathrm{p}})$, let $\mathbf{u}$ be the input that Equation~\ref{eq:law} computes, $\bar{\mathbf{u}}$ the input after the clip, and $\bar{\mathbf{u}}_j(k-1)$ the previous applied input, with $|\bar{u}_{l,j}(k-1)| \le 1$.
\begin{enumerate}
\item[(a)] The shortfall holds the shares of the damping, the weight, the clip, and the projection,
\begin{multline}
\mathbf{s}_j(k+1) = -\varepsilon\bar{g}\,\hat{\mathbf{B}}_{1,\mathrm{p}}^{-T}\mathbf{u} - \rho\,\hat{\mathbf{B}}_{1,\mathrm{p}}\big(\mathbf{u} - \bar{\mathbf{u}}_j(k-1)\big) \\
+ \hat{\mathbf{B}}_{1,\mathrm{p}}(\bar{\mathbf{u}} - \mathbf{u}) + (\hat{\mathbf{B}}_1 - \hat{\mathbf{B}}_{1,\mathrm{p}})\bar{\mathbf{u}}.
\label{eq:shortfall}
\end{multline}
\item[(b)] At a sample where the clip does not bind, $\|\mathbf{s}_j(k+1)\| \le \sqrt{n}\,[\|\hat{\mathbf{B}}_{1,\mathrm{p}}\|(\varepsilon\,\kappa(\hat{\mathbf{B}}_{1,\mathrm{p}}) + 2\rho) + \|\hat{\mathbf{B}}_1 - \hat{\mathbf{B}}_{1,\mathrm{p}}\|]$.
\end{enumerate}
\end{lemma}

So the shortfall is bounded wherever the input stays within its limits.  The bound holds the norm and the condition number of the input gain that the law inverts and the change that the projection makes, all of which the run can monitor.  Where the clip binds, the shortfall also holds what the clip removed, which no bound on the model can limit, since the target itself may then be out of reach.

{\it The position error:} Let the velocity be the backward difference of the measured position, the S setup of Section~\ref{sec:robots}.  The {\it sampling term} of the velocity of the reference, $\mathbf{d}_j(k+1) = \mathbf{q}_{d,j}(k+1) - \mathbf{q}_{d,j}(k) - T_s\dot{\mathbf{q}}_{d,j}(k+1)$, is zero when the law uses the backward difference of the reference.  With its derivative, Taylor's theorem bounds it by $|d_{l,j}(k+1)| \le \bar{d}_l = T_s^2\bar{a}_{d,l}/2$, where $\bar{a}_{d,l}$ bounds the acceleration of the reference of joint $l$.  Then Equation~\ref{eq:vdes} yields, with no approximation, for the position error $\mathbf{e}_j(k) = \mathbf{q}_{d,j}(k) - \hat{\mathbf{q}}_j(k)$,
\begin{multline}
\mathbf{e}_j(k+1) = \left(\mathbf{I} - \mathbf{C}_{\mathrm{p}}(j)\right)\mathbf{e}_j(k) \\
- T_s\left[\mathbf{p}_j(k+1) + \mathbf{s}_j(k+1)\right] + \mathbf{d}_j(k+1).
\label{eq:pos_rec}
\end{multline}
With a velocity sensor, the T and G setups, and on the idealized robots, the measured velocity is not the difference of the measured positions.  Equation~\ref{eq:pos_rec} and the theorem below therefore hold for the S setup only.  A version for a velocity sensor would need a bound on that difference, which is open.  The same differences bound the regressor.  Two positions within $\bar{e}$ of the reference yield $|\hat{v}_{l,j}(k)| \le \bar{v}_{d,l} + 2\bar{e}/T_s$, where $\bar{v}_{d,l}$ bounds $|q_{d,l}(k) - q_{d,l}(k-1)|/T_s$ over the trips.  The clip keeps the scaled inputs in $[-1, 1]$, so while the measured position stays within $\bar{e}$ of the reference,
\begin{equation}
\|\bm{\psi}_j(k)\|^2 \le \bar{\psi}^2 = 2\sum_{l=1}^{n}\left(\bar{v}_{d,l} + \frac{2\bar{e}}{T_s}\right)^2 + 2n + 1.
\label{eq:psibar}
\end{equation}

\begin{definition}[A Certificate]
\label{def:cert}
A run of the ELSTR keeps the {\it certificate} $(\underline{y}{}_{\mathrm{c}}, \underline{c}, \bar{s})$, with $\underline{y}{}_{\mathrm{c}} > 0$, $0 < \underline{c} \le 1$, and $\bar{s} \ge 0$, up to node $(j,k)$ if, at every node $(i,m)$ up to $(j,k)$ in the order of the lattice,
\begin{enumerate}
\item[(C1)] the model of the law of node $(i,m+1)$, with which the law computed $\mathbf{u}_{\mathrm{sc},i}(m)$, has the information $\mathbf{Y}_{\mathrm{c}} \succeq \underline{y}{}_{\mathrm{c}}\mathbf{I}$,
\item[(C2)] the position gains of trip $i$ obey $c_l(i) \ge \underline{c}$ for every joint, and
\item[(C3)] the shortfall obeys $|s_{l,i}(m+1)| \le \bar{s}$ for every joint.
\end{enumerate}
\end{definition}

The regulator computes all three itself.  The information of its model is the inverse of the covariance that it holds, the gains are set at the start of every trip, and the shortfall is known when the input is applied.  The rules of Section~\ref{sec:gain} yield gains in $(0, 1)$, but no positive floor, so (C2) is a condition, not a property of the rules.

\begin{theorem}[A Conditional Corridor]
\label{th:cert}
Let the velocities be backward differences of the measured position, with the velocity of the reference its backward difference ($\bar{d}_l = 0$) or its derivative ($\bar{d}_l = T_s^2\bar{a}_{d,l}/2$).  Let the plant follow its local models $\bm{\Theta}_j(k)$, under Assumption~\ref{ass:slow}.  Let its equation error be at most $\bar{w}(\bar{e})$ at every node whose regressor is formed from measured positions within $\bar{e}$ of the reference in every joint.  Let every trip start at rest at the first point of its reference, with $|e_{l,j}(1)| \le \bar{e}_1 < \bar{e}$.  Let the weights of the ELSTR be those of Theorem~\ref{th:track}, set by any rule, the confidence rule of Equation~\ref{eq:conf} included.  Let the inflations be present or not, and let $V_{\mathrm{init}} \le \bar{V}_{\mathrm{init}}$.  Let $\bar{\psi}$ be that of Equation~\ref{eq:psibar}, $\bar{Y}$ that of Theorem~\ref{th:elstr_bounds}a, and
\begin{equation}
\begin{gathered}
\bar{V}_{\mathrm{c}} = \bar{V}_{\mathrm{init}} + \gamma_\Delta\bar{Y}(\Delta_t^2 + \Delta_r^2) + \gamma_w\bar{w}^2/\sigma^2,\\
\bar{p}_{\mathrm{c}} = \bar{w} + \bar{\psi}\,(\bar{V}_{\mathrm{c}}/\underline{y}{}_{\mathrm{c}})^{1/2},
\end{gathered}
\label{eq:cert_consts}
\end{equation}
with the constants of Theorem~\ref{th:track} and $\bar{w} = \bar{w}(\bar{e})$.  If a run keeps the certificate $(\underline{y}{}_{\mathrm{c}}, \underline{c}, \bar{s})$ up to node $(j,k)$, and
\begin{equation}
\max_l\ \frac{T_s\left(\bar{p}_{\mathrm{c}} + \bar{s}\right) + \bar{d}_l}{\underline{c}} < \bar{e},
\label{eq:cert}
\end{equation}
then the measured position lies within $\bar{e}$ of the reference in every joint at every sample up to sample $k+1$ of trip $j$, and $\|\mathbf{p}_i(m+1)\| \le \bar{p}_{\mathrm{c}}$ at every node $(i,m)$ up to $(j,k)$.
\end{theorem}

The theorem needs neither the excitation nor any hypothesis on the first samples of a trip, and it covers every sample of the trips that the certificate covers, repetition 0 included.  What it needs instead is the information of the model that the law inverts, monitored by (C1), in place of the lower bound of Theorem~\ref{th:elstr_bounds}b, which the excitation would provide.  The bound on the error quadratic comes from the forgetting and the fusion alone (Theorem~\ref{th:track}b), and the excitation enters only through $\bm{\psi}^T\mathbf{Y}_{\mathrm{c}}^{-1}\bm{\psi}$, which (C1) bounds by the information that the run actually holds.  The bound on the regressors is not assumed either, since the induction supplies it.  Equation~\ref{eq:cert} also needs $\bar{V}_{\mathrm{init}}$, $\Delta_t$, $\Delta_r$, $\bar{w}(\bar{e})$, and $\bar{e}$, which belong to the plant and to the initial guess, so it cannot be evaluated from the run alone.  As on one time axis~\cite{r-m:zang-1994}, a bound on the transient rests on a bound on the initial conditions, here $\bar{V}_{\mathrm{init}}$, and on the excitation, here replaced by the information that (C1) monitors.  The hypothesis on the plant concerns the measured position.  With a noise of the encoders bounded by $\bar{n}_q$, the true position then lies within $\bar{e} + \bar{n}_q$ of the reference, and with an unbounded noise the hypothesis is one on the plant and the sensor together.  %

{\it What Equation~\ref{eq:cert} asks:} By Equation~\ref{eq:psibar}, $T_s\bar{\psi} \ge 2\sqrt{2n}\,\bar{e}$, and $\bar{s}$ and $\bar{d}_l$ are not negative, so Equation~\ref{eq:cert} implies $2\sqrt{2n}\,\bar{e}\,(\bar{V}_{\mathrm{c}}/\underline{y}{}_{\mathrm{c}})^{1/2} < \underline{c}\,\bar{e}$, that is, $\bar{V}_{\mathrm{c}} < \underline{c}^2\underline{y}{}_{\mathrm{c}}/(8n)$, whatever $\bar{e}$ and $T_s$.  With the floors that the pilot below realized, $n = 2$, $\underline{c} = 0.351$, and $\underline{y}{}_{\mathrm{c}} = 0.086$, this asks $\bar{V}_{\mathrm{c}} < 6.6 \times 10^{-4}$.  The first samples cap $\underline{y}{}_{\mathrm{c}}$ at $\bar{\lambda}_{\max}^{\,j+1}/p_0$ in every run (Corollary~\ref{cor:early}), 0.089 after the 120 repetitions of the pilot, so the length of the run sets this floor.  Since $\bar{V}_{\mathrm{c}} \ge \gamma_w\bar{w}^2/\sigma^2$, with $\gamma_w = 3.94 \times 10^4$, it asks an equation error $\bar{w} < 1.3 \times 10^{-4}\sigma$, four orders of magnitude below the noise that the estimator assumes.  Since $\bar{V}_{\mathrm{c}} \ge \bar{V}_{\mathrm{init}}$, it also asks the initial model to lie within 0.026 of the parameters in the Frobenius norm at $p_0 = 1$, which an initial estimate with $\hat{\mathbf{B}}_1 = \mathbf{I}$ is not expected to do.  So Equation~\ref{eq:cert} is not met in any reported run, for any corridor, and Theorem~\ref{th:cert} is a conditional statement.  %
Its hypothesis on the plant is strong as well.  A corridor of half-width $\bar{e}$ admits velocity deviations up to $2\bar{e}/T_s$.  This is 12.8~rad/s for $\bar{e} = 0.032$~rad at 5~ms, above the peak speed of the task of the Pelican, 10.4~rad/s (Table~\ref{tab:pA_tasks}).  Therefore, $\bar{w}(\bar{e})$ bounds the error of the linearization of a robot with Coriolis terms over a wide range of states.  %

\begin{corollary}[The Start-Up with the Realized Information]
\label{cor:cert_exact}
Let the data be exact and the parameters constant, with or without the inflations, let Assumption~\ref{ass:bounded} hold, and let (C1) hold at node $(j,k)$.  Then $\|\mathbf{p}_j(k+1)\| \le \bar{\lambda}_{\max}^{\,j+k}\bar{\psi}\,\|\tilde{\bm{\Theta}}_{\mathrm{init}}\|_F/(p_0\underline{y}{}_{\mathrm{c}})$.
\end{corollary}

With $\bar{\lambda}_{\max} = 0.98$ this term falls below 1\% of $\bar{\psi}\|\tilde{\bm{\Theta}}_{\mathrm{init}}\|_F/p_0$ after 228 steps of the lattice without the factor $1/\underline{y}{}_{\mathrm{c}}$, and after 3876 steps with a worst-case lower bound of $10^{-32}$.  With the information that the pilot below realized, $\underline{y}{}_{\mathrm{c}} = 0.086$, it takes 350 steps, which is 1.75~s of the first repetition at $T_s = 5$~ms.  %

{\it The explicit form:} Under Assumption~\ref{ass:pe_time}, Theorem~\ref{th:elstr_bounds}b yields (C1) for $k \ge N_0$ with $\underline{y}{}_{\mathrm{c}} = \underline{\pi}_{\mathrm{T}}\bar{\lambda}'\underline{Y}$, and Equation~\ref{eq:cert} then becomes the explicit condition $\max_l\,[T_s(\bar{p} + \bar{s}) + \bar{d}_l]/\underline{c} < \bar{e}$, with $\bar{p}$ the bound of Theorem~\ref{th:track}b.  That condition still leaves (C1) at the first $N_0$ samples of every trip, (C2), and (C3) to the run, and its worst-case constants make it unattainable.  Since $\alpha_0 \le N_0\bar{\psi}^2/n_\psi$, the noise term alone yields $T_s\bar{p} \ge T_s\bar{w}\,[\gamma_w n_\psi/(N_0(\underline{\pi}_{\mathrm{T}}\bar{\lambda})^{N_0})]^{1/2}$, whose factor, with $\pi_{\min} = 0.05$ and $\bar{\lambda} = 0.98$, exceeds $1.5 \times 10^{8}$ on the Pelican and $6 \times 10^{10}$ on the PUMA 560 and the Delta robot.  %
On the Pelican at $T_s = 5$~ms, a corridor of 0.5~rad would then need an equation error below $6.4 \times 10^{-7}$~rad/s.  Yet the quantization of its encoders alone puts a standard deviation of $7.8 \times 10^{-4}$~rad/s on its differenced velocities.  %
The certificate replaces the worst-case lower bound in (C1) by the information that the run realizes, but, as shown above, the rest of Equation~\ref{eq:cert} is still not met.

{\it A run-time check on the data:} A closed-loop pilot ran the ELSTR with the law of Section~\ref{sec:osa} on the repeated task of the Pelican with differenced velocities for 120 repetitions (Appendix~\ref{app:th-runtime}).  It logged every sample of the first three and the last three repetitions of three seeds.  The run kept (C1) to (C3) with $\underline{y}{}_{\mathrm{c}} = 0.086$ and $\underline{c} = 0.351$, and the projection acted on 9.0\% of the samples.  %
Theorem~\ref{th:elstr_bounds}b provides no number to set beside $\underline{y}{}_{\mathrm{c}}$.  Its floor of the information of the model of the law, $\underline{\pi}_{\mathrm{T}}\bar{\lambda}'\underline{Y}$, carries the factor $(\underline{\pi}_{\mathrm{T}}\bar{\lambda})^{N_0}$, $1.6 \times 10^{-12}$ at $N_0 = n_\psi = 9$ and $\pi_{\min} = 0.05$ without the inflations, times $\alpha_0/\sigma^2$, which the run does not compute.  With the inflations, $\bar{\lambda}' = \bar{\lambda}/(1 + \bar{\lambda}q_t\bar{Y})$ replaces $\bar{\lambda}$, where $q_t\bar{Y} \ge q_t\bar{\psi}^2/(\sigma^2(1-\bar{\lambda}_{\max}))$ is $5 \times 10^3\,\bar{\psi}^2$ at $\sigma = 10^{-3}$~rad/s, so it is smaller still by many orders of magnitude.  %
Evaluated with the realized velocity errors $\mathbf{p} + \mathbf{s}$, Equation~\ref{eq:pos_rec} is an identity, so the bound that the proof of Theorem~\ref{th:cert} draws from it, $\max(|e_l(25)|, (T_s\max|p_l + s_l| + \bar{d}_l)/c_l)$, cannot fail.  It is a run-time consistency check, a monitor of the realized errors, and not an instance of Theorem~\ref{th:cert}, whose content is the bound $\bar{p}_{\mathrm{c}}$ given in advance.  Beyond the first 25 samples the realized velocity errors were at most 2.06~rad/s, which yielded a corridor of 0.032~rad, conservative since it allowed for the sampling term of the derivative of the reference.  The largest error there was 0.018~rad, 0.58 of that corridor, and at most 0.72 of the corridor of its own joint (Table~\ref{tab:th-cert_pilot}).  Without the projection, the velocity errors of the first repetitions reached 618~rad/s, and the same check yielded 7.8~rad, wider than the range of the joints.  %

{\it What the statement covers:} Theorem~\ref{th:cert} covers the ELSTR as it is run, on the setups whose velocities are differenced from the encoders.  It includes the confidence rule of Equation~\ref{eq:conf}, the inflations, the projection, and the clip, which enter through (C1) and (C3).  It covers the H-ELSTR where (C1) holds for both of the models that it blends and $\bar{V}_{\mathrm{init}}$ bounds the initial error of every trip.  By Corollary~\ref{cor:helstr} its prediction error is then at most the larger of theirs, and by the proof of that corollary the error quadratic of the model of the STR is at most $\bar{V}_{\mathrm{c}}$.  It does not cover the T and G setups or the idealized robots.  By Theorem~\ref{th:elstr_bounds}a the information of the model of the ELSTR is at most $\bar{Y}$, so under (C1) its covariance lies between $\mathbf{I}/\bar{Y}$ and $\mathbf{I}/\underline{y}{}_{\mathrm{c}}$.  With exact data the LSTR with exponential forgetting has no such band.  On a long repeated task its information decays in the directions that the converged task stops exciting (Proposition~\ref{prop:lstr_info}c), and no $\underline{y}{}_{\mathrm{c}}$ holds over the repetitions.  The ELSTR has none either at the first two samples of a trip, where its information decays along the entries that the regulators hold at zero (Corollary~\ref{cor:early}).  The predictions of the law there, however, do not depend on them.  So the $\underline{y}{}_{\mathrm{c}}$ of a run is a floor over its repetitions, not one uniform in the repetition.  We conjecture that on a repeated task the ELSTR keeps (C1), restricted to the directions that the regressor of each node can take.  The conjectured floor is bounded away from zero uniformly in the repetition, without excitation beyond that of the task and the noise.  Theorem~\ref{th:window} below proves a version of this only under Assumption~\ref{ass:pe_window}.  %

\subsection{Weaker Assumptions}
\label{sec:bounds_weak}

{\it Excitation over a window of the lattice:} Assumption~\ref{ass:pe_time} asks every trip to excite the regressor within $N_0$ samples.  The ELSTR can draw on a window that spans both directions of the lattice.

\begin{assumption}[Excitation over a Window]
\label{ass:pe_window}
There are a window of $N_0 \ge 1$ samples and $N_{\mathrm{r}} \ge 1$ repetitions, a set $\mathcal{N}$ of nodes, and a level $\alpha_{\mathcal{W}} > 0$ such that, for every node $(j,k) \in \mathcal{N}$,
\begin{equation}
\begin{split}
\bm{\Psi}_{\mathcal{W}}(j,k) &= \sum_{b=0}^{\min(j,\,N_{\mathrm{r}}-1)}\ \sum_{a=0}^{\min(k,\,N_0)-1}\bm{\psi}_{j-b}(k-a)\,\bm{\psi}_{j-b}^T(k-a)\\
&\succeq \alpha_{\mathcal{W}}\mathbf{I}.
\end{split}
\label{eq:window}
\end{equation}
\end{assumption}

With $N_{\mathrm{r}} = 1$ and $\mathcal{N}$ the nodes with $k \ge N_0$, this is Assumption~\ref{ass:pe_time}.  With $N_{\mathrm{r}} > 1$, it holds in a trip whose own motion is poor if earlier trips within the window were rich.  It does not hold at the first samples of a trip, whatever the starts of the trips.  Every trip starts at rest, the regressor has no position entries, and the regulators hold its past velocities and inputs at zero there (Section~\ref{sec:model}), so $\bm{\Psi}_{\mathcal{W}}(j,1)$ is singular for every $N_{\mathrm{r}}$.  %

\begin{theorem}[Information from a Window]
\label{th:window}
Let the weights lie in $[\underline{\pi}_{\mathrm{T}}, 1-\underline{\pi}_{\mathrm{T}}]$, with $\pi_{\mathrm{T}} = 1$ in repetition 0, let Assumption~\ref{ass:bounded} hold, and let $\bar{\lambda}'_{\min} = \min(\bar{\lambda}', \bar{\lambda}'_{\mathrm{r}})$, with $\bar{\lambda}'$ of Theorem~\ref{th:elstr_bounds} and $\bar{\lambda}'_{\mathrm{r}} = \bar{\lambda}_{\mathrm{r}}/(1 + \bar{\lambda}_{\mathrm{r}}q_r\bar{Y})$.  Then at every node
\begin{equation}
\mathbf{Y}_j(k) \succeq \sigma^{-2}\left(\underline{\pi}_{\mathrm{T}}\bar{\lambda}'_{\min}\right)^{N_0+N_{\mathrm{r}}-2}\,\bm{\Psi}_{\mathcal{W}}(j,k),
\label{eq:window_info}
\end{equation}
so under Assumption~\ref{ass:pe_window}, $\mathbf{Y}_j(k) \succeq \underline{Y}_{\mathcal{W}}\mathbf{I}$ on $\mathcal{N}$, with $\underline{Y}_{\mathcal{W}} = \alpha_{\mathcal{W}}(\underline{\pi}_{\mathrm{T}}\bar{\lambda}'_{\min})^{N_0+N_{\mathrm{r}}-2}/\sigma^2$.  The information of the LSTR at node $k$ holds the regressors of node $k$ alone, so only windows with $N_0 = 1$ can bound it.
\end{theorem}

Theorem~\ref{th:track} and Proposition~\ref{prop:exact}b then hold at the nodes of $\mathcal{N}$ with $\underline{Y}_{\mathcal{W}}$ in place of $\underline{Y}$, since they use Assumption~\ref{ass:pe_time} only through the lower bound on the information.  (C1) holds there with $\underline{y}{}_{\mathrm{c}} = \underline{\pi}_{\mathrm{T}}\bar{\lambda}'\underline{Y}_{\mathcal{W}}$, but, as stated above, $\mathcal{N}$ cannot hold the first samples of a trip.  The explicit form of Section~\ref{sec:bounds_cert} would need $\mathcal{N}$ to hold every node.  On the plant with one output and the dither in the odd trips only, the time window of 12 samples yielded $\alpha_0 = 4.1 \times 10^{-10}$ in the even trips, which makes the bound of Theorem~\ref{th:elstr_bounds}b negligible.  The window of 12 samples over 2 trips yielded $\alpha_{\mathcal{W}} = 8.7 \times 10^{-5}$.  The smallest eigenvalue of the information of the ELSTR in the even trips stayed at $1.29 \times 10^{-2}$ from repetition 40 on, while that of the LSTR kept falling as $\bar{\lambda}_{\mathrm{r}}^{\,j}/p_0$.  %
The dither is the same sequence in every odd trip, so on identical trips the regressor of a node takes nearly two values, which span at most two of its five directions.  The LSTR, which sees that node alone, leaves the other three unexcited.  %
The constant $(\underline{\pi}_{\mathrm{T}}\bar{\lambda}'_{\min})^{N_0+N_{\mathrm{r}}-2}$ is small, so the gain of the theorem is where it holds, not how much it provides.

Where a window excites only some directions, Equation~\ref{eq:window_info} still yields $\mathbf{Y} \succeq y_\Pi\bm{\Pi}$.  Here $\bm{\Pi}$ is the projector on the span of the regressors of the window, and $y_\Pi$ is its constant times the smallest nonzero eigenvalue of $\bm{\Psi}_{\mathcal{W}}$.  Then $\bm{\psi}^T\mathbf{Y}^{-1}\bm{\psi} \le (\|\bm{\Pi}\bm{\psi}\|/\sqrt{y_\Pi} + \|(\mathbf{I}-\bm{\Pi})\bm{\psi}\|/\sqrt{\lambdacirc_{\min}(\mathbf{Y})})^2$, so only the component of the next regressor outside that span is amplified by $1/\lambdacirc_{\min}(\mathbf{Y})$.  For the LSTR the span is that of its past regressors at the node, and with exact data the amplification grows as $\bar{\lambda}_{\mathrm{r}}^{-j}$, which is its bursting in numbers.  For the ELSTR the samples of the same trip just before the node count as well.  On the plant with one output, the next regressor lay in the span of its window up to a median of $1.8 \times 10^{-4}$ of its norm.  %

{\it Without forgetting:} The classical proofs derive convergence from the key technical lemma~\cite{r-m:goodwin-1980}, through the square summability of the normalized prediction errors.  On the lattice that route needs $\bm{\psi}^T\bm{\Sigma}\bm{\psi}$ to stay bounded, which forgetting without excitation does not ensure, and it leads to the case without forgetting.  {\it Egardt} needed the same condition to prove least squares stable under bounded disturbances, with the sign of the input gain known~\cite[Thm.~4.5]{r-m:egardt-1979}.

\begin{proposition}[Without Forgetting]
\label{prop:noforget}
Let $\bar{\lambda} = \bar{\lambda}_{\mathrm{r}} = 1$, the inflations be absent, the data exact, and the parameters constant, a plant linear and time invariant within the model class.
\begin{enumerate}
\item[(a)] For any weights, $\mathbf{Y}_j(k) \succeq \mathbf{I}/p_0$ and $\|\mathbf{p}_j(k+1)\|^2 \le p_0\|\bm{\psi}_j(k+1)\|^2V_{\mathrm{init}}$ at every sample of every trip, with no excitation.  Consider the S setup, with $\bar{\psi}$ of Equation~\ref{eq:psibar}.  Let every trip start at rest as in Theorem~\ref{th:cert}, let the run keep (C2) and (C3), and let $[T_s(\bar{\psi}\sqrt{p_0V_{\mathrm{init}}} + \bar{s}) + \bar{d}_l]/\underline{c} < \bar{e}$ for every joint.  Then the measured position stays within $\bar{e}$ of the reference at every sample, the first ones included.
\item[(b)] The LSTR obeys  %
\begin{equation*}
\sum_{j \ge 1}\frac{\|\mathbf{p}_j(k)\|^2}{\sigma^2 + \bm{\psi}_j^T(k)\bm{\Sigma}_{\mathrm{c}}\bm{\psi}_j(k)} \le V_{\mathrm{s}}(k)
\end{equation*}
at every node $k$, so with bounded regressors $\mathbf{p}_j(k) \to \mathbf{0}$, with no excitation.
\item[(c)] For the ELSTR with $\pi_{\mathrm{T}} \ge \underline{\pi}_{\mathrm{T}} > 0$ for $j \ge 1$, under Assumption~\ref{ass:bounded}, every unit vector $\bm{\xi}$ orthogonal to the regressors $\bm{\psi}_i(1)$ of the first samples of the trips has $\bm{\xi}^T\mathbf{Y}_j(k)\,\bm{\xi} \le 1/p_0 + (k-1)\bar{\psi}^2/(\underline{\pi}_{\mathrm{T}}\sigma^2)$, whatever $j$.
\end{enumerate}
\end{proposition}

In part (a) the model holds everywhere, so the corridor bounds the position error rather than keeping the plant where its model holds.  By the argument given for Equation~\ref{eq:cert}, its condition implies $\|\tilde{\bm{\Theta}}_{\mathrm{init}}\|_F < \underline{c}/(2\sqrt{2n})$, whatever $p_0$, so the initial model alone must already hold the corridor.  What part (a) says is that learning without forgetting never makes the corridor worse than the initial model allows.  %
Part (b) is the classical convergence of the self-tuning regulator with least squares~\cite{r-m:goodwin-1980,r-m:goodwin-1984}, node by node across the repetitions, and it needs no excitation.  The ELSTR does not inherit it.  Every step along time moves the backward walk of the proof of part (c) away from a column for good.  The information of the ELSTR therefore stays bounded, however many repetitions pass, along the directions that the starts of the trips do not visit.  Since every trip starts at rest, the velocities are among those directions.  By Proposition~\ref{prop:exact}a, with $\varpi = 1$, its parameter error then need not vanish along those directions.  Part (c) concerns the information and the parameter error, and whether the prediction error of the ELSTR without forgetting converges is open.  On the convergence of the prediction error with exact data, the theory therefore favors the LSTR.  On the plant with one output without forgetting, the largest prediction error of the LSTR fell from $3.1 \times 10^{-2}$ in repetition 1 to $2.7 \times 10^{-3}$ in repetition 59, while that of the ELSTR stayed near $2.8 \times 10^{-2}$.  %
So, for such a plant, the ELSTR converges by forgetting, through the factor $\varpi$ of Proposition~\ref{prop:exact}, not by accumulating information.  It needs the excitation of Theorem~\ref{th:window} to keep its covariance bounded while it forgets.  As with the forgetting of {\it Kulhav\'{y} and Zarrop}, whose information settles at a level set by its reference~\cite[Ex.~1]{r-m:kulhavy-1993}, the information of the ELSTR stays bounded (Theorem~\ref{th:elstr_bounds}a).  The ELSTR therefore does not average the noise over the repetitions as least squares without forgetting would.  Without forgetting it forgoes the convergence of its parameters but keeps a corridor that needs no excitation at all.

{\it Noise in mean square:} Theorem~\ref{th:track}b treats the noise as an adversary bounded by $\bar{w}$.  If the equation error is unpredictable from the past, a bound in mean square holds with the covariance of the error in place of its bound.  Its floor is lower, by 594 times in the following example.

\begin{proposition}[A Mean-Square Bound]
\label{prop:ms}
Let $\E[\mathbf{w}_j(k) \mid \mathcal{F}_j(k)] = \mathbf{0}$ and $\E[\mathbf{w}_j(k)\mathbf{w}_j^T(k) \mid \mathcal{F}_j(k)] \preceq \mathbf{Q}_w$, where $\mathcal{F}_j(k)$ holds everything computed before the measurement of node $(j,k)$, its regressor included, let the weights be fixed in advance, and let the parameters be constant.  Then $\E\,V_j(k) \le \bar{\lambda}_{\max}^{\,j+k-1}V_{\mathrm{init}} + (\tr\mathbf{Q}_w/\sigma^2)/(1-\bar{\lambda}_{\max})$, with or without the inflations.  Under the bound on the regressors of Assumption~\ref{ass:bounded}, Assumption~\ref{ass:pe_time}, and the bounds on the weights of Theorem~\ref{th:track}, the part $\tilde{\mathbf{p}}_j(k+1)$ of the prediction error that the model causes obeys $\E\|\tilde{\mathbf{p}}_j(k+1)\|^2 \le \bar{\Gamma}[\bar{\lambda}_{\max}^{\,j+k}V_{\mathrm{init}} + (\tr\mathbf{Q}_w/\sigma^2)/(1-\bar{\lambda}_{\max})]$ for $k \ge N_0$.  The weights of the confidence rule of Equation~\ref{eq:conf}, computed from the innovations, are not fixed in advance.  The measured velocities are regressors in every setup, so the equation error holds $-\mathbf{A}_1\mathbf{n}_v(k-1) - \mathbf{A}_2\mathbf{n}_v(k-2)$, which the regressor holds too.  The first condition therefore fails in the S, T, and G setups alike, since $\mathbf{A}_1$ is near $\mathbf{I}$.  So the proposition covers neither the confidence rule nor any simulated setup.
\end{proposition}

For an equation error uniform in $[-\bar{w}, \bar{w}]$ on one output and $\bar{\lambda}_{\max} = 0.98$, the floor is 594 times lower than that of the worst-case bound with constant parameters (Appendix~\ref{app:th-floor}).  Over 30 runs of the plant with one output, the mean of $V$ stayed within a factor of 1.3 to 3.1 of the bound, against factors of 17 to 375 for the worst-case one.  %
With measured velocities in the regressor, the conditional mean of the equation error is not zero, the bias noted in Section~\ref{sec:estimators}.  In a simulation of the differenced encoder with $\sigma_q = 10^{-3}$ rad of independent errors in the readings, least squares estimated a coefficient of 0.600 as 0.598.  %
The stochastic theory of adaptive control with least squares assumes noise that is a martingale difference~\cite{r-m:goodwin-1981,r-m:lai-1982} or independent and Gaussian~\cite{r-m:kumar-1990}.  Colored noise of this kind is the setting of extended least squares, consistent under a positive-real condition~\cite{r-m:lai-1986,r-m:guo-1991}, or of instrumental variables, which the estimators here do not use.  Theorem~\ref{th:track}b, which treats the noise as a bounded adversary, is the result that applies to every setup of this paper.  %

{\it Robustness:} The forgetting of the ELSTR is the least-squares form of leakage~\cite[Sec.~8.5.4]{r-m:ioannou-1996}.  Its fusion is a leakage too.  By Equation~\ref{eq:ci_theta}, the fused estimate minimizes the sum of the error quadratics of the two priors, weighted by $\pi_{\mathrm{T}}$ and $1-\pi_{\mathrm{T}}$.  This pulls it toward the two priors rather than toward zero or a fixed guess.  In information form it is the forgetting of {\it Kulhav\'{y} and Zarrop} toward a reference density~\cite[Prop.~2]{r-m:kulhavy-1993}, with the repetition prior as the reference.  That reference, however, shares data with the time prior, which is why the ELSTR fuses by covariance intersection.  Neither is a dead zone or a projection~\cite[Ch.~8]{r-m:ioannou-1996}, so a bounded disturbance without excitation can still move the estimate along directions of small information.  {\it Sastry and Bodson} trace bursting to such drift and name persistent excitation as the safeguard against it~\cite[Sec.~5.4]{r-m:sastry-1989}.  Theorem~\ref{th:window} is the form of that safeguard that the lattice allows, weaker than excitation along time.  The LSTR, which can use only the repetitions at one node, cannot draw on the samples of the trip for it.

The bounds of this section are qualitative.  Their constants are very small.  Without the inflations, $(\underline{\pi}_{\mathrm{T}}\bar{\lambda})^{N_0-1}$ is below $10^{-31}$ on a six-link arm with $\pi_{\min} = 0.05$ and $N_0 \ge n_\psi = 25$.  With them, $\bar{\lambda}' = \bar{\lambda}/(1 + \bar{\lambda}q_t\bar{Y})$ replaces $\bar{\lambda}$, and $q_t\bar{Y}$ is in the thousands or more for $\sigma$ near $10^{-3}$~rad/s, so the constant is smaller by many orders of magnitude.  So the bounds describe mechanisms, the windup of the LSTR with exact data and the role of the forgetting of the ELSTR, rather than guarantee the accuracy of a robot or rank the regulators.  %
Theorem~\ref{th:cert} is conditional, and its condition is not met in any reported run, so a closed-loop certificate whose bound a run can evaluate is open.  Open as well is a proof of convergence of the ELSTR with forgetting and without excitation through the key technical lemma.  Another open question is a condition on the reference under which Assumption~\ref{ass:pe_time} or~\ref{ass:pe_window} holds in closed loop.  So are a stochastic version of Assumption~\ref{ass:pe_window}, as on one time axis~\cite{r-m:guo-1990,r-m:guo-1995}, and a version of Proposition~\ref{prop:ms} with the weights of the confidence rule.  Also open are a bound for the inflated estimator in part (c) of Theorem~\ref{th:elstr_bounds} and a closed-loop statement for a velocity sensor.  The numerical checks are in Appendix~\ref{app:th-numchecks}.

\section{Robots, Tasks, and Protocol}
\label{sec:setup}

\subsection{Robots and Sensing}
\label{sec:robots}

\begin{figure}[t]
\centering
\resizebox{0.78\columnwidth}{!}{%
\tikzset{
  link/.style={draw=black!80, line width=0.5pt, top color=black!8, bottom color=black!28},
  motor/.style={draw=black!85, line width=0.5pt, inner color=black!35, outer color=black!75},
  shaft/.style={draw=black!85, line width=0.4pt, fill=black!10},
  pulley/.style={draw=black!80, line width=0.45pt, fill=black!18},
  belt/.style={draw=black!70, line width=0.8pt},
  refline/.style={draw=black!45, dashed, line width=0.35pt},
  anglearc/.style={draw=black!75, line width=0.4pt, -{Latex[length=1.1mm]}},
  torque/.style={draw=black!85, line width=0.6pt, -{Latex[length=1.4mm]}},
  ground/.style={pattern=north east lines, pattern color=black!55, draw=none},
}
\providecommand{\rbar}[5]{%
  \begin{scope}[shift={#1}, rotate={90-(#2)}]
    \draw[link] (0,-#4/2) -- (#3,-#4/2) arc[start angle=-90, end angle=90, radius=#4/2]
                -- (0,#4/2) arc[start angle=90, end angle=270, radius=#4/2] -- cycle;
    \coordinate (#5) at (#3,0);
  \end{scope}}
\providecommand{\com}[1]{%
  \fill[white, draw=black, line width=0.35pt] #1 circle (0.055);
  \fill[black] #1 -- ++(0.055,0) arc[start angle=0, end angle=90, radius=0.055] -- cycle;
  \fill[black] #1 -- ++(-0.055,0) arc[start angle=180, end angle=270, radius=0.055] -- cycle;}
\providecommand{\motorat}[2]{%
  \shade[motor] #1 circle (#2); \draw[black!85, line width=0.5pt] #1 circle (#2);
  \fill[shaft] #1 circle (0.42*#2);
  \foreach \b in {45,135,225,315} {\fill[white] #1 ++(\b:0.72*#2) circle (0.07*#2);}}
\providecommand{\basemount}[3]{%
  \begin{scope}[shift={#1}]
    \fill[black!35, draw=black!80, line width=0.5pt] (-0.5*#2,-#3*0.16) rectangle (0.5*#2,-#3*0.02);
    \fill[ground] (-0.75*#2,-#3*0.16) rectangle (0.75*#2,-#3*0.30);
    \draw[black!85, line width=0.6pt] (-0.75*#2,-#3*0.16) -- (0.75*#2,-#3*0.16);
  \end{scope}}

\providecommand{\imuat}[2]{%
  \begin{scope}[shift={#1}, rotate={#2}]
    \fill[white, draw=black!85, line width=0.4pt] (-0.09,-0.06) rectangle (0.09,0.06);
    \fill[black!70] (0,0) circle (0.022);
  \end{scope}}
\space

\begin{tikzpicture}[x=1.15cm, y=1.15cm, font=\footnotesize]
\begin{scope}[shift={(0,2.15)}]
  \basemount{(0,0)}{0.9}{-1}
  \draw[refline] (0,0) -- (0,-2.5);
  \coordinate (J0) at (0,0);
  \foreach \i/\ang/\len/\wid in {1/192/0.56/0.15, 2/168/0.49/0.135, 3/197/0.42/0.12, 4/163/0.35/0.105, 5/200/0.28/0.09, 6/160/0.21/0.08} {
    \pgfmathtruncatemacro{\j}{\i-1}
    \rbar{(J\j)}{\ang}{\len}{\wid}{J\i}
    \com{($(J\j)!0.5!(J\i)$)}
  }
  \foreach \i/\r in {0/0.15, 1/0.12, 2/0.11, 3/0.095, 4/0.085, 5/0.075} { \motorat{(J\i)}{\r} }
  \fill[black!80] (J6) circle (0.04);
  \node[anchor=north, align=center] at (0.0,-2.57) {(a) Joint actuation,\\hanging};
\end{scope}
\begin{scope}[shift={(2.9,0)}]
  \basemount{(0,0)}{0.9}{1}
  \draw[refline] (0,0) -- (0,2.5);
  \coordinate (J0) at (0,0);
  \foreach \i/\ang/\len/\wid in {1/9/0.56/0.15, 2/12/0.49/0.135, 3/15/0.42/0.12, 4/18/0.35/0.105, 5/21/0.28/0.09, 6/24/0.21/0.08} {
    \pgfmathtruncatemacro{\j}{\i-1}
    \rbar{(J\j)}{\ang}{\len}{\wid}{J\i}
    \com{($(J\j)!0.5!(J\i)$)}
  }
  \motorat{(J0)}{0.19}
  \foreach \i/\r in {0/0.09, 1/0.075, 2/0.068, 3/0.06, 4/0.052, 5/0.045} { \fill[pulley] (J\i) circle (\r); \fill[shaft] (J\i) circle (0.4*\r); }
  \fill[black!80] (J6) circle (0.04);
  \node[anchor=west, black!75, align=left, font=\scriptsize] at (0.5,0.22) {six motors at the\\base, belts to\\every joint};
  \node[anchor=north, align=center] at (0.3,-0.42) {(b) Absolute-angle\\actuation, inverted};
  \draw[-{Latex[length=1.6mm]}, line width=0.6pt] (1.6,2.3) -- (1.6,1.8) node[midway, right] {$g_{\mathrm{a}}$};
\end{scope}
\end{tikzpicture}
}
\caption{The idealized six-link chains, which move in a vertical plane.  (a) A motor at every joint.  (b) Every link driven about its absolute angle, as by belts from the base.}
\label{fig:robots}
\end{figure}
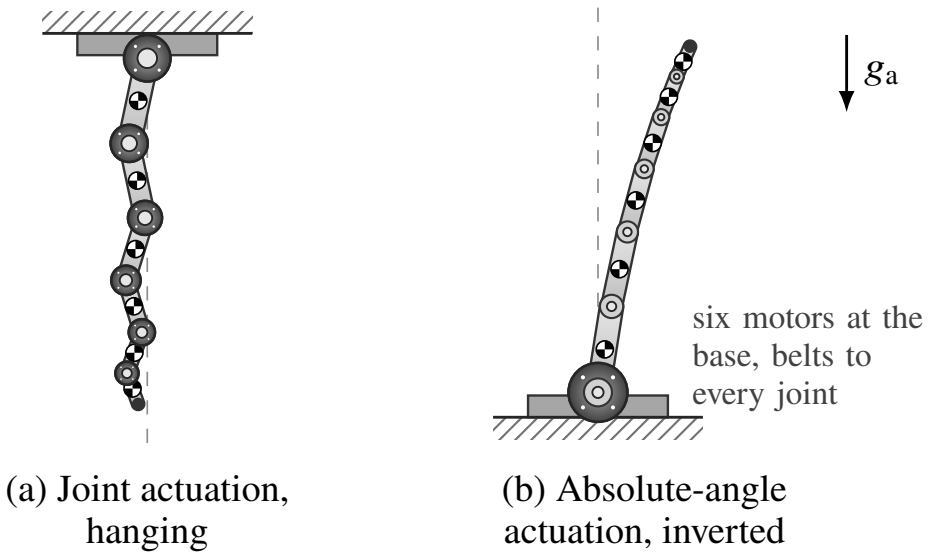

{\it Idealized robots:} Two six-link chains are simulated in a vertical plane (Figure~\ref{fig:robots}), with uniform links and viscous damping, integrated by the fourth-order Runge-Kutta method with the torque held over each sample.  One has a motor at every joint, so the torque of a joint also acts, in reaction, on the link before it, and it hangs.  The other is inverted and driven about its absolute link angles, which changes the coupling that the estimators must learn.  None of the controllers knows of the friction, a Coulomb level of 6\% of the torque limits that rises to 1.5 times that below 0.1 rad/s, as in a Stribeck curve.  The joint states are measured directly, with white noise at two levels, N0 ($\sigma_q = 0.01$ rad, $\sigma_v = 0.02$ rad/s) and N1 ($0.05$, $0.1$), both well above the noise of an encoder.

{\it Realistic robots:} The Pelican is the direct-drive two-link arm of CICESE, with the geometry, masses, and inertias of~\cite{r-m:kelly-2005}.  Its torque limits (15 and 4 N\,m), encoders, and differenced velocities are those of~\cite{r-m:campa-2004}, and its friction was measured on the motor of an earlier arm of the same laboratory~\cite{r-m:reyes-1997}.  {\it Campa, et al.}~\cite{r-m:campa-2004} ran the PD+ controller, a PD feedback plus the torque of the model along the reference~\cite{r-m:kelly-2005}, and the Slotine-Li controller on the real arm.  They measured $L_2$ norms of the position error of 8.7 and 7.6 mrad, and our model, run like theirs, yields 9.8 and 7.75 mrad.  %
The PUMA 560, its first three joints with the wrist locked, has the parameters of~\cite{r-m:armstrong-1986} and the measured friction of~\cite{r-m:corke-1994}, with its encoders on the motors.  The Delta robot is that of~\cite{r-m:wu-2024}, with its motors behind a gear of 15 and a payload of 2 kg on the platform.  Its reflected motor inertia is about half of its inertia matrix, so it is nearly linear, and its difficulty is the acceleration, up to about 12$g$.  On the realistic robots the torque is applied after a computation time of 10\% of the sample period, and a torque noise of 0.5\% of the limits acts on the plant.  In the S setup the velocity is differenced from the encoders, and the law uses $\rho = 0.3$.  In the T setup a velocity sensor (0.01 rad/s noise) is used with $\rho = 0$.  In the G setup, on the Pelican and the PUMA 560, gyros on the links are used, with the noise, resolution, and bias of a Bosch BNO055.  S0, T0, and G0 are these setups with the robot's own encoders, whose quantization, $\Delta_q^2/12$ for a resolution $\Delta_q$, sets $\sigma_q^2$.  The encoders of the Pelican resolve $2\pi/655360$~rad, 9.6~$\mu$rad~\cite{r-m:campa-2004}.  On the PUMA 560 the encoders on the motors are taken to count 1000 per revolution, which amounts to 59 to 117~$\mu$rad at the joints behind their gears.  On the Delta robot they count $2^{20}$ per revolution of the motor, 0.40~$\mu$rad behind its gear.  Neither of the last two values is taken from a document.  %
The Delta robot is sampled at 1 ms, and at 2 ms in a variant, and the other robots at 5 ms.  Appendix~\ref{app:res-setup} presents the robots, the sensing, and the tasks in full, and Appendix~\ref{app:res-studies} varies the sample period and the order of the model.

\begin{table}[t]\centering\footnotesize  %
\caption{The settings commissioned once per robot and sensor on the nominal task.  For the regulators, the setting is the damping $\varepsilon$.  For classical ILC, they are the feedback and its natural frequency $\omega_n$, the learning gain $\phi$, the phase lead $\nu_{\mathrm{L}}$ (samples), and the cutoff $f_c$.  The six-link chains keep the settings of N1 at N0.}
\label{tab:pA_settings}
\setlength{\tabcolsep}{3pt}
\begin{tabular}{llrlrrrr}
\toprule
Robot & Setup & $\varepsilon$ & Feedback & $\omega_n$ (rad/s) & $\phi$ & $\nu_{\mathrm{L}}$ & $f_c$ (Hz) \\
\midrule
Six-link & N0, N1 & $10^{-3}$ & PD & 160 & 0.5 & 6 & 10 \\
Six-link abs. & N0, N1 & $10^{-4}$ & PD & 10 & 0.5 & 3 & 41 \\
Pelican & S & $10^{-4}$ & PD+ & $^{\dagger}$ & 0.25 & 9 & 10 \\
Pelican & T, G & $10^{-3}$ & PD+ & $^{\dagger}$ & 0.25 & 6 & 16 \\
PUMA 560 & S & $10^{-1}$ & PD & 20 & 0.125 & 1 & 5 \\
PUMA 560 & T & $10^{-2}$ & PD+ & 20 & 0.5 & 3 & 16 \\
PUMA 560 & G & $10^{-3}$ & PD+ & 20 & 0.5 & 6 & 25.6 \\
Delta & S & 1 & PD & 280 & 1 & 1 & 10 \\
Delta & T & $10^{-3}$ & PD+ & 560 & 0.25 & 5 & 64 \\
Delta 2 ms & S & 1 & PD & 200 & 0.5 & 1 & 10 \\
Delta 2 ms & T & $10^{-3}$ & PD+ & 280 & 0.25 & 1 & 102 \\
\bottomrule
\multicolumn{8}{l}{$^{\dagger}$The gains of~\cite{r-m:campa-2004}, $\mathbf{K}_P = \diag(200, 150)$ N\,m/rad, $\mathbf{K}_D = 3$ N\,m\,s/rad.}
\end{tabular}
\end{table}

\begin{table}[t]
\centering
\caption{The robots and their aggressive tasks.  The table lists the stroke amplitudes, the stroke duration, the peak torque of the most loaded joint as a share of its limit, and the share of the Coriolis and centrifugal torques at their peak.  It also lists the peak joint speed, the sample period, and the sensing.}
\label{tab:pA_tasks}
\footnotesize
\setlength{\tabcolsep}{2.5pt}
\renewcommand{\arraystretch}{1.1}
\begin{tabular}{@{}>{\raggedright\arraybackslash}p{1.55cm}>{\raggedright\arraybackslash}p{1.65cm}rrrrr>{\raggedright\arraybackslash}p{0.9cm}@{}}
\toprule
Robot & Strokes (deg) & Stroke & Load & C+C & Speed & $T_s$ & Sensing \\
 & & (s) & & & (rad/s) & (ms) & \\
\midrule
Six-link, serial & 60 to 100, alternating & 1.75 & 83\% & 35\% & 3.7 & 5 & N0, N1 \\
Six-link, absolute & 35 to 45, alternating & 1.05 & 85\% & 20\% & 2.8 & 5 & N0, N1 \\
Pelican & 40, $-160$ & 1.01 & 85\% & 6\% & 10.4 & 5 & S, T, G \\
PUMA 560 & 100, $-40$, 70 & 1.61 & 85\% & 27\% & 4.1 & 5 & S, T, G \\
Delta, 2 kg & pick and place & 0.4 & 27\% & 7\% & 8.1 & 1, 2 & S, T \\
\bottomrule
\end{tabular}
\end{table}

\subsection{Tasks That Repeat but Not Identically}
\label{sec:tasks}

{\it The aggressive task:} Every robot but the Delta robot runs an aggressive cycle of strokes.  From rest, every joint moves out to its amplitude, makes two full strokes to the opposite amplitude and back, and returns home.  The moves are minimum-jerk, between rests of 0.1 s, so the joints reverse often and move together.  The duration of a stroke was sized so that the most loaded joint needs about 85\% of its torque limit, friction included.  The Delta robot runs the industry's pick-and-place cycle (up 25 mm, across 305 mm, down 25 mm, and back) in 0.4 s (Table~\ref{tab:pA_tasks}).  The cycle uses only 27\% of its torque limit behind its gear but accelerates the platform at up to about 12$g$.  It is therefore aggressive in acceleration, not in torque.

{\it Changing trips:} In every trip the amplitude of every joint is scaled by a factor drawn uniformly from 0.8 to 1, and its center is moved by up to $\pm 5$ degrees.  The Delta robot's cycle is scaled by 0.8 to 1, turned about the vertical by up to $\pm 30$ degrees, and moved by up to $\pm 20$ mm in both horizontal directions.  The duration is kept, so every node of the lattice keeps its place in time.

{\it Task families:} Every trip draws at random one of four fixed variants of the changing trip.  The four variants are the same for every seed.

{\it A changing payload and a drifting friction:} Both run the reference of the nominal task.  The first adds a payload drawn in every trip from 0 to 30\% of the mass of the last link (on the Delta robot, 0 to 0.3 kg on its platform).  In the second, the viscous and the Coulomb friction grow toward 50\% with a time constant of 20 repetitions (Equation~\ref{app:res-eq-drift}), with a scatter of 5\% from repetition to repetition.  The variation comes from a random stream of the seed and the repetition, so every controller meets the same trips and the same noise.  No controller is told of the variation beyond receiving the reference of the trip at its start.  %

{\it The identical repetition} is the baseline of learning control, on which classical ILC is commissioned.  {\it The long runs} repeat it for 600 repetitions on 10 seeds, on the serial six-link chain at N0 and N1 and on the Pelican and the PUMA 560 with differenced velocities.  They run without and with a payload of 30\% of the mass of the last link from repetition 300 onward.  %

\subsection{Controllers and the Black-Box Protocol}
\label{sec:protocol}

\begin{table}[t]
\centering
\caption{What each controller sets itself or keeps fixed, and what is commissioned on tuning seeds disjoint from those of the evaluation.  The commissioning is once per robot and sensor or, for ILC on the task, once per task.}  %
\label{tab:pA_protocol}
\footnotesize
\renewcommand{\arraystretch}{1.1}
\begin{tabular}{@{}>{\raggedright\arraybackslash}p{1.45cm}>{\raggedright\arraybackslash}p{3.6cm}>{\raggedright\arraybackslash}p{2.95cm}@{}}
\toprule
Controller & Set by itself, or fixed for every system & Commissioned once \\
\midrule
STR, warm STR, LSTR, ELSTR, H-ELSTR & The position gain of every joint in every repetition (Section~\ref{sec:gain}).  The model order, the constants of the estimators, the initial estimate, and the schedule of $\beta$.  The weight $\rho$, from the sensor.  The noise model, from the specification of the sensors. & The damping $\varepsilon$ and, where the velocity is differenced, the velocity of the reference, on the nominal task, with the ELSTR, shared by all the regulators \\
Classical ILC & The PD-type learning law of~\cite{r-m:longman-2000} & The learning gain, phase lead, cutoff, and feedback, on the nominal task (54 to 81 settings, and more past the edges) \\
ILC on the task & The same law & The same, on the changing trips, the task family, or the identically repeated task itself (241 settings) \\
ILC bank & One ILC per variant of a family & The nominal setting \\
W+ref & The warm STR, with an offset of its reference learned by a P-type ILC law & The gain, lead, and cutoff of that law, from the ELSTR+ref~\cite{r-m:beigi-2026-3} \\
Feedback alone & No learning & The feedback of classical ILC \\
\bottomrule
\end{tabular}
\end{table}

Our earlier comparisons tuned every controller at every condition (Appendix~\ref{app:res-protocols}), which costs hundreds or thousands of repetitions and must be repeated whenever the sensor, the load, or the task changes.  Every controller but classical ILC on the task, a stronger baseline commissioned on each task itself, is therefore run as a black box (Table~\ref{tab:pA_protocol}).  Appendix~\ref{app:res-protocols} compares this protocol with the tuning of every condition.  The STR is the same regulator without the repetition domain, restarted in every trip, and the warm STR carries its model from trip to trip, so that it adapts continuously along time.  %

Classical ILC~\cite{r-m:longman-2000} adds a learned feedforward $\mathbf{u}_{\mathrm{L},j}(k)$ to a feedback law, updated after each repetition from the tracking errors of the measured states, $\mathbf{e} = \mathbf{q}_d - \hat{\mathbf{q}}$ and $\dot{\mathbf{e}} = \dot{\mathbf{q}}_d - \hat{\mathbf{v}}$, by the PD-type law,
\begin{equation}
\mathbf{u}_{\mathrm{L},j+1}(k) = Q\Big\{\mathbf{u}_{\mathrm{L},j}(k) + \phi\left[\mathbf{K}_P\mathbf{e}_j(k+\nu_{\mathrm{L}}) + \mathbf{K}_D\dot{\mathbf{e}}_j(k+\nu_{\mathrm{L}})\right]\Big\},
\label{eq:ilc}
\end{equation}
where $\phi$ is the learning gain, $\nu_{\mathrm{L}}$ the phase lead in samples, and $\mathbf{K}_P$ and $\mathbf{K}_D$ the gains of the feedback.  The filter $Q$ is a second-order Butterworth low-pass filter of cutoff $f_c$, run forward and backward along the repetition.  The feedback is PD on the idealized robots, $\mathbf{K}_P = \omega_n^2 \mathbf{M}_d$ and $\mathbf{K}_D = 2\omega_n \mathbf{M}_d$ with $\mathbf{M}_d$ the diagonal of the inertia matrix at the start of the reference.  On the realistic robots it is PD or PD+, whichever tracked better.  Either way, classical ILC knows more of the robot than the regulators do.  It is commissioned once per robot and sensor on the identically repeated task, at N1 on the idealized robots, the way it would be commissioned on a machine (Table~\ref{tab:pA_settings}).  As a stronger baseline, on every task that changes it is also commissioned on that task itself.  The search covers its learning gain, phase lead, and cutoff and a stiffer or softer feedback, 240 settings and the nominal one, scored on repetitions 21 to 30 of the tuning seeds.  On the task families a bank of four ILCs, one per variant, each updated only by the trips of its variant, is a third.  The feedback alone is the feedback of classical ILC without the learning.  The warm STR with a learned reference offset (W+ref) shifts the reference that the warm STR tracks by an offset.  A P-type law of the form of Equation~\ref{eq:ilc} learns this offset from the position errors after every repetition.  Its learning gain, phase lead, and zero-phase filter are those first commissioned once per robot and sensor for the ELSTR+ref of the companion paper~\cite{r-m:beigi-2026-3}.  The ELSTR+ref is the ELSTR with the learned reference offset, one of the two learning layers of that paper.  That paper commissioned the lead and cutoff again on the Pelican, the PUMA 560, and the Delta robot with differenced velocities.  With those later settings, one condition of the comparison with the ELSTR below would move from worse to level.  %
W+ref adds a learned command to a regulator that keeps its model, and it is the baseline hardest for the ELSTR to beat.  %
A task-flexible ILC~\cite{r-m:vandewijdeven-2010,r-m:vanzundert-2016} learns, for every joint $l$, the weights of a command made of functions of the reference of the current trip.  The functions are the acceleration $\ddot{q}_{d,l}(k)$, the velocity $\dot{q}_{d,l}(k)$, the jerk, and a constant, with and without a smoothed Coulomb term, $\tanh[50\,\dot{q}_{d,l}(k)/\dot{q}_{\max,l}]$.  Here $\dot{q}_{\max,l}$ is the largest speed of joint $l$ on the nominal reference.  After every trip it projects the filtered update of Equation~\ref{eq:ilc} onto these functions, on the feedback of classical ILC, so its command follows a new reference.  It was commissioned once per robot and sensor on the nominal task, over the grid of classical ILC on the Pelican and the PUMA 560, on the Delta robot too (Appendix~\ref{app:res-setup}).  %

\subsection{The Measure}
\label{sec:measure}

The error of a repetition is the root mean square of the position error against the true position, pooled over the joints and the samples.  The measures, the commissioning, and the tables count the executions from 1, so that their repetition $j + 1$ is repetition $j$ of Section~\ref{sec:model}.  All the controllers of a condition run to the same horizon $R_f$ (Appendix~\ref{app:res-setup}).  It is the first of 60, 120, and 240 at which no controller that the rule checks still improves by more than 1\% per repetition, and 240 at most.  The rule checks every controller but W+ref and the task-flexible ILC.  For every seed we fit a line to its error over the last $\max(10, \lceil 0.05R_f\rceil)$ of the $R_f$ repetitions and divide its slope by the mean error there.  A controller still improves when the mean of these relative slopes over the seeds exceeds both 1\% per repetition and three standard errors.  %
Converged thus means converged by this rule, and an order of two controllers at that repetition need not hold much later.  Over 600 repetitions of the repeated task, the LSTR overtook the ELSTR on the Pelican and the ELSTR overtook the LSTR on the PUMA 560, both with differenced velocities (Section~\ref{sec:res_long}).  Where this paper says at convergence, it means at the horizon that this rule sets, and a ranking at convergence may change at a longer horizon.  %
We also ran all 48 conditions to a common horizon of 240 repetitions, the 39 that the rule had stopped at 60 and the 9 that it had stopped at 120.  This changed few verdicts against classical ILC and many between the regulators.  Here the error of a seed is its mean over repetitions 229 to 240, and the tests use Holm's correction over the 48 conditions.  The LSTR then tracked better than the strongest classical ILC in 46 conditions and worse in 2.  With the same measure, the ELSTR and the best member tracked better in all 48.  The ELSTR was better than the LSTR in 8 conditions, worse in 32, and level in 8, against 6, 22, and 20 at $R_f$.  The LSTR was the most accurate member in 38 conditions, against 33.  %
  The error of a seed is the mean of its final 5\% of the repetitions.  The error of a controller is the median over the seeds, 20 where the task or the plant changes and 50 on the identical repetition (20 on the Delta robot).  We name the LSTR and the ELSTR in advance as the two regulators compared with classical ILC, and the ELSTR as the method of this paper.  The best member of the family, chosen after the runs, is reported only beside them.  Every comparison is paired on the same seeds.  Its test is the Wilcoxon signed-rank test at $p < 0.05$ on the per-seed errors of the two controllers, that is, on their differences.  Its effect, the ratio of the two controllers, is the median of their per-seed ratios.  The two can disagree when the few largest differences favor one controller and most seeds the other, since the test weighs every difference by its rank, while the median ratio counts every seed once.  Under the drifting friction on the serial six-link chain at N1, the LSTR was better than classical ILC on 15 of the 20 seeds, a median ratio of 0.80.  On 4 of the other 5 seeds, however, its error was 1.45 to 3.4 times that of classical ILC, and 3 of these were seeds with lost repetitions.  On the fifth it was 1.11 times.  These largest differences carry the largest ranks, and the test yielded $p = 0.28$, 0.555 after the correction.  %
Holm's correction runs over the 48 conditions of a column of a table, so each column is one test set, and the error rate across the columns is not controlled.  We call a controller better or worse than another only where its test is significant after the correction, and level with it otherwise.  A ratio counts as lower or higher by its value before rounding, and ratios between 0.99 and 1.01 are printed with three digits.  %
The ratio of two tasks, whose seeds differ, is the ratio of their medians.  The simulations run in MATLAB R2025b, and every number may be reproduced from its seed.

\section{Results}
\label{sec:results}

\begin{table}[!t]
\centering\scriptsize
\caption{The controllers of the results, by designator.}
\label{tab:pA_members}
\setlength{\tabcolsep}{3pt}\setlength{\extrarowheight}{1.5pt}\setlength{\arrayrulewidth}{0.3pt}
\begin{tabular}{@{}>{\raggedright\arraybackslash}p{0.24\linewidth}>{\raggedright\arraybackslash}p{0.73\linewidth}@{}}
\toprule
Designator & What it is made of \\
\midrule
\arrayrulecolor{black!22}
STR, warm STR & one model, from the previous instant, restarted in every trip (STR) or carried from trip to trip (warm STR) \\
\hline
LSTR & one model per instant, from the same instant of the previous repetition (1990~\cite{r:beigi-cl-conf-1990}), also with directional forgetting \\
\hline
ELSTR & the LSTR with the prior of the previous instant too, the two fused by covariance intersection \\
\hline
H-ELSTR & the STR and the ELSTR side by side, their models blended, all ELSTR from the sixth execution \\
\hline
H-LSTR & the same hybrid start with the LSTR \\
\hline
Best member & the one of the LSTR, the ELSTR, and the H-ELSTR with the smallest median error \\
\hline
ILC, ILC$^{\dagger}$,\newline ILC$^{\ddagger}$ & classical ILC (Equation~\ref{eq:ilc}) on PD or PD+ feedback, commissioned on the repeated task, on the changing task ($\dagger$), or on the repeated task over the 241 settings of ILC$^{\dagger}$ ($\ddagger$) \\
\hline
Bank & one classical ILC per variant of a task family \\
\hline
Task-flexible ILC & classical ILC projected onto functions of the current reference \\
\hline
W+ref & the warm STR with a reference offset learned by a P-type update (Equation~\ref{eq:ilc}) \\
\hline
Feedback alone & the feedback of classical ILC without the learning \\
\arrayrulecolor{black}
\bottomrule
\end{tabular}
\end{table}

{\it Controllers:} Table~\ref{tab:pA_members} lists every controller of the results, with its designator and its components.  %

Every controller of the campaign on every condition is in Table~\ref{app:res-tab-all}, and W+ref in Table~\ref{tab:pA_main_b}, with the learning curves of every condition in Figures~\ref{app:res-fig-trips} to~\ref{app:res-fig-paydrift}.  Here we present the results that shaped the family, then its standing against the classical baselines, and last the final results, Table~\ref{tab:pA_main} and its graphs.  %
A ratio of two controllers is the median over the seeds of the per-seed ratio of their errors on the same seed, below 1 where the first is better (Section~\ref{sec:measure}).

\subsection{Why Both Domains}
\label{sec:res_lstr}
\label{sec:res_early}

At convergence the LSTR was level with the ELSTR or ahead of it on most of the changing trips.  The error of the ELSTR was up to 1.23 times that of the LSTR, on the PUMA 560 with differenced velocities.  The LSTR was behind it on the Pelican with differenced velocities, where the error of the ELSTR was 0.40 of that of the LSTR.  The LSTR learns every point from the repetitions alone, with no lag along the task.  The noise of its measured regressors supplies part of the excitation across the repetitions that Theorem~\ref{th:track}c assumes (Section~\ref{sec:bounds}).  This is consistent with its accuracy at convergence, but the bounds do not rank the two regulators.  %
Its cost is the start (Table~\ref{tab:pA_transient}).  On the changing trips the error of the ELSTR summed over the first 20 repetitions was 0.57 to 0.93 of that of the LSTR in 11 of the 14 conditions.  It was 0.20 to 0.49 of it on the six-link chains at N0 and on the Pelican with differenced velocities.  The reason is that the ELSTR also fuses the model of the previous point of the current trip and keeps learning within every trip.  %
Over all 38 conditions where the plant or the task changed, the error of the ELSTR summed over the first 20 repetitions was lower than that of the LSTR in 34.  It was significantly lower in 33 after Holm's correction over the 48 conditions, including all 22 where the task changed.  The median ratio was 0.81 under the changing plant and 0.65 under the changing task.  The error was significantly higher in the other 4, by at most 20\%, all with a velocity sensor under the changing payload or the drifting friction.  %
Its worst repetition after the first was lower in 35, significantly in 31, again all 22 where the task changed, by a median ratio of 0.29 on the changing tasks.  It was significantly higher in one, by 26\%, under the drifting friction on the Pelican with a velocity sensor.  %
The warm STR also learns along the time of every trip and keeps its model.  Against it, the error of the ELSTR over the first 20 repetitions was significantly lower in 14 of the 38 conditions, significantly higher in 10, and level in 14, with a median ratio of 0.97.  So in its first repetitions the ELSTR was about as fast as a regulator that learns along time only and keeps its model.  %
In the 48 conditions, repetitions were lost, with a position error above 0.5~rad, on the six-link chains.  On the realistic robots only the STR restarted in every trip lost repetitions, 0.1\% on the changing trips of the PUMA 560 with differenced velocities.  On the six-link chains at N0 the LSTR lost 1.2\% and 1.0\% of its repetitions on the changing trips, against 0.1\% and 0.04\%, one repetition in 2400, for the ELSTR.  At N1 the ELSTR lost up to 1.9\%, on the repeated task, the H-ELSTR up to 0.6\%, and the LSTR up to 4.0\%.  The restarted and the warm STR lost up to 3.7\% and 3.9\%, and W+ref up to 13.9\%, while classical ILC lost none.  These starts, and the windup of the long runs below, are what the fusion of the time and the repetition domains addresses.  %
The H-ELSTR controls the first repetitions with the model of the STR.  After them it converged to the error of the ELSTR, within 3.1\% in the median of its per-seed ratios to the ELSTR in every condition with changing trips.  %

\begin{table*}[!t]\centering\scriptsize
\caption{The result of every condition, with the LSTR and the ELSTR specified before the runs as the two regulators compared with classical ILC.  The table continues with the strongest baselines and the best member of the family.  The error of a seed is the mean of its RMS position error (mrad) over the final 5\% of the repetitions.  Every controller of the condition first runs to the same number of repetitions, set by the rule of convergence of Section~\ref{sec:measure}.  The error of a controller is the median over the seeds.  The strongest classical ILC is the best of the classical ILC run in the condition.  It was commissioned on the identically repeated task (ILC), on the varying task itself (ILC$^{\dagger}$), or as a bank of one ILC per variant (Bank).  On the identically repeated tasks of the six-link chains at N0 and of the Pelican, the PUMA 560, and the Delta, it was also commissioned on that task itself (ILC$^{\ddagger}$).  ILC$^{\ddagger}$ searched the 241 settings of ILC$^{\dagger}$, the feedback gains included.  /ILC is the median over the seeds of the per-seed ratio of the error of the regulator to that of the strongest classical ILC.  It is below 1 where the regulator is better (0.50 is half the error), and it is printed with three digits between 0.99 and 1.01.  Its 95\% interval comes from 2000 bootstrap resamples of the seeds (percentile interval, random-number seed 20261117), not adjusted for the number of rows.  $p_{\rm H}$ is the $p$-value of the paired Wilcoxon signed-rank test on the per-seed errors, that is, on their differences, after Holm\textquoteright s correction over the 48 rows of the column.  Each column is one test set, and the error rate across the columns is not controlled.  W and L mark the regulator significantly better or worse ($p_{\rm H} < 0.05$), and T a difference that is not significant, which we call level.  The smallest median error of a row, over both parts of the table, is in bold.  Bold compares the medians of the errors, while the ratios are medians of per-seed ratios, so a regulator may have a ratio below 1 without the bold.}
\label{tab:pA_main}
\setlength{\tabcolsep}{2.4pt}
\begin{tabular}{@{}llrrlrcrlrc@{}}
\toprule
& \multicolumn{2}{c}{Classical ILC} & \multicolumn{4}{c}{LSTR, pre-specified} & \multicolumn{4}{c}{ELSTR, pre-specified} \\
\cmidrule(lr){2-3}\cmidrule(lr){4-7}\cmidrule(l){8-11}
Condition & Best & Error & Error & /ILC [95\% CI] & $p_{\rm H}$ & & Error & /ILC [95\% CI] & $p_{\rm H}$ & \\
\midrule
\multicolumn{11}{@{}l}{\it Changing trips} \\
Six-link N0 & ILC$^{\dagger}$ & 43.7 & 44.4 & 1.03 [0.92, 1.08] & 0.985 & T & 44.5 & 0.98 [0.88, 1.13] & 0.729 & T \\
Six-link N1 & ILC$^{\dagger}$ & 67.9 & \textbf{54.0} & 0.78 [0.75, 0.83] & 0.002 & W & 54.7 & 0.85 [0.76, 0.89] & $<$0.001 & W \\
Six-link abs. N0 & ILC$^{\dagger}$ & 23.2 & 4.34 & 0.19 [0.18, 0.20] & $<$0.001 & W & 4.07 & 0.18 [0.17, 0.19] & $<$0.001 & W \\
Six-link abs. N1 & ILC$^{\dagger}$ & 23.7 & 19.9 & 0.84 [0.74, 0.88] & $<$0.001 & W & 18.8 & 0.78 [0.69, 0.83] & $<$0.001 & W \\
Pelican S0 & ILC & 0.945 & 0.297 & 0.31 [0.30, 0.35] & $<$0.001 & W & \textbf{0.119} & 0.13 [0.12, 0.14] & $<$0.001 & W \\
Pelican T0 & ILC$^{\dagger}$ & 0.132 & \textbf{0.098} & 0.74 [0.73, 0.75] & $<$0.001 & W & 0.111 & 0.83 [0.80, 0.86] & $<$0.001 & W \\
Pelican G0 & ILC$^{\dagger}$ & 0.083 & \textbf{0.063} & 0.75 [0.72, 0.78] & $<$0.001 & W & 0.067 & 0.80 [0.78, 0.82] & $<$0.001 & W \\
PUMA 560 S0 & ILC$^{\dagger}$ & 0.653 & \textbf{0.106} & 0.16 [0.15, 0.18] & $<$0.001 & W & 0.133 & 0.20 [0.19, 0.21] & $<$0.001 & W \\
PUMA 560 T0 & ILC$^{\dagger}$ & 0.167 & \textbf{0.062} & 0.37 [0.34, 0.40] & $<$0.001 & W & 0.068 & 0.40 [0.38, 0.44] & $<$0.001 & W \\
PUMA 560 G0 & ILC$^{\dagger}$ & 0.179 & 0.043 & 0.23 [0.22, 0.25] & $<$0.001 & W & 0.043 & 0.24 [0.21, 0.25] & $<$0.001 & W \\
Delta S0 & ILC$^{\dagger}$ & 0.342 & 0.088 & 0.26 [0.24, 0.27] & $<$0.001 & W & 0.089 & 0.26 [0.23, 0.28] & $<$0.001 & W \\
Delta T0 & ILC$^{\dagger}$ & 0.026 & \textbf{0.014} & 0.51 [0.49, 0.54] & $<$0.001 & W & 0.016 & 0.61 [0.59, 0.64] & $<$0.001 & W \\
Delta 2 ms S0 & ILC$^{\dagger}$ & 0.631 & 0.337 & 0.53 [0.50, 0.56] & $<$0.001 & W & 0.328 & 0.53 [0.48, 0.54] & $<$0.001 & W \\
Delta 2 ms T0 & ILC$^{\dagger}$ & 0.084 & \textbf{0.038} & 0.44 [0.43, 0.45] & $<$0.001 & W & 0.045 & 0.52 [0.50, 0.54] & $<$0.001 & W \\
\multicolumn{11}{@{}l}{\it Task families} \\
Six-link N1 & ILC$^{\dagger}$ & 71.4 & 59.0 & 0.80 [0.72, 0.94] & 0.017 & W & 62.6 & 0.90 [0.77, 0.996] & 0.228 & T \\
Six-link abs. N1 & Bank & 13.8 & 12.7 & 0.92 [0.87, 0.97] & 0.004 & W & \textbf{11.9} & 0.84 [0.80, 0.92] & $<$0.001 & W \\
Pelican S0 & ILC & 0.911 & 0.302 & 0.34 [0.31, 0.36] & $<$0.001 & W & \textbf{0.097} & 0.11 [0.098, 0.12] & $<$0.001 & W \\
Pelican T0 & ILC$^{\dagger}$ & 0.145 & \textbf{0.091} & 0.62 [0.61, 0.64] & $<$0.001 & W & 0.102 & 0.68 [0.65, 0.71] & $<$0.001 & W \\
PUMA 560 S0 & ILC$^{\dagger}$ & 0.653 & 0.114 & 0.18 [0.17, 0.19] & $<$0.001 & W & 0.119 & 0.18 [0.18, 0.19] & $<$0.001 & W \\
PUMA 560 T0 & ILC$^{\dagger}$ & 0.168 & \textbf{0.061} & 0.36 [0.35, 0.38] & $<$0.001 & W & 0.066 & 0.39 [0.38, 0.41] & $<$0.001 & W \\
Delta S0 & Bank & 0.215 & 0.085 & 0.40 [0.39, 0.40] & $<$0.001 & W & 0.087 & 0.41 [0.40, 0.41] & $<$0.001 & W \\
Delta T0 & Bank & 0.017 & \textbf{0.013} & 0.76 [0.75, 0.77] & $<$0.001 & W & 0.016 & 0.91 [0.89, 0.92] & $<$0.001 & W \\
\multicolumn{11}{@{}l}{\it Changing payload} \\
Six-link N1 & ILC & 68.0 & \textbf{51.5} & 0.76 [0.69, 0.84] & 0.036 & W & 55.1 & 0.78 [0.71, 0.98] & 0.107 & T \\
Six-link abs. N1 & ILC & 22.9 & \textbf{8.17} & 0.37 [0.33, 0.39] & $<$0.001 & W & 9.37 & 0.41 [0.38, 0.44] & $<$0.001 & W \\
Pelican S0 & ILC & 1.53 & \textbf{0.360} & 0.23 [0.21, 0.26] & $<$0.001 & W & 0.478 & 0.27 [0.22, 0.31] & $<$0.001 & W \\
Pelican T0 & ILC & 1.24 & 0.203 & 0.17 [0.15, 0.25] & $<$0.001 & W & 0.209 & 0.20 [0.15, 0.27] & $<$0.001 & W \\
PUMA 560 S0 & ILC & 2.92 & 0.114 & 0.038 [0.032, 0.046] & $<$0.001 & W & 0.143 & 0.048 [0.043, 0.054] & $<$0.001 & W \\
PUMA 560 T0 & ILC & 3.06 & \textbf{0.067} & 0.022 [0.020, 0.030] & $<$0.001 & W & 0.077 & 0.025 [0.023, 0.034] & $<$0.001 & W \\
Delta S0 & ILC & 0.246 & 0.099 & 0.40 [0.39, 0.41] & $<$0.001 & W & 0.103 & 0.42 [0.41, 0.43] & $<$0.001 & W \\
Delta T0 & ILC & 0.018 & \textbf{0.013} & 0.73 [0.72, 0.74] & $<$0.001 & W & 0.016 & 0.87 [0.86, 0.90] & $<$0.001 & W \\
\multicolumn{11}{@{}l}{\it Drifting friction} \\
Six-link N1 & ILC & 65.6 & \textbf{51.1} & 0.80 [0.70, 0.86] & 0.555 & T & 56.0 & 0.85 [0.76, 0.98] & 0.032 & W \\
Six-link abs. N1 & ILC & 39.3 & 14.4 & 0.36 [0.33, 0.46] & $<$0.001 & W & 12.5 & 0.32 [0.29, 0.43] & $<$0.001 & W \\
Pelican S0 & ILC & 1.17 & 0.665 & 0.58 [0.53, 0.64] & $<$0.001 & W & \textbf{0.164} & 0.14 [0.11, 0.18] & $<$0.001 & W \\
Pelican T0 & ILC & 0.522 & \textbf{0.095} & 0.18 [0.14, 0.25] & $<$0.001 & W & 0.112 & 0.21 [0.17, 0.29] & $<$0.001 & W \\
PUMA 560 S0 & ILC & 1.47 & 0.134 & 0.093 [0.083, 0.10] & $<$0.001 & W & \textbf{0.127} & 0.083 [0.079, 0.090] & $<$0.001 & W \\
PUMA 560 T0 & ILC & 1.03 & 0.071 & 0.072 [0.055, 0.11] & $<$0.001 & W & \textbf{0.069} & 0.067 [0.055, 0.100] & $<$0.001 & W \\
Delta S0 & ILC & 0.249 & 0.110 & 0.44 [0.43, 0.45] & $<$0.001 & W & 0.102 & 0.41 [0.40, 0.41] & $<$0.001 & W \\
Delta T0 & ILC & 0.018 & \textbf{0.014} & 0.77 [0.76, 0.80] & $<$0.001 & W & 0.016 & 0.87 [0.85, 0.89] & $<$0.001 & W \\
\multicolumn{11}{@{}l}{\it Identical repetition} \\
Six-link N0 & ILC$^{\ddagger}$ & 42.8 & 45.3 & 1.05 [1.02, 1.10] & $<$0.001 & L & 44.0 & 1.02 [0.97, 1.06] & 0.665 & T \\
Six-link N1 & ILC & 69.2 & \textbf{54.7} & 0.79 [0.72, 0.86] & $<$0.001 & W & 57.2 & 0.85 [0.78, 0.89] & $<$0.001 & W \\
Six-link abs. N0 & ILC & 19.8 & \textbf{2.40} & 0.13 [0.12, 0.13] & $<$0.001 & W & 3.21 & 0.17 [0.15, 0.18] & $<$0.001 & W \\
Six-link abs. N1 & ILC & 24.2 & \textbf{8.18} & 0.33 [0.32, 0.35] & $<$0.001 & W & 9.30 & 0.38 [0.37, 0.41] & $<$0.001 & W \\
Pelican S0 & ILC & 1.03 & 0.115 & 0.11 [0.11, 0.12] & $<$0.001 & W & \textbf{0.048} & 0.047 [0.047, 0.048] & $<$0.001 & W \\
Pelican T0 & ILC$^{\ddagger}$ & 0.133 & \textbf{0.089} & 0.68 [0.66, 0.69] & $<$0.001 & W & 0.097 & 0.73 [0.72, 0.74] & $<$0.001 & W \\
PUMA 560 S0 & ILC$^{\ddagger}$ & 0.617 & 0.111 & 0.18 [0.18, 0.18] & $<$0.001 & W & 0.121 & 0.20 [0.19, 0.20] & $<$0.001 & W \\
PUMA 560 T0 & ILC$^{\ddagger}$ & 0.117 & \textbf{0.058} & 0.49 [0.49, 0.50] & $<$0.001 & W & 0.065 & 0.55 [0.55, 0.56] & $<$0.001 & W \\
Delta S0 & ILC$^{\ddagger}$ & 0.226 & 0.093 & 0.41 [0.41, 0.42] & $<$0.001 & W & 0.097 & 0.43 [0.42, 0.43] & $<$0.001 & W \\
Delta T0 & ILC$^{\ddagger}$ & 0.017 & \textbf{0.013} & 0.77 [0.76, 0.78] & $<$0.001 & W & 0.016 & 0.92 [0.90, 0.93] & $<$0.001 & W \\
\bottomrule
\end{tabular}
\end{table*}

\begin{table*}[!t]\centering\scriptsize
\addtocounter{table}{-1}
\caption{(Continued.)  The strongest baselines and the best member of the family.  The warm STR carries its model from trip to trip, and W+ref is the warm STR with a learned reference offset.  W+ref was not checked by the rule of convergence (Appendix~\ref{app:res-setup}).  ELSTR/X is the median over the seeds of the per-seed ratio of the error of the ELSTR to that of X, below 1 where the ELSTR is better.  Its interval, $p_{\rm H}$, and W, L, T are as in the first part, for the ELSTR, with Holm\textquoteright s correction over the 48 rows of each column.  The best member is the one of the LSTR, the ELSTR, and the H-ELSTR with the smallest error, chosen after the runs on the same seeds, which favors it.  Its column, against the strongest classical ILC, is secondary.}
\label{tab:pA_main_b}
\setlength{\tabcolsep}{2.4pt}
\begin{tabular}{@{}lrlrcrlrclrrc@{}}
\toprule
& \multicolumn{4}{c}{Warm STR} & \multicolumn{4}{c}{W+ref, classical ILC on the warm STR} & \multicolumn{4}{c}{Best member, after the runs} \\
\cmidrule(lr){2-5}\cmidrule(lr){6-9}\cmidrule(l){10-13}
Condition & Error & ELSTR/X [95\% CI] & $p_{\rm H}$ & & Error & ELSTR/X [95\% CI] & $p_{\rm H}$ & & Member & Error & /ILC & \\
\midrule
\multicolumn{13}{@{}l}{\it Changing trips} \\
Six-link N0 & 37.9 & 1.12 [1.05, 1.21] & 0.825 & T & \textbf{35.4} & 1.19 [1.08, 1.40] & 0.389 & T & H-ELSTR & 44.0 & 0.95 & T \\
Six-link N1 & 103 & 0.60 [0.34, 0.67] & $<$0.001 & W & 410 & 0.13 [0.089, 0.22] & $<$0.001 & W & LSTR & \textbf{54.0} & 0.78 & W \\
Six-link abs. N0 & 9.00 & 0.45 [0.40, 0.51] & $<$0.001 & W & 8.04 & 0.53 [0.47, 0.55] & $<$0.001 & W & H-ELSTR & \textbf{4.01} & 0.18 & W \\
Six-link abs. N1 & 24.9 & 0.75 [0.70, 0.79] & $<$0.001 & W & \textbf{15.8} & 1.14 [1.07, 1.26] & 0.133 & T & ELSTR & 18.8 & 0.78 & W \\
Pelican S0 & 1.06 & 0.11 [0.10, 0.13] & $<$0.001 & W & 0.427 & 0.28 [0.25, 0.31] & $<$0.001 & W & ELSTR & \textbf{0.119} & 0.13 & W \\
Pelican T0 & 0.138 & 0.80 [0.79, 0.82] & $<$0.001 & W & 0.124 & 0.89 [0.88, 0.91] & $<$0.001 & W & LSTR & \textbf{0.098} & 0.74 & W \\
Pelican G0 & 0.086 & 0.77 [0.77, 0.78] & $<$0.001 & W & 0.073 & 0.92 [0.90, 0.94] & 0.002 & W & LSTR & \textbf{0.063} & 0.75 & W \\
PUMA 560 S0 & 0.147 & 0.91 [0.85, 0.98] & 0.058 & T & 0.113 & 1.16 [1.12, 1.22] & 0.010 & L & LSTR & \textbf{0.106} & 0.16 & W \\
PUMA 560 T0 & 0.078 & 0.87 [0.86, 0.87] & $<$0.001 & W & 0.071 & 0.95 [0.94, 0.95] & $<$0.001 & W & LSTR & \textbf{0.062} & 0.37 & W \\
PUMA 560 G0 & 0.047 & 0.91 [0.89, 0.94] & $<$0.001 & W & \textbf{0.038} & 1.15 [1.08, 1.23] & $<$0.001 & L & LSTR & 0.043 & 0.23 & W \\
Delta S0 & 0.096 & 0.93 [0.90, 0.95] & $<$0.001 & W & \textbf{0.038} & 2.34 [2.04, 2.48] & $<$0.001 & L & LSTR & 0.088 & 0.26 & W \\
Delta T0 & 0.015 & 1.06 [1.04, 1.08] & $<$0.001 & L & 0.015 & 1.06 [1.04, 1.08] & $<$0.001 & L & LSTR & \textbf{0.014} & 0.51 & W \\
Delta 2 ms S0 & 0.325 & 0.997 [0.98, 1.02] & 1.000 & T & \textbf{0.153} & 2.16 [2.03, 2.27] & $<$0.001 & L & H-ELSTR & 0.328 & 0.53 & W \\
Delta 2 ms T0 & 0.045 & 0.99 [0.98, 1.003] & 0.825 & T & 0.044 & 1.01 [1.002, 1.03] & 0.082 & T & LSTR & \textbf{0.038} & 0.44 & W \\
\multicolumn{13}{@{}l}{\it Task families} \\
Six-link N1 & 135 & 0.48 [0.34, 0.63] & $<$0.001 & W & 291 & 0.22 [0.12, 0.29] & $<$0.001 & W & H-ELSTR & \textbf{58.4} & 0.83 & W \\
Six-link abs. N1 & 23.7 & 0.48 [0.46, 0.52] & $<$0.001 & W & 14.8 & 0.81 [0.75, 0.83] & $<$0.001 & W & ELSTR & \textbf{11.9} & 0.84 & W \\
Pelican S0 & 1.06 & 0.092 [0.084, 0.10] & $<$0.001 & W & 0.416 & 0.23 [0.21, 0.26] & $<$0.001 & W & ELSTR & \textbf{0.097} & 0.11 & W \\
Pelican T0 & 0.135 & 0.75 [0.74, 0.76] & $<$0.001 & W & 0.121 & 0.85 [0.83, 0.85] & $<$0.001 & W & LSTR & \textbf{0.091} & 0.62 & W \\
PUMA 560 S0 & 0.143 & 0.83 [0.78, 0.85] & $<$0.001 & W & \textbf{0.112} & 1.07 [1.04, 1.10] & 0.011 & L & LSTR & 0.114 & 0.18 & W \\
PUMA 560 T0 & 0.078 & 0.85 [0.84, 0.86] & $<$0.001 & W & 0.071 & 0.93 [0.92, 0.94] & $<$0.001 & W & LSTR & \textbf{0.061} & 0.36 & W \\
Delta S0 & 0.094 & 0.93 [0.92, 0.94] & $<$0.001 & W & \textbf{0.037} & 2.34 [2.22, 2.42] & $<$0.001 & L & LSTR & 0.085 & 0.40 & W \\
Delta T0 & 0.015 & 1.04 [1.02, 1.06] & $<$0.001 & L & 0.015 & 1.04 [1.02, 1.06] & $<$0.001 & L & LSTR & \textbf{0.013} & 0.76 & W \\
\multicolumn{13}{@{}l}{\it Changing payload} \\
Six-link N1 & 99.2 & 0.58 [0.46, 0.82] & 0.003 & W & 216 & 0.24 [0.17, 0.47] & $<$0.001 & W & LSTR & \textbf{51.5} & 0.76 & W \\
Six-link abs. N1 & 25.1 & 0.37 [0.34, 0.39] & $<$0.001 & W & 16.8 & 0.57 [0.50, 0.59] & $<$0.001 & W & LSTR & \textbf{8.17} & 0.37 & W \\
Pelican S0 & 0.702 & 0.62 [0.39, 0.74] & $<$0.001 & W & 0.416 & 0.98 [0.75, 1.21] & 1.000 & T & LSTR & \textbf{0.360} & 0.23 & W \\
Pelican T0 & 0.122 & 1.70 [1.51, 2.26] & $<$0.001 & L & \textbf{0.115} & 1.81 [1.61, 2.41] & $<$0.001 & L & LSTR & 0.203 & 0.17 & W \\
PUMA 560 S0 & 0.133 & 1.05 [1.001, 1.13] & 0.085 & T & \textbf{0.096} & 1.45 [1.40, 1.53] & $<$0.001 & L & LSTR & 0.114 & 0.038 & W \\
PUMA 560 T0 & 0.081 & 0.95 [0.90, 0.99] & 0.004 & W & 0.073 & 1.05 [1.01, 1.09] & 0.011 & L & LSTR & \textbf{0.067} & 0.022 & W \\
Delta S0 & 0.105 & 0.97 [0.94, 1.02] & 0.684 & T & \textbf{0.041} & 2.50 [2.30, 2.72] & $<$0.001 & L & LSTR & 0.099 & 0.40 & W \\
Delta T0 & 0.015 & 1.03 [1.01, 1.04] & 0.001 & L & 0.015 & 1.03 [1.02, 1.04] & $<$0.001 & L & LSTR & \textbf{0.013} & 0.73 & W \\
\multicolumn{13}{@{}l}{\it Drifting friction} \\
Six-link N1 & 72.7 & 0.84 [0.64, 1.03] & 0.032 & W & 234 & 0.22 [0.13, 0.35] & $<$0.001 & W & LSTR & \textbf{51.1} & 0.80 & T \\
Six-link abs. N1 & 23.7 & 0.53 [0.49, 0.54] & $<$0.001 & W & 17.6 & 0.70 [0.61, 0.78] & $<$0.001 & W & H-ELSTR & \textbf{12.3} & 0.31 & W \\
Pelican S0 & 1.29 & 0.13 [0.095, 0.17] & $<$0.001 & W & 0.501 & 0.33 [0.24, 0.48] & $<$0.001 & W & ELSTR & \textbf{0.164} & 0.14 & W \\
Pelican T0 & 0.147 & 0.76 [0.74, 0.78] & $<$0.001 & W & 0.130 & 0.87 [0.84, 0.89] & $<$0.001 & W & LSTR & \textbf{0.095} & 0.18 & W \\
PUMA 560 S0 & 0.171 & 0.75 [0.68, 0.81] & $<$0.001 & W & 0.131 & 0.98 [0.89, 1.04] & 0.783 & T & ELSTR & \textbf{0.127} & 0.083 & W \\
PUMA 560 T0 & 0.085 & 0.82 [0.80, 0.84] & $<$0.001 & W & 0.077 & 0.90 [0.87, 0.92] & $<$0.001 & W & ELSTR & \textbf{0.069} & 0.067 & W \\
Delta S0 & 0.115 & 0.89 [0.88, 0.91] & $<$0.001 & W & \textbf{0.043} & 2.34 [2.23, 2.55] & $<$0.001 & L & ELSTR & 0.102 & 0.41 & W \\
Delta T0 & 0.016 & 0.995 [0.98, 1.02] & 1.000 & T & 0.016 & 0.994 [0.98, 1.02] & 1.000 & T & LSTR & \textbf{0.014} & 0.77 & W \\
\multicolumn{13}{@{}l}{\it Identical repetition} \\
Six-link N0 & 43.2 & 1.000 [0.89, 1.07] & 1.000 & T & \textbf{35.1} & 1.19 [1.05, 1.30] & 0.001 & L & ELSTR & 44.0 & 1.02 & T \\
Six-link N1 & 78.5 & 0.69 [0.57, 0.83] & $<$0.001 & W & 189 & 0.30 [0.24, 0.44] & $<$0.001 & W & LSTR & \textbf{54.7} & 0.79 & W \\
Six-link abs. N0 & 10.7 & 0.30 [0.28, 0.31] & $<$0.001 & W & 9.20 & 0.35 [0.34, 0.37] & $<$0.001 & W & LSTR & \textbf{2.40} & 0.13 & W \\
Six-link abs. N1 & 25.7 & 0.36 [0.35, 0.38] & $<$0.001 & W & 17.2 & 0.54 [0.51, 0.57] & $<$0.001 & W & LSTR & \textbf{8.18} & 0.33 & W \\
Pelican S0 & 1.12 & 0.043 [0.043, 0.043] & $<$0.001 & W & 0.382 & 0.13 [0.12, 0.13] & $<$0.001 & W & ELSTR & \textbf{0.048} & 0.047 & W \\
Pelican T0 & 0.142 & 0.68 [0.68, 0.69] & $<$0.001 & W & 0.129 & 0.75 [0.74, 0.76] & $<$0.001 & W & LSTR & \textbf{0.089} & 0.68 & W \\
PUMA 560 S0 & 0.135 & 0.90 [0.87, 0.91] & $<$0.001 & W & \textbf{0.103} & 1.15 [1.12, 1.20] & $<$0.001 & L & LSTR & 0.111 & 0.18 & W \\
PUMA 560 T0 & 0.080 & 0.81 [0.81, 0.82] & $<$0.001 & W & 0.072 & 0.90 [0.89, 0.90] & $<$0.001 & W & LSTR & \textbf{0.058} & 0.49 & W \\
Delta S0 & 0.105 & 0.92 [0.87, 0.95] & $<$0.001 & W & \textbf{0.040} & 2.39 [2.28, 2.53] & $<$0.001 & L & LSTR & 0.093 & 0.41 & W \\
Delta T0 & 0.015 & 1.01 [1.006, 1.03] & 0.066 & T & 0.015 & 1.01 [1.005, 1.03] & 0.058 & T & LSTR & \textbf{0.013} & 0.77 & W \\
\bottomrule
\end{tabular}
\end{table*}
\space %

\begin{table*}[t]\centering\scriptsize
\caption{The first repetitions, the worst repetition, and the repetitions lost, in every condition of Table~\ref{tab:pA_main}.  First 20: the error summed over the first 20 repetitions.  Worst: the largest error of repetitions 2 to $R_f$.  Each is the ratio ELSTR/X, the median over the seeds of the per-seed ratio, below 1 where the ELSTR is better (0.50 is half), printed with three digits between 0.99 and 1.01.  X is the STR restarted in every trip (STR), the warm STR (Warm), the LSTR, or the LSTR with directional forgetting (DF).  An asterisk marks $p < 0.05$ for the paired Wilcoxon signed-rank test on the per-seed values after Holm\textquoteright s correction over the 48 rows of the column.  Lost: the share of repetitions 1 to $R_f$, over all seeds, with an RMS position error above 0.5~rad, 0 where none was lost.  It is listed for the strongest classical ILC of the condition (ILC), the STR, the warm STR, and the warm STR with a learned reference offset (W+r).  It is also listed for the LSTR, DF, the ELSTR (E), and the H-ELSTR (H).  The smallest lost share of a row is in bold where the shares differ.}
\label{tab:pA_transient}
\setlength{\tabcolsep}{2.6pt}
\begin{tabular}{@{}lrrrrrrrrrrrrrr@{}}
\toprule
 & \multicolumn{4}{c}{First 20, ELSTR/X} & \multicolumn{2}{c}{Worst, ELSTR/X} & \multicolumn{8}{c}{Lost [\%]} \\
\cmidrule(lr){2-5}\cmidrule(lr){6-7}\cmidrule(l){8-15}
Condition & STR & Warm & LSTR & DF & LSTR & DF & ILC & STR & Warm & W+r & LSTR & DF & E & H \\
\midrule
\multicolumn{15}{@{}l}{\it Changing trips} \\
Six-link N0 & 0.54$^{*}$ & 1.35$^{*}$ & 0.49$^{*}$ & 0.50$^{*}$ & 0.38$^{*}$ & 0.38$^{*}$ & \textbf{0} & 0.2 & 0.1 & 0.1 & 1.2 & 1.2 & 0.1 & 0.1 \\
Six-link N1 & 0.49$^{*}$ & 0.67 & 0.72$^{*}$ & 0.72$^{*}$ & 0.53$^{*}$ & 0.53$^{*}$ & \textbf{0} & 3.5 & 3.4 & 13.5 & 0.8 & 0.9 & 0.3 & 0.2 \\
Six-link abs. N0 & 0.22$^{*}$ & 1.004 & 0.20$^{*}$ & 0.25$^{*}$ & 0.080$^{*}$ & 0.077$^{*}$ & \textbf{0} & 0.3 & \textbf{0} & \textbf{0} & 1.0 & 1.0 & \textbf{0.0} & \textbf{0} \\
Six-link abs. N1 & 0.30$^{*}$ & 1.09$^{*}$ & 0.61$^{*}$ & 0.60$^{*}$ & 0.52$^{*}$ & 0.52$^{*}$ & \textbf{0} & 0.2 & \textbf{0} & \textbf{0} & \textbf{0} & \textbf{0} & \textbf{0} & \textbf{0} \\
Pelican S0 & 0.32$^{*}$ & 0.34$^{*}$ & 0.26$^{*}$ & 0.17$^{*}$ & 0.13$^{*}$ & 0.058$^{*}$ & 0 & 0 & 0 & 0 & 0 & 0 & 0 & 0 \\
Pelican T0 & 0.81$^{*}$ & 1.01 & 0.93$^{*}$ & 0.92$^{*}$ & 0.39$^{*}$ & 0.39$^{*}$ & 0 & 0 & 0 & 0 & 0 & 0 & 0 & 0 \\
Pelican G0 & 0.72$^{*}$ & 1.11$^{*}$ & 0.93$^{*}$ & 0.92$^{*}$ & 0.34$^{*}$ & 0.34$^{*}$ & 0 & 0 & 0 & 0 & 0 & 0 & 0 & 0 \\
PUMA 560 S0 & 0.45$^{*}$ & 0.95$^{*}$ & 0.57$^{*}$ & 0.57$^{*}$ & 0.27$^{*}$ & 0.27$^{*}$ & \textbf{0} & 0.1 & \textbf{0} & \textbf{0} & \textbf{0} & \textbf{0} & \textbf{0} & \textbf{0} \\
PUMA 560 T0 & 0.85$^{*}$ & 0.98$^{*}$ & 0.75$^{*}$ & 0.75$^{*}$ & 0.30$^{*}$ & 0.30$^{*}$ & 0 & 0 & 0 & 0 & 0 & 0 & 0 & 0 \\
PUMA 560 G0 & 0.90$^{*}$ & 1.010 & 0.58$^{*}$ & 0.58$^{*}$ & 0.18$^{*}$ & 0.17$^{*}$ & 0 & 0 & 0 & 0 & 0 & 0 & 0 & 0 \\
Delta S0 & 0.90$^{*}$ & 0.92$^{*}$ & 0.88$^{*}$ & 0.88$^{*}$ & 0.40$^{*}$ & 0.40$^{*}$ & 0 & 0 & 0 & 0 & 0 & 0 & 0 & 0 \\
Delta T0 & 0.94$^{*}$ & 1.07$^{*}$ & 0.57$^{*}$ & 0.57$^{*}$ & 0.081$^{*}$ & 0.081$^{*}$ & 0 & 0 & 0 & 0 & 0 & 0 & 0 & 0 \\
Delta 2 ms S0 & 0.88$^{*}$ & 1.02 & 0.89$^{*}$ & 0.89$^{*}$ & 0.54$^{*}$ & 0.54$^{*}$ & 0 & 0 & 0 & 0 & 0 & 0 & 0 & 0 \\
Delta 2 ms T0 & 0.60$^{*}$ & 0.98$^{*}$ & 0.69$^{*}$ & 0.69$^{*}$ & 0.13$^{*}$ & 0.13$^{*}$ & 0 & 0 & 0 & 0 & 0 & 0 & 0 & 0 \\
\multicolumn{15}{@{}l}{\it Task families} \\
Six-link N1 & 0.50 & 0.77 & 0.72$^{*}$ & 0.71$^{*}$ & 0.60$^{*}$ & 0.60$^{*}$ & \textbf{0} & 3.7 & 3.9 & 11.9 & 1.8 & 1.8 & 1.1 & 0.2 \\
Six-link abs. N1 & 0.27$^{*}$ & 0.994 & 0.58$^{*}$ & 0.59$^{*}$ & 0.41$^{*}$ & 0.41$^{*}$ & \textbf{0} & 0.3 & \textbf{0} & \textbf{0} & \textbf{0.0} & \textbf{0.0} & \textbf{0} & \textbf{0} \\
Pelican S0 & 0.30$^{*}$ & 0.31$^{*}$ & 0.13$^{*}$ & 0.13$^{*}$ & 0.049$^{*}$ & 0.050$^{*}$ & 0 & 0 & 0 & 0 & 0 & 0 & 0 & 0 \\
Pelican T0 & 0.76$^{*}$ & 0.99 & 0.86$^{*}$ & 0.86$^{*}$ & 0.25$^{*}$ & 0.25$^{*}$ & 0 & 0 & 0 & 0 & 0 & 0 & 0 & 0 \\
PUMA 560 S0 & 0.48$^{*}$ & 0.94 & 0.54$^{*}$ & 0.55$^{*}$ & 0.26$^{*}$ & 0.26$^{*}$ & 0 & 0 & 0 & 0 & 0 & 0 & 0 & 0 \\
PUMA 560 T0 & 0.84$^{*}$ & 0.97$^{*}$ & 0.72$^{*}$ & 0.72$^{*}$ & 0.26$^{*}$ & 0.26$^{*}$ & 0 & 0 & 0 & 0 & 0 & 0 & 0 & 0 \\
Delta S0 & 0.90$^{*}$ & 0.90$^{*}$ & 0.85$^{*}$ & 0.85$^{*}$ & 0.35$^{*}$ & 0.35$^{*}$ & 0 & 0 & 0 & 0 & 0 & 0 & 0 & 0 \\
Delta T0 & 0.92$^{*}$ & 1.06$^{*}$ & 0.47$^{*}$ & 0.47$^{*}$ & 0.061$^{*}$ & 0.061$^{*}$ & 0 & 0 & 0 & 0 & 0 & 0 & 0 & 0 \\
\multicolumn{15}{@{}l}{\it Changing payload} \\
Six-link N1 & 0.42$^{*}$ & 0.70 & 0.78$^{*}$ & 0.76 & 0.58$^{*}$ & 0.58$^{*}$ & \textbf{0} & 3.6 & 3.0 & 13.9 & 0.3 & 0.3 & 0.3 & 0.2 \\
Six-link abs. N1 & 0.26$^{*}$ & 0.88 & 0.55$^{*}$ & 0.55$^{*}$ & 0.47$^{*}$ & 0.47$^{*}$ & \textbf{0} & 0.2 & \textbf{0} & \textbf{0} & 0.1 & 0.2 & \textbf{0} & \textbf{0} \\
Pelican S0 & 0.89 & 0.87$^{*}$ & 0.48$^{*}$ & 0.42$^{*}$ & 0.29$^{*}$ & 0.30$^{*}$ & 0 & 0 & 0 & 0 & 0 & 0 & 0 & 0 \\
Pelican T0 & 1.80$^{*}$ & 2.22$^{*}$ & 0.85$^{*}$ & 0.94 & 0.47$^{*}$ & 0.74$^{*}$ & 0 & 0 & 0 & 0 & 0 & 0 & 0 & 0 \\
PUMA 560 S0 & 0.51$^{*}$ & 1.16$^{*}$ & 0.75$^{*}$ & 0.75$^{*}$ & 0.80 & 0.75 & 0 & 0 & 0 & 0 & 0 & 0 & 0 & 0 \\
PUMA 560 T0 & 0.88$^{*}$ & 1.01$^{*}$ & 1.05$^{*}$ & 1.06$^{*}$ & 1.01 & 1.03 & 0 & 0 & 0 & 0 & 0 & 0 & 0 & 0 \\
Delta S0 & 0.94$^{*}$ & 0.94$^{*}$ & 0.97$^{*}$ & 0.97 & 0.999 & 1.004 & 0 & 0 & 0 & 0 & 0 & 0 & 0 & 0 \\
Delta T0 & 0.91$^{*}$ & 1.04$^{*}$ & 1.10$^{*}$ & 1.10$^{*}$ & 1.02 & 1.02 & 0 & 0 & 0 & 0 & 0 & 0 & 0 & 0 \\
\multicolumn{15}{@{}l}{\it Drifting friction} \\
Six-link N1 & 0.44 & 0.51 & 0.70$^{*}$ & 0.68$^{*}$ & 0.76 & 0.76 & \textbf{0} & 3.5 & 3.8 & 10.8 & 3.7 & 3.8 & 1.5 & 0.6 \\
Six-link abs. N1 & 0.27$^{*}$ & 0.87$^{*}$ & 0.56$^{*}$ & 0.55$^{*}$ & 0.44$^{*}$ & 0.44$^{*}$ & \textbf{0} & 0.1 & \textbf{0} & \textbf{0} & 0.2 & 0.2 & \textbf{0} & \textbf{0} \\
Pelican S0 & 0.29$^{*}$ & 0.33$^{*}$ & 0.36$^{*}$ & 0.36$^{*}$ & 0.20$^{*}$ & 0.28$^{*}$ & 0 & 0 & 0 & 0 & 0 & 0 & 0 & 0 \\
Pelican T0 & 0.71$^{*}$ & 0.98 & 1.20$^{*}$ & 1.19$^{*}$ & 1.26$^{*}$ & 1.25$^{*}$ & 0 & 0 & 0 & 0 & 0 & 0 & 0 & 0 \\
PUMA 560 S0 & 0.42$^{*}$ & 0.95 & 0.72$^{*}$ & 0.70$^{*}$ & 0.81$^{*}$ & 0.72$^{*}$ & 0 & 0 & 0 & 0 & 0 & 0 & 0 & 0 \\
PUMA 560 T0 & 0.80$^{*}$ & 0.93$^{*}$ & 0.99 & 0.99 & 0.93$^{*}$ & 0.93$^{*}$ & 0 & 0 & 0 & 0 & 0 & 0 & 0 & 0 \\
Delta S0 & 0.96$^{*}$ & 0.94$^{*}$ & 0.97$^{*}$ & 0.97$^{*}$ & 0.96$^{*}$ & 0.98$^{*}$ & 0 & 0 & 0 & 0 & 0 & 0 & 0 & 0 \\
Delta T0 & 0.91$^{*}$ & 1.04$^{*}$ & 1.04$^{*}$ & 1.04$^{*}$ & 0.998 & 0.992 & 0 & 0 & 0 & 0 & 0 & 0 & 0 & 0 \\
\multicolumn{15}{@{}l}{\it Identical repetition} \\
Six-link N0 & 0.53$^{*}$ & 1.06$^{*}$ & 0.42$^{*}$ & 0.40$^{*}$ & 0.15$^{*}$ & 0.16$^{*}$ & \textbf{0} & 0.1 & \textbf{0} & \textbf{0} & 1.4 & 1.5 & \textbf{0.0} & \textbf{0} \\
Six-link N1 & 0.46$^{*}$ & 0.69 & 0.74$^{*}$ & 0.73$^{*}$ & 0.66$^{*}$ & 0.66$^{*}$ & \textbf{0} & 3.1 & 3.1 & 10.2 & 4.0 & 4.5 & 1.9 & 0.4 \\
Six-link abs. N0 & 0.26$^{*}$ & 0.96 & 0.28$^{*}$ & 0.29$^{*}$ & 0.17$^{*}$ & 0.17$^{*}$ & \textbf{0} & 0.3 & \textbf{0} & \textbf{0} & 1.6 & 1.5 & 0.2 & \textbf{0} \\
Six-link abs. N1 & 0.26$^{*}$ & 0.87$^{*}$ & 0.56$^{*}$ & 0.55$^{*}$ & 0.45$^{*}$ & 0.45$^{*}$ & \textbf{0} & 0.3 & \textbf{0} & \textbf{0} & 0.1 & 0.1 & \textbf{0} & \textbf{0} \\
Pelican S0 & 0.26$^{*}$ & 0.28$^{*}$ & 0.17$^{*}$ & 0.17$^{*}$ & 0.049$^{*}$ & 0.056$^{*}$ & 0 & 0 & 0 & 0 & 0 & 0 & 0 & 0 \\
Pelican T0 & 0.76$^{*}$ & 0.97$^{*}$ & 1.20$^{*}$ & 1.20$^{*}$ & 1.23$^{*}$ & 1.23$^{*}$ & 0 & 0 & 0 & 0 & 0 & 0 & 0 & 0 \\
PUMA 560 S0 & 0.47$^{*}$ & 0.96 & 0.77$^{*}$ & 0.77$^{*}$ & 0.81$^{*}$ & 0.81$^{*}$ & 0 & 0 & 0 & 0 & 0 & 0 & 0 & 0 \\
PUMA 560 T0 & 0.80$^{*}$ & 0.92$^{*}$ & 1.06$^{*}$ & 1.06$^{*}$ & 1.009 & 1.007 & 0 & 0 & 0 & 0 & 0 & 0 & 0 & 0 \\
Delta S0 & 0.94$^{*}$ & 0.94$^{*}$ & 0.98 & 0.98 & 0.995 & 0.996 & 0 & 0 & 0 & 0 & 0 & 0 & 0 & 0 \\
Delta T0 & 0.90$^{*}$ & 1.03$^{*}$ & 1.10$^{*}$ & 1.10$^{*}$ & 1.03 & 1.03 & 0 & 0 & 0 & 0 & 0 & 0 & 0 & 0 \\
\bottomrule
\end{tabular}
\end{table*}
\space

\subsection{Long Runs Past Convergence}
\label{sec:res_long}

\begin{figure*}[t]
\centering
\includegraphics[width=0.92\textwidth]{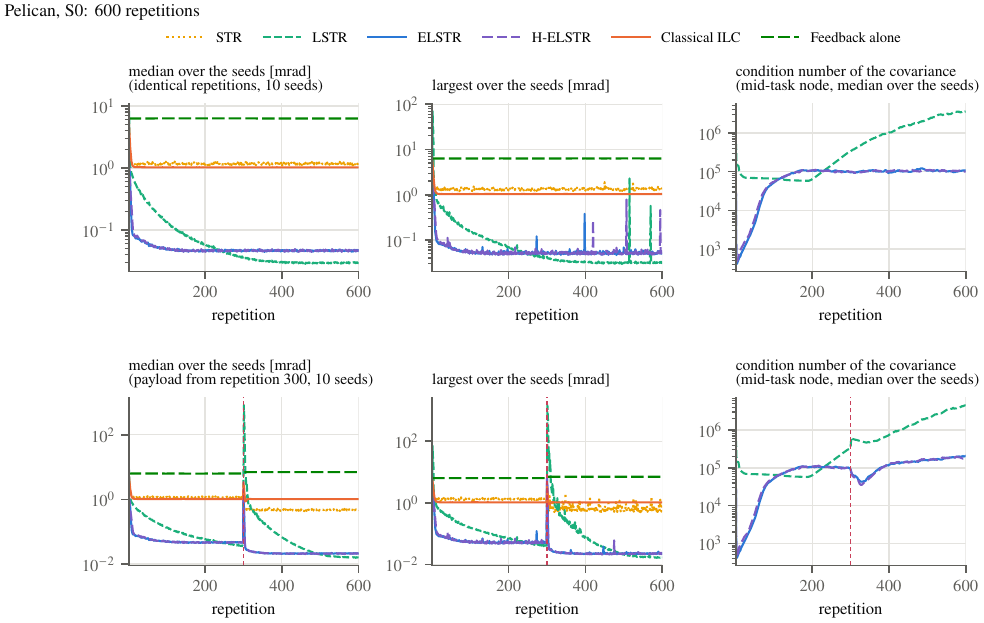}
\caption{The Pelican with differenced velocities over 600 repetitions on 10 seeds, identical (top) and with a payload of 30\% of the mass of the last link from repetition 300 on (bottom).  Left, the median error over the seeds.  Middle, the largest error over the seeds at every repetition.  Right, the condition number of the covariance at mid-task, its largest eigenvalue over its smallest, median over the seeds (the text quotes both the condition number and the largest eigenvalue)}
\label{fig:burst}
\end{figure*}

The rule of convergence asks only whether a controller still improves, so we also ran 600 repetitions of the identically repeated task.  The error of the LSTR over the last 50 repetitions grew to 2.70 times its error of repetitions 51 to 100 on the PUMA 560 with differenced velocities, to 0.314 mrad.  It grew by 7\% on the serial six-link chain at N0, where that of the ELSTR fell by 30\%.  The error of the ELSTR grew by at most 31\%, on the PUMA 560, where it ended at 0.174 mrad.  %
The covariance of the LSTR at mid-task grew meanwhile, from repetitions 51 to 100 to repetitions 551 to 600.  Its largest eigenvalue grew by up to 530 times, and its condition number, which Figure~\ref{fig:burst} plots, by 49 times on the Pelican.  Those of the ELSTR grew by at most 3.7 and 3.8 times.  %
The growth was finite, as the noise of the regressors leads one to expect (Section~\ref{sec:bounds}), where Proposition~\ref{prop:lstr_info}c, a result for exact data, would let it grow without bound.  On the Pelican with differenced velocities, after repetition 100, we counted the repetitions whose error exceeded three times the median of the 20 before them on the same seed.  They numbered 3 for the LSTR, in 2 of the 10 seeds, 1 for the ELSTR, and 3 for the H-ELSTR, each in a seed of its own.  The STR and classical ILC had none.  Figure~\ref{fig:burst} plots the largest error over the seeds.  In it, the largest of these spikes was 73 times the median of the 20 repetitions before it for the LSTR, 7.4 times for the ELSTR, and 16 times for the H-ELSTR.  Their cause is not known.  %
A regulator {\it exhibits a burst} at a change of the plant when its worst repetition after the change exceeds ten times that of the STR restarted in every trip, on the same seed.  The restarted STR carries no model from one trip to the next.  A payload of 30\% of the mass of the last link from repetition 300 on then made the LSTR exhibit a burst in every seed on the Pelican.  Its worst repetition after the step was a median of 756 times that of the restarted STR.  Its error peaked at a median of about 22000 times its error of repetitions 290 to 299, and it stayed above twice that error for a median of 96 repetitions.  The ELSTR peaked at 52 times its own, much lower, error.  Its worst repetition after the step was a median of 1.8 times that of the restarted STR, and it was back within twice its error before the step after 3 repetitions (Figure~\ref{fig:burst}).  The H-ELSTR exhibited no burst either.  Its worst repetition after the step was 1.85~mrad, 1.7 times that of the restarted STR, and it spent a median of 3 repetitions above twice its error before the step.  %
The same step on the PUMA 560 with differenced velocities and on the serial six-link chain at N0 and N1 made no member exhibit a burst.  The evidence for the burst thus comes from one robot.  %
An LSTR with directional forgetting~\cite{r-m:kulhavy-1984,r-m:bittanti-1990,r-m:cao-2000} forgets only along the directions that its data excite.  It exhibited no burst at the step either, with a worst repetition of 2.7 mrad against 828 for the LSTR and 2.4 for the ELSTR.  Its error, however, stayed above twice its error before the step for a median of 100 repetitions.  The ELSTR still learned faster than it in 34 of the 38 conditions that change, significantly in 30, and had the lower worst repetition in 34, significantly in 31 (Table~\ref{tab:pA_transient}).  In these runs the ELSTR thus obtained, without a separate anti-windup, the benefit for which the LSTR needs one.  %
These runs are why the ELSTR keeps its forgetting, which it needs (Proposition~\ref{prop:noforget}), and why it learns along the time as well as across the repetitions.  The long-run tables are Tables~\ref{tab:pA_longrun} and~\ref{app:res-tab-motion}.

\subsection{Against Classical ILC and the Self-Tuning Regulators}
\label{sec:res_ilc}
\label{sec:res_str}

On the changing trips, classical ILC was commissioned both on the identically repeated task and on the trips themselves.  The ELSTR tracked better than the better of the two in 13 of the 14 conditions and was level with it on the serial six-link chain at N0, with a median ratio of 0.53.  On the task families it tracked better than the best of these and the bank of one classical ILC per variant in 7 of the 8, with a median ratio of 0.55.  It was level with the best of them on the serial six-link chain at N1.  %
The bank changed the protocol.  It had not converged within 60 repetitions on three families, since each of its commands learns from a quarter of the trips.  We therefore ran every controller of those three conditions to 120 repetitions, where none improved by more than 1\% per repetition.  Converged, the bank reduced its error by 1.8 to 3.1 times.  It became the strongest classical ILC on the absolute six-link chain at N1, where a large error repeats within each variant.  The ELSTR still tracked better than it in all three, with ratios of 0.84 there, 0.54 on the Pelican with a velocity sensor, and 0.13 on the PUMA 560 with differenced velocities.  On that robot and sensor, noise and unmodeled friction set the floor of classical ILC.  %
Under the changing payload and the drifting friction it tracked better than classical ILC in 15 of the 16 conditions.  It was level with classical ILC under the payload on the serial six-link chain at N1 (Table~\ref{tab:pA_main}).  %
Classical ILC learns a command for one reference, so a change of the task cost it the most.  Under the payload its error grew by up to 16 times over its error on the repeated task, on the PUMA 560 with a velocity sensor, where that of the ELSTR grew by 1.2 times.  The error of the ELSTR grew by at most 2.2 times except on the Pelican with differenced velocities.  There it grew from 0.048 mrad on the repeated task to 0.48 mrad, still 0.27 of the error of classical ILC.  %
On the identically repeated task itself the ELSTR tracked better than classical ILC in 9 of the 10 conditions and was level with it on the serial six-link chain at N0.  %
Against the STR restarted in every trip it tracked better on all 14 changing trips and on all 8 task families.  On the changing trips it tracked better by a median factor of 1.8, and by up to 18 times on the six-link chains.  The STR must learn their 150 parameters per point again in every trip.  %
The warm STR carries its model from trip to trip and was the stronger of the two.  On the changing trips, the task families, and the identical repetition, the ELSTR tracked better than it in 21 of these 24 conditions on the Pelican, the PUMA 560, and the six-link chains.  Its ratios to the warm STR in these 21 ran from 0.043 to 0.91.  It was level with it in the other three.  On the changing trips of the serial six-link chain at N0 the ratio was 1.12 [1.05, 1.21], with $p_{\rm H} = 0.825$.  This interval is not adjusted for the 48 rows.  On the repeated task of that chain the ratio was 1.000 [0.89, 1.07].  On the changing trips of the PUMA 560 with differenced velocities it was 0.91 [0.85, 0.98], with $p_{\rm H} = 0.058$.  The two were close on the nearly linear Delta robot, where a single model along time serves almost as well as a model of every point.  %
Under the changing payload and the drifting friction the ELSTR tracked better than the restarted STR in 15 of the 16 conditions.  It tracked better than the warm STR in 11, with a median ratio of 0.83 over the 16, and worse in 2.  The two losses are under the payload on the Pelican with a velocity sensor, by 1.7 times, and under the payload on the Delta robot with a velocity sensor, by 3\%.  Over all 48 conditions it thus tracked better than the warm STR in 35, worse in 4, and level in 9.  %
On the Pelican with a velocity sensor under the payload both STRs tracked better than every member of the family.  The restarted one reached 0.146 mrad and the warm one 0.122 mrad, against 0.209 for the ELSTR and 0.203 for the LSTR.  %

\subsection{Further Baselines and Ablations}
\label{sec:res_ablations}

\begin{figure*}[!t]
\centering
\includegraphics[width=\textwidth]{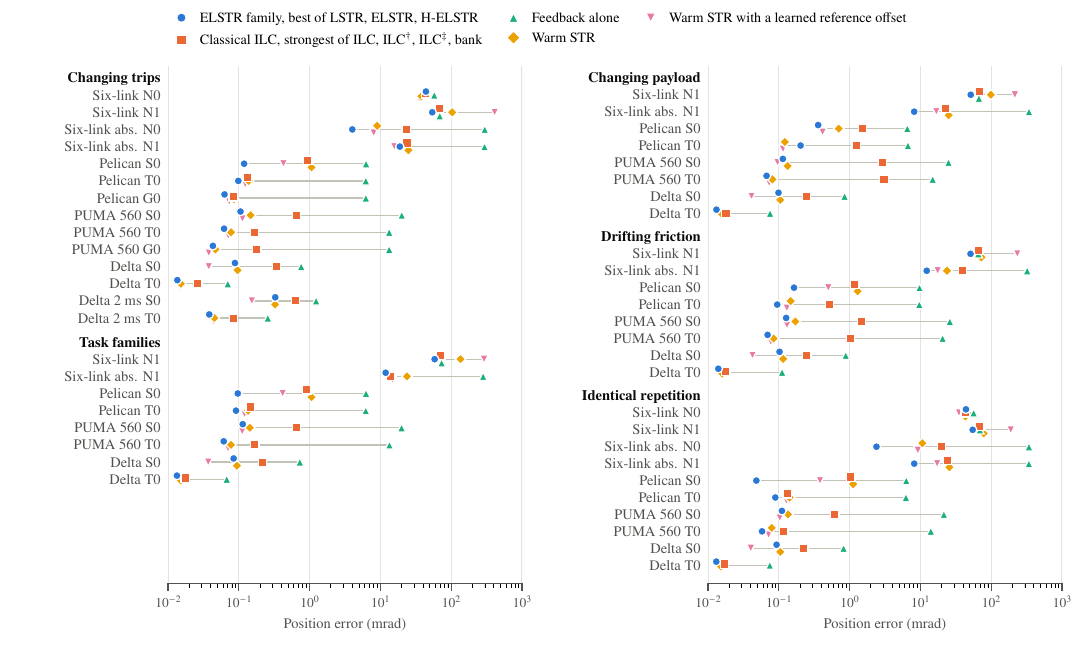}
\caption{The position error (mrad, logarithmic axis) of five kinds of controller in every condition of Table~\ref{tab:pA_main}.  The first kind is the family, the best of the LSTR, the ELSTR, and the H-ELSTR.  The second is classical ILC, the strongest of ILC, ILC$^{\dagger}$, ILC$^{\ddagger}$, and, on the task families, the bank.  The other three are the feedback alone, the warm STR, and the warm STR with a learned reference offset (W+ref).  The error is the median over the seeds of the mean of the final 5\% of the repetitions, and the best of a kind is chosen by it, on the same seeds, after the runs.  Markers that would hide each other are moved apart vertically.}  %
\label{fig:pA_compare}
\end{figure*}

\begin{figure*}[t]
\centering
\includegraphics[width=\textwidth]{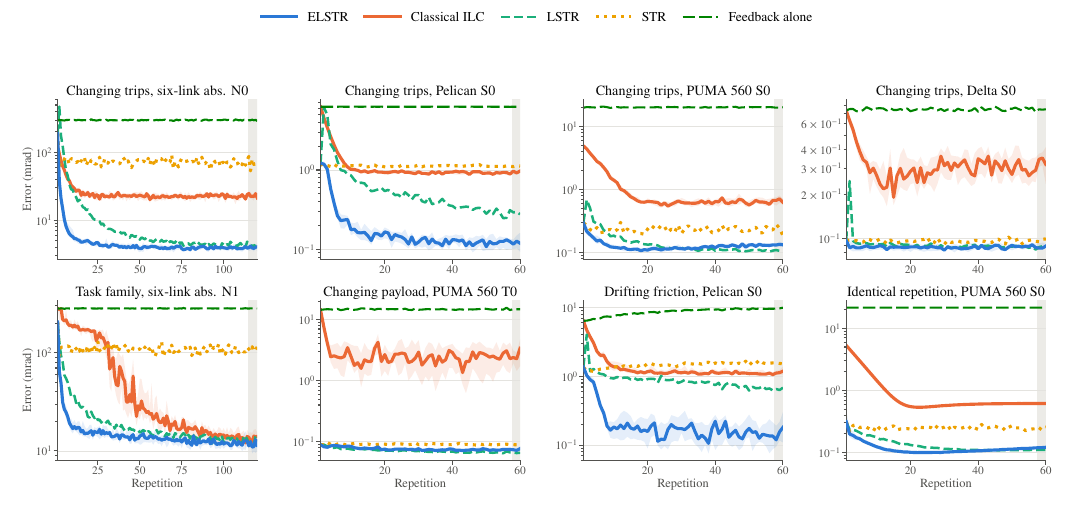}
\caption{Learning on the changing trips (top row) and on a task family, under a changing payload, under a drifting friction, and on the identical repetition (bottom row).  The top row shows the absolute six-link chain at N0 and the realistic robots with differenced velocities.  Each panel shows the median over the seeds of the position error at every repetition (logarithmic axis), with the interquartile band for the ELSTR and classical ILC.  The ELSTR is blue and solid, classical ILC, the strongest of the condition, orange and solid, and the LSTR aqua and dashed.  The STR restarted in every repetition is yellow and dotted, and the feedback of classical ILC alone green with long dashes.  The shaded strip is the final 5\% of the repetitions, over which the tables measure the error.}
\label{fig:pA_curves}
\end{figure*}

\begin{table*}[t]\centering\scriptsize
\caption{The control effort at convergence in every condition of Table~\ref{tab:pA_main}.  $\Delta u$: the standard deviation over the samples of a repetition of the torque increment $u_l(k) - u_l(k-1)$ of every joint, the root mean square over the joints, in N\,m.  Sat: the share of the samples of all joints at which the torque was at its limit, in percent.  Both are computed from the torque that the controller applied, after the clip and before the torque noise of the plant.  Each is the mean over the final 5\% of the repetitions and the median over the seeds.  They are given for the strongest classical ILC of the condition (ILC), the warm STR, the warm STR with a learned reference offset (W+ref), the LSTR, the ELSTR, and the H-ELSTR.  Classical ILC acts through a fixed feedback, PD or PD+ (Appendix~\ref{app:th-comm}).  --: not stored, since the classical ILC of these conditions was run before the campaign logged the effort.}
\label{tab:pA_effort}
\setlength{\tabcolsep}{3pt}
\begin{tabular}{@{}lrrrrrrrrrrrr@{}}
\toprule
 & \multicolumn{6}{c}{$\Delta u$ [N\,m]} & \multicolumn{6}{c}{Sat [\%]} \\
\cmidrule(lr){2-7}\cmidrule(l){8-13}
Condition & ILC & Warm & W+ref & LSTR & ELSTR & H-ELSTR & ILC & Warm & W+ref & LSTR & ELSTR & H-ELSTR \\
\midrule
\multicolumn{13}{@{}l}{\it Changing trips} \\
Six-link N0 & 25.0 & 11.6 & 11.7 & 4.67 & 6.81 & 6.99 & 96 & 4.8 & 5.6 & 0.10 & 0.7 & 0.7 \\
Six-link N1 & 25.9 & 12.3 & 10.2 & 6.14 & 5.58 & 5.68 & 92 & 6.5 & 15 & 0.4 & 0.4 & 0.4 \\
Six-link abs. N0 & 18.9 & 16.0 & 16.1 & 7.26 & 14.0 & 14.2 & 8.8 & 4.9 & 4.7 & 0.3 & 2.7 & 2.8 \\
Six-link abs. N1 & 21.6 & 16.9 & 16.9 & 14.9 & 15.1 & 15.2 & 12 & 5.9 & 5.9 & 3.8 & 3.8 & 3.7 \\
Pelican S0 & 0.108 & 6.23 & 6.22 & 2.96 & 2.43 & 2.37 & 0 & 6.9 & 6.5 & 1.4 & 0.2 & 0.2 \\
Pelican T0 & 1.76 & 1.48 & 1.46 & 1.31 & 1.61 & 1.61 & 1.9 & 0.03 & 0.03 & 0.02 & 0.1 & 0.1 \\
Pelican G0 & 0.276 & 0.897 & 0.887 & 0.867 & 1.04 & 1.04 & 0 & 0 & 0 & 0 & 0 & 0 \\
PUMA 560 S0 & 4.49 & 27.3 & 27.0 & 19.1 & 14.1 & 14.5 & 0 & 0.7 & 0.6 & 0.07 & 0.1 & 0.1 \\
PUMA 560 T0 & 6.50 & 22.0 & 21.7 & 19.6 & 21.2 & 21.1 & 0 & 0.1 & 0.1 & 0.05 & 0.06 & 0.06 \\
PUMA 560 G0 & 2.57 & 15.2 & 15.2 & 12.5 & 14.1 & 14.1 & 0 & 0 & 0.01 & 0 & 0 & 0 \\
Delta S0 & 10.1 & 20.7 & 20.5 & 27.3 & 18.8 & 18.8 & 0 & 0 & 0 & 0 & 0 & 0 \\
Delta T0 & 61.2 & 41.5 & 41.5 & 37.4 & 50.4 & 50.4 & 0 & 0 & 0 & 0 & 0 & 0 \\
Delta 2 ms S0 & 54.0 & 23.7 & 23.4 & 29.4 & 22.1 & 22.1 & 0 & 0 & 0 & 0 & 0 & 0 \\
Delta 2 ms T0 & 40.4 & 34.8 & 34.8 & 29.2 & 36.1 & 36.3 & 0 & 0 & 0 & 0 & 0 & 0 \\
\multicolumn{13}{@{}l}{\it Task families} \\
Six-link N1 & 25.2 & 11.7 & 10.2 & 7.39 & 5.67 & 5.81 & 92 & 7.4 & 13 & 0.6 & 0.3 & 0.3 \\
Six-link abs. N1 & 3.56 & 16.9 & 17.0 & 12.1 & 14.6 & 14.7 & 0.03 & 5.9 & 5.8 & 1.9 & 3.1 & 3.1 \\
Pelican S0 & 0.107 & 6.02 & 5.98 & 2.80 & 2.06 & 2.07 & 0 & 6.4 & 6.3 & 1.0 & 0.2 & 0.3 \\
Pelican T0 & 1.78 & 1.42 & 1.40 & 1.07 & 1.47 & 1.47 & 1.8 & 0.06 & 0.04 & 0.02 & 0.1 & 0.1 \\
PUMA 560 S0 & 4.46 & 27.4 & 27.8 & 15.8 & 14.3 & 14.2 & 0 & 0.6 & 0.6 & 0.02 & 0.07 & 0.07 \\
PUMA 560 T0 & 6.50 & 21.7 & 21.6 & 19.1 & 20.8 & 20.8 & 0 & 0.08 & 0.08 & 0.03 & 0.02 & 0.03 \\
Delta S0 & 9.97 & 20.5 & 20.5 & 27.0 & 18.5 & 18.5 & 0 & 0 & 0 & 0 & 0 & 0 \\
Delta T0 & 61.3 & 41.5 & 41.6 & 37.1 & 48.1 & 48.2 & 0 & 0 & 0 & 0 & 0 & 0 \\
\multicolumn{13}{@{}l}{\it Changing payload} \\
Six-link N1 & -- & 12.7 & 11.6 & 7.14 & 6.02 & 6.45 & -- & 6.6 & 11 & 0.7 & 0.4 & 0.4 \\
Six-link abs. N1 & -- & 16.8 & 16.9 & 11.5 & 14.5 & 14.6 & -- & 7.0 & 6.7 & 2.1 & 3.5 & 3.6 \\
Pelican S0 & 0.083 & 6.87 & 6.98 & 3.71 & 2.01 & 2.01 & 0 & 8.8 & 8.6 & 2.1 & 1.4 & 1.3 \\
Pelican T0 & -- & 1.79 & 1.78 & 1.66 & 1.68 & 1.69 & -- & 0.1 & 0.2 & 0.1 & 0.3 & 0.4 \\
PUMA 560 S0 & 2.23 & 30.9 & 30.3 & 24.9 & 19.7 & 19.2 & 0 & 1.2 & 1.0 & 0.4 & 0.4 & 0.4 \\
PUMA 560 T0 & -- & 24.3 & 24.3 & 21.8 & 25.0 & 25.2 & -- & 0.5 & 0.5 & 0.4 & 0.4 & 0.4 \\
Delta S0 & 10.6 & 21.7 & 21.5 & 32.6 & 19.0 & 19.1 & 0 & 0 & 0 & 0 & 0 & 0 \\
Delta T0 & -- & 43.4 & 43.5 & 37.9 & 48.8 & 48.8 & -- & 0 & 0 & 0 & 0 & 0 \\
\multicolumn{13}{@{}l}{\it Drifting friction} \\
Six-link N1 & -- & 12.8 & 11.2 & 7.82 & 6.17 & 6.55 & -- & 6.1 & 12 & 0.9 & 0.5 & 0.5 \\
Six-link abs. N1 & -- & 16.6 & 16.8 & 14.2 & 14.2 & 14.2 & -- & 6.9 & 6.7 & 3.8 & 3.7 & 3.6 \\
Pelican S0 & 0.115 & 6.39 & 6.53 & 4.12 & 0.914 & 0.924 & 0 & 9.6 & 9.3 & 3.3 & 0.02 & 0.02 \\
Pelican T0 & -- & 1.61 & 1.59 & 1.13 & 1.27 & 1.27 & -- & 0.4 & 0.3 & 0.07 & 0.4 & 0.4 \\
PUMA 560 S0 & 2.23 & 33.6 & 33.2 & 23.5 & 15.0 & 14.9 & 0 & 1.9 & 1.9 & 0.5 & 0.4 & 0.4 \\
PUMA 560 T0 & -- & 22.2 & 22.2 & 19.6 & 21.5 & 21.5 & -- & 0.6 & 0.6 & 0.4 & 0.4 & 0.5 \\
Delta S0 & 10.5 & 23.4 & 23.4 & 36.9 & 18.9 & 19.0 & 0 & 0 & 0 & 0 & 0 & 0 \\
Delta T0 & -- & 43.1 & 43.0 & 39.0 & 47.6 & 47.7 & -- & 0 & 0 & 0 & 0 & 0 \\
\multicolumn{13}{@{}l}{\it Identical repetition} \\
Six-link N0 & 24.6 & 11.6 & 11.5 & 4.10 & 6.31 & 6.32 & 96 & 5.7 & 6.0 & 0.07 & 0.5 & 0.4 \\
Six-link N1 & -- & 12.8 & 11.6 & 7.22 & 5.98 & 6.29 & -- & 6.2 & 9.8 & 0.7 & 0.4 & 0.4 \\
Six-link abs. N0 & -- & 15.8 & 15.8 & 5.75 & 13.4 & 13.5 & -- & 5.6 & 5.5 & 0.2 & 2.6 & 2.8 \\
Six-link abs. N1 & -- & 16.7 & 16.8 & 11.2 & 14.4 & 14.5 & -- & 6.7 & 6.5 & 2.0 & 3.6 & 3.6 \\
Pelican S0 & 0.109 & 6.66 & 6.58 & 1.22 & 0.538 & 0.534 & 0 & 7.9 & 7.5 & 0.02 & 0 & 0 \\
Pelican T0 & 1.71 & 1.56 & 1.56 & 1.11 & 1.25 & 1.25 & 1.7 & 0.07 & 0.07 & 0 & 0.09 & 0.08 \\
PUMA 560 S0 & 4.51 & 28.7 & 29.0 & 19.7 & 13.3 & 13.2 & 0 & 0.9 & 0.8 & 0.1 & 0.08 & 0.1 \\
PUMA 560 T0 & 6.50 & 22.3 & 22.4 & 18.8 & 21.0 & 21.0 & 0 & 0.2 & 0.2 & 0.1 & 0.1 & 0.1 \\
Delta S0 & 10.6 & 21.7 & 21.7 & 29.9 & 18.6 & 18.4 & 0 & 0 & 0 & 0 & 0 & 0 \\
Delta T0 & 61.2 & 42.5 & 42.5 & 36.7 & 47.3 & 47.3 & 0 & 0 & 0 & 0 & 0 & 0 \\
\bottomrule
\end{tabular}
\end{table*}
\space %

Five further runs on all 48 conditions test the strength of the baselines and the parts of the ELSTR.  Appendix~\ref{app:res-further} presents all but the H-LSTR, by group in Table~\ref{app:res-tab-ablsum} and condition by condition in Table~\ref{app:res-tab-ablcond}.  W+ref is the exception and appears in Table~\ref{tab:pA_main_b}.  They are classical ILC with its settings chosen on its converged error, W+ref, the ELSTR with its weight fixed at 0.5, 0.2, or 0.8, the H-LSTR, and the LSTR with directional forgetting.  %
One run chose the learning gain, phase lead, and cutoff of classical ILC on its converged error, over repetitions 51 to 60 of 60 runs of the nominal task.  The commissioning chooses them over repetitions 21 to 30 instead.  This classical ILC was better than the strongest classical ILC of the condition in 10 conditions, with ratios down to 0.22 on the absolute six-link chain.  It was worse in 19, with a median ratio of 1.00.  The ELSTR tracked better than the stronger of the two in 43 of the 48 conditions and was level in five.  %
W+ref adds a learned reference offset to the regulator that carries its model from trip to trip.  It tracked better than the strongest classical ILC in 41 of the 48 conditions and better than the best of the LSTR, the ELSTR, and the H-ELSTR in 11.  %
The ELSTR alone, specified in advance, tracked better than it in 24 conditions, worse in 17, and level in 7 (Table~\ref{tab:pA_main_b}).  Nine of the 17 are on the nearly linear Delta robot, where the error of the ELSTR reached up to 2.5 times that of W+ref.  Six are on the PUMA 560, one is under the payload on the Pelican with a velocity sensor, and one is on the repeated task of the serial six-link chain at N0.  So W+ref, a regulator that keeps its model and learns a reference offset, is the baseline hardest for the ELSTR to beat.  A learned command removes a repeatable part of the warm STR's error, most of all on the Delta robot with differenced velocities.  Adding such a command to the members of the family is the subject of the companion paper~\cite{r-m:beigi-2026-3}.  %
With its fusion weight fixed at 0.5 instead of set from the data, the ELSTR ended with about the same error.  Its median ratio to the ELSTR was 0.994, slightly better in 18 conditions and worse in 3.  It also learned about as fast where the plant or the task changed.  On the changing trips and the task families of the Pelican with differenced velocities, however, its error over the first 20 repetitions was 1.9 to 3.2 times that of the ELSTR.  Its worst repetition there was 2.4 to 12 times that of the ELSTR.  The weight set from the data is thus what protects these starts.  Fixed at 0.2, leaning on the prior of the repetitions, the weight ended better in 26 conditions and worse in 4, a median ratio of 0.94.  Its worst repetition on the changing trips and task families, however, was higher than that of the ELSTR in 21 of the 22, by 36\% in the median and up to 15 times.  Fixed at 0.8, leaning on the prior of the samples, the weight was about as safe as the ELSTR while the task changed.  Its final error, however, was worse in 29 conditions and better in 9, a median ratio of 1.07.  No fixed weight therefore achieved both.  %
The hybrid start of the H-ELSTR controls the first repetitions with a blend of the model of the STR and its own.  The LSTR given this start (the H-LSTR) ended where the LSTR did, better in 5 conditions and worse in none.  The start helped it while the plant or the task changed.  There its error over the first 20 repetitions was lower than that of the LSTR in 31 of the 38 conditions, significantly in 27.  Its worst repetition was lower in 29, significantly in 21, by a median of 44\%.  %
The start, however, closed only part of the gap to the ELSTR.  The error of the ELSTR over the first 20 repetitions was lower than that of the H-LSTR in 30 of the 38 conditions, significantly in 21 against 4, by a median of 8\%.  Its worst repetition was lower in 33, significantly in 19 and never significantly higher, by a median of 21\%.  Under the drifting friction and on the task families of the Pelican with differenced velocities, it was lower by 4.5 to 9.8 times.  The fusion along time alone thus learned faster and kept a lower worst repetition than the hybrid start alone.  %
At convergence, the LSTR with directional forgetting of Section~\ref{sec:res_long} was better than the LSTR in 13 conditions and worse in 22.  %
The damping $\varepsilon$ is commissioned with the ELSTR and shared by every regulator.  We therefore also ran the STR, the LSTR, and the ELSTR at 0.3 and 3 times the commissioned damping.  These runs covered the changing trips and the changing payload of the eight robots and sensors with a changing payload, 16 conditions.  %
The damping moved the errors of the LSTR and the ELSTR alike and left their comparison almost unchanged.  The errors moved by up to about 8 times, at three times the damping on the Delta robot with differenced velocities.  %
At 0.3, 1, and 3 times the damping, the error of the ELSTR summed over the first 20 repetitions was lower than that of the LSTR in 14 of the 16 conditions each time.  The median ratios were 0.71, 0.75, and 0.74.  Its worst repetition was lower in 14 each time, with medians of 0.47, 0.47, and 0.55.  At convergence the LSTR stayed slightly ahead, with medians of 1.08, 1.09, and 1.05.  Commissioning the damping with the ELSTR therefore does not favor it.  %
On the same 16 conditions we also changed, one at a time, the constants that were never searched.  We set $\bar{\lambda} = \bar{\lambda}_{\mathrm{r}}$ to 0.95 and 0.995, $q_t$ and $q_r$ to a tenth and ten times their values, $\alpha$ and $\pi_{\min}$ to half and twice theirs, and $n_\sigma$ to 1 and 3.  For the schedule of $\beta$ of the H-ELSTR we tried a faster one, 0 and 0.5 in repetitions 0 and 1.  We also tried a slower one, rising by 1/8 per repetition from repetition 2 to reach 1 at repetition 9.  %
Changing $\alpha$, $\pi_{\min}$, $n_\sigma$, or the schedule moved the final error by a median of less than 1\% and by at most 16\% in any condition, significantly in at most 3 of the 16.  %
The forgetting and the two inflations mattered more in single conditions but little in the median.  With $\bar{\lambda}$ at 0.95 and 0.995, the final error changed by a median of 1\% and 3\%, but by 0.86 to 1.47 times over the conditions.  It fell by a median of 4\% with $q_t$ at a tenth, significantly in 8 conditions against 3.  With $q_r$ at a tenth it fell by a median of 1\%, significantly in 8 conditions against none.  It rose by 2\% with either at ten times.  %
None of the changes reversed the comparison with the LSTR.  For the schedule of $\beta$, the H-ELSTR takes the place of the ELSTR in what follows.  Under every one, the error of the ELSTR over the first 20 repetitions was significantly lower than that of the LSTR in at least 10 of the 16 conditions, against 14 at the nominal constants.  It was significantly higher in at most 3.  Its worst repetition was significantly lower in at least 9, against 12, and significantly higher in at most 1, the fewest with the forgetting changed.  At convergence the LSTR stayed slightly ahead, better in 7 to 10 conditions and worse in 1 to 3, against 8 and 1.  All these counts use Holm's correction over the 16.  So the faster learning and the lower worst repetition of the ELSTR do not hang on the constants that were never searched.  %

\subsection{The Final Results}
\label{sec:res_final}

Table~\ref{tab:pA_main} presents the result of every condition in one place and is the main result of this paper.  The LSTR and the ELSTR were specified before the runs as the regulators compared with the strongest classical ILC.  The LSTR tracked better than the strongest classical ILC in 45 of the 48 conditions and the ELSTR in 44.  In every condition that each of them won, the whole 95\% interval of its median ratio was below 1.  The only loss is that of the LSTR on the repeated task of the serial six-link chain at N0.  There its ratio to classical ILC commissioned at that noise level was 1.05.  The ties are all on the serial six-link chain.  Both members tie on its changing trips at N0, and the LSTR also ties under the drifting friction at N1.  The ELSTR also ties on its task family and under its payload at N1, and on its repeated task at N0.  At N1 classical ILC ended there within 3\% of its feedback alone.  %
The second part of the table sets the ELSTR against the two baselines hardest for it to beat.  It tracked better than the warm STR in 35 of the 48 conditions, worse in 4, and level in 9.  Against W+ref it was better in 24, worse in 17, and level in 7.  Nine of the 17 are on the Delta robot, by up to 2.5 times.  %
The best member is the one of the three with the smallest error, chosen after the runs, which favors it.  It tracked better than the strongest classical ILC in 45 of the 48 conditions and was level in three.  The original LSTR of 1990~\cite{r:beigi-cl-conf-1990,r:beigi-thesis-1991,r:beigi-cl-journal-1993}, simulated here at this scale for the first time, was the best member in 33 of the 48 conditions, the ELSTR in 10, and the H-ELSTR in 5.  %
Figure~\ref{fig:pA_compare} is its graph, the error of the best of each kind of controller in every condition.  The family had the smallest error of the five kinds in 34 of the 48 conditions, and W+ref had it in the other 14.  Among those 14 are all the conditions of the Delta robot with differenced velocities, where the best member had up to 2.4 times its error.  The repeated task of the serial six-link chain at N0 is also among them, with 1.25 times.  %
Figure~\ref{fig:pA_curves} shows how the controllers learn over the repetitions, on the changing trips and on one condition of each of the other kinds of task and of the identical repetition.

\section{Discussion}
\label{sec:disc}

{\it Why the learned models transfer to new trips:} A change of the trip moves the operating point of every instant by about the change of the reference there.  The local model of the instant learned in earlier trips thus remains a good prior for the current one.  The law computes the command for the current reference from it.  Classical ILC learns the command itself, which is specific to one reference, so on the changing trips it relearns a moving target, and commissioning it on the changing task did not close the gap.  The argument has limits, since the trips change the amplitudes by up to 20\% and the centers by up to $\pm 5$ degrees.  On the Delta robot with a velocity sensor at 2 ms, however, the ratio of the ELSTR to classical ILC commissioned on the nominal task fell as the size of the change grew.  For a change of 5, 10, 20, and 40\% it was 0.92, 0.73, 0.50, and 0.32 (Table~\ref{app:res-tab-sweep}).  At 20\% it was 0.52 against the better of the two classical ILCs.  %

{\it A task-flexible ILC:} An ILC whose learned weights carry over to a new reference did not close the gap either.  On the 14 changing trips and the 8 task families, the ELSTR tracked better than it in all 22 with the Coulomb term, with a median ratio of 0.33.  Without the term it tracked better in 21, with a median of 0.065 and one tie.  These wins are significant after Holm's correction over the 22.  The LSTR did the same in all 22 with either.  The task-flexible ILC was better than the strongest classical ILC only on the Delta robot with a velocity sensor, in 3 of the 22 conditions, and worse in 17.  Its few functions span only a fixed-coefficient approximation of the inverse dynamics of each joint, which on these robots changes with the pose.  %

{\it Speed against accuracy:} The LSTR has no lag along time, so once the repetitions agree it can be the more accurate.  It was, significantly after Holm's correction over the 48 conditions, in 22 of them, against 6 for the ELSTR.  In return, its error over the first 20 repetitions was significantly higher than that of the ELSTR in 33 of the 38 conditions whose plant or task changes.  The reason is that it spends them on a poor model.  Its covariance also grew in three of the four long runs (Table~\ref{app:res-tab-motion}), and on the Pelican it exhibited a burst at a change of the plant.  Some nonlinear plants must stay in the region where their local models hold.  For such a plant, the early repetitions, the worst repetition, and the response to a change of the plant matter as much as the converged error.  These are the three things that the ELSTR improves in most of these conditions.  %

{\it Where classical ILC came level:} %
Among the conditions of this paper, the strongest classical ILC was level with the best member of the family only on the serial six-link chain.  These ties are on its changing trips at N0, under its drifting friction at N1, and on its repeated task at N0.  The strongest classical ILC lost everywhere else (Table~\ref{tab:pA_main}).  W+ref, which adds a learned reference offset to a regulator that keeps its model, did better.  It was ahead of the ELSTR in 17 conditions, by up to 2.5 times on the Delta robot with differenced velocities (Table~\ref{tab:pA_main_b}).  The shortfall holds the shares of the damping and of the weight on the increment of the input.  By Equation~\ref{eq:pos_rec} and Lemma~\ref{lem:shortfall}, a repeatable part of the prediction error or of the shortfall passes into the position error in every trip, and a learned command can remove it.  This is a limitation of the ELSTR as it stands.  The companion paper~\cite{r-m:beigi-2026-3} decomposes the repeatable error of the ELSTR and adds learned commands to the family.  %

{\it The price and the way to hardware:} The torque of the one-step-ahead law is rougher than that of a fixed feedback, since it reacts to every measurement within one sample, and the weight $\rho$ smooths it where the velocity is differenced.  Table~\ref{tab:pA_effort} lists the control effort at convergence.  On the realistic robots the standard deviation of the torque increment of the ELSTR was a median of 3.0 times that of the strongest classical ILC, from 0.41 to 24 times.  These ratios are over the 28 conditions on those robots where the effort of classical ILC was stored.  The torque increment of the ELSTR was about that of the warm STR and of the LSTR, with medians of 0.92 and 1.05.  Its torque was at the limit on at most 1.4\% of the samples at convergence there.  %
On the repeated task of the serial six-link chain at N0, classical ILC, the LSTR, the ELSTR, and the warm STR ended between 42.8 and 45.3~mrad, about four times $\sigma_q$.  W+ref reached 35.1~mrad, so part of that error repeats.  Classical ILC was at the torque limit there on 96\% of the samples at convergence, the members of the family on less than 1\%, and the warm STR on 6\%.  The limits therefore do not explain the floor of the regulators, whose cause is otherwise not known.  %
The errors at convergence are small.  On the Pelican those of the LSTR and the ELSTR, 0.048 to 0.67~mrad, are 13 to 180 times below the 8.7~mrad that PD+ left on the real arm on its benchmark task~\cite{r-m:campa-2004}.  Our model reproduces that error at 9.8~mrad.  The smallest is about five counts of the encoders of the Pelican.  Learning removes the repeatable part of the error that PD+ leaves.  The simulated robots, however, have no joint flexibility or backlash, which would set a floor that we have not simulated.  This gap is a limitation of the results.  %

{\it Lag and jitter:} We added two of the missing effects to the changing trips of the Pelican and the PUMA 560 with both kinds of sensing, without commissioning anything again.  We modeled a current loop of 100~Hz as a first-order lag between the clipped command and the joint.  This lag is equivalent to a delay of a third of a sample at 5~ms.  It raised the final error of the ELSTR by a median of 22\% over the four conditions, that of the LSTR by 8\%, and that of the strongest classical ILC by 90\%.  For classical ILC the rise reached eight times on the Pelican with a velocity sensor.  A jitter of $\pm 20\%$ in the computation delay changed none of them by more than 5\%.  A current loop of 50~Hz, two thirds of a sample, raised the errors of all of them, that of the ELSTR by 1.25 to 14 times, most on the Pelican with differenced velocities.  Under every option the ELSTR still tracked better than the strongest classical ILC in all four conditions, significantly after Holm's correction over them.  Against the LSTR it kept the ranking of the nominal plant, except under the loop of 50~Hz on the Pelican with differenced velocities, where the LSTR became better by 3\%.  The worst repetition of the ELSTR rose by a median of 32\% under the loop of 100~Hz and doubled under that of 50~Hz.  Of the two effects tested, the one-step-ahead law is thus the more sensitive to a slow current loop, as a law that reaches its target in one sample would be.  %
The models are learned along the trajectories of the task, so a motion of another kind or duration needs a new learning phase, as it would for classical ILC.  The local models of a real arm would also have to absorb those unmodeled dynamics.  The regulators need the model order, the sign of the input gain, the sample period, the torque limits, the specifications of their sensors, and the type of the input.  Where the velocity is differenced, they also need the computation delay.  They set their own gain, so a robot needs only the commissioning of the damping, and of the velocity of the reference where the velocity is differenced.  This commissioning takes 600 to 1{,}080 repetitions of its nominal task in all, before the robot is put to work on tasks that change.
This commissioning chose the velocity of the reference at the damping already chosen, so it did not search the two jointly.  A joint search of the two lowered the error of the ELSTR to about a tenth on the Delta robot and about half on the PUMA 560 with differenced velocities~\cite{r-m:beigi-2026-3}.  Every comparison of this paper runs the members on the same commissioned law.  %

\section{Conclusion}
\label{sec:conclusion}

This paper revived the LSTR of Li, Beigi, et al., presented in 1990 and tested then on a piezoelectric actuator~\cite{r:beigi-cl-conf-1990,r:beigi-thesis-1991,r:beigi-cl-journal-1993}, with simulations at scale and with bounds on what it knows.  It also introduced the ELSTR, with its hybrid start, the H-ELSTR.  The ELSTR learns a local model of the robot at every point of a task from both domains of the lattice of repetitions and sampling instants and fuses their priors by covariance intersection.  Like every regulator here, it sets its own position gain in every repetition.  Its bounds are qualitative, their proofs are complete, and they assume bounded signals in closed loop.  What they add to the known results of least squares with forgetting is the convex combination of two priors at every node.  The information of the ELSTR at a node stays bounded above, as that of the LSTR does.  Beyond the first samples of a trip, and under an assumed closed-loop excitation along each trip or over a window of trips and samples, it stays bounded below, uniformly in the repetition.  With exact data, the information of the LSTR instead decays in the directions that a converging identical task stops exciting.  At the first samples of a trip, the information of the ELSTR can decay as that of the LSTR does.  The fusion never raises the error quadratic above the mix of its priors, so that quadratic is bounded at every node.  Beyond the first samples of a trip, under excitation along each trip, the prediction error of the model of the law is bounded too.  The floor of that bound adds the changes of the plant along the task and across the trips, where the bound of the LSTR holds the change across the trips alone.  The two bounds, however, rest on different excitation and do not rank the regulators.  On the setups with differenced velocities, a theorem keeps the robot in a corridor around its reference while a certificate that the run computes holds and a condition on constants of the plant is met.  No reported run meets that condition, so the theorem is a conditional statement.  For a plant linear and time invariant within the model class, an identity yields the prediction error.  With excitation along each trip, the error falls through the forgetting alone.  Without forgetting, the parameter error need not vanish (Proposition~\ref{prop:noforget}).  %
Run as black boxes and specified before the runs, the LSTR and the ELSTR tracked better than the strongest classical ILC in 45 and 44 of the 48 conditions.  The LSTR lost one, and the other exceptions are ties, all on the serial six-link chain (Table~\ref{tab:pA_main}).  The LSTR was the most accurate member of the family at convergence in 33 of the 48 conditions.  Convergence here is the horizon that a rule of convergence set.  At a common horizon of 240 repetitions, the LSTR and the ELSTR tracked better than the strongest classical ILC in 46 and 48 conditions.  At that horizon the LSTR was the most accurate member in 38 and better than the ELSTR in 32, against 22 at convergence.  The baseline hardest for the ELSTR to beat was the warm STR with a learned reference offset.  Against it the ELSTR was better in 24 conditions, worse in 17, and level in 7.  Nine of the 17 are on the Delta robot, by up to 2.5 times.  The ELSTR leaves a repeatable error, and the companion paper adds a learned command to remove it.  %
While the plant or the task changed, the ELSTR improved on the LSTR in three ways.  Its error summed over the first 20 repetitions was lower in 34 of the 38 conditions, significantly in 33, by up to 7.8 times, on a task family of the Pelican (Table~\ref{tab:pA_transient}).  Its worst repetition was lower in 35, significantly in 31, by a median factor of about 3.5 on the changing tasks, and both held nearly as often against an LSTR given an anti-windup.  At a payload step on the one robot where the LSTR exhibited a burst, with an error of about 22000 times that before the step, neither the ELSTR nor the H-ELSTR did.  The ELSTR also tracked better than classical ILC in 35 of the 38 conditions that change and was level in 3.  This held also where classical ILC was commissioned on that task itself.  A task-flexible ILC learns the weights of functions of the reference.  The ELSTR tracked better than it on all 22 changing trips and task families with its Coulomb term, and on 21 without it.  A bank holds one classical ILC per variant, run to convergence.  Of the families where the ELSTR tracked better, the bank came closest to it on the absolute six-link chain and on the Delta robot with a velocity sensor.  There the ELSTR had 0.84 and 0.91 of the error of the bank.  The ELSTR tracked better than a self-tuning regulator restarted in every trip on every changing trip and task family.  It tracked better than one that keeps its model in 35 of the 48 conditions.  Under the payload on the Pelican with a velocity sensor, however, both regulators tracked better than the ELSTR.  Its torque increments were about three times those of classical ILC on the realistic robots, and its torque was at the limit on at most 1.4\% of the samples at convergence there.  %
Changed one at a time, the constants that were never searched moved the final error of the ELSTR by a median of at most 4\%.  Under every change it still learned significantly faster than the LSTR in at least 10 of 16 conditions, with a significantly lower worst repetition in at least 9.  %
These results are from simulation, on robots without joint flexibility or backlash.  A current loop of 100~Hz raised the error of the ELSTR by a median of 22\% and that of the strongest classical ILC by 90\%.  A jitter of the computation delay changed neither by more than 5\%.  The errors at convergence lie far below the error measured on the real Pelican with a fixed feedback, so the next step is a robot.  %

\appendices
\counterwithin*{table}{section}\counterwithin*{figure}{section}%
\renewcommand{\thetable}{\thesection.\arabic{table}}\renewcommand{\thefigure}{\thesection.\arabic{figure}}
\section{Proofs}
\label{ap:proofs}

Every induction over the nodes follows an order in which both priors of a node come before it, repetition by repetition and in time within a repetition.  At $k = 1$ both priors of node $(j,1)$, $j \ge 1$, come from node $(j-1,1)$, each with its own forgetting and inflation.  In repetition 0 only the time prior exists, with $\pi_{\mathrm{T}} = 1$ and no inflation.  For a prior $X$ formed from a node, $\mathbf{Y}_X$ is its information and $\mathbf{Y}'$ that of the node.  An inflation adds $q\mathbf{I}$ to a covariance, so $\mathbf{Y}_X = (\mathbf{Y}'^{-1}/\bar{\lambda}_X + q_X\mathbf{I})^{-1} = \bar{\lambda}_X(\mathbf{I} + \bar{\lambda}_Xq_X\mathbf{Y}')^{-1}\mathbf{Y}' \preceq \bar{\lambda}_X\mathbf{Y}'$, and the estimate is carried unchanged.

\begin{proof}[Proof of Proposition~\ref{prop:kernel}]
In information form, Equation~\ref{eq:ci} reads $\mathbf{Y}_F = \pi_{\mathrm{T}}\mathbf{Y}_T + (1-\pi_{\mathrm{T}})\mathbf{Y}_R$, with $\mathbf{Y}_T = \bar{\lambda}\mathbf{Y}_j(k-1)$ and $\mathbf{Y}_R = \bar{\lambda}_{\mathrm{r}}\mathbf{Y}_{j-1}(k)$ without the inflations, and Equation~\ref{eq:ci_theta} reads $\mathbf{Y}_F\hat{\bm{\Theta}}_F = \pi_{\mathrm{T}}\mathbf{Y}_T\hat{\bm{\Theta}}_T + (1-\pi_{\mathrm{T}})\mathbf{Y}_R\hat{\bm{\Theta}}_R$.  The update of Equation~\ref{eq:rls} adds $\bm{\psi}\bm{\psi}^T/\sigma^2$ to the information and $\bm{\psi}\mathbf{v}^T/\sigma^2$ to the information vector $\mathbf{Y}\hat{\bm{\Theta}}$, which yields Equation~\ref{eq:kernel_rec} and the same recursion for $\mathbf{Y}\hat{\bm{\Theta}}$.  Unrolling it, the data of node $(j-b,k-a)$ reach node $(j,k)$ along every monotone path of the lattice with $a$ steps along time and $b$ steps across the repetitions.  This holds as long as the path meets neither the column $k = 1$ nor repetition 0.  There are $\binom{a+b}{a}$ such paths, and each multiplies the data by $x^a y^b$, which yields Equation~\ref{eq:kernel}.  On a lattice without boundaries, $\sum_{a,b} \binom{a+b}{a} x^a y^b = \sum_{m \ge 0} (x+y)^m = 1/(1-x-y)$, since $x + y \le \bar{\lambda}_{\max} < 1$, and $\sum_{a,b} a\binom{a+b}{a} x^a y^b = x\,\partial_x (1-x-y)^{-1} = x/(1-x-y)^2$, whose ratio to the sum is the mean time offset.  Equation~\ref{eq:kernel_rec} is the doubly-indexed model of {\it Fornasini and Marchesini}~\cite[Eq.~(1)]{r-m:fornasini-1978} on the lattice, and the weights of Equation~\ref{eq:kernel} are the coefficients of $(1-xz_1-yz_2)^{-1}$.
\end{proof}

\begin{proof}[Proof of Proposition~\ref{prop:lstr_info}]
(a) The LSTR updates node $k$ across the repetitions only, with the forgetting $\bar{\lambda}_{\mathrm{r}}$ and no inflation, so $\mathbf{Y}_{\mathrm{L},j}(k) = \bar{\lambda}_{\mathrm{r}}\mathbf{Y}_{\mathrm{L},j-1}(k) + \bm{\psi}_j(k)\bm{\psi}_j^T(k)/\sigma^2$ from $\mathbf{Y}_0(k)$, which unrolls to (a).
(b) The sum in (a) has rank at most $j < n_\psi$, so a unit $\bm{\xi}$ with $\bm{\xi}^T\bm{\psi}_i(k) = 0$ for $i \le j$ exists.  For such an $\bm{\xi}$, the sum adds nothing to $\bm{\xi}^T\mathbf{Y}_{\mathrm{L},j}(k)$, which is $\bar{\lambda}_{\mathrm{r}}^{\,j}\bm{\xi}^T\mathbf{Y}_0(k)$.  In information form, $\mathbf{Y}_{\mathrm{L},j}(k)\hat{\bm{\Theta}}_{\mathrm{L},j}(k) = \bar{\lambda}_{\mathrm{r}}^{\,j}\mathbf{Y}_0(k)\hat{\bm{\Theta}}_{\mathrm{L},0}(k) + \sigma^{-2}\sum_{i=1}^{j}\bar{\lambda}_{\mathrm{r}}^{\,j-i}\bm{\psi}_i(k)\mathbf{v}_i^T(k)$, and multiplying by $\bm{\xi}^T$ on the left removes the sum and leaves $\bar{\lambda}_{\mathrm{r}}^{\,j}\bm{\xi}^T\mathbf{Y}_0(k)\hat{\bm{\Theta}}_{\mathrm{L},j}(k) = \bar{\lambda}_{\mathrm{r}}^{\,j}\bm{\xi}^T\mathbf{Y}_0(k)\hat{\bm{\Theta}}_{\mathrm{L},0}(k)$.  With $\mathbf{Y}_0(k) = \mathbf{I}/p_0$, $\mathbf{Y}_{\mathrm{L},j}(k)\bm{\xi} = \bar{\lambda}_{\mathrm{r}}^{\,j}\bm{\xi}/p_0$, and since the sum is positive semidefinite, no eigenvalue is smaller.
(c) For a unit $\bm{\xi}$ orthogonal to $\bm{\psi}^*(k)$, $(\bm{\xi}^T\bm{\psi}_i(k))^2 = (\bm{\xi}^T(\bm{\psi}_i(k) - \bm{\psi}^*(k)))^2 \le \|\bm{\psi}_i(k) - \bm{\psi}^*(k)\|^2$.  So $\bm{\xi}^T\mathbf{Y}_{\mathrm{L},j}(k)\,\bm{\xi}$ is at most $\bar{\lambda}_{\mathrm{r}}^{\,j}\bm{\xi}^T\mathbf{Y}_0(k)\bm{\xi}$ plus $\sigma^{-2}$ times the convolution of a sequence that tends to zero with the geometric sequence $\bar{\lambda}_{\mathrm{r}}^{\,j}$, and both tend to zero.  The equation error does not enter the information.  %
\end{proof}

\begin{proof}[Proof of Theorem~\ref{th:elstr_bounds}]
(a) An inflation can only lower the information, so
\begin{equation}
\mathbf{Y}_j(k) \preceq \pi_{\mathrm{T}}\bar{\lambda}\,\mathbf{Y}_j(k-1) + (1-\pi_{\mathrm{T}})\bar{\lambda}_{\mathrm{r}}\,\mathbf{Y}_{j-1}(k) + \bm{\psi}\bm{\psi}^T/\sigma^2,
\label{eq:info_rec_upper}
\end{equation}
with both priors from node $(j-1,1)$ at $k = 1$ and $\pi_{\mathrm{T}} = 1$ in repetition 0.  At node $(0,1)$, $\mathbf{Y} = \mathbf{I}/p_0 + \bm{\psi}\bm{\psi}^T/\sigma^2 \preceq \bar{Y}\mathbf{I}$.  If the nodes of both priors are below $\bar{Y}\mathbf{I}$, Equation~\ref{eq:info_rec_upper} yields $\mathbf{Y}_j(k) \preceq (\bar{\lambda}_{\max}\bar{Y} + \bar{\psi}^2/\sigma^2)\mathbf{I}$, and $\bar{\lambda}_{\max}\bar{Y} + \bar{\psi}^2/\sigma^2 = \bar{\lambda}_{\max}/p_0 + \bar{\psi}^2/(\sigma^2(1-\bar{\lambda}_{\max})) \le \bar{Y}$.  The weights enter only as a convex combination, so no bound on them is needed.

(b) By (a), $\mathbf{I} \preceq \bar{Y}\bm{\Sigma}_j(k-1)$, so $\bm{\Sigma}_j(k-1)/\bar{\lambda} + q_t\mathbf{I} \preceq (1/\bar{\lambda} + q_t\bar{Y})\,\bm{\Sigma}_j(k-1)$, and inverting yields $\mathbf{Y}_T \succeq \bar{\lambda}'\mathbf{Y}_j(k-1)$.  For $k \ge 2$ the time prior is node $(j,k-1)$.  Dropping the repetition prior, which is positive semidefinite, $\mathbf{Y}_j(k) \succeq \underline{\pi}_{\mathrm{T}}\bar{\lambda}'\,\mathbf{Y}_j(k-1) + \bm{\psi}_j(k)\bm{\psi}_j^T(k)/\sigma^2$, also in repetition 0.  For $k \ge N_0$, the steps back to $k - N_0 + 1 \ge 1$ stay along time within repetition $j$, and $N_0 - 1$ of them yield $\mathbf{Y}_j(k) \succeq \sigma^{-2}(\underline{\pi}_{\mathrm{T}}\bar{\lambda}')^{N_0-1}\sum_{a=0}^{N_0-1}\bm{\psi}_j(k-a)\bm{\psi}_j^T(k-a) \succeq \underline{Y}\mathbf{I}$.

(c) Without the inflations, $\mathbf{Y}$ and $\mathbf{Z} = \mathbf{Y}\hat{\bm{\Theta}}$ obey the same linear recursion.  The forgetting multiplies both by $\bar{\lambda}$ or $\bar{\lambda}_{\mathrm{r}}$, the fusion reads $\mathbf{Z}_F = \pi_{\mathrm{T}}\mathbf{Z}_T + (1-\pi_{\mathrm{T}})\mathbf{Z}_R$, and the measurement adds $\bm{\psi}\mathbf{v}^T/\sigma^2$ to $\mathbf{Z}$ where it adds $\bm{\psi}\bm{\psi}^T/\sigma^2$ to $\mathbf{Y}$.  The initial estimate enters once, as the prior $(\hat{\bm{\Theta}}_0, p_0\mathbf{I})$ of node $(0,1)$.  With $\bm{\psi}_{im} = \bm{\psi}_i(m)$, unrolling yields
\begin{align*}
\mathbf{Y}_j(k) &= \frac{\varpi_j(k)}{p_0}\mathbf{I} + \frac{1}{\sigma^2}\sum_{(i,m)} \varsigma_{jk}(i,m)\,\bm{\psi}_{im}\bm{\psi}_{im}^T,\\
\mathbf{Z}_j(k) &= \frac{\varpi_j(k)}{p_0}\hat{\bm{\Theta}}_0 + \frac{1}{\sigma^2}\sum_{(i,m)} \varsigma_{jk}(i,m)\,\bm{\psi}_{im}\mathbf{v}_i^T(m),
\end{align*}
where $\varsigma_{jk}(i,m)$ and $\varpi_j(k)$ are the sums of the products of the weights of the steps of a path.  The sums run over the monotone paths of the lattice to node $(j,k)$ from node $(i,m)$, or from the prior of node $(0,1)$.  These are $\pi_{\mathrm{T}}\bar{\lambda}$ along time, $(1-\pi_{\mathrm{T}})\bar{\lambda}_{\mathrm{r}}$ across the repetitions, $\pi_{\mathrm{T}}\bar{\lambda} + (1-\pi_{\mathrm{T}})\bar{\lambda}_{\mathrm{r}}$ into a node $(j,1)$, and $\bar{\lambda}$ along time in repetition 0, with $\varsigma_{jk}(j,k) = 1$ and $\varpi_0(1) = 1$.  Substituting $\mathbf{v}_i(m) = \bm{\Theta}_i^T(m)\bm{\psi}_{im} + \mathbf{w}_i(m)$ and subtracting $\mathbf{Z}_j(k)$ from $\mathbf{Y}_j(k)\bm{\Theta}_j(k)$, with $\tilde{\bm{\Theta}} = \bm{\Theta}_j(k) - \hat{\bm{\Theta}}_j(k)$,
\begin{multline*}
\mathbf{Y}_j(k)\,\tilde{\bm{\Theta}} = \frac{\varpi_j(k)}{p_0}\left(\bm{\Theta}_j(k) - \hat{\bm{\Theta}}_0\right)\\
+ \frac{1}{\sigma^2}\sum_{(i,m)} \varsigma_{jk}(i,m)\,\bm{\psi}_{im}\big(\bm{\psi}_{im}^T\Delta\bm{\Theta}_{im} - \mathbf{w}_i^T(m)\big).
\end{multline*}
The weights of the steps into every node sum to at most $\bar{\lambda}_{\max}$, and every path from node $(0,1)$ to node $(j,k)$ has $j+k-1$ steps, so induction over the nodes yields $\varpi_j(k) \le \bar{\lambda}_{\max}^{\,j+k-1}$.  Likewise, the total weight of the data in a node is at most 1 plus $\bar{\lambda}_{\max}$ times the larger total weight of the nodes of its priors, so it is at most $1/(1-\bar{\lambda}_{\max})$.  With $\|\bm{\psi}\bm{\psi}^T\| \le \bar{\psi}^2$ and $\|\bm{\psi}\mathbf{w}^T\| \le \bar{\psi}\bar{w}$, Equation~\ref{eq:err_bound} follows, and the data add a positive semidefinite sum to the information, so $\mathbf{Y}_j(k) \succeq \varpi_j(k)\mathbf{I}/p_0$.

(d) Under the assumptions of Proposition~\ref{prop:kernel}, on a lattice without boundaries, $\varsigma_{jk}(j-b,k-a) = \varsigma(a,b)$ of Equation~\ref{eq:kernel}, and $\|\bm{\Theta}_{j-b}(k-a) - \bm{\Theta}_j(k)\| \le a\Delta_t + b\Delta_r$.  As in the proof of Proposition~\ref{prop:kernel}, $\sum_{a,b} a\,\varsigma(a,b) = x/(1-x-y)^2$ and $\sum_{a,b} b\,\varsigma(a,b) = y/(1-x-y)^2$.
\end{proof}

\begin{proof}[Proof of Corollary~\ref{cor:early}]
Without the inflations, the unrolling in the proof of Theorem~\ref{th:elstr_bounds}c yields, for a unit $\bm{\xi}$,
\begin{equation*}
\bm{\xi}^T\mathbf{Y}_j(k)\,\bm{\xi} = \frac{\varpi_j(k)}{p_0} + \frac{1}{\sigma^2}\sum_{(i,m)} \varsigma_{jk}(i,m)\,(\bm{\xi}^T\bm{\psi}_i(m))^2,
\end{equation*}
where the sum runs over the nodes with $i \le j$ and $m \le k$, since data reach a node only along monotone paths of the lattice.  The first term is at most $\bar{\lambda}_{\max}^{\,j+k-1}/p_0$, which tends to zero.  A monotone path from node $(i,m)$ to node $(j,k)$ has $k - m$ steps along time and $j - i$ steps across the repetitions, a step into a node $(i',1)$ counted as one step across with its combined weight.  There are at most $\binom{j-i+k-m}{k-m}$ such paths, and the weight of every step is at most $\bar{\lambda}_{\max}$, so $\varsigma_{jk}(i,m) \le g_m(j-i)$ with $g_m(t) = \binom{t+k-m}{k-m}\bar{\lambda}_{\max}^{\,t+k-m}$.  For a unit $\bm{\xi}$ orthogonal to $\bm{\psi}^*(m)$, $(\bm{\xi}^T\bm{\psi}_i(m))^2 \le \|\bm{\psi}_i(m) - \bm{\psi}^*(m)\|^2$, as in the proof of Proposition~\ref{prop:lstr_info}c.  So, for each $m \le k$, the sum over $i$ is at most the convolution, at $j$, of the sequence $g_m$ with the sequence $\|\bm{\psi}_i(m) - \bm{\psi}^*(m)\|^2$.  The sequence $g_m$ is a polynomial in $t$ times $\bar{\lambda}_{\max}^{\,t}$ and so summable, and the second sequence tends to zero as $i$ grows.  The convolution of a summable sequence with one that tends to zero tends to zero, and so does the finite sum over $m = 1, \ldots, k$.  With the inflations, the information obeys Equation~\ref{eq:info_rec_upper}, whose right side is the recursion without the inflations, with the same weights and regressors, and is monotone in the information of the priors.  By induction over the nodes, the information with the inflations is at most that without them, and $\bm{\xi}^T\mathbf{Y}_j(k)\,\bm{\xi}$ tends to zero as well.  The vectors $\bm{\psi}^*(1), \ldots, \bm{\psi}^*(k)$ span at most $k$ dimensions, so at least $n_\psi - k$ orthonormal directions $\bm{\xi}$ are orthogonal to all of them.  %
\end{proof}

\begin{proof}[Proof of Lemma~\ref{lem:lyap}]
(a) Let $\mathbf{E}_X = \mathbf{Y}_X\tilde{\bm{\Theta}}_X$ for $X \in \{T, R\}$.  Both priors are measured from the same $\bm{\Theta}$, so subtracting Equation~\ref{eq:ci_theta}, multiplied by $\mathbf{Y}_F$, from $\mathbf{Y}_F\bm{\Theta} = \pi_{\mathrm{T}}\mathbf{Y}_T\bm{\Theta} + (1-\pi_{\mathrm{T}})\mathbf{Y}_R\bm{\Theta}$ yields $\mathbf{Y}_F\tilde{\bm{\Theta}}_F = \pi_{\mathrm{T}}\mathbf{E}_T + (1-\pi_{\mathrm{T}})\mathbf{E}_R$.  With $\mathbf{Y}_X\mathbf{D}_X = \mathbf{E}_X - \mathbf{Y}_X\tilde{\bm{\Theta}}_F$, expanding the two terms of $G$ yields
\begin{align*}
G ={}& \pi_{\mathrm{T}}\tr(\mathbf{E}_T^T\mathbf{Y}_T^{-1}\mathbf{E}_T) + (1-\pi_{\mathrm{T}})\tr(\mathbf{E}_R^T\mathbf{Y}_R^{-1}\mathbf{E}_R)\\
&- 2\tr\big(\tilde{\bm{\Theta}}_F^T[\pi_{\mathrm{T}}\mathbf{E}_T + (1-\pi_{\mathrm{T}})\mathbf{E}_R]\big) + \tr(\tilde{\bm{\Theta}}_F^T\mathbf{Y}_F\tilde{\bm{\Theta}}_F)\\
={}& \pi_{\mathrm{T}}V_T + (1-\pi_{\mathrm{T}})V_R - V_F,
\end{align*}
which is Equation~(13) of~\cite{r-m:hurley-2002} at the parameters of the node.
(b) In information form the update is $\mathbf{Y} = \mathbf{Y}_p + \bm{\psi}\bm{\psi}^T/\sigma^2$ and $\mathbf{Y}\hat{\bm{\Theta}} = \mathbf{Y}_p\hat{\bm{\Theta}}_p + \bm{\psi}\mathbf{v}^T/\sigma^2$, so $\mathbf{Y}\tilde{\bm{\Theta}} = \mathbf{Y}_p\tilde{\bm{\Theta}}_p - \bm{\psi}\mathbf{w}^T/\sigma^2$.  By the matrix inversion lemma (Lemma~3.3.4 of~\cite{r-m:goodwin-1984}), $\mathbf{Y}^{-1} = \bm{\Sigma}_p - \bm{\Sigma}_p\bm{\psi}\bm{\psi}^T\bm{\Sigma}_p/(\sigma^2 + \bm{\psi}^T\bm{\Sigma}_p\bm{\psi})$.  With $\mathbf{w} = \mathbf{0}$, $V = \tr(\tilde{\bm{\Theta}}_p^T\mathbf{Y}_p\mathbf{Y}^{-1}\mathbf{Y}_p\tilde{\bm{\Theta}}_p)$, which is the identity since $\mathbf{v} - \hat{\bm{\Theta}}_p^T\bm{\psi} = \tilde{\bm{\Theta}}_p^T\bm{\psi}$.  In general, for matrices $\mathbf{A}$ and $\mathbf{B}$ and $\mathbf{M} \succeq \mathbf{0}$, $\tr((\mathbf{A}+\mathbf{B})^T\mathbf{M}(\mathbf{A}+\mathbf{B})) \le (1+\zeta)\tr(\mathbf{A}^T\mathbf{M}\mathbf{A}) + (1+1/\zeta)\tr(\mathbf{B}^T\mathbf{M}\mathbf{B})$.  With $\mathbf{A} = \mathbf{Y}_p\tilde{\bm{\Theta}}_p$, $\mathbf{B} = -\bm{\psi}\mathbf{w}^T/\sigma^2$, and $\mathbf{M} = \mathbf{Y}^{-1}$, the first trace is at most $V_p$, and the second is $\|\mathbf{w}\|^2\bm{\psi}^T\mathbf{Y}^{-1}\bm{\psi}/\sigma^4 \le \bar{w}^2/\sigma^2$, since $\bm{\psi}^T\mathbf{Y}^{-1}\bm{\psi} = \sigma^2\bm{\psi}^T\bm{\Sigma}_p\bm{\psi}/(\sigma^2 + \bm{\psi}^T\bm{\Sigma}_p\bm{\psi}) < \sigma^2$.
(c) $\mathbf{Y}_X \preceq \bar{\lambda}_X\mathbf{Y}'$, and the estimate is carried, so $\tilde{\bm{\Theta}}_X = \tilde{\bm{\Theta}}' + \Delta\bm{\Theta}$.  Hence $V_X \le \bar{\lambda}_X\tr((\tilde{\bm{\Theta}}' + \Delta\bm{\Theta})^T\mathbf{Y}'(\tilde{\bm{\Theta}}' + \Delta\bm{\Theta}))$, which is $\bar{\lambda}_X V'$ if $\Delta\bm{\Theta} = \mathbf{0}$.  In general, the inequality of part (b) with $\zeta = \eta$ and $\tr(\Delta\bm{\Theta}^T\mathbf{Y}'\Delta\bm{\Theta}) \le \|\mathbf{Y}'\|\,\|\Delta\bm{\Theta}\|_F^2 \le \bar{Y}\|\Delta\bm{\Theta}\|_F^2$, by Theorem~\ref{th:elstr_bounds}a, yield Equation~\ref{eq:lyap_forget}.
(d) For each column $\tilde{\bm{\theta}}_l$ of $\tilde{\bm{\Theta}}_p$, the Cauchy--Schwarz inequality in the inner product of $\mathbf{Y}_p$ yields $(\tilde{\bm{\theta}}_l^T\bm{\psi})^2 \le (\tilde{\bm{\theta}}_l^T\mathbf{Y}_p\tilde{\bm{\theta}}_l)(\bm{\psi}^T\mathbf{Y}_p^{-1}\bm{\psi})$, and summing over the columns yields the bound.
\end{proof}

\begin{proof}[Proof of Theorem~\ref{th:track}]
Let $\bar{\lambda}_\Delta = (1+\bar{\lambda}_{\max})/2$ and $\zeta = (1-\bar{\lambda}_\Delta)/(2\bar{\lambda}_\Delta) = (1-\bar{\lambda}_{\max})/(2(1+\bar{\lambda}_{\max}))$, so that $(1+\zeta)\bar{\lambda}_\Delta = \bar{\lambda}_w$, $1/(1-\bar{\lambda}_w) = 4/(1-\bar{\lambda}_{\max})$, and $1 + 1/\zeta = (3+\bar{\lambda}_{\max})/(1-\bar{\lambda}_{\max})$.
(a) The prior of node $(0,1)$ is the initial estimate with the information $\mathbf{I}/p_0$, so its error quadratic is $V_{\mathrm{init}}$, and the measurement only lowers it (Lemma~\ref{lem:lyap}b).  In repetition 0, Lemma~\ref{lem:lyap}c yields $V_0(k) \le \bar{\lambda}V_0(k-1)$.  For $j \ge 1$, Lemma~\ref{lem:lyap}a and c yield $V_F \le \pi_{\mathrm{T}}\bar{\lambda}V_j(k-1) + (1-\pi_{\mathrm{T}})\bar{\lambda}_{\mathrm{r}}V_{j-1}(k) \le \bar{\lambda}_{\max}\max\{V_j(k-1), V_{j-1}(k)\}$, with both priors from node $(j-1,1)$ at $k = 1$, and the measurement lowers $V_F$ to $V_j(k)$.  Every path of the lattice from node $(0,1)$ to node $(j,k)$ has $j+k-1$ steps, so $V_j(k) \le \bar{\lambda}_{\max}^{\,j+k-1}V_{\mathrm{init}}$.  The model of the law at node $(j,k+1)$ fuses priors from nodes $(j,k)$ and $(j-1,k+1)$, both $j+k-1$ steps from node $(0,1)$, so the same argument yields $V_{\mathrm{c}} \le \bar{\lambda}_{\max}^{\,j+k}V_{\mathrm{init}}$.  Its information is at least $\underline{\pi}_{\mathrm{T}}$ times that of its time prior.  By Theorem~\ref{th:elstr_bounds}b and its proof, the information of the time prior is at least $\bar{\lambda}'\mathbf{Y}_j(k) \succeq \bar{\lambda}'\underline{Y}\mathbf{I}$ for $k \ge N_0$.  Thus $\bm{\psi}^T\bm{\Sigma}_{\mathrm{c}}\bm{\psi} \le \bar{\Gamma}$, and Lemma~\ref{lem:lyap}d yields (a), since $\mathbf{p} = \tilde{\mathbf{p}}$.

(b) Lemma~\ref{lem:lyap}c with $\eta = (1-\bar{\lambda}_X)/(2\bar{\lambda}_X)$ yields, for a prior whose parameters change by at most $\Delta_X$ in the Frobenius norm,
\begin{equation*}
V_X \le \frac{1+\bar{\lambda}_X}{2}V' + \frac{\bar{\lambda}_X(1+\bar{\lambda}_X)}{1-\bar{\lambda}_X}\bar{Y}\Delta_X^2 \le \bar{\lambda}_\Delta V' + V_{\Delta,X},  %
\end{equation*}
with $V_{\Delta,X} = \bar{\lambda}_{\max}(1+\bar{\lambda}_{\max})\bar{Y}\Delta_X^2/(1-\bar{\lambda}_{\max})$, since both coefficients grow with $\bar{\lambda}_X \le \bar{\lambda}_{\max}$.  By Assumption~\ref{ass:slow}, the time prior of a node $(j,k)$ with $k \ge 2$ has $\Delta_X = \Delta_t$, yielding $V_{\Delta,\mathrm{t}}$, and the repetition prior and both priors of a node $(j,1)$ have $\Delta_X = \Delta_r$, yielding $V_{\Delta,\mathrm{r}}$.  By Lemma~\ref{lem:lyap}a, the fused prior of a node obeys $V_F \le \bar{\lambda}_\Delta\max\{V', V''\} + V_{\Delta,F}$ over the nodes of its priors, where $V_{\Delta,F}$ is $V_{\Delta,\mathrm{t}}$ in repetition 0, $V_{\Delta,\mathrm{r}}$ at $k = 1$, and $\pi_{\mathrm{T}}V_{\Delta,\mathrm{t}} + (1-\pi_{\mathrm{T}})V_{\Delta,\mathrm{r}} \le \bar{\pi}_{\mathrm{T}}V_{\Delta,\mathrm{t}} + (1-\underline{\pi}_{\mathrm{T}})V_{\Delta,\mathrm{r}}$ elsewhere.  Lemma~\ref{lem:lyap}b, with $E_w = (1+1/\zeta)\bar{w}^2/\sigma^2$, then yields $V_j(k) \le \bar{\lambda}_w\max\{V', V''\} + (1+\zeta)V_{\Delta,F} + E_w$.  Let
\begin{equation*}
\begin{gathered}
H = (1+\zeta)\big[\bar{\pi}_{\mathrm{T}}V_{\Delta,\mathrm{t}} + (1-\underline{\pi}_{\mathrm{T}})V_{\Delta,\mathrm{r}}\big] + E_w,\\
H_{\mathrm{t}} = (1+\zeta)(1-\bar{\pi}_{\mathrm{T}})V_{\Delta,\mathrm{t}}, \qquad H_{\mathrm{r}} = (1+\zeta)\underline{\pi}_{\mathrm{T}}V_{\Delta,\mathrm{r}}.
\end{gathered}
\end{equation*}
We show by induction over the nodes that
\begin{equation}
V_j(k) \le (1+\zeta)\bar{\lambda}_w^{\,j+k-1}V_{\mathrm{init}} + \frac{\bar{\lambda}_w^{\,j}H_{\mathrm{t}} + \bar{\lambda}_w^{\,k-1}H_{\mathrm{r}} + H}{1-\bar{\lambda}_w}.
\label{eq:app_vnode}
\end{equation}
At node $(0,1)$, $V \le (1+\zeta)V_{\mathrm{init}} + E_w$, below the right side.  For the other nodes, the larger of the right sides of the nodes of the two priors is at most the sum of the larger of their terms.  Since $\bar{\lambda}_w H/(1-\bar{\lambda}_w) + H = H/(1-\bar{\lambda}_w)$, $\bar{\lambda}_w$ times that sum plus $(1+\zeta)V_{\Delta,F} + E_w$ is at most the right side of Equation~\ref{eq:app_vnode} at node $(j,k)$ if $(1+\zeta)V_{\Delta,F} + E_w$ is at most $H_{\mathrm{t}} + H$ in repetition 0, $H_{\mathrm{r}} + H$ at $k = 1$, and $H$ elsewhere.  It is, in each case.  In repetition 0 the only prior is node $(0,k-1)$, whose term in $H_{\mathrm{t}}$ has $\bar{\lambda}_w^{\,0}$.  At $k = 1$ the only prior is node $(j-1,1)$, whose term in $H_{\mathrm{r}}$ has $\bar{\lambda}_w^{\,0}$.  Elsewhere, the larger term in $H_{\mathrm{t}}$ is that of node $(j-1,k)$, $\bar{\lambda}_w^{\,j-1}H_{\mathrm{t}}$, and the larger term in $H_{\mathrm{r}}$ is that of node $(j,k-1)$, $\bar{\lambda}_w^{\,k-2}H_{\mathrm{r}}$.

The model of the law at node $(j,k+1)$, $j \ge 1$, fuses the priors from nodes $(j,k)$ and $(j-1,k+1)$, so $V_{\mathrm{c}} \le \bar{\lambda}_\Delta$ times the larger of their bounds plus $\bar{\pi}_{\mathrm{T}}V_{\Delta,\mathrm{t}} + (1-\underline{\pi}_{\mathrm{T}})V_{\Delta,\mathrm{r}}$.  With $(1+\zeta)\bar{\lambda}_\Delta = \bar{\lambda}_w$, the terms of Equation~\ref{eq:app_vnode} yield $\bar{\lambda}_w^{\,j+k}V_{\mathrm{init}}$, $\bar{\lambda}_w^{\,j}(1-\bar{\pi}_{\mathrm{T}})V_{\Delta,\mathrm{t}}/(1-\bar{\lambda}_w)$, $\bar{\lambda}_w^{\,k}\underline{\pi}_{\mathrm{T}}V_{\Delta,\mathrm{r}}/(1-\bar{\lambda}_w)$, and $\bar{\lambda}_w[\bar{\pi}_{\mathrm{T}}V_{\Delta,\mathrm{t}} + (1-\underline{\pi}_{\mathrm{T}})V_{\Delta,\mathrm{r}}]/(1-\bar{\lambda}_w) + \bar{\lambda}_\Delta E_w/(1-\bar{\lambda}_w)$, and the added term brings the coefficient of $\bar{\pi}_{\mathrm{T}}V_{\Delta,\mathrm{t}} + (1-\underline{\pi}_{\mathrm{T}})V_{\Delta,\mathrm{r}}$ to $1/(1-\bar{\lambda}_w)$.  In repetition 0 the model is the time prior of node $(0,k)$, and the same count yields the coefficient $1/(1-\bar{\lambda}_w)$ for $V_{\Delta,\mathrm{t}}$, which is the case $j = 0$ of Equation~\ref{eq:track_b}.  Finally, $V_{\Delta,X}/(1-\bar{\lambda}_w) = \gamma_\Delta\bar{Y}\Delta_X^2$ and $\bar{\lambda}_\Delta(1+1/\zeta)/(1-\bar{\lambda}_w) = \gamma_w$, which is Equation~\ref{eq:track_b}.  No excitation has been used.  Under Assumption~\ref{ass:pe_time}, $\bm{\psi}^T\bm{\Sigma}_{\mathrm{c}}\bm{\psi} \le \bar{\Gamma}$ for $k \ge N_0$ as in (a), and $\mathbf{p} = \tilde{\mathbf{p}} + \mathbf{w}$ with $\|\tilde{\mathbf{p}}\|^2 \le \bar{\Gamma}V_{\mathrm{c}}$ by Lemma~\ref{lem:lyap}d.

(c) The LSTR updates node $k$ across the repetitions only, from its seed, whose error quadratic against $\bm{\Theta}_0(k)$ is $V_{\mathrm{s}}(k)$, with the forgetting $\bar{\lambda}_{\mathrm{r}}$ and no inflation.  Its information is at most $\bar{Y}$, since that of its seed, the information of the STR, is at most $\bar{Y}$ by Theorem~\ref{th:elstr_bounds}a, and $\bar{\lambda}_{\mathrm{r}}\bar{Y} + \bar{\psi}^2/\sigma^2 \le \bar{Y}$.  The argument of (b), with the constants at $\bar{\lambda}_{\mathrm{r}}$ and a single prior with the change $\Delta_r$, yields $V_{\mathrm{L},j}(k) \le \bar{\lambda}_w^{\,j}V_{\mathrm{s}}(k) + [(1+\zeta)V_{\Delta,\mathrm{r}} + E_w]/(1-\bar{\lambda}_w)$, and for its model at node $(j,k+1)$, the repetition prior of node $(j-1,k+1)$, $V_{\mathrm{c}} \le \bar{\lambda}_w^{\,j}V_{\mathrm{s}}(k+1) + \gamma_\Delta\bar{Y}\Delta_r^2 + \gamma_w\bar{w}^2/\sigma^2$.  By Proposition~\ref{prop:lstr_info}a, keeping only the repetitions $j - N_{\mathrm{r}}$ to $j-1$, its information is $\bar{\lambda}_{\mathrm{r}}\mathbf{Y}_{\mathrm{L},j-1}(k+1) \succeq \sigma^{-2}\bar{\lambda}_{\mathrm{r}}^{\,N_{\mathrm{r}}}\sum_{b=1}^{N_{\mathrm{r}}}\bm{\psi}_{j-b}(k+1)\bm{\psi}_{j-b}^T(k+1) \succeq (\alpha_{\mathrm{r}}\bar{\lambda}_{\mathrm{r}}^{\,N_{\mathrm{r}}}/\sigma^2)\mathbf{I}$, so $\bm{\psi}^T\bm{\Sigma}_{\mathrm{c}}\bm{\psi} \le \bar{\Gamma}_{\mathrm{L}}$, and Lemma~\ref{lem:lyap}d yields Equation~\ref{eq:track_lstr}.

(d) With exact data and constant parameters, Lemma~\ref{lem:lyap}b and c yield $V_{\mathrm{L},j}(k) \le \bar{\lambda}_{\mathrm{r}}^{\,j}V_{\mathrm{s}}(k)$.  The model of the law at node $(j,k+1)$ is the repetition prior of node $(j-1,k+1)$.  Its error quadratic is at most $\bar{\lambda}_{\mathrm{r}}^{\,j}V_{\mathrm{s}}(k+1)$, and its information is at least $\bar{\lambda}_{\mathrm{r}}^{\,j}\mathbf{Y}_0(k+1)$ by Proposition~\ref{prop:lstr_info}a.  Thus $\bm{\psi}^T\bm{\Sigma}_{\mathrm{c}}\bm{\psi} \le \|\bm{\Sigma}_0(k+1)\|\,\bar{\psi}^2\bar{\lambda}_{\mathrm{r}}^{-j}$.  Lemma~\ref{lem:lyap}d then yields the bound, in which the powers of $\bar{\lambda}_{\mathrm{r}}$ cancel.  The last statement follows from Proposition~\ref{prop:lstr_info}b, since that model is the estimate of node $(j-1,k+1)$ and the parameters are constant.
\end{proof}

\begin{proof}[Proof of Corollary~\ref{cor:helstr}]
The blend is linear in the estimates, so $\mathbf{v} - \hat{\bm{\Theta}}_{\mathrm{H}}^T\bm{\psi} = (1-\beta)(\mathbf{v} - \hat{\bm{\Theta}}_{\mathrm{S}}^T\bm{\psi}) + \beta(\mathbf{v} - \hat{\bm{\Theta}}_{\mathrm{E}}^T\bm{\psi})$, and $\|\mathbf{p}_{\mathrm{H}}\| \le (1-\beta)\|\mathbf{p}_{\mathrm{S}}\| + \beta\|\mathbf{p}_{\mathrm{E}}\| \le \max\{\|\mathbf{p}_{\mathrm{S}}\|, \|\mathbf{p}_{\mathrm{E}}\|\}$.  The restarted STR is the ELSTR with $\pi_{\mathrm{T}} = 1$ along one trip, started from $(\hat{\bm{\Theta}}_0, p_0\mathbf{I})$ at $k = 1$, without inflation.  Its model of node $(j,k+1)$ is its estimate of node $(j,k)$, and we take for it the information $\bar{\lambda}\mathbf{Y}_{\mathrm{S},j}(k)$ of its prior at node $(j,k+1)$.  The argument of Theorem~\ref{th:track}b along time only, from $V_{\mathrm{S},j}(1) \le (1+\zeta)\bar{V}_{\mathrm{init}} + E_w$ with the change $\Delta_t$, yields $V_{\mathrm{S},j}(k) \le (1+\zeta)\bar{\lambda}_w^{\,k-1}\bar{V}_{\mathrm{init}} + [(1+\zeta)V_{\Delta,\mathrm{t}} + E_w]/(1-\bar{\lambda}_w)$, and its model has $V \le \bar{\lambda}_w^{\,k}\bar{V}_{\mathrm{init}} + \gamma_\Delta\bar{Y}\Delta_t^2 + \gamma_w\bar{w}^2/\sigma^2$.  As in the proof of Theorem~\ref{th:elstr_bounds}b with $\pi_{\mathrm{T}} = 1$ and no inflation, its information for $k \ge N_0$ is at least $\alpha_0\bar{\lambda}^{N_0}/\sigma^2 \ge \underline{\pi}_{\mathrm{T}}\bar{\lambda}'\underline{Y}$, so $\bm{\psi}^T\bm{\Sigma}\bm{\psi} \le \bar{\Gamma}$, and Lemma~\ref{lem:lyap}d yields Equation~\ref{eq:track_str}.  From repetition 5 on, $\beta = 1$.
\end{proof}

\begin{proof}[Proof of Proposition~\ref{prop:exact}]
(a) Without the inflations, the unrolled sums of the proof of Theorem~\ref{th:elstr_bounds}c, with $\Delta\bm{\Theta}_{im} = \mathbf{0}$ and $\mathbf{w} = \mathbf{0}$, yield $\mathbf{Y}_j(k)\tilde{\bm{\Theta}}_j(k) = \varpi_j(k)\tilde{\bm{\Theta}}_{\mathrm{init}}/p_0$, and $\varpi$ obeys the stated recursion.  If $\bar{\lambda} = \bar{\lambda}_{\mathrm{r}}$, the two weights into every node sum to $\bar{\lambda}$, also at $k = 1$ and in repetition 0, so induction yields $\varpi_j(k) = \bar{\lambda}^{\,j+k-1}$.  With the inflations, let $\mathbf{E} = \mathbf{Y}\tilde{\bm{\Theta}}$ for a node or a prior.  The forgetting and the inflation carry the estimate, and with constant parameters $\tilde{\bm{\Theta}}_X = \tilde{\bm{\Theta}}'$, so $\mathbf{E}_X = \bar{\lambda}_X(\mathbf{I} + \bar{\lambda}_Xq_X\mathbf{Y}')^{-1}\mathbf{E}'$ and $\|\mathbf{E}_X\|_F \le \bar{\lambda}_X\|\mathbf{E}'\|_F$, since $\|(\mathbf{I} + \bar{\lambda}_Xq_X\mathbf{Y}')^{-1}\| \le 1$.  The fusion yields $\mathbf{E}_F = \pi_{\mathrm{T}}\mathbf{E}_T + (1-\pi_{\mathrm{T}})\mathbf{E}_R$, as in the proof of Lemma~\ref{lem:lyap}a, and the measurement with exact data leaves $\mathbf{E}$ unchanged, as in the proof of Lemma~\ref{lem:lyap}b.  So $\|\mathbf{E}_j(k)\|_F \le \pi_{\mathrm{T}}\bar{\lambda}\|\mathbf{E}_j(k-1)\|_F + (1-\pi_{\mathrm{T}})\bar{\lambda}_{\mathrm{r}}\|\mathbf{E}_{j-1}(k)\|_F$, and induction over the nodes from $\|\mathbf{E}_0(1)\|_F = \|\tilde{\bm{\Theta}}_{\mathrm{init}}\|_F/p_0$ yields (a).
(b) The model of the law fuses priors from nodes $(j,k)$ and $(j-1,k+1)$, so the same argument yields $\mathbf{Y}_{\mathrm{c}}\tilde{\bm{\Theta}}_{\mathrm{c}} = \varpi_{\mathrm{c}}\tilde{\bm{\Theta}}_{\mathrm{init}}/p_0$ without the inflations, and $\|\mathbf{Y}_{\mathrm{c}}\tilde{\bm{\Theta}}_{\mathrm{c}}\|_F \le \varpi_{\mathrm{c}}\|\tilde{\bm{\Theta}}_{\mathrm{init}}\|_F/p_0$ with them, with $\varpi_{\mathrm{c}} = \pi_{\mathrm{T}}\bar{\lambda}\varpi_j(k) + (1-\pi_{\mathrm{T}})\bar{\lambda}_{\mathrm{r}}\varpi_{j-1}(k+1) \le \bar{\lambda}_{\max}^{\,j+k}$.  Then $\mathbf{p} = \tilde{\bm{\Theta}}_{\mathrm{c}}^T\bm{\psi} = (\mathbf{Y}_{\mathrm{c}}\tilde{\bm{\Theta}}_{\mathrm{c}})^T\bm{\Sigma}_{\mathrm{c}}\bm{\psi}$, which is Equation~\ref{eq:exact_p}, and $\|\mathbf{A}^T\mathbf{x}\| \le \|\mathbf{A}\|_F\|\mathbf{x}\|$ yields the bound.  For $k \ge N_0$, $\mathbf{Y}_{\mathrm{c}} \succeq \underline{\pi}_{\mathrm{T}}\bar{\lambda}'\mathbf{Y}_j(k) \succeq \underline{\pi}_{\mathrm{T}}\bar{\lambda}'\underline{Y}\mathbf{I}$, as in the proof of Theorem~\ref{th:track}a, so $\|\bm{\Sigma}_{\mathrm{c}}\bm{\psi}\| \le \bar{\psi}/(\underline{\pi}_{\mathrm{T}}\bar{\lambda}'\underline{Y})$.
(c) The LSTR updates node $k$ across the repetitions only, from its seed with the information $\mathbf{Y}_0(k)$, so the same unrolling applies with the single weight $\bar{\lambda}_{\mathrm{r}}$ per step.
\end{proof}

\begin{proof}[Proof of Lemma~\ref{lem:shortfall}]
(a) Setting the gradient of Equation~\ref{eq:gmv}, with the projected input gain, to zero yields $\hat{\mathbf{B}}_{1,\mathrm{p}}^T[\hat{\mathbf{B}}_{1,\mathrm{p}}\mathbf{u} - (\mathbf{v}_{\mathrm{des}} - \bm{\chi})] = -\mathbf{R}\mathbf{u} - \mathbf{W}(\mathbf{u} - \bar{\mathbf{u}}_j(k-1))$, with $\mathbf{W} = \rho\hat{\mathbf{B}}_{1,\mathrm{p}}^T\hat{\mathbf{B}}_{1,\mathrm{p}}$.  Multiplying by $\hat{\mathbf{B}}_{1,\mathrm{p}}^{-T}$ yields $\bm{\chi} + \hat{\mathbf{B}}_{1,\mathrm{p}}\mathbf{u} - \mathbf{v}_{\mathrm{des}} = -\varepsilon\bar{g}\hat{\mathbf{B}}_{1,\mathrm{p}}^{-T}\mathbf{u} - \rho\hat{\mathbf{B}}_{1,\mathrm{p}}(\mathbf{u} - \bar{\mathbf{u}}_j(k-1))$.  The projection changes only the input gain, so the model of the law predicts $\hat{\bm{\Theta}}_{\mathrm{c}}^T\bm{\psi}_j(k+1) = \bm{\chi} + \hat{\mathbf{B}}_1\bar{\mathbf{u}}$ for the applied input, and $\mathbf{s} = [\bm{\chi} + \hat{\mathbf{B}}_{1,\mathrm{p}}\mathbf{u} - \mathbf{v}_{\mathrm{des}}] + \hat{\mathbf{B}}_{1,\mathrm{p}}(\bar{\mathbf{u}} - \mathbf{u}) + (\hat{\mathbf{B}}_1 - \hat{\mathbf{B}}_{1,\mathrm{p}})\bar{\mathbf{u}}$.
(b) Where the clip does not bind, $\bar{\mathbf{u}} = \mathbf{u}$ with $|u_l| \le 1$, so $\|\mathbf{u}\| \le \sqrt{n}$ and $\|\mathbf{u} - \bar{\mathbf{u}}_j(k-1)\| \le 2\sqrt{n}$, and $\bar{g} = \|\hat{\mathbf{B}}_{1,\mathrm{p}}\|_F^2/n \le \|\hat{\mathbf{B}}_{1,\mathrm{p}}\|^2$ yields $\varepsilon\bar{g}\|\hat{\mathbf{B}}_{1,\mathrm{p}}^{-1}\| \le \varepsilon\|\hat{\mathbf{B}}_{1,\mathrm{p}}\|\kappa(\hat{\mathbf{B}}_{1,\mathrm{p}})$.
\end{proof}

\begin{proof}[Proof of Theorem~\ref{th:cert}]
We argue by induction over the nodes in the order of the lattice, trip by trip and sample by sample.  At the first sample of every trip, $|e_{l,i}(1)| \le \bar{e}_1 < \bar{e}$, and the regressors of the first samples hold the rest at the first point of the reference.  Suppose that the measured position stayed within $\bar{e}$ of the reference at every sample of the trips before trip $i$ and at every sample of trip $i$ up to sample $m$.  Here node $(i,m)$ is not after node $(j,k)$.  Then every node up to $(i,m+1)$ has a regressor formed from measured positions within $\bar{e}$, so $\|\bm{\psi}\| \le \bar{\psi}$ by Equation~\ref{eq:psibar} and $\|\mathbf{w}\| \le \bar{w}$ by hypothesis.  These are the assumptions of Theorem~\ref{th:track}b at every node whose data enter the model of the law of node $(i,m+1)$.  The part of its proof that bounds the error quadratic uses no excitation.  Since $\bar{\pi}_{\mathrm{T}} + (1-\bar{\pi}_{\mathrm{T}})\bar{\lambda}_w^{\,i} \le 1$ and $1-\underline{\pi}_{\mathrm{T}} + \underline{\pi}_{\mathrm{T}}\bar{\lambda}_w^{\,m} \le 1$, that model has $V_{\mathrm{c}} \le \bar{V}_{\mathrm{c}}$.  By Lemma~\ref{lem:lyap}d and (C1), $\|\tilde{\mathbf{p}}_i(m+1)\|^2 \le \bar{V}_{\mathrm{c}}\,\bm{\psi}^T\mathbf{Y}_{\mathrm{c}}^{-1}\bm{\psi} \le \bar{V}_{\mathrm{c}}\bar{\psi}^2/\underline{y}{}_{\mathrm{c}}$, and with the equation error, $\|\mathbf{p}_i(m+1)\| \le \bar{p}_{\mathrm{c}}$.  The gains lie in $(0, 1]$, so joint $l$ of Equation~\ref{eq:pos_rec} yields, with $p_l$, $s_l$, and $d_l$ those of node $(i,m+1)$,
\begin{equation*}
|e_{l,i}(m+1)| \le (1-c_l)\,|e_{l,i}(m)| + c_l\,\frac{T_s(|p_l| + |s_l|) + |d_l|}{c_l},
\end{equation*}
a convex combination of $|e_{l,i}(m)| < \bar{e}$ and of a quotient that (C2), (C3), and $|p_l| \le \|\mathbf{p}\|$ bound by the left side of Equation~\ref{eq:cert}, which is below $\bar{e}$.  So $|e_{l,i}(m+1)| < \bar{e}$.
\end{proof}

\begin{proof}[Proof of Corollary~\ref{cor:cert_exact}]
The corollary follows from Proposition~\ref{prop:exact}b with $\varpi_{\mathrm{c}} \le \bar{\lambda}_{\max}^{\,j+k}$.  By (C1), $\|\bm{\Sigma}_{\mathrm{c}}\bm{\psi}\| \le \bar{\psi}/\underline{y}{}_{\mathrm{c}}$.
\end{proof}

\begin{proof}[Proof of Theorem~\ref{th:window}]
As in the proof of Theorem~\ref{th:elstr_bounds}b, each prior obeys $\mathbf{Y}_X \succeq \bar{\lambda}'_X\mathbf{Y}'$, so $\mathbf{Y}_j(k) \succeq \pi_{\mathrm{T}}\bar{\lambda}'\mathbf{Y}_j(k-1) + (1-\pi_{\mathrm{T}})\bar{\lambda}'_{\mathrm{r}}\mathbf{Y}_{j-1}(k) + \bm{\psi}_j(k)\bm{\psi}_j^T(k)/\sigma^2$, with both priors from node $(j-1,1)$ at $k = 1$.  Expanding this inequality over the ancestors of node $(j,k)$ shows that $\mathbf{Y}_j(k)$ is at least $\sigma^{-2}$ times a sum of $\bm{\psi}\bm{\psi}^T$ over the ancestors.  Each term is weighted by the sum, over the paths from its ancestor to node $(j,k)$, of the products of the coefficients of their steps.  Every term is positive semidefinite.  For the node $(j-b, k-a)$ of the window, take the path of $b$ steps across the repetitions in column $k-a$ and then $a$ steps along time in repetition $j$.  A step across the repetitions into a node of a repetition $i \ge 1$ has the coefficient $(1-\pi_{\mathrm{T}})\bar{\lambda}'_{\mathrm{r}} \ge \underline{\pi}_{\mathrm{T}}\bar{\lambda}'_{\min}$ in a column $k-a \ge 2$, and $\pi_{\mathrm{T}}\bar{\lambda}' + (1-\pi_{\mathrm{T}})\bar{\lambda}'_{\mathrm{r}} \ge \bar{\lambda}'_{\min}$ in column 1.  A step along time has the coefficient $\pi_{\mathrm{T}}\bar{\lambda}' \ge \underline{\pi}_{\mathrm{T}}\bar{\lambda}'_{\min}$ in a repetition $j \ge 1$, and $\bar{\lambda} \ge \bar{\lambda}'$ in repetition 0, where the time prior has no inflation.  So the weight of that node is at least $(\underline{\pi}_{\mathrm{T}}\bar{\lambda}'_{\min})^{a+b}$, with $a \le N_0 - 1$ and $b \le N_{\mathrm{r}} - 1$, and dropping all the other ancestors yields Equation~\ref{eq:window_info}.
\end{proof}

\begin{proof}[Proof of Proposition~\ref{prop:noforget}]
(a) By Proposition~\ref{prop:exact}a, $\varpi_j(k) = 1$, so the unrolled information of Theorem~\ref{th:elstr_bounds}c is $\mathbf{I}/p_0$ plus a positive semidefinite sum, and so is that of every model of the law.  The argument of Theorem~\ref{th:track}a needs neither a bound on the weights nor one on the regressors.  It yields $V \le V_{\mathrm{init}}$ at every node and for every model of the law, with $\bar{\lambda}_{\max} = 1$.  Lemma~\ref{lem:lyap}d then yields $\|\mathbf{p}\|^2 \le (\bm{\psi}^T\bm{\Sigma}_{\mathrm{c}}\bm{\psi})V \le p_0\|\bm{\psi}\|^2V_{\mathrm{init}}$.  The corridor follows from the induction of the proof of Theorem~\ref{th:cert}, with this bound in place of $\bar{p}_{\mathrm{c}}$.  The induction starts at the first sample of every trip, where the error is that of the start at rest.
(b) With $\bar{\lambda}_{\mathrm{r}} = 1$, the model of the LSTR at node $(j,k)$ is the estimate of node $(j-1,k)$.  This estimate is also the prior of its update there, so the prediction error of Lemma~\ref{lem:lyap}b is $\mathbf{p}_j(k)$.  The lemma then yields $V_{\mathrm{L},j}(k) = V_{\mathrm{L},j-1}(k) - \|\mathbf{p}_j(k)\|^2/(\sigma^2 + \bm{\psi}_j^T(k)\bm{\Sigma}_{\mathrm{c}}\bm{\psi}_j(k))$.  Summing over $j$, with $V_{\mathrm{L},0}(k) = V_{\mathrm{s}}(k)$ and $V \ge 0$, yields the sum.  Without forgetting, the information of the LSTR only grows from that of its seed, which the STR built from $\mathbf{I}/p_0$, so $\bm{\Sigma}_{\mathrm{c}} \preceq p_0\mathbf{I}$, and with bounded regressors the denominators are bounded, so $\mathbf{p}_j(k) \to \mathbf{0}$.
(c) With $\bar{\lambda} = \bar{\lambda}_{\mathrm{r}} = 1$, the weight $\varsigma_{jk}(i,m)$ of the proof of Theorem~\ref{th:elstr_bounds}c is the probability that a walk backward from node $(j,k)$ visits node $(i,m)$.  The walk steps from $(i,m)$, $i \ge 1$, $m \ge 2$, to $(i,m-1)$ with the probability $\pi_{\mathrm{T}}$ and to $(i-1,m)$ otherwise, from $(i,1)$ to $(i-1,1)$, and from $(0,m)$ to $(0,m-1)$, until it reaches $(0,1)$.  It never returns to a column that it has left.  In a column $m \ge 2$ it leaves at every step with a probability of at least $\underline{\pi}_{\mathrm{T}}$, and surely in repetition 0.  The expected number of its visits there is thus at most $1/\underline{\pi}_{\mathrm{T}}$.  Then $\bm{\xi}^T\mathbf{Y}_j(k)\bm{\xi} = 1/p_0 + \sigma^{-2}\sum_{(i,m)}\varsigma_{jk}(i,m)(\bm{\xi}^T\bm{\psi}_i(m))^2$, in which column 1 adds nothing and every other column adds at most $\bar{\psi}^2/(\underline{\pi}_{\mathrm{T}}\sigma^2)$.
\end{proof}

\begin{proof}[Proof of Proposition~\ref{prop:ms}]
In the proof of Lemma~\ref{lem:lyap}b, $V = \tr(\mathbf{A}^T\mathbf{Y}^{-1}\mathbf{A}) + 2\tr(\mathbf{A}^T\mathbf{Y}^{-1}\mathbf{B}) + \tr(\mathbf{B}^T\mathbf{Y}^{-1}\mathbf{B})$, with $\mathbf{A} = \mathbf{Y}_p\tilde{\bm{\Theta}}_p$ and $\mathbf{B} = -\bm{\psi}\mathbf{w}^T/\sigma^2$.  With weights fixed in advance, $\mathbf{A}$, $\mathbf{Y}$, and $\bm{\psi}$ are known in $\mathcal{F}_j(k)$, so the middle term has the conditional mean zero, and the last has a conditional mean of at most $\tr(\mathbf{Q}_w)\,\bm{\psi}^T\mathbf{Y}^{-1}\bm{\psi}/\sigma^4 < \tr(\mathbf{Q}_w)/\sigma^2$.  The first is at most $V_p$, so $\E[V \mid \mathcal{F}_j(k)] \le V_p + \tr(\mathbf{Q}_w)/\sigma^2$.  The fusion and the forgetting of Lemma~\ref{lem:lyap} hold for every outcome, so $\E V_F \le \pi_{\mathrm{T}}\bar{\lambda}\,\E V_j(k-1) + (1-\pi_{\mathrm{T}})\bar{\lambda}_{\mathrm{r}}\,\E V_{j-1}(k)$, and induction over the nodes as in the proof of Theorem~\ref{th:track}a yields the bound on $\E V$.  For $k \ge N_0$, $\|\tilde{\mathbf{p}}\|^2 \le \bar{\Gamma}V_{\mathrm{c}}$ for the model of the law, for every outcome, which yields the last statement.
\end{proof}

\makeatletter
\setlength{\@dblfptop}{0pt}\setlength{\@dblfpsep}{18pt plus 4pt minus 4pt}\setlength{\@dblfpbot}{0pt plus 1fil}
\setlength{\@fptop}{0pt}\setlength{\@fpsep}{18pt plus 4pt minus 4pt}\setlength{\@fpbot}{0pt plus 1fil}
\makeatother   %

\section{The Velocity Model from the Dynamics}
\label{app:th-iomodel}

This appendix supports Section~\ref{sec:model}, where the velocity model of Equation~\ref{eq:arx} is introduced.
Equation~\ref{eq:arx} is not a postulate.
It is the input-output form of the dynamics of the plant along its reference, and its orders follow from those dynamics.
Along the reference of repetition $j$, the robot with its actuators and its sensors is a nonlinear sampled system.
Linearized along the reference, it is the plant of the generalized secant learning-adaptive control of {\it Beigi}~\cite{r:beigi-cl-journal-1997},
\begin{equation}
\begin{split}
\mathbf{x}_j(k+1) ={}& \mathbf{x}_{d,j}(k+1) + \mathbf{w}_{x,j}(k) + \mathbf{A}(k)\left[\mathbf{x}_j(k) - \mathbf{x}_{d,j}(k)\right]\\
&+ \mathbf{B}(k)\left[\mathbf{u}_{\mathrm{sc},j}(k) - \mathbf{u}_{d,j}(k)\right],\\
\mathbf{v}_j(k) ={}& \mathbf{C}(k)\,\mathbf{x}_j(k),
\end{split}
\label{eq:th-ltv}
\end{equation}
with the state $\mathbf{x}_j(k)$ of dimension $n_x$, which holds the joint positions and velocities and the states of the actuators that have dynamics of their own.  The state $\mathbf{x}_{d,j}$ and the input $\mathbf{u}_{d,j}$ are those along the reference, which the regulators do not know.  The vector $\mathbf{w}_{x,j}$ is the process noise and the error of the linearization.
The matrices $\mathbf{A}(k)$, $\mathbf{B}(k)$, and $\mathbf{C}(k)$ are the derivatives of the sampled dynamics and of the measurement along the reference.
They depend on $k$ through the operating point, in the same way in every repetition of the same task~\cite{r:beigi-cl-journal-1997}, and on a task that changes they also depend weakly on $j$.
Let $\mathbf{P}(k, m) = \mathbf{C}(k)\mathbf{A}(k-1)\cdots\mathbf{A}(m+1)\mathbf{B}(m)$ for $m < k$, with $\mathbf{P}(k, k-1) = \mathbf{C}(k)\mathbf{B}(k-1)$.  It is the block of the matrix $\mathbf{P}$ of~\cite{r:beigi-cl-journal-1997} in the row of the output at $k$ and the column of the input at $m$.  The matrix $\mathbf{P}$ relates the control history of a repetition to its output history.

\begin{definition}[Observability Index]
\label{def:th-obsindex}
The plant of Equation~\ref{eq:th-ltv} is uniformly observable with the index $n_{\mathrm{o}}$ if $n_{\mathrm{o}}$ is the smallest integer for which
\begin{equation*}
\mathbf{O}(k) = \begin{bmatrix} \mathbf{C}(k-n_{\mathrm{o}}) \\ \mathbf{C}(k-n_{\mathrm{o}}+1)\mathbf{A}(k-n_{\mathrm{o}}) \\ \vdots \\ \mathbf{C}(k-1)\mathbf{A}(k-2)\cdots\mathbf{A}(k-n_{\mathrm{o}}) \end{bmatrix}
\end{equation*}
has the full column rank $n_x$ at every $k$.
\end{definition}

\begin{proposition}[The Velocity Model]
\label{prop:th-iomodel}
Let the plant of Equation~\ref{eq:th-ltv} be uniformly observable with the index $n_{\mathrm{o}}$.
Then Equation~\ref{eq:arx} holds with $n_{\mathrm{o}}$ past velocities and $n_{\mathrm{o}}$ past inputs, where the matrices $\mathbf{A}_i(k)$ solve
\begin{equation}
\left[\mathbf{A}_{n_{\mathrm{o}}}(k)\ \cdots\ \mathbf{A}_1(k)\right]\mathbf{O}(k) = \mathbf{C}(k)\mathbf{A}(k-1)\cdots\mathbf{A}(k-n_{\mathrm{o}}),
\label{eq:th-io_a}
\end{equation}
and, for $i = 1, \ldots, n_{\mathrm{o}}$,
\begin{equation}
\mathbf{B}_i(k) = \mathbf{P}(k, k-i) - \sum_{l=1}^{i-1} \mathbf{A}_l(k)\,\mathbf{P}(k-l, k-i),
\label{eq:th-io_b}
\end{equation}
so that $\mathbf{B}_1(k) = \mathbf{C}(k)\mathbf{B}(k-1)$.
The bias is $\mathbf{h}(k) = \mathbf{v}_{d,j}(k) - \sum_i \mathbf{A}_i(k)\mathbf{v}_{d,j}(k-i) - \sum_i \mathbf{B}_i(k)\mathbf{u}_{d,j}(k-i)$, with $\mathbf{v}_{d,j} = \mathbf{C}\mathbf{x}_{d,j}$, and the equation error $\mathbf{w}_j(k)$ is a moving average of the process noise over $n_{\mathrm{o}}$ samples.
All of them depend only on the plant at the samples $k - n_{\mathrm{o}}$ to $k$, so they depend on $k$ and not on $j$ when the task repeats.
\end{proposition}

\begin{proof}
Write $\bar{\mathbf{x}} = \mathbf{x} - \mathbf{x}_{d,j}$, $\bar{\mathbf{u}} = \mathbf{u}_{\mathrm{sc}} - \mathbf{u}_{d,j}$, and $\bar{\mathbf{v}} = \mathbf{v} - \mathbf{v}_{d,j}$, and leave out the noise.
Propagating Equation~\ref{eq:th-ltv} from $k - n_{\mathrm{o}}$, for $l = 0, \ldots, n_{\mathrm{o}}$,
\begin{multline*}
\bar{\mathbf{v}}_j(k-l) = \mathbf{C}(k-l)\mathbf{A}(k-l-1)\cdots\mathbf{A}(k-n_{\mathrm{o}})\,\bar{\mathbf{x}}_j(k-n_{\mathrm{o}}) \\
+ \sum_{i=l+1}^{n_{\mathrm{o}}} \mathbf{P}(k-l, k-i)\,\bar{\mathbf{u}}_j(k-i).
\end{multline*}
The rows $l = n_{\mathrm{o}}, \ldots, 1$ stack into $\mathbf{O}(k)\,\bar{\mathbf{x}}_j(k-n_{\mathrm{o}})$ plus the inputs.
Multiplying them by $[\mathbf{A}_{n_{\mathrm{o}}}(k) \cdots \mathbf{A}_1(k)]$ of Equation~\ref{eq:th-io_a}, which exists since $\mathbf{O}(k)$ has full column rank, and subtracting the result from the row $l = 0$ removes the state and leaves $\bar{\mathbf{v}}_j(k) = \sum_l \mathbf{A}_l(k)\bar{\mathbf{v}}_j(k-l) + \sum_i \mathbf{B}_i(k)\bar{\mathbf{u}}_j(k-i)$ with the $\mathbf{B}_i(k)$ of Equation~\ref{eq:th-io_b}.
Adding back the reference yields Equation~\ref{eq:arx} with $\mathbf{h}(k)$, and the noise enters through the same products over the window.
\end{proof}

So the observability index of the plant bounds the orders of the model, and the parameters $\bm{\Theta}(k)$ are functions of $\mathbf{A}$, $\mathbf{B}$, and $\mathbf{C}$ along the reference.  %
The regressor $\bm{\psi}_j(k)$ is itself the state of a non-minimal realization of the same plant.
The first block row of its transition is $\bm{\Theta}^T(k)$, which the parameter update learns, and its other rows shift the past velocities and inputs into the regressor.
In the generalized secant method~\cite{r:beigi-cl-journal-1997}, one matrix maps the vector of the state and the input to the next output.  Here that matrix is $\bm{\Theta}^T(k)$ and that vector is $\bm{\psi}_j(k)$, with one matrix for every node of the lattice.
The input matrix $\mathbf{B}_1(k) = \mathbf{C}(k)\mathbf{B}(k-1)$ is the diagonal block of the matrix $\mathbf{P}$, from the control history to the output history, that the generalized secant learning-adaptive controller estimates~\cite{r:beigi-cl-journal-1997}.  The one-step-ahead law of Section~\ref{sec:law} inverts the estimate of this block, node by node.

Table~\ref{tab:th-io_order} lists the exact orders for one joint, computed from its sampled dynamics.
Without a dependence of the acceleration on the position, the velocity of a rigid joint is a first-order system.
A dependence on the position, from gravity at the operating point or from the inertia that changes with the configuration, makes it second order, $n_{\mathrm{o}} = 2$.  The model with two past velocities and two past inputs is then exact for a measured velocity without latency.
A computation latency and a velocity differenced from the encoder each make the measured velocity depend on the input of one more sample.  Each thus adds one input lag, as the coefficient $b_3$ of Section~\ref{sec:law} shows.
For the arms with a differenced velocity the model of Equation~\ref{eq:arx} is therefore of reduced order.  Its one-step error on a white input is 22 to 25\% of the change of the velocity, and smaller for the smooth inputs of a task.  %
The order is the one structural fact that the regulators take from the plant, besides the sign of its input gain, and choosing it from the data, per robot and sensor, is left open.

\begin{table}[!t]
\centering\scriptsize
\caption{The exact orders of the velocity model of one rigid joint, and the one-step error of the model of Equation~\ref{eq:arx}.  The orders are the smallest numbers of past velocities, $n_a$, and past inputs, $n_b$, that fit its sampled dynamics exactly.  The model of Equation~\ref{eq:arx} has two of each, and its error is relative to the change of the velocity, on a white input, with $T_s = 5$ ms.  The joint itself has $n_x = 2$, and the latency and the differencing each add a state, hence the larger $n_b$.  Position term: a dependence of the acceleration on the position, of 2 Hz.}
\label{tab:th-io_order}
\setlength{\tabcolsep}{3pt}
\begin{tabular}{@{}lllrrr@{}}
\toprule
Position term & Velocity & Latency & $n_a$ & $n_b$ & Error \\
\midrule
None & Measured & 0 & 1 & 1 & exact \\
None & Measured & $0.1\,T_s$ & 1 & 2 & exact \\
None & Differenced & 0 & 1 & 2 & exact \\
None & Differenced & $0.1\,T_s$ & 1 & 3 & $5.9 \times 10^{-5}$ \\
2 Hz & Measured & 0 & 2 & 2 & exact \\
2 Hz & Measured & $0.1\,T_s$ & 2 & 3 & $4.3 \times 10^{-2}$ \\
2 Hz & Differenced & 0 & 2 & 3 & $2.2 \times 10^{-1}$ \\
2 Hz & Differenced & $0.1\,T_s$ & 2 & 4 & $2.5 \times 10^{-1}$ \\
\bottomrule
\end{tabular}
\end{table}

\section{The Estimators: Remarks, Square-Root Form, and Constants}
\label{app:th-est}

{\it Purpose:} This appendix supports Section~\ref{sec:estimators}, where the three estimators are defined.

{\it One covariance for all outputs:} One covariance and one variance $\sigma^2$ serve all $n$ outputs, as in the multivariable estimator of~\cite{r-m:koivo-1980}, although the noise may differ from joint to joint.
The true $\mathbf{B}_1$, about $T_s$ times the inverse of the inertia matrix times the torque limits, may be far from the initial $\mathbf{I}$.  A model that expects a large change of the velocity per unit of input commands small inputs, so the first inputs of a run are small.

{\it The LSTR between the repetitions:} The models that the LSTR uses within a repetition are fixed, so its $N$ updates may run between the repetitions~\cite{r:beigi-cl-journal-1993}.
On a task that changes from trip to trip, however, the model of node $k+1$ is that of the earlier trips.  Nothing within the trip moves it toward the operating point that the current trip visits.

{\it The inflations and the confidences of the ELSTR:} In the Kalman view of recursive least squares the inflations $q_t\mathbf{I}$ and $q_r\mathbf{I}$ of Equations~\ref{eq:prior_t} and~\ref{eq:prior_r} are the covariances of the process noise of the two priors.  On a task that changes from trip to trip, $q_r\mathbf{I}$ is what lets the repetition prior follow the change.
For a consistent prior the score $\nu_X$ of Equation~\ref{eq:conf} is roughly $\chi^2$ with $n$ degrees of freedom.
The confidence $e^{-\nu_X/2}$ is not a likelihood, since it leaves out the normalizing factor.  For the same innovation it is thus higher for the more diffuse prior, and it favors the prior that claims less confidence.
At node $(j,k)$ the measurement $\mathbf{v}_j(k)$ sets the weight and enters the update of the fused prior.  The same measurement is thus used twice, and the weight is not independent of the data that it fuses.
For tasks that do not repeat exactly, the two priors play distinct parts.
The repetition prior brings what the previous trips taught about node $k$, which is the part of the task that repeats.
The time prior lets the estimate move within the trip toward the operating point that this trip visits, and toward the load and the friction of this trip.
The weight of Equation~\ref{eq:conf} tends to shift toward the time prior where the repetition prior predicts the current trip poorly, and back where the trips agree.

{\it The kernel:} Proposition~\ref{prop:kernel} holds under its assumptions only.
At $k = 1$ the time prior and the repetition prior are both node $(j-1,1)$, so that node is fused with itself, and near the start of a repetition the kernel is cut short along time.
When $\pi_{\mathrm{T}}$ varies from node to node, as it does in the ELSTR, each monotone path of the lattice carries the product of the weights of its steps.  The kernel is then no longer binomial, though it keeps its support on those paths.
With $\bar{\lambda} = \bar{\lambda}_{\mathrm{r}} = 0.98$, a larger $\pi_{\mathrm{T}}$ lengthens the memory along time, from a mean offset of 9.8 samples at $\pi_{\mathrm{T}} = 0.2$ to 39.2 at $\pi_{\mathrm{T}} = 0.8$, against 24.5 samples, about 0.12~s at $T_s = 5$~ms, at $\pi_{\mathrm{T}} = 0.5$.  %
The LSTR has no such lag, and $q_t$ is a hundred times $q_r$, so the effective lag of the ELSTR is shorter than these offsets.

{\it Square-root form:} All estimators propagate Cholesky factors, $\bm{\Sigma} = \mathbf{S}\mathbf{S}^T$, so every matrix they use has the square root of the condition number of the covariance~\cite{r-m:bierman-1977}.
Every node of the trip keeps an estimate and the Cholesky factor of its covariance, so the storage of the ELSTR grows with the length of the trip.  Each sample costs one fusion and one update of that size.
The measurement update is Potter's algorithm.
With the prior $\bm{\Sigma}_p = \mathbf{S}\mathbf{S}^T$,
\begin{equation}
\begin{gathered}
\mathbf{f} = \mathbf{S}^T \bm{\psi}, \quad a = \mathbf{f}^T \mathbf{f} + \sigma^2, \quad \bm{\kappa} = \mathbf{S}\mathbf{f}/a,\\
\mathbf{S}^+ = \mathbf{S} - \bm{\kappa}\mathbf{f}^T/\big(1 + \sqrt{\sigma^2 / a}\big),
\end{gathered}
\label{eq:th-potter}
\end{equation}
where $\mathbf{S}^+$ is the factor of the posterior covariance.  %
The factor of the inflated covariance $\mathbf{S}\mathbf{S}^T/\bar{\lambda} + q\mathbf{I}$ is the transpose of the triangular factor of a QR factorization of $[\mathbf{S}^T/\sqrt{\bar{\lambda}}\,;\, \sqrt{q}\,\mathbf{I}]$.
The fusion is computed in square-root information form.
The QR factorization of $[\sqrt{\pi_{\mathrm{T}}}\, \mathbf{S}_T^{-1} ;\, \sqrt{1-\pi_{\mathrm{T}}}\, \mathbf{S}_R^{-1}]$ yields the triangular factor $\mathbf{U}_F$, with $\bm{\Sigma}_F = \mathbf{U}_F^{-1}\mathbf{U}_F^{-T}$, and the fused estimate is the least-squares solution of the same stacked system, with the right-hand sides $\sqrt{\pi_{\mathrm{T}}}\,\mathbf{S}_T^{-1}\hat{\bm{\Theta}}_T$ and $\sqrt{1-\pi_{\mathrm{T}}}\,\mathbf{S}_R^{-1}\hat{\bm{\Theta}}_R$.
No covariance or information matrix is inverted.
The covariance form of the LSTR and the ELSTR agreed with the square-root form to within $10^{-10}$.  In the covariance form, however, the covariance of the STR became numerically singular in early runs, with a condition number near $10^{16}$.  This is the windup of exponential forgetting in poorly excited directions, and the square-root form keeps that covariance positive definite.  %

{\it The constants:} Table~\ref{tab:th-estconst} gathers every constant of the estimators.
They were set once, when the LSTR and the ELSTR were first built, and none of them was searched (Section~\ref{sec:res_ablations} changes each of them).  %
The inflations $q_t$ and $q_r$, however, are absolute, so they are tied to the scale of the parameters, which the sample period and the input limits set.

\begin{table}[!t]
\centering\scriptsize
\caption{The constants of the estimators, the same for every robot, sensor, and task.}
\label{tab:th-estconst}
\setlength{\tabcolsep}{3pt}
\begin{tabular}{@{}l>{\raggedright\arraybackslash}p{0.22\columnwidth}>{\raggedright\arraybackslash}p{0.55\columnwidth}@{}}
\toprule
Constant & Value & Role and how it was set \\
\midrule
$\bar{\lambda}$ & 0.98 & Forgetting along time, a memory of about 50 samples (never searched) \\
$\bar{\lambda}_{\mathrm{r}}$ & 0.98 & Forgetting across the repetitions (never searched) \\
$q_t$ & $10^{-4}$ & Inflation of the time prior, which caps its information at $1/q_t$ (a hundred times $q_r$) \\
$q_r$ & $10^{-6}$ & Inflation of the repetition prior, which lets it follow a change from trip to trip (never searched) \\
$\alpha$ & 0.05 & Smoothing of the confidences of the priors along the trajectory (never searched) \\
$\pi_{\min}$ & 0.05 & Bound of the fusion weight, which keeps both priors in play (never searched) \\
$p_0$ & 1 & Scale of the initial covariance \\
$\hat{\bm{\Theta}}_0$ & $\mathbf{A}_1 = \mathbf{B}_1 = \mathbf{I}$, the rest 0 & The initial estimate, with the sign of the input gain, the one fact of the robot that the family needs \\
$\sigma^2$ & $3\sigma_v^2$, plus the input noise & Variance of the equation error, exact for a differenced velocity with $\mathbf{A}_1 = \mathbf{I}$ \\
$\beta$ & 0, 0, 0.25, 0.5, 0.75, 1, \ldots & Weight of the model of the ELSTR in the H-ELSTR, by repetition (set by hand) \\
Lost repetition & 0.5 rad & Measured RMS position error above which a repetition counts as lost (discarding it is implemented, not used in the runs) \\
\bottomrule
\end{tabular}
\end{table}

{\it Discarding a lost repetition:} A repetition far from its reference visits other operating points, so its data describe other coefficients (Section~\ref{sec:model}).  %
The encoders detect a lost repetition, one whose measured RMS position error exceeds 0.5 rad (Section~\ref{sec:estimators}), without the true state.
The LSTR and the ELSTR may then discard the updates of that repetition and keep the lattice of repetition $j-1$, and the next repetition starts again at rest at the first point of its reference.
A lost repetition, a collision, or a dropped item then does not teach the estimators a wrong model.
The STR restarts in every repetition anyway, so it needs no such rule, while the warm STR would restore its estimate from the end of repetition $j-1$.
In the runs of this paper no repetition is discarded.  %

\section{The Sampling Zero and the Weight on Coupled Joints}
\label{app:th-zero}

{\it Purpose:} This appendix supports the paragraph on the sampling zero and coupled joints of Section~\ref{sec:law}.

{\it The zero:} The map from torque to position has relative degree two.
With a zero-order hold and no computation time, the position of a double integrator responds to the torques of the last two samples with the same weight, $T_s^2/2$.  A velocity differenced from the encoder thus takes the input as $b_1 u(k-1) + b_2 u(k-2)$ with $b_1 = b_2$.  This is a zero at $-1$, the limiting zero of a sampled double integrator~\cite{r-m:astrom-1984-1}.
A computation time of a share $\delta$ of the sample moves the coefficients to those of Section~\ref{sec:law}, $b_1 = 0.405$ and $b_2 = 0.590$ at $\delta = 0.1$, and the zero to $-z_{\mathrm{s}}$, $z_{\mathrm{s}} = 1.457$.  %
In the hidden mode of the plain law at $-z_{\mathrm{s}}$ the input diverges with alternating sign while the position stays on its target, until the input saturates.
With a velocity sensor the zero lies at $-z_{\mathrm{T}}$, $z_{\mathrm{T}} = \delta/(1-\delta) = 0.111$, inside the unit circle, and the plain law suffices there.  %

{\it The pole of the regulator:} For a single joint with the input coefficients $b_1$ and $b_2$, the coefficient of $u(k-1)$ in the law for $\varepsilon \to 0$ is
\begin{equation}
z_{\mathrm{u}} = \frac{\rho g - b_1 b_2}{b_1^2 + \rho g},
\label{eq:th-pole}
\end{equation}
where $g = b_1^2$ is the scale of the joint, the one-joint form of $\bm{\Xi}$, so that $z_{\mathrm{u}} = (\rho - z_{\mathrm{s}})/(1+\rho)$, the pole of Section~\ref{sec:law} at $\varepsilon = 0$.
It is stable for $\rho g > b_1(b_2 - b_1)/2$, that is, for $\rho > (z_{\mathrm{s}} - 1)/2 = 0.23$.  %
The past inputs, in Equation~\ref{eq:law} and in $\bm{\chi}$, are the applied ones, after the clip.
When the input saturates, the loop opens, so it is the regulator itself, not only the closed loop, that must be stable.
The effect is classical~\cite{r-m:astrom-1984-1}, and the conditions of stability of a weighted one-step-ahead law with a zero outside the unit circle are those of~\cite{r-m:goodwin-1984}.  It nevertheless decides the law on every robot whose velocity is differenced from its encoders.

{\it The diagonal weight:} For a rigid robot with a common delay, $\mathbf{B}_2 = z_{\mathrm{s}}\mathbf{B}_1$, and for $\varepsilon \to 0$ the coefficient of $\mathbf{u}_{\mathrm{sc}}(k-1)$ in the law is $\bm{\Phi} = (\bm{\Xi} + \mathbf{W})^{-1}(\mathbf{W} - z_{\mathrm{s}}\bm{\Xi})$.
The natural first choice weighs the increment of every joint by its own input gain alone, $\mathbf{W} = \rho\diag(\bm{\Xi})$, which is the same as the full weight for a single joint.
With it, the eigenvalues of $\bm{\Phi}$ are $(\rho - z_{\mathrm{s}}\lambdacirc)/(\rho + \lambdacirc)$ for the eigenvalues $\lambdacirc$ of $\bar{\bm{\Xi}} = \diag(\bm{\Xi})^{-1/2}\bm{\Xi}\diag(\bm{\Xi})^{-1/2}$, the input Gramian normalized to a unit diagonal, so the regulator itself is stable if and only if
\begin{equation}
\rho > (z_{\mathrm{s}} - 1)\,\lambdacirc_{\max}(\bar{\bm{\Xi}})/2,
\label{eq:th-rho_mv}
\end{equation}
and the same diagonalization yields $\rho > (z_{\mathrm{s}} - 1)\lambdacirc_{\max}(\bar{\bm{\Xi}})/4$ for the closed loop with $\mathbf{A}_1 = \mathbf{I}$ and without the position term.
The trace of $\bar{\bm{\Xi}}$ is $n$, so $\lambdacirc_{\max}(\bar{\bm{\Xi}}) \ge 1$, with equality only when the columns of $\hat{\mathbf{B}}_1$ are orthogonal, as they are for decoupled joints, and the bound for a single joint is the best case.
Table~\ref{tab:th-rho_coupling} lists these bounds on the true local models of the arms run with differenced velocities.
Without the damping, the weight $\rho = 0.3$ with the diagonal weight kept the closed loop stable on the three arms but not the regulator itself.  The spectral radius of the regulator reached 1.07 to 1.15 and exceeded 1 at 72.5 to 100\% of the samples.  At the damping commissioned for each robot (Table~\ref{tab:th-eps}), the regulator itself remained unstable on the Pelican, with $\varepsilon = 10^{-4}$, a radius of 1.12, and 72.4\% of the samples above 1.  It was stable on the PUMA 560 and on the Delta robot, with radii of 0.994 at $\varepsilon = 0.1$ and 0.82 at $\varepsilon = 1$.  %
With the full weight $\mathbf{W} = \rho\bm{\Xi}$ of Equation~\ref{eq:law}, $\bm{\Phi} = (\rho - z_{\mathrm{s}})\mathbf{I}/(1+\rho)$, whose eigenvalue at $\rho = 0.3$ is $-0.89$ on every joint.  This is why the law weighs the change of the next velocity, $\rho\|\hat{\mathbf{B}}_1\Delta\mathbf{u}_{\mathrm{sc}}\|^2$, and not the increment of every joint by its own gain.  %

\begin{table}[!t]
\centering\scriptsize
\caption{The coupling of the arms run with differenced velocities, and the bounds on $\rho$ under the diagonal weight $\mathbf{W} = \rho\diag(\bm{\Xi})$ ($\delta = 0.1$, $z_{\mathrm{s}} = 1.457$).  Both come from the true local models along the nominal task and 20 changing trips (every fifth sample).  Stable for: the bound of Equation~\ref{eq:th-rho_mv} on the regulator itself (Reg.) and the bound after it on the closed loop (Loop), both as the damping tends to zero.  Radius: the largest spectral radius of the regulator\textquoteright s own recursion at $\rho = 0.3$, without the damping ($\varepsilon = 0$) and with the damping commissioned once per robot and sensor (Table~\ref{tab:th-eps}).  $> 1$: the share of the samples where it exceeds 1.  Under the full weight $\mathbf{W} = \rho\bm{\Xi}$ of Equation~\ref{eq:law} the regulator is stable for $\rho > 0.23$ on every arm, at every damping.}
\label{tab:th-rho_coupling}
\setlength{\tabcolsep}{2.4pt}
\begin{tabular}{@{}lrrrrrrrr@{}}
\toprule
 & & \multicolumn{2}{c}{Stable for $\rho >$} & \multicolumn{2}{c}{$\varepsilon = 0$} & \multicolumn{3}{c}{Commissioned $\varepsilon$} \\
\cmidrule(lr){3-4}\cmidrule(lr){5-6}\cmidrule(l){7-9}
Robot & $\lambdacirc_{\max}(\bar{\bm{\Xi}})$ & Reg. & Loop & Radius & $> 1$ & $\varepsilon$ & Radius & $> 1$ \\
\midrule
Pelican & 1.92 & 0.44 & 0.22 & 1.125 & 72.5\% & $10^{-4}$ & 1.124 & 72.4\% \\
PUMA 560 & 1.60 & 0.36 & 0.18 & 1.068 & 95.7\% & $10^{-1}$ & 0.994 & 0.0\% \\
Delta, 1 ms & 2.13 & 0.49 & 0.24 & 1.154 & 100.0\% & 1 & 0.817 & 0.0\% \\
Delta, 2 ms & 2.13 & 0.49 & 0.24 & 1.153 & 100.0\% & 1 & 0.816 & 0.0\% \\
\bottomrule
\end{tabular}
\end{table}
\space %

\section{The Gain the Regulator Sets Itself, in Full}
\label{app:th-gain}

{\it Purpose:} This appendix supports Section~\ref{sec:gain}, which states the rule of the position gain and its three bounds.

\subsection{Why the Regulator Sets Its Gain}

While the family was developed, every controller was tuned at every condition.  Those searches tell which of the three settings of the regulators, the weight $\rho$, the damping $\varepsilon$, and the position gains, encode the plant.
The best position gain of the ELSTR moved tenfold with the noise on the six-link chains.  Across the sensors and encoders simulated for the Pelican it moved from 0.05 to 0.7, so no single gain per robot serves.  %
The damping mattered less.  One setting of classical ILC per robot and feedback lost at most 4\% against the setting of each condition.  The setting itself mattered, however, since the middle of its grid had 1.4 times the error of the best.  %
So the regulator sets its gains itself in every repetition, the damping is commissioned once per robot and sensor (Appendix~\ref{app:th-comm}), and the weight is set by the sensor (Appendix~\ref{app:th-zero}).

\subsection{The Kalman Bound and the Headroom}

For the position error of Section~\ref{sec:gain}, $e(k+1) = (1 - c)\, e(k) + c\, n_q(k) - T_s\, w(k)$, with white $n_q$ and $w$ of variances $\sigma_q^2$ and $\sigma_w^2$, the stationary variance of $e$ is $(c^2\sigma_q^2 + T_s^2\sigma_w^2)/[c(2 - c)]$, and Equation~\ref{eq:auto_c} is the gain that minimizes it.
With a velocity differenced from the encoder, $\sigma_v T_s = \sqrt{2}\,\sigma_q$, so the noise alone yields $r_{\mathrm{K}} = 2$ and $c_K = 0.732$, while on the six-link chains at the noise N1 it yields $r_{\mathrm{K}} = 10^{-4}$ and $c_K \approx 0.01$.  %
The prediction error of Equation~\ref{eq:auto_sigw} holds the error of the model, the noise of the measured velocity, and the noise that the measured velocities of the regressor carry into the law.  All but the second move the velocity itself, hence the subtraction.
The shortfall of the law, the velocity predicted minus its target, is a poor measure of $w$, since it also holds the noise that $c$ itself injects.  Taken as the measure, it drove $c$ to 1 and lost the idealized arms, so it was dropped.  %
Two forms of the headroom were dropped as well.
Asking the room below the limits to hold the noise of the measured velocities too was too strict, since where that noise is large it fills the room alone, and it drove $c$ to zero.  %
A percentile of the input of the task, or a chance constraint on the clipping, could replace the room of every sample.  Either was too strict where the input of the task sits at the limit.  %

\subsection{The Damping Cap}

{\it The loop of the law on one joint:} Consider one joint and drop its index.
Let its local velocity model be $v(k+1) = \sum_{i} a_i\, v(k+1-i) + b_1 u(k) + \sum_{m \ge 2} b_m\, u(k+1-m)$, and let $z_m = b_{m+1}/b_1$ be the later input coefficients relative to the first, so that the part of the prediction fixed by the past is $\chi = \sum_i a_i v(k+1-i) + \sum_m z_m b_1 u(k-m)$.
For a single joint, the law of Equation~\ref{eq:law}, multiplied by $b_1$, reads
\begin{equation}
b_1 u(k) = \mu\left[v_{\mathrm{des}} - \chi\right] + \vartheta\, b_1 u(k-1),
\label{eq:th-loop}
\end{equation}
with the shares $\mu = b_1^2/((1+\rho)b_1^2 + \varepsilon\bar g)$ of a change of its target that the law meets in one sample and $\vartheta = \rho\mu$ of the last input that it keeps.  Their multivariable forms $\mu_l$ and $\vartheta_l$ are those of Section~\ref{sec:gain}, averaged over the samples of the previous repetition.
These shares depend only on $\hat{\mathbf{B}}_1$, the damping, and $\rho$, which the estimator determines well.
On the reference every error is a deviation, and the position error in units of velocity, $\tilde{q} = (q - q_d)/T_s$, yields $v_{\mathrm{des}} = -c\,\tilde{q}$.
With a velocity differenced from the encoder, $q(k+1) = q(k) + T_s v(k+1)$ exactly, so $\tilde{q}(k+1) = \tilde{q}(k) + v(k+1)$, and we keep the same relation as the model of the position for the other sensors.
The loop of the joint then has the state of $\tilde{q}$, the past velocities, and the past scaled inputs.  The rows of its transition $\mathbf{F}(c)$ yield $b_1u(k)$ from Equation~\ref{eq:th-loop}, $v(k+1)$ from the model, $\tilde{q}(k+1)$ from the position, and shift the rest.
Its spectral radius, $r(c) = \max|\lambdacirc(\mathbf{F}(c))|$, sets the rate at which every error decays.

{\it The critical damping of a lag:} Suppose the velocity has no memory of its own and the input acts within one sample, $a_i = 0$ and $z_m = 0$, and neglect the damping, so that $\vartheta = 1 - \mu$.
Then $v(k)$ and $b_1 u(k-1)$ coincide after one sample, and Equation~\ref{eq:th-loop} becomes the first-order lag $v(k+1) = (1 - \mu)\, v(k) - \mu c\, \tilde{q}(k)$, whose loop with the position has the characteristic polynomial $\lambdacirc^2 - (2 - \mu - \mu c)\,\lambdacirc + 1 - \mu$.
Its roots coincide when $(2 - \mu - \mu c)^2 = 4(1 - \mu)$, at the critical damping $c_{\mathrm{crit}}(\mu)$ of Section~\ref{sec:gain}, which is 1 for $\mu = 1$, 0.351 for $\mu = 1/1.3$, the share with $\rho = 0.3$, and 0.240 for $\rho = 0.6$.  %

\begin{proposition}[The Cap of a Lag]
\label{prop:th-caplag}
For $a_i = 0$, $z_m = 0$, and $\vartheta = 1 - \mu$ with $0 < \mu < 1$, the smallest gain at which $r(c)$ reaches its minimum over $(0, 1]$ is $c_{\mathrm{crit}}(\mu)$.
\end{proposition}

\begin{proof}
With $a_i = 0$ and $z_m = 0$, the velocity and the first past input obey the same row, so they coincide after one sample.  The eigenvalues of $\mathbf{F}(c)$ are then 0 and the roots of the characteristic polynomial of the lag.
The product of these roots is $1 - \mu$ for every $c$.
For $c < c_{\mathrm{crit}}$ they are real and positive, and since their sum $2 - \mu - \mu c$ falls with $c$, the larger root falls toward $\sqrt{1 - \mu}$ and stays above it.
At $c = c_{\mathrm{crit}}$ they coincide at $\sqrt{1 - \mu}$.
For $c_{\mathrm{crit}} < c < (1 + \sqrt{1 - \mu})^2/\mu$, an interval that contains $(c_{\mathrm{crit}}, 1]$, they are complex with the modulus $\sqrt{1 - \mu}$.
The minimum of $r$ over $(0, 1]$ is therefore $\sqrt{1 - \mu}$, and the smallest gain that reaches it is $c_{\mathrm{crit}}$.
\end{proof}

{\it Where the critical damping is wrong:} For a torque input with a differenced velocity, the loop of the joint is the third-order loop of Section~\ref{sec:gain}, with the velocity coefficient $a_1 = 1$ and the zero $z_{\mathrm{s}}$.  This loop is not near the critical damping of a lag at all.
At $\rho = 0.3$ and $c = 0.351$ its eigenvalues are 0.66 and $-0.29 \pm 0.51\,i$.  %
The real eigenvalue, the {\it position mode}, lies near $1 - c$ and is the slowest.  The complex pair, which the sampling zero and the weight create, has a modulus of about 0.59 that hardly moves with $c$.  %
Raising $c$ speeds the position mode up until it meets the modulus of the pair, at $c \approx 0.40$ with $r = 0.61$, and beyond that the pair dominates and the loop slows down and rings.  %
The critical damping thus holds the gain below the value at which this loop decays fastest.
With a velocity sensor the zero is $z_{\mathrm{T}} = 0.111$, and at $\rho = 0$ the loop has the eigenvalues $1 - c$, $-z_{\mathrm{T}}$, and 0, so it decays fastest from $c = 1 - z_{\mathrm{T}} = 0.889$ on, while the critical damping equals 1.  %
At $\rho = 0$ with a differenced velocity, finally, the regulator itself has the pole $-z_{\mathrm{s}}$, and no gain stabilizes the loop, which is why the weight is there.

{\it The cap from the loop:} The first case of Equation~\ref{eq:caprule} keeps the purpose of the critical damping, a gain no larger than the one at which the position loop stops gaining from it.  It computes that gain from the loop of the joint.
The regulator evaluates $r(c)$ on a grid of step 0.0025 at the start of every repetition, for every joint, which costs 400 eigenvalue problems of size 3 per joint and repetition.  %
The tolerance of 0.5\% makes the cap the start of the flat or shallow bottom of $r(c)$, not a point in the middle of it.  A larger gain there adds noise and ringing and does not accelerate the decay.  %
By Proposition~\ref{prop:th-caplag}, for a lag the rule yields the critical damping as the tolerance tends to zero.  On the grid it yields 0.3525 at $\rho = 0.3$, against $c_{\mathrm{crit}} = 0.351$, the difference being the step of the grid.
Table~\ref{tab:th-cap_values} lists both for three structures of a joint.

\begin{table}[!t]
\centering\scriptsize
\caption{The critical damping $c_{\mathrm{crit}}$ and the cap from the loop, $c_{\mathrm{loop}}$, the first case of Equation~\ref{eq:caprule}, for three structures of the joint, at three weights.  The latency is $0.1\,T_s$, and there is no damping.  The value $c_{\mathrm{crit}}$ is in closed form, and $c_{\mathrm{loop}}$ is on the grid of step 0.0025.}
\label{tab:th-cap_values}
\setlength{\tabcolsep}{3pt}
\begin{tabular}{@{}lrrrrrr@{}}
\toprule
& \multicolumn{2}{c}{$\rho = 0$} & \multicolumn{2}{c}{$\rho = 0.3$} & \multicolumn{2}{c}{$\rho = 0.6$} \\
\cmidrule(lr){2-3}\cmidrule(lr){4-5}\cmidrule(lr){6-7}
Structure of the joint & $c_{\mathrm{crit}}$ & $c_{\mathrm{loop}}$ & $c_{\mathrm{crit}}$ & $c_{\mathrm{loop}}$ & $c_{\mathrm{crit}}$ & $c_{\mathrm{loop}}$ \\
\midrule
Lag, $a_i = 0$, $z_m = 0$ & 1.000 & 1.000 & 0.351 & 0.353 & 0.240 & 0.242 \\
Torque, velocity sensor & 1.000 & 0.890 & 0.351 & 0.422 & 0.240 & 0.297 \\
Torque, differenced & 1.000 & unstable & 0.351 & 0.398 & 0.240 & 0.285 \\
\bottomrule
\end{tabular}
\end{table}

{\it The source of the structure:} The cap from the loop needs the structure of the joint, its $a_i$ and $z_m$, besides the shares $\mu$ and $\vartheta$.
The regulator has learned estimates of all of them, but they are poorly determined one by one.
The law makes each input a function of the recent velocities, so in the closed loop the regressors $v(k)$, $v(k-1)$, and $u(k-1)$ are nearly collinear.  The estimator fixes only the combinations of the coefficients that predict the velocity along the trajectory.
On the Pelican with a velocity sensor, after 10 repetitions, the model of the second joint had $a_1 = 1.66$, $a_2 = -0.81$, and $z_1 = -0.68$.  The joint itself is close to a double integrator with $a_1 = 1$, $a_2 = 0$, and $z_1 = 0.111$.  %
The predictions of such a model are good, and its coefficients say little about the loop.
The structure is therefore taken from what the implementer of the controller knows, as the weight $\rho$ already is.  This is whether the input is a torque, $a_1 = 1$, and the sampling zero of the velocity sensing with the latency of the computer.  That zero is $z_1 = z_{\mathrm{s}}$ for a velocity differenced from the encoder and $z_1 = z_{\mathrm{T}}$ for a velocity sensor.
Only the shares come from the learned model.

{\it The pilot:} A pilot ran the ELSTR with its own gain, the full weight, and the commissioned damping for 60 repetitions on the eight tuning seeds 101 to 108.  It ran with the critical damping as the cap, with the cap from the loop of the learned model, and with the cap from the structure (Table~\ref{tab:th-cappilot}).  %
Both caps from the loop cut the error by 10 to 20\% on all eight seeds on the Pelican, the PUMA 560, and the Delta robot with differenced velocities.  There the gain rose from 0.351 to between 0.387 and 0.449.  %
With a velocity sensor the two disagree.
The learned loop cost the Delta robot 16\%, with a cap of 0.44 where the critical damping allowed 0.92.  The cap from the structure raised the error by 4\% on the Pelican and by 1\% on the Delta robot, significantly, and left the PUMA 560 unchanged.  %
So the cap is taken from the loop with the structure only where its analysis holds, a torque input with a velocity differenced from the encoder.  Everywhere else it is the critical damping (Equation~\ref{eq:caprule}).
The structural cap everywhere would have changed the setups with velocity sensors and gyros, where it brought no gain in the pilot.
The tuning of every condition placed the gain that minimizes the tracking error at 0.5 to 0.7 on these arms with differenced velocities.  A cap at that gain is not a property of the loop that the regulator can compute.  It depends on the repeatable error and on the noise, which the Kalman bound already weighs.  The cap therefore does not close the whole gap to the tuned gains.  %

\begin{table}[!t]
\centering\scriptsize
\caption{The pilot of the damping cap: the ELSTR, 60 repetitions, tuning seeds 101 to 108.  The table lists the median over the seeds of the mean position error of the final three repetitions (mrad) and the median gain used there.  It also lists the median per-seed ratio of the error to that with the critical damping as the cap.  A ratio is in bold where the new cap is better on a signed-rank test ($p < 0.05$, exact for eight seeds) and in italics where it is worse.  The structure is $[a_1, z_1] = [1, z_{\mathrm{s}}]$ in the S setups and $[1, z_{\mathrm{T}}]$ in the T setups.  The caps use the shares of the law and of the weight that the regulator learned, so they differ from Table~\ref{tab:th-cap_values}.  On the Delta robot with a velocity sensor the cap from the structure reached 1, where the gain, 0.9999 on every seed, is that of Equation~\ref{eq:auto_avg}.}
\label{tab:th-cappilot}
\setlength{\tabcolsep}{2.2pt}
\begin{tabular}{@{}llrrrrrrrr@{}}
\toprule
& & \multicolumn{2}{c}{Critical} & \multicolumn{3}{c}{Learned loop} & \multicolumn{3}{c}{Structure} \\
\cmidrule(lr){3-4}\cmidrule(lr){5-7}\cmidrule(lr){8-10}
Robot & Setup & Error & $c$ & Error & $c$ & Ratio & Error & $c$ & Ratio \\
\midrule
Pelican & S & 0.747 & 0.351 & 0.634 & 0.387 & {\bf 0.85} & 0.661 & 0.398 & {\bf 0.89} \\
PUMA 560 & S & 0.201 & 0.351 & 0.161 & 0.449 & {\bf 0.80} & 0.180 & 0.398 & {\bf 0.90} \\
Delta, 1 ms & S & 0.147 & 0.351 & 0.130 & 0.399 & {\bf 0.88} & 0.130 & 0.398 & {\bf 0.89} \\
Delta, 2 ms & S & 0.567 & 0.351 & 0.504 & 0.400 & {\bf 0.89} & 0.506 & 0.398 & {\bf 0.89} \\
Pelican & T & 0.0965 & 0.816 & 0.0936 & 0.821 & 0.97 & 0.100 & 0.885 & {\it 1.04} \\
PUMA 560 & T & 0.0650 & 0.692 & 0.0646 & 0.781 & 1.000 & 0.0651 & 0.737 & 0.998 \\
Delta, 1 ms & T & 0.0153 & 0.918 & 0.0178 & 0.440 & {\it 1.16} & 0.0154 & 1.000 & {\it 1.006} \\
\bottomrule
\end{tabular}
\end{table}

\section{The Damping and Classical ILC, Commissioned Once}
\label{app:th-comm}

{\it Purpose:} This appendix supports the paragraph on the damping in Section~\ref{sec:gain} and the commissioning of classical ILC in Section~\ref{sec:protocol}, whose settings are in Table~\ref{tab:pA_settings}.

{\it The cautious law:} The law of {\it {\AA}str\"{o}m and Wittenmark} that Section~\ref{sec:gain} tested minimizes the expected squared error of the next velocity under the uncertainty of the model.  It thus damps the inversion by the covariance of $\hat{\mathbf{B}}_1$ itself~\cite{r-m:astrom-1995},
\begin{multline}
\left(\bm{\Xi} + n\,\bm{\Sigma}_{uu} + \mathbf{W}\right)\mathbf{u}_{\mathrm{sc}}(k) = \hat{\mathbf{B}}_1^T\left[\mathbf{v}_{\mathrm{des}}(k+1) - \bm{\chi}(k)\right] \\
- n\,\bm{\Sigma}_{u\cdot}\bm{\psi}_0 + \mathbf{W}\,\mathbf{u}_{\mathrm{sc}}(k-1),
\label{eq:th-cautious}
\end{multline}
where $\bm{\Sigma}_{uu}$ and $\bm{\Sigma}_{u\cdot}$ are the block and the rows of the covariance of every column of $\hat{\bm{\Theta}}$ at the current input, and $\bm{\psi}_0$ is the regressor without it.

{\it The damping:} Algorithm~\ref{alg:th-epscomm} commissions the damping, and with it the velocity of the reference where the velocity is differenced, once per robot and sensor.  %
The setups with differenced velocities were commissioned with the full weight and the damping cap of Equation~\ref{eq:caprule}.  %
Table~\ref{tab:th-eps} lists, for the setups of this paper, the damping chosen, the error of the ELSTR with it, and the error at $10^{-3}$.
The damping chosen lowered the error by 19 to 32\% on the PUMA 560 and the two Delta robots with differenced velocities, and by at most 3\% on the other setups.  Those two Delta robots took $\varepsilon = 1$.  %
On the serial six-link chain a damping with a smaller error lost more repetitions than the damping $10^{-3}$ on the tuning seeds and was not chosen.  %

\begin{algorithm}[!t]
\caption{The Damping and the Velocity of the Reference, Commissioned Once per Robot and Sensor}
\label{alg:th-epscomm}
\begin{algorithmic}[1]
\Require the robot and its sensor on the nominal task, the tuning seeds $\mathcal{S}$ (101 to 104 on the realistic robots, else 101 to 106)
\State $\mathcal{E} \gets \{10^{-4}, 10^{-3}, 10^{-2}, 10^{-1}, 1\}$
\For{pass $= 1, 2$}
    \For{$\varepsilon \in \mathcal{E}$ not yet run, and every seed $s \in \mathcal{S}$}
        \State run the ELSTR with its own gain and the damping $\varepsilon$ for 30 repetitions
        \State $J_s(\varepsilon) \gets$ the mean position error of repetitions 21 to 30, $L_s(\varepsilon) \gets$ its lost repetitions
    \EndFor
    \State $J(\varepsilon) \gets \mathrm{median}_s J_s(\varepsilon)$, $L(\varepsilon) \gets \mathrm{mean}_s L_s(\varepsilon)$
    \State $\varepsilon^* \gets \arg\min J(\varepsilon)$ over the $\varepsilon$ with $L(\varepsilon) \le L(10^{-3})$
    \If{$\varepsilon^*$ is the largest or the smallest tried}
        \State add $10\,\varepsilon^*$ or $\varepsilon^*/10$ to $\mathcal{E}$
    \Else
        \State \textbf{break}
    \EndIf
\EndFor
\If{the velocity is differenced}
    \State run the ELSTR with $\varepsilon^*$ and the projection for 30 repetitions on every seed, once with the derivative of the reference and once with its backward difference
    \State keep the one with the smaller median over the seeds of the mean position error of repetitions 21 to 30
\EndIf
\State \Return $\varepsilon^*$ and the velocity of the reference, for every member, task, trip, load, and noise level of this robot and sensor
\end{algorithmic}
\end{algorithm}

\begin{table}[!t]
\centering\scriptsize
\caption{The damping commissioned once per robot and sensor on the nominal task (Algorithm~\ref{alg:th-epscomm}): the damping chosen, the error of the ELSTR with it (mrad), the error at $10^{-3}$, and their ratio.  Each error is the median over the tuning seeds of the mean of repetitions 21 to 30.  The six-link chains are commissioned at N1 and keep the damping at N0.}
\label{tab:th-eps}
\setlength{\tabcolsep}{3pt}
\begin{tabular}{@{}llcrrr@{}}
\toprule
Robot & Setup & $\varepsilon$ & Error & At $10^{-3}$ & Ratio \\
\midrule
Six-link, serial & N1 & $10^{-3}$ & 65.3 & 65.3 & 1.000 \\
Six-link, absolute & N1 & $10^{-4}$ & 12.4 & 12.8 & 0.97 \\
Pelican & S & $10^{-4}$ & 0.662 & 0.663 & 0.999 \\
Pelican & T & $10^{-3}$ & 0.109 & 0.109 & 1.000 \\
Pelican & G & $10^{-3}$ & 0.0706 & 0.0706 & 1.000 \\
PUMA 560 & S & $10^{-1}$ & 0.144 & 0.179 & 0.81 \\
PUMA 560 & T & $10^{-2}$ & 0.0664 & 0.0665 & 0.999 \\
PUMA 560 & G & $10^{-3}$ & 0.0370 & 0.0370 & 1.000 \\
Delta, 1 ms & S & 1 & 0.0986 & 0.130 & 0.76 \\
Delta, 1 ms & T & $10^{-3}$ & 0.0155 & 0.0155 & 1.000 \\
Delta, 2 ms & S & 1 & 0.343 & 0.506 & 0.68 \\
Delta, 2 ms & T & $10^{-3}$ & 0.0429 & 0.0429 & 1.000 \\
\bottomrule
\end{tabular}
\end{table}

{\it Classical ILC:} Its learning gain, phase lead, and cutoff are searched over $\phi \in \{0.25, 0.5, 1\}$, $\nu_{\mathrm{L}} \in \{1, 3, 6\}$ samples, and $f_c \in \{2, 5, 10\}$ Hz.  %
On the six-link chains the search also covers $\omega_n \in \{10, 20, 40\}$ rad/s, 81 settings in all, against 27 for each of the two feedbacks on the Pelican and the PUMA 560.
On the Delta robot the search is over $\phi \in \{0.25, 0.5, 1\}$, $\nu_{\mathrm{L}} \in \{2, 5, 10\}$, and $f_c \in \{10, 20, 40\}$ Hz, with $\omega_n$ of the PD+ feedback tuned first.  %
Each search is extended past every edge of its best setting, up to three rounds while the best improves.
The gains are halved or doubled, the cutoff divided or multiplied by 1.6, and the lead moved by $-2$ or $+3$ samples, or halved or doubled on the Delta robot.  %
Each setting is scored by the mean over the seeds of the mean position error of repetitions 21 to 30 of 30 runs of the nominal task.  The tuning seeds are 101 to 106, or 101 to 104 on the Delta robot.  %
Both feedbacks are commissioned on the realistic robots, and the results take, in every condition, the better of the two by its median.
Table~\ref{tab:th-ilc} lists the setting of each feedback, of which Table~\ref{tab:pA_settings} lists the one that tracked better on the nominal task.

\begin{table}[!t]
\centering\scriptsize
\caption{Classical ILC commissioned once per robot and sensor on the identically repeated task.  The table lists the natural frequency $\omega_n$ (rad/s) of its feedback.  On the PD and on the PD+ feedback, it lists the learning gain $\phi$, the phase lead $\nu_{\mathrm{L}}$ (samples), and the cutoff $f_c$ (Hz) of Equation~\ref{eq:ilc}.  The six-link chains have the PD feedback only and keep the settings of N1 at N0.  $^{\dagger}$The gains of~\cite{r-m:campa-2004}, as in Table~\ref{tab:pA_settings}.}
\label{tab:th-ilc}
\setlength{\tabcolsep}{2.5pt}
\begin{tabular}{@{}llrrrrrrr@{}}
\toprule
& & & \multicolumn{3}{c}{PD} & \multicolumn{3}{c}{PD+} \\
\cmidrule(lr){4-6}\cmidrule(lr){7-9}
Robot & Setup & $\omega_n$ & $\phi$ & $\nu_{\mathrm{L}}$ & $f_c$ & $\phi$ & $\nu_{\mathrm{L}}$ & $f_c$ \\
\midrule
Six-link, serial & N0, N1 & 160 & 0.5 & 6 & 10 & -- & -- & -- \\
Six-link, absolute & N0, N1 & 10 & 0.5 & 3 & 40.96 & -- & -- & -- \\
Pelican & S & $^{\dagger}$ & 0.5 & 6 & 10 & 0.25 & 9 & 10 \\
 & T & $^{\dagger}$ & 0.5 & 6 & 10 & 0.25 & 6 & 16 \\
 & G & $^{\dagger}$ & 0.5 & 6 & 10 & 0.25 & 6 & 16 \\
PUMA 560 & S & 20 & 0.125 & 1 & 5 & 0.25 & 1 & 40.96 \\
 & T & 20 & 0.5 & 3 & 25.6 & 0.5 & 3 & 16 \\
 & G & 20 & 0.5 & 3 & 40.96 & 0.5 & 6 & 25.6 \\
Delta, 1 ms & S & 280 & 1 & 1 & 10 & 0.5 & 2 & 102.4 \\
 & T & 560 & 1 & 5 & 40 & 0.25 & 5 & 64 \\
Delta, 2 ms & S & 200 & 0.5 & 1 & 10 & 1 & 2 & 40 \\
 & T & 280 & 0.5 & 1 & 102.4 & 0.25 & 1 & 102.4 \\
\bottomrule
\end{tabular}
\end{table}

\section{Further Results on the Bounds}
\label{app:th-bounds}

This appendix supports Section~\ref{sec:bounds}.
It provides the lemma behind the projection of Section~\ref{sec:law}, the lemma behind the visited directions of Section~\ref{sec:bounds_weak}.  It also provides a proposition on directional forgetting and the worst-case floor of the noise with constant parameters against which Proposition~\ref{prop:ms} is compared.

\subsection{The Projection}
\label{app:th-proj}

The projection of Section~\ref{sec:law} raises each diagonal entry of the $\hat{\mathbf{B}}_1$ that the law inverts to at least $f\,b_l^0$, where $b_l^0$ is the median of that entry over repetition 0 and $f = 0.2$.  It does so only when every $b_l^0$ is positive.
On the rigid arms driven by their torques the true input gain is about $T_s$ times the inverse of the inertia matrix times the torque limits.  The inverse of a positive definite matrix has a positive diagonal, so the projected model agrees with the plant on the sign of every diagonal entry.

\begin{lemma}[The Projection]
\label{lem:th-proj}
Let every $b_l^0 > 0$, let $\varepsilon > 0$, and let $\hat{\mathbf{B}}_{1,\mathrm{p}}$ be the input gain after the projection, from which the law forms $\bm{\Xi}$, $\bar{g}$, and $\mathbf{W}$.
Then at every sample,
\begin{enumerate}
\item[(a)] $[\hat{\mathbf{B}}_{1,\mathrm{p}}]_{ll} \ge f\,b_l^0 > 0$ for every joint $l$,
\item[(b)] $\bar{g} = \tr(\bm{\Xi})/n \ge \bar{g}_0 = f^2\sum_{l=1}^{n}(b_l^0)^2/n > 0$, and
\item[(c)] $\bm{\Xi} + \mathbf{R} + \mathbf{W} \succeq \varepsilon\,\bar{g}_0\,\mathbf{I}$, so the law of Equation~\ref{eq:law} is defined, whatever the conditioning of $\hat{\mathbf{B}}_{1,\mathrm{p}}$, and $\|(\bm{\Xi} + \mathbf{R} + \mathbf{W})^{-1}\| \le 1/(\varepsilon\bar{g}_0)$.
\end{enumerate}
\end{lemma}

\begin{proof}
(a) The floor replaces every diagonal entry below $f\,b_l^0$ by $f\,b_l^0$, and the guard adds a nonnegative multiple of $\mathbf{I}$, which can only raise the diagonal.
(b) $\tr(\bm{\Xi}) = \|\hat{\mathbf{B}}_{1,\mathrm{p}}\|_F^2 \ge \sum_l [\hat{\mathbf{B}}_{1,\mathrm{p}}]_{ll}^2 \ge f^2\sum_l (b_l^0)^2$ by (a).
(c) With $\mathbf{W} = \rho\bm{\Xi}$ and $\mathbf{R} = \varepsilon\bar{g}\mathbf{I}$, $\bm{\Xi} + \mathbf{R} + \mathbf{W} = (1+\rho)\bm{\Xi} + \varepsilon\bar{g}\mathbf{I} \succeq \varepsilon\bar{g}_0\mathbf{I}$, since $\bm{\Xi} \succeq \mathbf{0}$, and (b) yields the floor.
\end{proof}

The damping alone would keep the law defined if $\bar{g}$ stayed away from zero, and the projection is what keeps it there.
Without it, a model whose input gain collapses toward zero makes $\bar{g}$, and with it the damping, collapse too, and the law may invert a nearly singular matrix.
In the closed-loop pilot of Appendix~\ref{app:th-runtime}, the projection removed the large errors of the first repetitions of the law without it, with no change at convergence.  Without the projection, the worst repetition reached 1.8~rad on the Pelican with differenced velocities.  %

\subsection{The Directions That the Loop Visits}
\label{app:th-dir}

The lower bound on the information matters only along the directions in which the next regressor points.
Section~\ref{sec:bounds_weak} uses the following lemma with $\bm{\Pi}$ the projector on the span of the regressors of a window.

\begin{lemma}[Visited Directions]
\label{lem:th-dir}
Let $\mathbf{Y} \succ \mathbf{0}$, let $\bm{\Pi}$ be an orthogonal projector, and let $\mathbf{Y} \succeq y_\Pi\,\bm{\Pi}$ with $y_\Pi > 0$.
Then every vector $\mathbf{x}$ obeys
\begin{equation}
\mathbf{x}^T\mathbf{Y}^{-1}\mathbf{x} \le \left(\frac{\|\bm{\Pi}\mathbf{x}\|}{\sqrt{y_\Pi}} + \frac{\|(\mathbf{I}-\bm{\Pi})\mathbf{x}\|}{\sqrt{\lambdacirc_{\min}(\mathbf{Y})}}\right)^2.
\label{eq:th-dir}
\end{equation}
\end{lemma}

\begin{proof}
The norm $\|\mathbf{x}\|_{\mathbf{Y}^{-1}} = (\mathbf{x}^T\mathbf{Y}^{-1}\mathbf{x})^{1/2}$ obeys the triangle inequality, so it suffices to bound its two parts.
For $\mathbf{y} = (\mathbf{I}-\bm{\Pi})\mathbf{x}$, $\mathbf{y}^T\mathbf{Y}^{-1}\mathbf{y} \le \|\mathbf{y}\|^2/\lambdacirc_{\min}(\mathbf{Y})$.
For $\mathbf{y} = \bm{\Pi}\mathbf{x}$, $\mathbf{y}^T\mathbf{Y}^{-1}\mathbf{y} = \max_{\mathbf{z}}(2\mathbf{z}^T\mathbf{y} - \mathbf{z}^T\mathbf{Y}\mathbf{z}) \le \max_{\mathbf{z}}(2(\bm{\Pi}\mathbf{z})^T\mathbf{y} - y_\Pi\|\bm{\Pi}\mathbf{z}\|^2) = \|\mathbf{y}\|^2/y_\Pi$, since $\mathbf{z}^T\mathbf{y} = (\bm{\Pi}\mathbf{z})^T\mathbf{y}$.
\end{proof}

Theorem~\ref{th:window} yields $y_\Pi$ as $(\underline{\pi}_{\mathrm{T}}\bar{\lambda}'_{\min})^{N_0+N_{\mathrm{r}}-2}/\sigma^2$ times the smallest nonzero eigenvalue of $\bm{\Psi}_{\mathcal{W}}$, even where the window does not excite every direction.  Lemma~\ref{lem:lyap}d bounds the prediction error of a prior by its error quadratic times the square in Equation~\ref{eq:th-dir}.
The lemma locates where the error can grow, rather than computing how much.

\subsection{Directional Forgetting}
\label{app:th-df}

Directional forgetting~\cite{r-m:kulhavy-1984,r-m:bittanti-1990,r-m:cao-2000}, which Section~\ref{sec:bounds} names as a remedy for the windup of the LSTR and Section~\ref{sec:res_long} runs, forgets only along the regressor of the update.
In information form, the prior of node $k$ of the LSTR is then
\begin{equation}
\mathbf{Y}^{-} = \mathbf{Y} - (1-\bar{\lambda}_{\mathrm{r}})\,\frac{\mathbf{Y}\bm{\psi}\bm{\psi}^T\mathbf{Y}}{\bm{\psi}^T\mathbf{Y}\bm{\psi}},  %
\label{eq:th-df}
\end{equation}
where $\mathbf{Y}$ is the information of node $k$ after the previous repetition and $\bm{\psi}$ the regressor about to be measured, against $\mathbf{Y}^{-} = \bar{\lambda}_{\mathrm{r}}\mathbf{Y}$ with exponential forgetting.
For a symmetric $\mathbf{M} \succ \mathbf{0}$ we write $\mathbf{M}^{\perp} = \mathbf{M} - \mathbf{M}\bm{\psi}\bm{\psi}^T\mathbf{M}/(\bm{\psi}^T\mathbf{M}\bm{\psi})$, the information of $\mathbf{M}$ that the regressor does not reach.

\begin{proposition}[Directional Forgetting]
\begin{enumerate}
\item[(a)] \phantomsection\label{prop:th-df}$\mathbf{Y}^{-} \succeq \bar{\lambda}_{\mathrm{r}}\mathbf{Y}$, and along every $\bm{\xi}$ with $\bm{\xi}^T\mathbf{Y}\bm{\psi} = 0$ nothing is forgotten, $\bm{\xi}^T\mathbf{Y}^{-}\bm{\xi} = \bm{\xi}^T\mathbf{Y}\bm{\xi}$.
\item[(b)] Let the regressor of node $k$ be the same $\bm{\psi} \ne \mathbf{0}$ in every repetition from $i_0$ on.
With directional forgetting, for every $i > i_0$, whatever the number of repetitions,
\begin{equation}
\mathbf{Y}_{\mathrm{L},i}(k) \succeq \mathbf{Y}_{\mathrm{L},i_0}^{\perp}(k) + \bm{\psi}\bm{\psi}^T/\sigma^2 \succ \mathbf{0}.
\label{eq:th-df_floor}
\end{equation}
With exponential forgetting, $\bm{\xi}^T\mathbf{Y}_{\mathrm{L},i}(k)\,\bm{\xi} = \bar{\lambda}_{\mathrm{r}}^{\,i-i_0}\,\bm{\xi}^T\mathbf{Y}_{\mathrm{L},i_0}(k)\,\bm{\xi} \to 0$ for every $\bm{\xi}$ with $\bm{\xi}^T\bm{\psi} = 0$.
\end{enumerate}
\end{proposition}

\begin{proof}
(a) With the unit vector $\mathbf{a} = \mathbf{Y}^{1/2}\bm{\psi}/\|\mathbf{Y}^{1/2}\bm{\psi}\|$, Equation~\ref{eq:th-df} reads $\mathbf{Y}^{-} = \mathbf{Y}^{1/2}(\mathbf{I} - (1-\bar{\lambda}_{\mathrm{r}})\mathbf{a}\mathbf{a}^T)\mathbf{Y}^{1/2}$, and $\mathbf{I} - (1-\bar{\lambda}_{\mathrm{r}})\mathbf{a}\mathbf{a}^T \succeq \bar{\lambda}_{\mathrm{r}}\mathbf{I}$.
If $\bm{\xi}^T\mathbf{Y}\bm{\psi} = 0$, the subtracted term of Equation~\ref{eq:th-df} vanishes on $\bm{\xi}$.
(b) For $\mathbf{M} \succ \mathbf{0}$, minimizing over $t$ yields $\bm{\xi}^T\mathbf{M}^{\perp}\bm{\xi} = \min_t (\bm{\xi} - t\bm{\psi})^T\mathbf{M}(\bm{\xi} - t\bm{\psi})$, so $\mathbf{M}^{\perp} \succeq \mathbf{0}$, $\mathbf{M}^{\perp}\bm{\psi} = \mathbf{0}$, and $\bm{\xi}^T\mathbf{M}^{\perp}\bm{\xi} = 0$ only for $\bm{\xi}$ parallel to $\bm{\psi}$.
Write $\mathbf{Y}_i = \mathbf{Y}_{\mathrm{L},i}(k)$.
Equation~\ref{eq:th-df} is $\mathbf{Y}^{-}_i = \mathbf{Y}_i^{\perp} + \bar{\lambda}_{\mathrm{r}}\mathbf{Y}_i\bm{\psi}\bm{\psi}^T\mathbf{Y}_i/(\bm{\psi}^T\mathbf{Y}_i\bm{\psi}) \succeq \mathbf{Y}_i^{\perp}$, and the measurement yields $\mathbf{Y}_{i+1} = \mathbf{Y}^{-}_i + \bm{\psi}\bm{\psi}^T/\sigma^2$.
Then $\bm{\xi}^T\mathbf{Y}_{i+1}^{\perp}\bm{\xi} = \min_t (\bm{\xi} - t\bm{\psi})^T\mathbf{Y}_{i+1}(\bm{\xi} - t\bm{\psi}) \ge \min_t (\bm{\xi} - t\bm{\psi})^T\mathbf{Y}_i^{\perp}(\bm{\xi} - t\bm{\psi}) = \bm{\xi}^T\mathbf{Y}_i^{\perp}\bm{\xi}$, since $\mathbf{Y}_i^{\perp}\bm{\psi} = \mathbf{0}$.
So $\mathbf{Y}_i^{\perp} \succeq \mathbf{Y}_{i_0}^{\perp}$ for $i \ge i_0$, and $\mathbf{Y}_{i+1} \succeq \mathbf{Y}_i^{\perp} + \bm{\psi}\bm{\psi}^T/\sigma^2 \succeq \mathbf{Y}_{i_0}^{\perp} + \bm{\psi}\bm{\psi}^T/\sigma^2$.
The last sum is positive definite, since $\mathbf{Y}_{i_0}^{\perp}$ vanishes only along $\bm{\psi}$, where $\bm{\psi}\bm{\psi}^T/\sigma^2$ is positive.
With exponential forgetting, $\mathbf{Y}_{i+1} = \bar{\lambda}_{\mathrm{r}}\mathbf{Y}_i + \bm{\psi}\bm{\psi}^T/\sigma^2$, and the second term adds nothing along a $\bm{\xi}$ with $\bm{\xi}^T\bm{\psi} = 0$.
\end{proof}

Part (b) is the windup of Proposition~\ref{prop:lstr_info}c in its simplest form, a regressor that repeats exactly.
With exponential forgetting every direction that the repeated regressor does not reach loses its information geometrically, and with directional forgetting none does.
A plant that changes at repetition $j_{\mathrm{s}}$ adds to the error quadratic of every member a term of the order of $\bar{Y}\Delta^2$ (Lemma~\ref{lem:lyap}c), whatever $j_{\mathrm{s}}$.  The prediction error is that quadratic times $\bm{\psi}^T\bm{\Sigma}_{\mathrm{c}}\bm{\psi}$ (Lemma~\ref{lem:lyap}d).
For the ELSTR under (C1), and for the LSTR with directional forgetting on a repeated regressor, that factor is bounded uniformly in $j_{\mathrm{s}}$.
For the LSTR with exponential forgetting and exact data, along the directions that its repetitions stopped exciting it grows as $\bar{\lambda}_{\mathrm{r}}^{-j_{\mathrm{s}}}$.  The bound on its prediction error after the change thus grows with the number of repetitions that came before it.
Whether the error itself follows the bound depends on the direction in which the change moves the regressor, which the bounds do not fix.
Appendix~\ref{app:th-runtime} records this factor in the long runs.

\subsection{The Worst-Case Floor of the Noise}
\label{app:th-floor}

Proposition~\ref{prop:ms} is compared in Section~\ref{sec:bounds_weak} with the worst-case bound with constant parameters.
With constant parameters the induction of the proof of Theorem~\ref{th:track}b needs no split for the change of the parameters.
Lemma~\ref{lem:lyap}b with $\zeta = (1-\bar{\lambda}_{\max})/(2\bar{\lambda}_{\max})$, Lemma~\ref{lem:lyap}c with $\Delta\bm{\Theta} = \mathbf{0}$, and Lemma~\ref{lem:lyap}a then yield, at every node,
\begin{equation}
V_j(k) \le (1+\zeta)\Big(\frac{1+\bar{\lambda}_{\max}}{2}\Big)^{j+k-1}V_{\mathrm{init}} + \frac{2(1+\bar{\lambda}_{\max})}{(1-\bar{\lambda}_{\max})^2}\,\frac{\bar{w}^2}{\sigma^2},  %
\label{eq:th-floor}
\end{equation}
since $\bar{\lambda}_{\max}(1+\zeta) = (1+\bar{\lambda}_{\max})/2$ and $1 + 1/\zeta = (1+\bar{\lambda}_{\max})/(1-\bar{\lambda}_{\max})$.
Its floor is $9{,}900\,\bar{w}^2/\sigma^2$ at $\bar{\lambda}_{\max} = 0.98$.
For an equation error uniform in $[-\bar{w}, \bar{w}]$ on one output, $\tr\mathbf{Q}_w = \bar{w}^2/3$, and the floor of Proposition~\ref{prop:ms}, $(\tr\mathbf{Q}_w/\sigma^2)/(1-\bar{\lambda}_{\max})$, is $16.7\,\bar{w}^2/\sigma^2$, lower by a factor of 594.  %

\section{The Run-Time Check and the Windup in the Long Runs}
\label{app:th-runtime}

{\it Purpose:} This appendix supports the run-time check of Section~\ref{sec:bounds_cert} and the reading of the burst of the LSTR in Sections~\ref{sec:bounds} and~\ref{sec:res_long}.

{\it The run-time check:} The closed-loop pilot ran the ELSTR on the repeated task of the Pelican with differenced velocities for 120 repetitions.  It ran with the law without the projection (V0), with the projection (V1), and with the projection and a small dither (V2).  It also ran with the projection and the backward difference of the reference as its velocity (V3), which is the law of Section~\ref{sec:law} on this setup.  %
It logged every sample of the first three and the last three repetitions of three seeds, and Table~\ref{tab:th-cert_pilot} lists the quantities of the certificate of Definition~\ref{def:cert} on those logs.
The run kept (C1) to (C3) with $\underline{y}{}_{\mathrm{c}} \ge 0.086$ in every variant and $\underline{c} = 0.351$.  %
The projection, acting on 6 to 9\% of the samples, shrank the largest velocity error from 618 to 5.4~rad/s.  It shrank the corridor of the check from 7.8~rad, wider than the range of the joints, to 0.079~rad.  The differenced reference shrank the corridor further, to 0.032~rad.

\begin{table}[!t]
\centering\scriptsize
\caption{The run-time check on the closed-loop pilot (Pelican, S setup, repeated task, 3 seeds, the first three and the last three of 120 repetitions, every sample).  $\underline{y}{}_{\mathrm{c}}$: the smallest information of the model that the law inverts.  $\underline{c}$: the smallest position gain.  $|p+s|$: the largest velocity error beyond the first 25 samples (rad/s).  Corridor: the largest over the joints and repetitions of $\max(|e_l(25)|, (T_s\max|p_l+s_l| + \bar{d}_l)/c_l)$ (rad), with the sampling term $\bar{d}_l$ of the derivative of the reference, at most $7.9 \times 10^{-4}$~rad, so conservative for V3.  Error: the largest measured position error beyond the first 25 samples (rad).  Ratio: the largest error of one joint over its own corridor, at most 1 since the check is an identity.  Proj.: the share of the samples where the projection acted.}
\label{tab:th-cert_pilot}
\setlength{\tabcolsep}{2.5pt}
\begin{tabular}{@{}lrrrrrrr@{}}
\toprule
Law & $\underline{y}{}_{\mathrm{c}}$ & $\underline{c}$ & $|p+s|$ & Corridor & Error & Ratio & Proj. \\
\midrule
V0, no projection & 0.087 & 0.351 & 618 & 7.77 & 7.75 & 0.997 & 0 \\
V1, projection & 0.086 & 0.351 & 5.37 & 0.079 & 0.054 & 0.882 & 7.4\% \\
V2, + dither & 0.087 & 0.351 & 2.44 & 0.037 & 0.021 & 0.854 & 6.1\% \\
V3, + differenced ref. & 0.086 & 0.351 & 2.06 & 0.032 & 0.018 & 0.723 & 9.0\% \\
\bottomrule
\end{tabular}
\end{table}

{\it The information in the long runs:} The long runs of Section~\ref{sec:res_long} logged the covariance of the lattice estimate at five nodes of the task after every repetition, which shows whether the information stays in a band over 600 repetitions.  %
Table~\ref{tab:th-cert_band} lists its smallest value over the five nodes, for the LSTR, the LSTR with directional forgetting, the ELSTR, and the H-ELSTR, in the runs with the payload step.
Over the eight long runs, with and without the step, the smallest information of the LSTR fell between repetitions 100 and 600 in every run.  It fell to a median of 0.056 of its value (0.017 to 0.12).  %
That of the LSTR with directional forgetting rose, to a median of 2.6 times its value (1.1 to 3.8).  It never fell below that of its seed, as Proposition~\ref{prop:th-df}b predicts for a regressor that repeats exactly.  The noise makes that repetition only approximate here.
That of the ELSTR did not trend to zero.
It stayed above 0.047 over all runs and repetitions, with a median ratio of 0.59 (0.12 to 3.6) between the two repetitions, and the H-ELSTR did the same, above 0.047.  %
In these runs the LSTR exhibited a burst at the payload step on the Pelican, with a worst repetition of 828~mrad after repetition 100.  The LSTR with directional forgetting reached 2.7~mrad and the ELSTR 2.4~mrad (Section~\ref{sec:res_long}).  %
At the five logged nodes, however, the smallest information of the LSTR just before the step on the Pelican, 0.83, was still above that of the ELSTR, 0.25.  The windup that the burst needs, along the direction of the regressor after the step, is thus not visible in what was logged there.

\begin{table}[!t]
\centering\scriptsize
\caption{The smallest information of the lattice estimate at five nodes of the task after the repetition of the column, in the long runs with the payload of 30\% from repetition 300 onward.  It is the inverse of the largest eigenvalue of its covariance, the smallest over the nodes, and the median over 10 seeds.  LSTR (DF): the LSTR with directional forgetting.  Every run starts from the seed of the STR of repetition 0, so the first column is the same for every member.}
\label{tab:th-cert_band}
\setlength{\tabcolsep}{3pt}
\begin{tabular}{@{}llrrrrr@{}}
\toprule
 & & \multicolumn{5}{c}{After repetition} \\
\cmidrule(lr){3-7}
Setup & Member & 1 & 100 & 299 & 320 & 600 \\
\midrule
Six-link N0 & LSTR & 0.178 & 1.05 & 0.108 & 0.098 & 0.035 \\
 & LSTR (DF) & 0.178 & 4.65 & 6.48 & 6.66 & 8.55 \\
 & ELSTR & 0.178 & 0.190 & 0.192 & 0.224 & 0.609 \\
 & H-ELSTR & 0.178 & 0.199 & 0.190 & 0.223 & 0.566 \\
\midrule
Six-link N1 & LSTR & 0.089 & 0.131 & 0.033 & 0.031 & 0.011 \\
 & LSTR (DF) & 0.089 & 0.569 & 0.951 & 1.00 & 1.55 \\
 & ELSTR & 0.089 & 0.085 & 0.048 & 0.051 & 0.071 \\
 & H-ELSTR & 0.089 & 0.083 & 0.049 & 0.052 & 0.090 \\
\midrule
Pelican S & LSTR & 62.7 & 13.4 & 0.834 & 4.79 & 0.239 \\
 & LSTR (DF) & 62.7 & 88.6 & 93.7 & 226 & 306 \\
 & ELSTR & 62.7 & 0.928 & 0.253 & 0.556 & 0.110 \\
 & H-ELSTR & 62.7 & 0.884 & 0.257 & 0.520 & 0.117 \\
\midrule
PUMA 560 S & LSTR & 3.05 & 2.68 & 2.09 & 4.23 & 0.291 \\
 & LSTR (DF) & 3.05 & 9.16 & 19.0 & 22.5 & 34.5 \\
 & ELSTR & 3.05 & 1.43 & 0.577 & 0.700 & 0.570 \\
 & H-ELSTR & 3.05 & 1.43 & 0.579 & 0.699 & 0.573 \\
\bottomrule
\end{tabular}
\end{table}

{\it The windup along the regressor:} A direct check followed.
On the Pelican and the PUMA 560 with the payload step, the estimators recorded the variance ratio $\bm{\psi}^T\bm{\Sigma}_{\mathrm{c}}\bm{\psi}/\sigma^2$ at every update of every node (Table~\ref{tab:th-cert_windup}).  This ratio is the variance of the prior along the regressor relative to the noise and the factor of Lemma~\ref{lem:lyap}d that sets the size of the correction.  %
On the Pelican, the variance ratio of the LSTR rose 369 times at the step.  This is of the order of the factor $\bar{\lambda}_{\mathrm{r}}^{-300} = 0.98^{-300} \approx 430$ by which its forgetting inflates, over 300 repetitions, a direction that no repetition excites.  That of every other member rose about 20 times, which the change of the regressor alone explains.
On the PUMA 560 the rise of the LSTR was smaller, 25 times, against at most 6.5 for the others.  So was its response to the step, a peak of 4.5 times its error before it, which is not a burst, against 22,375 on the Pelican (Section~\ref{sec:res_long}).  %
So a windup along the regressor after the step is there, and only in the LSTR, which agrees with the reading of Section~\ref{sec:bounds} without proving that it causes the burst.
In absolute terms, however, the variance of the ELSTR along the regressor was the larger, 17 against 0.58 before the step and 518 against 196 after it.  The reason is that its information stays bounded above (Theorem~\ref{th:elstr_bounds}a) and it never stops adapting.
What goes with the burst is therefore not the size of the gain but its sudden rise along a direction whose estimate is 300 repetitions old.  The ELSTR, which also learns within the trip, holds a recent estimate in every direction.

\begin{table}[!t]
\centering\scriptsize
\caption{The windup check: the variance ratio $\bm{\psi}^T\bm{\Sigma}_{\mathrm{c}}\bm{\psi}/\sigma^2$, the variance of the prior along the regressor relative to the noise, recorded at every update.  The table lists the largest over the nodes of the task at the repetition of the column (the median over 10 seeds), in the long runs with the payload of 30\% from repetition 300 onward.  Rise: the median over the seeds of the variance ratio at repetition 300, the first with the payload, over its mean over repetitions 290 to 299.  Worst: the median over the seeds of the largest error after repetition 100 (mrad).  For the H-ELSTR, the variance ratio of the ELSTR that it blends.}
\label{tab:th-cert_windup}
\setlength{\tabcolsep}{3pt}
\begin{tabular}{@{}llrrrrr@{}}
\toprule
 & & \multicolumn{3}{c}{Repetition} & & \\
\cmidrule(lr){3-5}
Setup & Member & 100 & 299 & 300 & Rise & Worst \\
\midrule
Pelican S & LSTR & 0.184 & 0.575 & 196 & 369 & 828 \\
 & LSTR (DF) & 0.080 & 0.038 & 0.995 & 22.7 & 2.70 \\
 & ELSTR & 16.6 & 17.3 & 518 & 19.3 & 2.39 \\
 & H-ELSTR & 16.2 & 18.9 & 563 & 18.4 & 1.85 \\
\midrule
PUMA 560 S & LSTR & 0.933 & 1.36 & 68.1 & 25.0 & 1.11 \\
 & LSTR (DF) & 0.325 & 0.096 & 0.642 & 6.5 & 0.344 \\
 & ELSTR & 41.8 & 67.5 & 264 & 1.3 & 0.430 \\
 & H-ELSTR & 19.7 & 107 & 518 & 2.7 & 0.435 \\
\bottomrule
\end{tabular}
\end{table}

\section{The Numerical Checks of the Bounds}
\label{app:th-numchecks}

This appendix supports Section~\ref{sec:bounds}.  The statements of that section were checked on two plants with one output, $n = 1$, that follow the model of Equation~\ref{eq:arx} exactly, with $T_s = 1$, $\sigma^2 = 1$, $p_0 = 1$, $\bar{\lambda} = \bar{\lambda}_{\mathrm{r}} = 0.98$, and the initial estimate $\hat{\bm{\theta}}_0 = (1, 0, 1, 0, 0)$ for $(a_1, a_2, b_1, b_2, h)$.  %
The scripts and their logs are available from the author.
The estimators run in information form, the LSTR seeded by the STR of repetition 0 with its covariance reset to $p_0\mathbf{I}$.

{\it The first plant:} Its parameters change along the task, $a_1 = 0.8 + 0.1\sin s$, $a_2 = 0.05\cos s$, $b_1 = 0.5 + 0.2\sin(s+1)$, $b_2 = 0.1 + 0.05\cos s$, and $h = 0.05\sin 2s$, with $s = 2\pi k/N$, so the input gain changes by $\pm 40$\%.  %
It runs a smooth target velocity, $\sin^2(\pi k/N)\sin(2\pi k/N)$, of $N = 240$ samples for 80 repetitions, under the one-step-ahead law with the input weight $\rho = 0.3$ and the input clipped to $\pm 5$, without the inflations, and with $\pi_{\mathrm{T}} = 0.5$.  %
The bound $\varpi_j(k) \le \bar{\lambda}_{\max}^{\,j+k-1}$ of Proposition~\ref{prop:exact} held at every node.
On the identical task with exact data, the smallest eigenvalue of the information of the LSTR at mid-task was $\bar{\lambda}_{\mathrm{r}}^{\,j}/p_0$ in every repetition, as Proposition~\ref{prop:lstr_info}b and c predict.
That of the ELSTR decayed at the same rate, from a level set in repetition 0, since the smooth reference and the exact data left one direction unexcited along time as well.
Both regulators tracked the reference anyway.
The tracking error of the LSTR settled within 5 repetitions, and that of the ELSTR fell more slowly.  The reason is that the parameters changed fast along this task and the lag of Theorem~\ref{th:elstr_bounds}c cost it more than the time direction gained.

{\it The second plant:} Its parameters are constant, $(a_1, a_2, b_1, b_2, h) = (0.6, 0.1, 0.5, 0.2, 0.05)$, or, where stated, change along the task as $a_1 = 0.6 + 0.04\sin s$, $a_2 = 0.1 + 0.02\cos s$, $b_1 = 0.5 + 0.08\sin(s+1)$, $b_2 = 0.2 + 0.02\cos s$, and $h = 0.05 + 0.02\sin 2s$, so the input gain changes by $\pm 16$\%.  %
It runs the position reference $q_d(k) = 0.6\sin^2(\pi k/N)[\sin(2\pi k/N) + 0.4\sin(7\pi k/N) + 0.3\sin(13\pi k/N)]$, of $N = 160$ samples, for 60 repetitions, under the law of Equation~\ref{eq:law}.  The law has $\varepsilon = 0.02$, $\rho = 0.3$, the position gain $c = 0.3$, the velocity of the reference its backward difference, and the input clipped to $\pm 50$.  %
Where stated, a dither of 0.05 times a fixed sequence of standard normal numbers is added to the input, the same in every trip, or in the odd trips only.  %

{\it Lemma~\ref{lem:lyap}, Theorem~\ref{th:track}, and Equation~\ref{eq:pos_rec}:} On the second plant, five relations held at every node to the rounding of the arithmetic.  They are the fusion inequality, the measurement identity, the bounds on $V$, the shortfall identity, and Equation~\ref{eq:pos_rec}.  %
With the smooth reference the motion did not excite the regressor along time, $\alpha_0 < 10^{-13}$, and Theorem~\ref{th:elstr_bounds}b provided no bound.  %
The dither yielded $\alpha_0 = 7.0 \times 10^{-5}$ with $N_0 = 12$.  %
The bounds on $\|\mathbf{p}\|$ then held at every node beyond $N_0$, but at mid-task of the last repetition the bound was $1.5 \times 10^{3}$ against a largest error of $3.8 \times 10^{-2}$ beyond $N_0$, with $\pi_{\mathrm{T}} = 0.5$.  %
On the identical trips the LSTR was the more accurate, with a largest error of $2.7 \times 10^{-3}$ in the trip before the last against $3.8 \times 10^{-2}$ for the ELSTR.  The smallest eigenvalue of the information of the LSTR at mid-task was $\bar{\lambda}_{\mathrm{r}}^{\,j}/p_0$, 0.98, 0.67, and 0.30 in repetitions 1, 20, and 59.  %
When the last trip moved the regressor into a direction that no earlier trip had excited, the largest error of the LSTR rose 52-fold, from $2.7 \times 10^{-3}$ to 0.14.  This is a fifth of its bound $(p_0\bar{\psi}^2 V_{\mathrm{s}})^{1/2} = 0.72$ of Theorem~\ref{th:track}d.  The largest error of the ELSTR rose from $3.8 \times 10^{-2}$ to $7.2 \times 10^{-2}$.  %
Without the dither both rose alike, to 0.18 and 0.17, since the time direction then does not inform the ELSTR along that direction either.  %

{\it Proposition~\ref{prop:exact}:} The identity of part (a) held to $2 \times 10^{-13}$ and $\varpi_j(k) = \bar{\lambda}^{\,j+k-1}$ to $10^{-14}$, with random weights too.  %
Section~\ref{sec:bounds_track} presents the check of part (b) and the rates of decay of the prediction errors.

{\it Theorem~\ref{th:window} and Lemma~\ref{lem:th-dir}:} With the dither in the odd trips only, the smallest eigenvalue of the information of the ELSTR in the even trips stayed at $1.29 \times 10^{-2}$ from repetition 40 onward.  This value is above the bound of $1.7 \times 10^{-8}$ of the theorem.  That of the LSTR, seeded with $\mathbf{I}/p_0$, fell as $\bar{\lambda}_{\mathrm{r}}^{\,j}/p_0$, to 0.31 in repetition 58.  %
Equation~\ref{eq:window_info} held at every node checked in five runs.  In all of them the excitation of the window of one sample and 12 repetitions, the only window that the LSTR can use, was zero to rounding, at most $4 \times 10^{-13}$ in magnitude.  %
With $y_\Pi$ taken from Theorem~\ref{th:window}, the bound of Equation~\ref{eq:th-dir} held but was not tighter than $\|\bm{\psi}\|^2/\lambdacirc_{\min}(\mathbf{Y})$, again because of the small constant of the theorem.  %

{\it Proposition~\ref{prop:noforget}:} Without forgetting, the weights of the columns of the lattice in the backward walk of the proof of part (c) were $1/\pi_{\mathrm{T}}$, 2 and 5 at $\pi_{\mathrm{T}} = 0.5$ and 0.2.  Their total was $j + k$, as in the proof of part (c).  %
The bound of part (a), the sum of part (b), and $\mathbf{Y} \succeq \mathbf{I}/p_0$ held at every node, and the largest prediction error of the ELSTR stayed near $2.5 \times 10^{-2}$ with $\pi_{\mathrm{T}} = 0.2$, as near $2.8 \times 10^{-2}$ with 0.5.  %

{\it Proposition~\ref{prop:ms}:} Over 30 runs of the second plant with an equation error uniform in $[-0.01, 0.01]$ and the dither, the mean of $V$ stayed within a factor of 1.3 to 3.1 of its bound.  For the worst-case bound of Equation~\ref{eq:th-floor} the factors were 17 to 375.  %
Consider a velocity that is the backward difference of encoder readings with independent errors of variance $\sigma_q^2$.  The covariance of the equation error of the second plant with the first velocity of the regressor is then $-(1 + 2a_1 - a_2)\,\sigma_q^2 = -2.1\,\sigma_q^2$.  An open-loop simulation of 200{,}000 samples with $\sigma_q = 10^{-3}$ yielded $-2.4\,\sigma_q^2$, within its standard error of $1.3\,\sigma_q^2$.  The condition of the proposition on the conditional mean thus fails, and least squares estimated $a_1$ as 0.598 against 0.600 (Section~\ref{sec:bounds_weak}).  %
\space %

\section{The Robots, the Sensing, and the Tasks in Full}
\label{app:res-setup}

{\it Purpose:} This appendix completes Section~\ref{sec:setup} with the details of the simulation, the robots, the sensing, the tasks, the controllers, and the measure that the section omits.

{\it The simulation:}
The plant is integrated by the fourth-order Runge-Kutta method with two steps per sample on the six-link chains and four on the realistic robots.  %
Every repetition starts at rest at the first point of its own reference.
A condition is a robot, a task, and a level of noise or a grade of sensing.
The evaluation uses the seeds 1 to 50 on the identically repeated tasks of the six-link chains and of the Pelican and the PUMA 560 with their own encoders.  It uses the seeds 1 to 10 with the encoders of grades 1 and 2 (Appendix~\ref{app:res-every}), and the seeds 1 to 20 elsewhere.  The commissioning uses the seeds 101 to 106, or 101 to 104 for the damping on the realistic robots and for classical ILC on the Delta robot.  %
Of the 48 conditions of Table~\ref{tab:pA_main}, 39 converged by the rule of Section~\ref{sec:measure} at 60 repetitions and 9 at 120, so that none needed 240.  %

{\it The aggressive tasks:}
The six-link chains start from zero, the Pelican from $(30, 0)$ degrees, and the PUMA 560 from $(0, -30, 60)$ degrees.  %
From rest at $\mathbf{q}_0$ the reference goes out to $\mathbf{q}_0 + \mathbf{q}_{\mathrm{a}}$ in half a stroke, with the amplitudes $\mathbf{q}_{\mathrm{a}}$ of Table~\ref{tab:pA_tasks}.  It then makes a full stroke to $\mathbf{q}_0 - \mathbf{q}_{\mathrm{a}}$ and one back, and returns home in half a stroke.  It rests 0.1 s at every reversal and 0.2 s at the start and the end.  %
A repetition has 1190 samples on the serial six-link chain, 770 on the absolute one, 746 on the Pelican, and 1106 on the PUMA 560.  On the Delta robot it has 400 samples, and 200 at its sample period of 2 ms.  %

{\it The six-link chains:}
The links are uniform, with viscous damping, from 0.40 down to 0.15 m long and from 2.0 down to 0.3 kg, with torque limits from 30 down to 5 N\,m.  %
Inverted, the serial chain could not be balanced from no prior model by any of the regulators.  The reason is that their velocity model has no position term with which to counter the gravity stiffness of its light last link, so it hangs.  %
With the absolute link angles $\mathbf{q}_{\mathrm{a}} = \mathbf{T}\mathbf{q}$, where $\mathbf{T}$ is the lower triangular matrix of ones for the serial chain, whose joint angles are relative, and the identity for the absolute one, the Lagrangian yields,
\begin{equation}
\mathbf{T}^T \mathbf{M}_{\mathrm{a}}(\mathbf{q}_{\mathrm{a}})\, \mathbf{T}\, \ddot{\mathbf{q}} = \bm{\tau} - \bm{\tau}_{\mathrm{f}}(\dot{\mathbf{q}}) - \mathbf{T}^T \left(\mathbf{C}_{\mathrm{a}}(\mathbf{q}_{\mathrm{a}})\, \dot{\mathbf{q}}_{\mathrm{a}}^2 + \frac{\partial \mathcal{V}}{\partial \mathbf{q}_{\mathrm{a}}}\right),  %
\label{app:res-eq-planar}
\end{equation}
where $\dot{\mathbf{q}}_{\mathrm{a}}^2$ is squared element by element, $M_{\mathrm{a},lj} = K_{lj}\cos(q_{\mathrm{a},l} - q_{\mathrm{a},j})$ plus $I_{c,l}$ when $l = j$, $C_{\mathrm{a},lj} = K_{lj}\sin(q_{\mathrm{a},l} - q_{\mathrm{a},j})$, and the potential is $\mathcal{V} = \pm g_{\mathrm{a}} \sum_l k_{g,l} \cos q_{\mathrm{a},l}$ for the inverted and the hanging chain.
The constants are $K_{lj} = \sum_i m_i d_{il} d_{ij}$ and $k_{g,l} = \sum_i m_i d_{il}$, where $d_{il}$ is the length of link $l$ for $l < i$, the distance of the center of mass of link $i$ from its joint for $l = i$, and 0 for $l > i$.
The friction is $\bm{\tau}_{\mathrm{f}}(\dot{\mathbf{q}}) = \mathbf{b} \odot \dot{\mathbf{q}} + \mathbf{c}_f \odot \tanh(\dot{\mathbf{q}}/v_c) + \mathbf{d}_f \odot |\tanh(\dot{\mathbf{q}}/v_c)|$, viscous plus a Coulomb term smoothed over $v_c = 0.05$ rad/s, with $\mathbf{c}_f$ and $\mathbf{d}_f$ the mean and the half difference of the Coulomb levels of the two directions.  %
Each level rises at low speed as in a Stribeck curve, $\bm{\tau}_{\mathrm{C}} + (\bm{\tau}_{\mathrm{S}} - \bm{\tau}_{\mathrm{C}})\, e^{-(\dot{q}/v_s)^2}$, from $\bm{\tau}_{\mathrm{C}}$, 6\% of the torque limits, to $\bm{\tau}_{\mathrm{S}} = 1.5\,\bm{\tau}_{\mathrm{C}}$, with $v_s = 0.1$ rad/s.  %

{\it The Pelican:}
Its links are 0.26 and 0.26 m long and weigh 6.5225 and 2.0458 kg, with their centers of mass at 0.0983 and 0.0229 m and inertias about them of 0.1213 and 0.0116 kg\,m$^2$~\cite{r-m:kelly-2005}.  %
Its friction is viscous (0.175 and 0.047 N\,m\,s/rad) and Coulomb (1.734 and 0.46 N\,m).  It was measured on the shoulder motor of an earlier arm of the same laboratory~\cite{r-m:reyes-1997} and scaled by the ratio of the torque limits, 4/15, for the elbow.  It was not fitted to the validation of Section~\ref{sec:robots}.  %
That validation ran with a sample period of 2.5 ms and viscous compensation only, as on the real arm~\cite{r-m:campa-2004}.  Without the Coulomb friction our model yields 0.16 and 0.57 mrad instead of 9.8 and 7.75 mrad, so the Coulomb friction causes the remaining error.  %

{\it The PUMA 560:}
It is modeled by the recursive Newton-Euler algorithm with the parameters of~\cite{r-m:armstrong-1986}.  These are the kinematic and inertial parameters and the motor and drive inertias at the joints (1.14, 4.71, and 0.83 kg\,m$^2$).  The parameters also include the gear ratios (62.61, 107.36, and 53.69) and the torque limits (97.6, 186.4, and 89.4 N\,m).  %
Its friction is that measured by~\cite{r-m:corke-1994}.  It is viscous (4.20, 8.10, and 3.15 N\,m\,s/rad, the means of the two directions) and Coulomb (8.43 and 8.26, 12.77 and 11.34, and 5.93 and 5.57 N\,m in the two directions).  %

{\it The Delta robot:}
It is that of Table~I of~\cite{r-m:wu-2024}, with upper arms of 0.375 m and parallelogram lower arms of 0.95 m.  Its base radius is 0.164 m and its platform radius 0.051 m.  The platform has 0.676 kg, the lumped mass is 0.157 kg, and the gear ratio is 15.  Its motors have a rotor inertia of $22 \times 10^{-4}$ kg\,m$^2$, a maximum torque of 105 N\,m, and a rotor damping of 0.05 N\,m\,s/rad.  %
The model is the usual lumped rigid one, in which every upper arm turns about its base axis.  The lumped mass and half of each lower-arm tube sit at the elbow, and the other half at the platform, which only translates.
The motor inertia reflected through the gear is 0.495 kg\,m$^2$ at each joint, and the Coulomb friction, 7.5 N\,m at the joint, is our estimate.  %
The cycle runs at the height $z = -0.90$ m.  %

\begin{table}[!t]
\centering\scriptsize
\caption{The grades of sensing and the robots that use them.  The encoders of grades 0, 1, and 2 are the robot's own, a 12-bit, and a 10-bit joint encoder.  Every grade but N has a computation time of 10\% of the sample period.}
\label{app:res-tab-sensing}
\setlength{\tabcolsep}{3pt}\setlength{\extrarowheight}{1.5pt}\setlength{\arrayrulewidth}{0.3pt}
\begin{tabular}{@{}>{\raggedright\arraybackslash}p{0.13\linewidth}>{\raggedright\arraybackslash}p{0.48\linewidth}>{\raggedright\arraybackslash}p{0.32\linewidth}@{}}
\toprule
Grade & Position and velocity & Robots \\
\midrule
\arrayrulecolor{black!22}
N0, N1 & the true states plus white noise, $\sigma_q = 0.01$ and 0.05 rad, $\sigma_v = 0.02$ and 0.1 rad/s & the six-link chains \\
\hline
S0, S1, S2 & encoder, the velocity differenced from it & Pelican (S0 to S2), PUMA 560 (S0, S1), Delta (S0) \\
\hline
T0, T1, T2 & encoder, and a velocity sensor with 0.01 rad/s of white noise & Pelican and PUMA 560 (T0 to T2), Delta (T0) \\
\hline
G0, G1, G2 & encoder, and gyros on the base and every link, a BNO055 in a non-fusion mode (a bandwidth of 116 Hz, read at every sample, 0.15 deg/s rms, bias 0.1 deg/s drifting by 0.002 deg/s per repetition) & Pelican and PUMA 560 (G0 to G2) \\
\arrayrulecolor{black}
\bottomrule
\end{tabular}
\end{table}

{\it Sensing:}
Table~\ref{app:res-tab-sensing} lists the grades.
In the G grades each joint velocity is the difference of two gyro rates.  We assume that a calibration at rest leaves the gyro a residual bias of 0.1 deg/s and that the temperature drifts it by 0.002 deg/s per repetition.  %
The fusion modes of the BNO055 output a rate only every 10 ms.  At the period of 5 ms of the Pelican and the PUMA 560, a rate held over two samples made the one-step-ahead law chatter at the torque limits.  The G grades therefore use a non-fusion mode.  %
The PUMA 560 has no S2 condition, since no setting of the regulators kept it stable there.  %

{\it The tasks that change:}
Whatever a regulator learned stays indexed by the sample, so the node $(j,k)$ of the lattice holds the $k$th sample of trip $j$ whatever its reference.  Every trip has the duration of the nominal task.
Every task of this paper is thus a small variation of one motion of fixed duration.
The four variants of a task family are fixed variants of the changing trip, the same for every seed.  %
The payload, drawn in every trip from 0 to 30\% of the mass of the last link, reaches 0.09, 0.61, and 1.81 kg on the six-link chains, the Pelican, and the PUMA 560.  On the Delta robot it is drawn from 0 to 0.3 kg on the platform.  %
Under the drift, the viscous and the Coulomb friction of repetition $j$ are scaled by,
\begin{equation}
f_d(j) = \left[1 + 0.5\left(1 - e^{-j/20}\right)\right] (1 + 0.05\,\xi_j),
\label{app:res-eq-drift}
\end{equation}
where $\xi_j$ is a standard normal draw.  %
Over the final three repetitions of all eight conditions with the drift, $j = 57$ to 59, the mean of this factor grows from 1.471 to 1.474.  This is about 0.1\% per repetition against the scatter of 5\%.  These conditions thus measure the controllers on a friction raised by about 47\%, after a drift that every learner has had time to follow.  %
For the size of the change (Appendix~\ref{app:res-every}), the changing trips of the Delta robot at 2 ms with a velocity sensor were also run at other sizes.  Their variation was scaled to 5, 10, and 40\% instead of 20\%.  The factors were then drawn from 0.95, 0.9, and 0.6 to 1, and the moves were scaled in the same proportion.  %

{\it The comparison controllers:}
The restarted STR starts again in every repetition from the same initial estimate $\hat{\bm{\Theta}}_0$, and the tables call it the STR.
The warm STR ran on the changing trips, the task families, and the repeated tasks, 32 conditions, and afterwards under the payload and the drift, 16 more.  %
Classical ILC on the task was commissioned on each of the 22 changing trips and task families.  The feedback of the nominal setting was made softer or stiffer, its natural frequency scaled by 0.5, 1, or 2.  The search ran over $\phi \in \{0.125, 0.25, 0.5, 1\}$, $\nu_{\mathrm{L}} \in \{1, 3, 6, 9\}$ samples, and $f_c \in \{5, 10, 16, 25.6, 41\}$ Hz, 240 settings and the nominal one.  %
Every setting ran 30 repetitions on the tuning seeds, and the setting kept has the smallest median error over repetitions 21 to 30 among those that lose no more repetitions than the nominal one.  %
Each ILC of the bank keeps the nominal setting and is updated only by the trips of its variant.
The task-flexible ILC was commissioned once per robot and sensor over $\phi \in \{0.25, 0.5, 1\}$, $\nu_{\mathrm{L}} \in \{1, 3, 6\}$ samples, and $f_c \in \{2, 5, 10\}$ Hz.  Up to two further rounds went one step past an edge of that grid, for 28 to 31 settings per setup.  Each setting ran for 30 repetitions on the six tuning seeds 101 to 106, on the Delta robot too.  It was scored, as classical ILC is, by the mean over the seeds of the mean error over repetitions 21 to 30.  %
The feedback alone runs on every task that changes and on the repeated tasks, the same repetitions as the learners, so its comparisons are paired too.  %

{\it The measure:}
A measure after a fixed number of repetitions would penalize the slower learners.  %
Consider the 246 pairs of a learning controller of the campaign and a condition of this paper.  The controllers are the STR, the LSTR, the ELSTR, the H-ELSTR, and classical ILC, on both of its feedbacks on the six repeated tasks of the realistic robots.  Of these pairs, 79 had an error at convergence more than 5\% below their error over repetitions 21 to 30, by the medians over the seeds.  %
On synthetic learning curves with 8\% noise per repetition, the estimate of the improvement of Section~\ref{sec:measure} reads zero for converged curves and for lost repetitions.  It flags a curve still improving by 1.3\% per repetition and yields at most 0.4\% for 20 converged curves at once.  %
The rule detects a controller that still improves, and not one whose error grows.  %
The baselines added later ran on the same seeds and to the same $R_f$ without the rule.  They are the warm STR, classical ILC on the task and the bank, W+ref, the task-flexible ILC, and the feedback alone on the repeated tasks.
By the same estimate the warm STR, classical ILC on the task, and the feedback alone had converged there.  So had the bank but on three task families, which were then run to 120 repetitions with every controller of those conditions (Section~\ref{sec:res_ilc}).  W+ref and the task-flexible ILC, which ran later, were not checked.  %
The error of a seed is the mean of its final 5\% of the repetitions, 3 at $R_f = 60$ and 6 at 120, and a lost repetition counts in it like any other.  %
The signed-rank test is computed exactly for up to 50 seeds without ties, so the smallest $p$-value possible is $2.0 \times 10^{-3}$ with 10 seeds, $1.9 \times 10^{-6}$ with 20, and $1.8 \times 10^{-15}$ with 50.  %

\section{Every Condition}
\label{app:res-every}

\begin{figure*}[!tp]
\centering
\includegraphics[width=\textwidth]{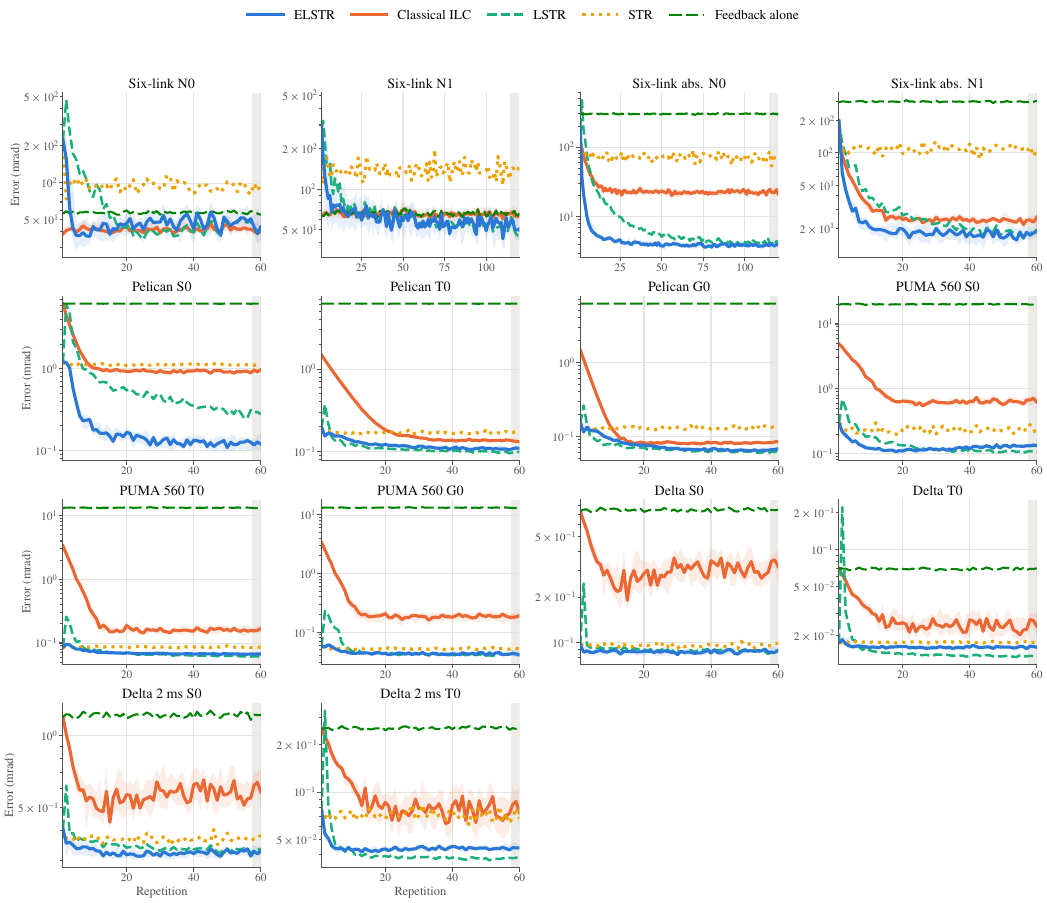}
\caption{The learning curves of the 14 changing trips: the median over the seeds of the error at every repetition up to $R_f$ (mrad, logarithmic axis).  The bands are the interquartile bands of the ELSTR and of classical ILC, the strongest of the condition.  The ELSTR is blue and solid, classical ILC orange and solid, and the LSTR aqua and dashed.  The STR restarted in every repetition is yellow and dotted, and the feedback of classical ILC alone green with long dashes.  The shaded strip is the final 5\% of the repetitions, over which the tables measure the error.}
\label{app:res-fig-trips}
\end{figure*}

\begin{figure*}[!tp]
\centering
\includegraphics[width=\textwidth]{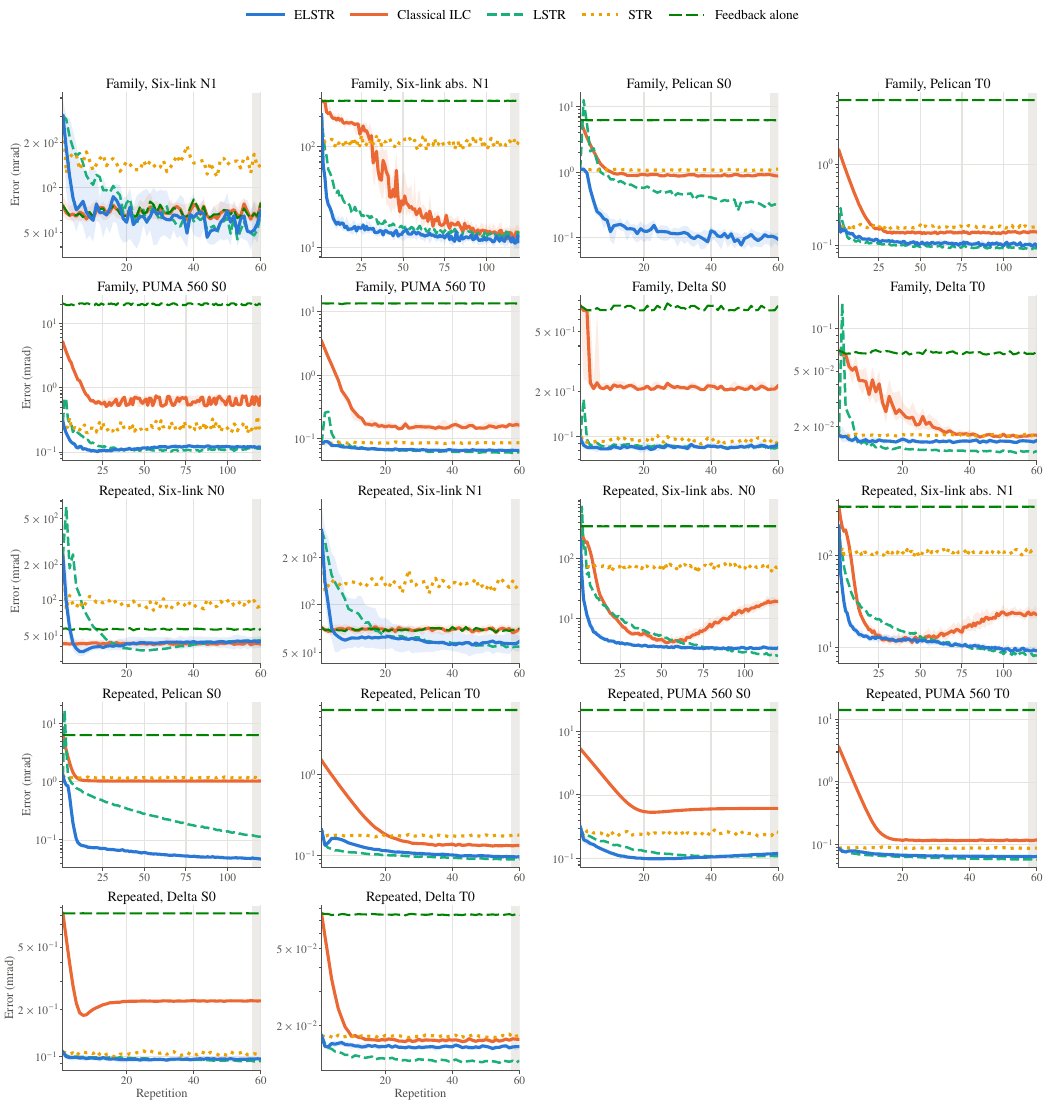}
\caption{The learning curves of the 8 task families and the 10 identically repeated tasks, as in Figure~\ref{app:res-fig-trips}.}
\label{app:res-fig-famrep}
\end{figure*}

\begin{figure*}[!tp]
\centering
\includegraphics[width=\textwidth]{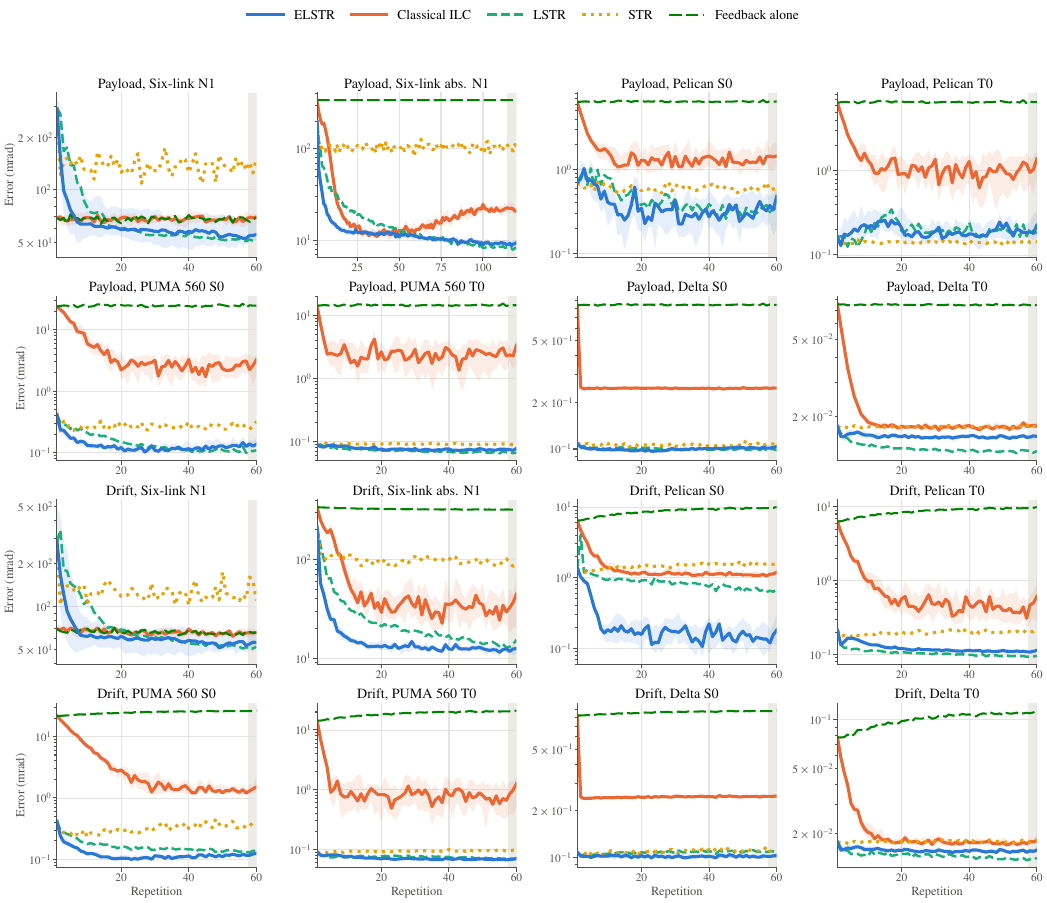}
\caption{The learning curves under the changing payload and the drifting friction, 8 conditions each, as in Figure~\ref{app:res-fig-trips}.}
\label{app:res-fig-paydrift}
\end{figure*}

This appendix presents every condition of Section~\ref{sec:results} in full, with the learning curves of every condition.  It also presents the long runs of Section~\ref{sec:res_long}, the size of the change of Section~\ref{sec:disc}, and the realistic robots with other encoders.
Table~\ref{app:res-tab-all} lists the error of every controller in each of the 48 conditions.  It also lists the ratios of the ELSTR to the restarted STR and to the LSTR and of the H-ELSTR to the ELSTR, with Holm's correction over the 48, as in Table~\ref{tab:pA_main}.  Table~\ref{tab:pA_main} provides the ratios to the strongest classical ILC, to the warm STR, and to W+ref.  %
The ELSTR tracked better than the restarted STR in 47 of the 48 conditions and worse in one, under the payload on the Pelican with a velocity sensor, with a median ratio of 0.51.  %
At convergence it tracked better than the LSTR in 6 conditions, worse in 22, and level in 20, with a median ratio of 1.07.  The H-ELSTR was level with the ELSTR in 46 conditions and better in 2.  %
Figures~\ref{app:res-fig-trips} to~\ref{app:res-fig-paydrift} show the learning curves of every condition, in the colors and line styles of Figure~\ref{fig:pA_curves}.  Each curve is the median over the seeds of the error at every repetition up to $R_f$, with the interquartile band for the ELSTR and classical ILC.

\begin{table*}[!p]\centering\scriptsize
\caption{Every condition of this paper: the error of every controller (mrad) and three ratios that Table~\ref{tab:pA_main} does not give.  Every controller of a condition runs to the same converged number of repetitions $R_f$, and its error is the median over the seeds of the mean of its final 5\% of them (mrad).  Seeds: the number of seeds.  Warm: the warm STR.  ILC: classical ILC commissioned on the identically repeated task.  ILC$^{\dagger}$: classical ILC commissioned on the varying task itself or, on the task families, the bank of one ILC per variant, whichever is better.  On the identically repeated tasks of the six-link chains at N0 and of the Pelican, the PUMA 560, and the Delta, it is ILC$^{\ddagger}$ of Table~\ref{tab:pA_members}.  That is classical ILC commissioned on that task itself over the 241 settings, the feedback gains included.  FB: the feedback of classical ILC alone.  The smallest error of a learning controller in a row is in bold.  E/STR compares the ELSTR with the STR restarted in every trip, E/LSTR with the LSTR, and H/E the H-ELSTR with the ELSTR.  A ratio X/Y is the median over the seeds of the per-seed ratio of the final error of X to that of Y on the same seed.  Below 1, X tracked better (0.50 is half the error).  An asterisk marks $p < 0.05$ in the paired signed-rank test on the per-seed errors after Holm's correction over the 48 conditions of this paper, one test set per comparison, as in Table~\ref{tab:pA_main}.  A dash: not run.  The ratios to the strongest classical ILC, to the warm STR, and to W+ref are in Table~\ref{tab:pA_main}.}
\label{app:res-tab-all}
\setlength{\tabcolsep}{2.6pt}
\setlength{\extrarowheight}{0.4pt}
\begin{tabular}{@{}lrrrrrrrrrrrrr@{}}
\toprule
Condition & $R_f$ & Seeds & STR & Warm & LSTR & ELSTR & H-ELSTR & ILC & ILC$^{\dagger}$ & FB & E/STR & E/LSTR & H/E \\
\midrule
\multicolumn{14}{@{}l}{\it Changing trips} \\
Six-link N0 & 60 & 20 & 99.1 & \textbf{37.9} & 44.4 & 44.5 & 44.0 & 56.7 & 43.7 & 57.7 & 0.45$^{*}$ & 0.992 & 0.99 \\
Six-link N1 & 120 & 20 & 165 & 103 & \textbf{54.0} & 54.7 & 55.5 & 68.9 & 67.9 & 68.9 & 0.36$^{*}$ & 1.06 & 0.97 \\
Six-link abs. N0 & 120 & 20 & 70.9 & 9.00 & 4.34 & 4.07 & \textbf{4.01} & 116 & 23.2 & 298 & 0.056$^{*}$ & 0.94 & 0.997 \\
Six-link abs. N1 & 60 & 20 & 112 & 24.9 & 19.9 & \textbf{18.8} & 18.9 & 78.0 & 23.7 & 296 & 0.17$^{*}$ & 0.94 & 0.996 \\
Pelican S0 & 60 & 20 & 1.13 & 1.06 & 0.297 & \textbf{0.119} & 0.125 & 0.945 & 0.945 & 6.28 & 0.10$^{*}$ & 0.40$^{*}$ & 1.005 \\
Pelican T0 & 60 & 20 & 0.172 & 0.138 & \textbf{0.098} & 0.111 & 0.110 & 0.167 & 0.132 & 6.22 & 0.65$^{*}$ & 1.13$^{*}$ & 1.000 \\
Pelican G0 & 60 & 20 & 0.140 & 0.086 & \textbf{0.063} & 0.067 & 0.067 & 0.168 & 0.083 & 6.22 & 0.47$^{*}$ & 1.08$^{*}$ & 0.999 \\
PUMA 560 S0 & 60 & 20 & 0.262 & 0.147 & \textbf{0.106} & 0.133 & 0.133 & 1.85 & 0.653 & 20.0 & 0.50$^{*}$ & 1.23$^{*}$ & 1.003 \\
PUMA 560 T0 & 60 & 20 & 0.089 & 0.078 & \textbf{0.062} & 0.068 & 0.068 & 0.516 & 0.167 & 13.3 & 0.77$^{*}$ & 1.09$^{*}$ & 0.999 \\
PUMA 560 G0 & 60 & 20 & 0.054 & 0.047 & \textbf{0.043} & \textbf{0.043} & \textbf{0.043} & 0.565 & 0.179 & 13.3 & 0.82$^{*}$ & 1.02 & 0.997 \\
Delta S0 & 60 & 20 & 0.099 & 0.096 & \textbf{0.088} & 0.089 & 0.089 & 0.412 & 0.342 & 0.761 & 0.90$^{*}$ & 1.02 & 1.000 \\
Delta T0 & 60 & 20 & 0.018 & 0.015 & \textbf{0.014} & 0.016 & 0.016 & 0.028 & 0.026 & 0.070 & 0.92$^{*}$ & 1.20$^{*}$ & 1.000 \\
Delta 2 ms S0 & 60 & 20 & 0.381 & \textbf{0.325} & 0.337 & 0.328 & 0.328 & 0.686 & 0.631 & 1.24 & 0.86$^{*}$ & 0.98 & 1.000 \\
Delta 2 ms T0 & 60 & 20 & 0.075 & 0.045 & \textbf{0.038} & 0.045 & 0.045 & 0.089 & 0.084 & 0.257 & 0.61$^{*}$ & 1.18$^{*}$ & 1.001 \\
\multicolumn{14}{@{}l}{\it Task families} \\
Six-link N1 & 60 & 20 & 159 & 135 & 59.0 & 62.6 & \textbf{58.4} & 73.8 & 71.4 & 73.2 & 0.38$^{*}$ & 1.09 & 0.90 \\
Six-link abs. N1 & 120 & 20 & 116 & 23.7 & 12.7 & \textbf{11.9} & \textbf{11.9} & 89.8 & 13.8 & 283 & 0.10$^{*}$ & 0.92$^{*}$ & 1.001 \\
Pelican S0 & 60 & 20 & 1.11 & 1.06 & 0.302 & \textbf{0.097} & 0.098 & 0.911 & 0.911 & 6.26 & 0.090$^{*}$ & 0.33$^{*}$ & 1.02 \\
Pelican T0 & 120 & 20 & 0.175 & 0.135 & \textbf{0.091} & 0.102 & 0.102 & 0.174 & 0.145 & 6.20 & 0.57$^{*}$ & 1.09$^{*}$ & 0.999 \\
PUMA 560 S0 & 120 & 20 & 0.309 & 0.143 & \textbf{0.114} & 0.119 & 0.118 & 1.69 & 0.653 & 19.9 & 0.38$^{*}$ & 1.06$^{*}$ & 1.005 \\
PUMA 560 T0 & 60 & 20 & 0.088 & 0.078 & \textbf{0.061} & 0.066 & 0.066 & 0.540 & 0.168 & 13.4 & 0.74$^{*}$ & 1.08$^{*}$ & 1.000 \\
Delta S0 & 60 & 20 & 0.092 & 0.094 & \textbf{0.085} & 0.087 & 0.087 & 0.316 & 0.215 & 0.727 & 0.94$^{*}$ & 1.03 & 1.000 \\
Delta T0 & 60 & 20 & 0.018 & 0.015 & \textbf{0.013} & 0.016 & 0.016 & 0.026 & 0.017 & 0.068 & 0.90$^{*}$ & 1.18$^{*}$ & 1.000 \\
\multicolumn{14}{@{}l}{\it Identical repetition} \\
Six-link N0 & 60 & 50 & 99.7 & 43.2 & 45.3 & 44.0 & 45.7 & 54.8 & \textbf{42.8} & 56.5 & 0.43$^{*}$ & 0.95 & 1.03 \\
Six-link N1 & 60 & 50 & 146 & 78.5 & \textbf{54.7} & 57.2 & 54.8 & 69.2 & -- & 69.3 & 0.40$^{*}$ & 1.07 & 0.91$^{*}$ \\
Six-link abs. N0 & 120 & 50 & 76.1 & 10.7 & \textbf{2.40} & 3.21 & 3.26 & 19.8 & 20.1 & 341 & 0.042$^{*}$ & 1.29$^{*}$ & 1.000 \\
Six-link abs. N1 & 120 & 50 & 115 & 25.7 & \textbf{8.18} & 9.30 & 9.24 & 24.2 & -- & 341 & 0.081$^{*}$ & 1.12$^{*}$ & 0.993 \\
Pelican S0 & 120 & 50 & 1.20 & 1.12 & 0.115 & \textbf{0.048} & \textbf{0.048} & 1.03 & 1.03 & 6.31 & 0.040$^{*}$ & 0.41$^{*}$ & 1.002 \\
Pelican T0 & 60 & 50 & 0.181 & 0.142 & \textbf{0.089} & 0.097 & 0.097 & 0.165 & 0.133 & 6.24 & 0.54$^{*}$ & 1.09$^{*}$ & 0.999 \\
PUMA 560 S0 & 60 & 50 & 0.275 & 0.135 & \textbf{0.111} & 0.121 & 0.120 & 1.12 & 0.617 & 21.5 & 0.42$^{*}$ & 1.10$^{*}$ & 0.992 \\
PUMA 560 T0 & 60 & 50 & 0.090 & 0.080 & \textbf{0.058} & 0.065 & 0.065 & 0.187 & 0.117 & 14.0 & 0.72$^{*}$ & 1.12$^{*}$ & 0.999 \\
Delta S0 & 60 & 20 & 0.107 & 0.105 & \textbf{0.093} & 0.097 & 0.096 & 0.239 & 0.226 & 0.821 & 0.90$^{*}$ & 1.04 & 1.001 \\
Delta T0 & 60 & 20 & 0.018 & 0.015 & \textbf{0.013} & 0.016 & 0.016 & 0.017 & 0.017 & 0.075 & 0.89$^{*}$ & 1.19$^{*}$ & 1.000 \\
\multicolumn{14}{@{}l}{\it Changing payload} \\
Six-link N1 & 60 & 20 & 146 & 99.2 & \textbf{51.5} & 55.1 & 52.8 & 68.0 & -- & 67.1 & 0.39$^{*}$ & 1.08 & 0.93 \\
Six-link abs. N1 & 120 & 20 & 105 & 25.1 & \textbf{8.17} & 9.37 & 9.39 & 22.9 & -- & 342 & 0.089$^{*}$ & 1.12$^{*}$ & 1.002 \\
Pelican S0 & 60 & 20 & 0.639 & 0.702 & \textbf{0.360} & 0.478 & 0.489 & 1.53 & -- & 6.53 & 0.64$^{*}$ & 1.02 & 1.03 \\
Pelican T0 & 60 & 20 & 0.146 & \textbf{0.122} & 0.203 & 0.209 & 0.222 & 1.24 & -- & 6.66 & 1.45$^{*}$ & 1.04 & 1.003 \\
PUMA 560 S0 & 60 & 20 & 0.332 & 0.133 & \textbf{0.114} & 0.143 & 0.148 & 2.92 & -- & 24.9 & 0.44$^{*}$ & 1.29$^{*}$ & 1.01 \\
PUMA 560 T0 & 60 & 20 & 0.095 & 0.081 & \textbf{0.067} & 0.077 & 0.078 & 3.06 & -- & 14.9 & 0.79$^{*}$ & 1.15$^{*}$ & 0.999 \\
Delta S0 & 60 & 20 & 0.106 & 0.105 & \textbf{0.099} & 0.103 & 0.103 & 0.246 & -- & 0.849 & 0.96$^{*}$ & 1.02 & 0.995 \\
Delta T0 & 60 & 20 & 0.018 & 0.015 & \textbf{0.013} & 0.016 & 0.016 & 0.018 & -- & 0.075 & 0.89$^{*}$ & 1.19$^{*}$ & 1.000 \\
\multicolumn{14}{@{}l}{\it Drifting friction} \\
Six-link N1 & 60 & 20 & 154 & 72.7 & \textbf{51.1} & 56.0 & 54.0 & 65.6 & -- & 65.8 & 0.36$^{*}$ & 1.07 & 0.92 \\
Six-link abs. N1 & 60 & 20 & 93.5 & 23.7 & 14.4 & 12.5 & \textbf{12.3} & 39.3 & -- & 322 & 0.13$^{*}$ & 0.90 & 0.99$^{*}$ \\
Pelican S0 & 60 & 20 & 1.54 & 1.29 & 0.665 & \textbf{0.164} & 0.165 & 1.17 & -- & 9.70 & 0.11$^{*}$ & 0.24$^{*}$ & 1.004 \\
Pelican T0 & 60 & 20 & 0.219 & 0.147 & \textbf{0.095} & 0.112 & 0.111 & 0.522 & -- & 9.66 & 0.52$^{*}$ & 1.17$^{*}$ & 0.999 \\
PUMA 560 S0 & 60 & 20 & 0.478 & 0.171 & 0.134 & \textbf{0.127} & 0.128 & 1.47 & -- & 26.1 & 0.26$^{*}$ & 0.94 & 1.003 \\
PUMA 560 T0 & 60 & 20 & 0.098 & 0.085 & 0.071 & \textbf{0.069} & 0.070 & 1.03 & -- & 20.6 & 0.72$^{*}$ & 0.97 & 0.996 \\
Delta S0 & 60 & 20 & 0.112 & 0.115 & 0.110 & \textbf{0.102} & 0.103 & 0.249 & -- & 0.883 & 0.91$^{*}$ & 0.94$^{*}$ & 1.003 \\
Delta T0 & 60 & 20 & 0.018 & 0.016 & \textbf{0.014} & 0.016 & 0.016 & 0.018 & -- & 0.111 & 0.87$^{*}$ & 1.12$^{*}$ & 1.000 \\
\bottomrule
\end{tabular}
\end{table*}
\space

{\it The long runs:}
Table~\ref{tab:pA_longrun} presents the long runs of Section~\ref{sec:res_long}, whose bold marks $p < 0.05$ in the signed-rank test, uncorrected for its eight rows, and Table~\ref{app:res-tab-motion} the motion of the estimates over them.  %
From repetitions 51 to 100 to repetitions 551 to 600, the change of the estimate of a node from one repetition to the next grew by 1.35 to 15.4 times for the LSTR.  For the ELSTR it grew by 1.12 to 2.01 times.  Over the same span, the largest eigenvalue of the covariance at mid-task of the LSTR grew by up to 528 times, on the Pelican with differenced velocities, against at most 3.72 times for the ELSTR.  %
On the PUMA 560 with differenced velocities, the error of the LSTR drifted up to 2.70 times its error of repetitions 51 to 100.  The largest eigenvalue of its covariance shrank, to 0.56 times, so a growth of its covariance does not explain its drift there.  %

\begin{table*}[t]\centering\footnotesize
\caption{The long runs: 600 repetitions of the identically repeated task, without and with a payload of 30\% of the mass of the last link from repetition 300 on, which no controller is told.  Final: the median over the seeds of the mean of the last 50 repetitions.  ELSTR/LSTR and ELSTR/ILC: the median over the seeds of the per-seed ratio of the final error of the ELSTR to that of the LSTR or of classical ILC.  A ratio is below 1 where the ELSTR is better and in bold where the paired signed-rank test yields $p < 0.05$, uncorrected for the eight rows.  Drift: the median over the seeds of the mean of the last 50 repetitions over that of repetitions 51 to 100, above 1 where the error grew after the early convergence.  Worst: the median over the seeds of the largest error after repetition 100, which in the runs with the step came after the step on every seed.  With the step: the peak of repetitions 300 to 320 over the error of repetitions 290 to 299, and the repetitions after the step whose error exceeds twice that error (medians over the seeds).}
\label{tab:pA_longrun}
\setlength{\tabcolsep}{3pt}
\begin{tabular}{lrrrrrrrrrrrrr}
\toprule
 & & \multicolumn{3}{c}{Final [mrad]} & ELSTR/ & ELSTR/ & \multicolumn{2}{c}{Drift} & \multicolumn{2}{c}{Worst [mrad]} & \multicolumn{2}{c}{Peak at step} & Above \\
Setup & Seeds & LSTR & ELSTR & ILC & LSTR & ILC & LSTR & ELSTR & LSTR & ELSTR & LSTR & ELSTR & 2$\times$ (L/E) \\
\midrule
Six-link N0 & 10 & 52.2 & 32.0 & 54.9 & \textbf{0.61} & \textbf{0.58} & 1.07 & 0.70 & 55.3 & 47.7 &  &  &  \\
Six-link N0, step & 10 & 48.7 & 29.9 & 50.5 & \textbf{0.62} & \textbf{0.60} & 1.003 & 0.67 & 53.0 & 47.4 & 1.0 & 1.1 & 0/0 \\
Six-link N1 & 10 & 50.2 & 60.9 & 69.3 & \textbf{1.16} & \textbf{0.88} & 0.94 & 1.04 & 54.0 & 85.2 &  &  &  \\
Six-link N1, step & 10 & 48.4 & 57.1 & 66.7 & \textbf{1.17} & \textbf{0.85} & 0.89 & 1.03 & 52.7 & 81.0 & 1.1 & 1.1 & 0/0 \\
Pelican S0 & 10 & 0.030 & 0.047 & 1.03 & \textbf{1.57} & \textbf{0.046} & 0.15 & 0.87 & 0.146 & 0.061 &  &  &  \\
Pelican S0, step & 10 & 0.016 & 0.021 & 1.02 & \textbf{1.32} & \textbf{0.021} & 0.085 & 0.40 & 828 & 2.39 & 22375 & 51.5 & 96/3 \\
PUMA 560 S0 & 10 & 0.314 & 0.174 & 1.13 & \textbf{0.56} & \textbf{0.15} & 2.70 & 1.31 & 0.326 & 0.205 &  &  &  \\
PUMA 560 S0, step & 10 & 0.287 & 0.168 & 1.15 & \textbf{0.60} & \textbf{0.15} & 2.43 & 1.26 & 1.11 & 0.430 & 4.5 & 2.5 & 6/2 \\
\bottomrule
\end{tabular}
\end{table*}
\space

\begin{table*}[!t]\centering\scriptsize
\caption{What the estimates do over the long runs of the identically repeated task.  The table lists the change of the estimate of a node from one repetition to the next (its Frobenius norm, logged at five nodes) and the largest eigenvalue of the covariance at mid-task.  Both are the medians over the seeds and the nodes of repetitions 51 to 100 and 551 to 600.  Their ratios are the value of repetitions 551 to 600 over that of repetitions 51 to 100, below 1 where it shrank.}
\label{app:res-tab-motion}
\setlength{\tabcolsep}{3pt}
\begin{tabular}{@{}lrrrrrrrr@{}}
\toprule
 & \multicolumn{4}{c}{LSTR} & \multicolumn{4}{c}{ELSTR} \\
\cmidrule(lr){2-5}\cmidrule(l){6-9}
 & \multicolumn{3}{c}{Change of the estimate} & Largest & \multicolumn{3}{c}{Change of the estimate} & Largest \\
Setup & 51--100 & 551--600 & Ratio & Eig.\ ratio & 51--100 & 551--600 & Ratio & Eig.\ ratio \\
\midrule
Six-link N0 & 0.322 & 0.955 & 2.97 & 23.37 & 0.963 & 1.25 & 1.29 & 1.09 \\
Six-link N1 & 0.429 & 1.58 & 3.67 & 3.62 & 0.561 & 0.831 & 1.48 & 1.08 \\
Pelican S0 & 0.00658 & 0.102 & 15.44 & 528 & 0.0333 & 0.0669 & 2.01 & 3.72 \\
PUMA 560 S0 & 0.0781 & 0.106 & 1.35 & 0.56 & 0.109 & 0.122 & 1.12 & 2.35 \\
\bottomrule
\end{tabular}
\end{table*}
\space

\begin{figure*}[!t]
\centering
\includegraphics[width=\textwidth]{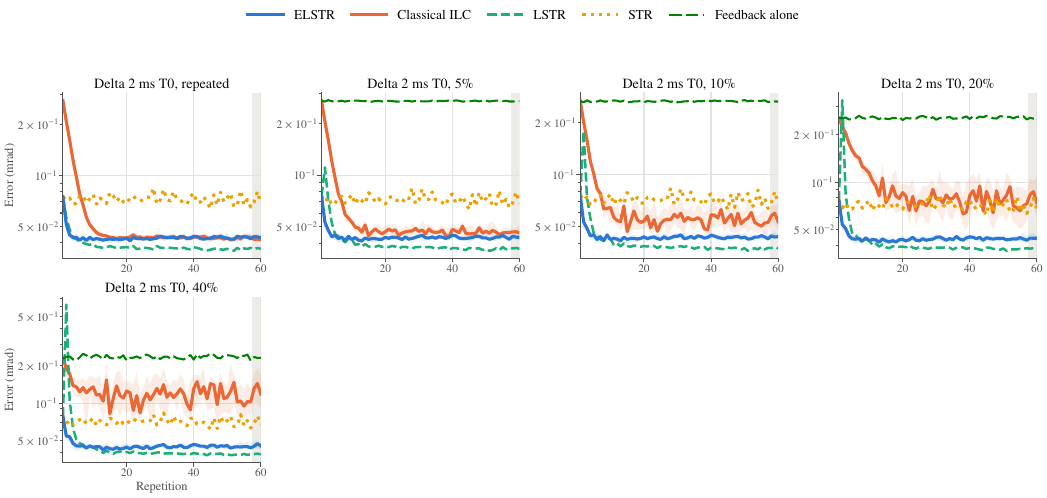}
\caption{The learning curves of the size of the change on the Delta robot at 2 ms with a velocity sensor (Table~\ref{app:res-tab-sweep}), as in Figure~\ref{app:res-fig-trips}.}
\label{app:res-fig-sweep}
\end{figure*}

{\it The size of the change:}
Table~\ref{app:res-tab-sweep} and Figure~\ref{app:res-fig-sweep} scale the change from trip to trip from the cycle repeated to 40\%, with classical ILC commissioned on the repeated cycle at every size.  The setup is the Delta robot sampled at 2 ms with a velocity sensor, a condition near the crossover of the family and classical ILC.
The error of the LSTR stayed at 0.037 to 0.039 mrad at every size, and that of the ELSTR at 0.044 to 0.046 mrad.  That of classical ILC grew from 0.042 to 0.141 mrad.  The ratio of the ELSTR to classical ILC thus fell from 1.04 with the cycle repeated to 0.92, 0.73, 0.50, and 0.32 at 5, 10, 20, and 40\%.  That of the best of the LSTR, the ELSTR, and the H-ELSTR, here the LSTR, fell from 0.88 to 0.27.  %

\begin{table*}[!t]\centering\scriptsize
\caption{The size of the change on the Delta robot sampled at 2 ms with a velocity sensor.  The table lists the error of every controller (mrad) with the cycle repeated and with the changing trips scaled to 5, 10, 20, and 40\%.  The size of the changing trips of every robot is 20\%.  ILC: classical ILC commissioned on the repeated cycle, the only classical ILC run at every size.  FB: the feedback of classical ILC alone.  Every controller of a condition runs to the same converged number of repetitions $R_f$, and its error is the median over the seeds of the mean of its final 5\% of them (mrad).  The smallest error of a learning controller in a row is in bold.  E/ILC compares the ELSTR with classical ILC, L/E/H/ILC the best of the LSTR, the ELSTR, and the H-ELSTR with it, and E/STR the ELSTR with the restarted STR.  A ratio X/Y is the median over the seeds of the per-seed ratio of the final error of X to that of Y on the same seed.  Below 1, X tracked better (0.50 is half the error).  An asterisk marks $p < 0.05$ after Holm's correction over the five rows, one test set per comparison.}
\label{app:res-tab-sweep}
\setlength{\tabcolsep}{3pt}
\begin{tabular}{@{}lrrrrrrrrrr@{}}
\toprule
Condition & $R_f$ & STR & LSTR & ELSTR & H-ELSTR & ILC & FB & E/ILC & L/E/H/ILC & E/STR \\
\midrule
Repeated & 60 & 0.076 & \textbf{0.037} & 0.044 & 0.044 & 0.042 & -- & 1.04$^{*}$ & 0.88$^{*}$ & 0.58$^{*}$ \\
5\% & 60 & 0.076 & \textbf{0.037} & 0.044 & 0.044 & 0.047 & 0.269 & 0.92$^{*}$ & 0.78$^{*}$ & 0.60$^{*}$ \\
10\% & 60 & 0.076 & \textbf{0.038} & 0.044 & 0.044 & 0.059 & 0.265 & 0.73$^{*}$ & 0.63$^{*}$ & 0.60$^{*}$ \\
20\% & 60 & 0.075 & \textbf{0.038} & 0.045 & 0.045 & 0.089 & 0.257 & 0.50$^{*}$ & 0.42$^{*}$ & 0.61$^{*}$ \\
40\% & 60 & 0.074 & \textbf{0.039} & 0.046 & 0.046 & 0.141 & 0.242 & 0.32$^{*}$ & 0.27$^{*}$ & 0.63$^{*}$ \\
\bottomrule
\end{tabular}
\end{table*}
\space

\begin{figure*}[!t]
\centering
\includegraphics[width=\textwidth]{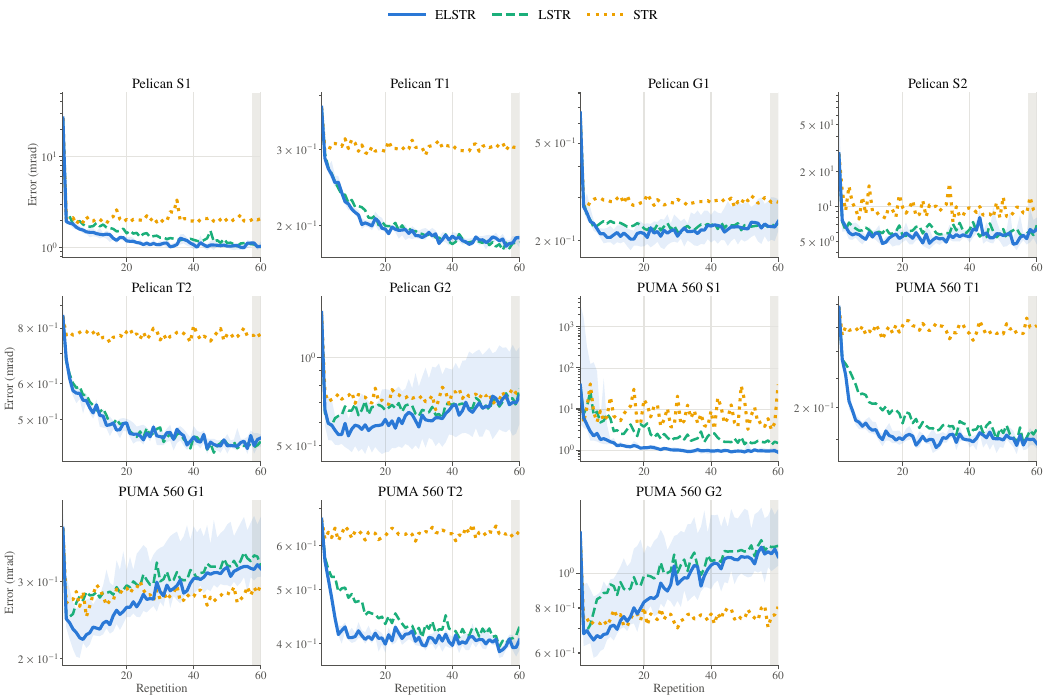}
\caption{The learning curves of the Pelican and the PUMA 560 with the encoders of grades 1 and 2 (Table~\ref{app:res-tab-grades}), identically repeated task, 10 seeds, as in Figure~\ref{app:res-fig-trips}.  Classical ILC and its feedback are absent, since they were not run there.}
\label{app:res-fig-grades}
\end{figure*}

{\it Other encoders:}
Table~\ref{app:res-tab-grades} and Figure~\ref{app:res-fig-grades} present the Pelican and the PUMA 560 with a 12-bit and a 10-bit joint encoder in place of their own, on the identically repeated task.  They present the regulators only, since classical ILC was not commissioned with these encoders.  %
With differenced velocities or a velocity sensor, the error of the ELSTR grew by 1.9 to 149 times over its error with the robot's own encoder on the repeated task of Table~\ref{app:res-tab-all}.  It grew most with differenced velocities on the Pelican at grade 2.  %
The ratios of the ELSTR to the LSTR stayed between 0.96 and 1.09 and those of the H-ELSTR to the ELSTR between 0.97 and 1.11.  The exception is the PUMA 560 with differenced velocities at grade 1.  There the ELSTR had 0.69 of the error of the LSTR, and the restarted STR reached 183 mrad, against 1.00 mrad for the ELSTR.  %
With gyros at grades 1 and 2 on the PUMA 560, the restarted STR tracked better than every member of the family, with ratios of the ELSTR to it of 1.13 and 1.52.  %

\begin{table*}[!t]\centering\scriptsize
\caption{The Pelican and the PUMA 560 with the encoders of grades 1 and 2, a 12-bit and a 10-bit joint encoder, on the identically repeated task, 10 seeds each.  The table lists the error of the regulators (mrad).  Classical ILC was not commissioned with these encoders.  Every controller of a condition runs to the same converged number of repetitions $R_f$, and its error is the median over the seeds of the mean of its final 5\% of them (mrad).  The smallest error of a row is in bold.  E/STR compares the ELSTR with the restarted STR, E/LSTR with the LSTR, and H/E the H-ELSTR with the ELSTR.  A ratio X/Y is the median over the seeds of the per-seed ratio of the final error of X to that of Y on the same seed.  Below 1, X tracked better (0.50 is half the error).  An asterisk marks $p < 0.05$ after Holm's correction over the 11 rows, one test set per comparison.}
\label{app:res-tab-grades}
\setlength{\tabcolsep}{3pt}
\begin{tabular}{@{}lrrrrrrrr@{}}
\toprule
Condition & $R_f$ & STR & LSTR & ELSTR & H-ELSTR & E/STR & E/LSTR & H/E \\
\midrule
Pelican S1 & 60 & 2.18 & \textbf{1.04} & 1.05 & 1.12 & 0.48$^{*}$ & 1.01 & 1.05 \\
Pelican T1 & 60 & 0.299 & \textbf{0.184} & \textbf{0.184} & 0.187 & 0.62$^{*}$ & 1.02 & 1.000 \\
Pelican G1 & 60 & 0.292 & 0.234 & 0.231 & \textbf{0.230} & 0.81 & 1.01 & 0.997 \\
Pelican S2 & 60 & 13.2 & 6.59 & 7.13 & \textbf{6.58} & 0.52$^{*}$ & 1.09 & 1.11 \\
Pelican T2 & 60 & 0.769 & \textbf{0.436} & 0.441 & 0.451 & 0.58$^{*}$ & 1.02 & 1.01 \\
Pelican G2 & 60 & 0.779 & 0.726 & 0.713 & \textbf{0.709} & 0.94 & 0.98 & 0.997 \\
PUMA 560 S1 & 60 & 183 & 1.47 & 1.00 & \textbf{0.946} & 0.008$^{*}$ & 0.69$^{*}$ & 0.97 \\
PUMA 560 T1 & 60 & 0.258 & 0.183 & \textbf{0.180} & 0.181 & 0.69$^{*}$ & 0.98 & 1.006 \\
PUMA 560 G1 & 60 & \textbf{0.287} & 0.338 & 0.320 & 0.319 & 1.13$^{*}$ & 0.97 & 0.998 \\
PUMA 560 T2 & 60 & 0.630 & 0.414 & 0.397 & \textbf{0.395} & 0.63$^{*}$ & 0.96$^{*}$ & 1.002 \\
PUMA 560 G2 & 60 & \textbf{0.786} & 1.18 & 1.13 & 1.12 & 1.52$^{*}$ & 0.98 & 0.998 \\
\bottomrule
\end{tabular}
\end{table*}
\space

\section{The Sampling Rate and the Order of the Model}
\label{app:res-studies}

This appendix asks two questions that the setups of Section~\ref{sec:setup} fix: how the comparison moves with the sample period and with the order of the velocity model.  It asks them on the serial six-link chain at N1 and on the Pelican and the PUMA 560 with differenced velocities.

\begin{table*}[!t]\centering\scriptsize
\caption{The sampling-rate study, stage A: the period of control and observation $T_s$ at 1, 2, and 4 times its default.  The plant is integrated as finely as at the default, and the damping and classical ILC are commissioned again at every period, the default included.  Classical ILC is commissioned over the 241 settings of ILC$^{\dagger}$ on the nominal task.  The runs use the seeds 1 to 20.  The $\times 1$ rows therefore differ from Table~\ref{app:res-tab-all} in their classical ILC and its feedback (on the PUMA 560, the PD feedback at twice its natural frequency) and, on the repeated tasks, in their seeds.  The final error of every controller (mrad), and the medians over the seeds of the per-seed ratios of the error of the ELSTR to that of classical ILC and of the LSTR.  A ratio is below 1 where the ELSTR is better and in bold where the paired signed-rank test yields $p < 0.05$ (uncorrected for the number of rows).}
\label{app:res-tab-rates}
\setlength{\tabcolsep}{2.5pt}
\begin{tabular}{@{}llrrrrrrrrrr@{}}
\toprule
Setup & & $T_s$ & $R_f$ & STR & LSTR & ELSTR & H-ELSTR & ILC & Feedback & ELSTR/ILC & ELSTR/LSTR \\
 & & [ms] & & \multicolumn{6}{c}{Final error [mrad]} & & \\
\midrule
Six-link, N1 & $\times1$ & 5 & 60 & 141 & 50.8 & 53.9 & 50.8 & 67.7 & 69.6 & \textbf{0.82} & 1.07 \\
 & $\times2$ & 10 & 60 & 385 & 34.5 & 30.3 & 30.2 & 146 & 146 & \textbf{0.21} & \textbf{0.90} \\
 & $\times4$ & 20 & 60 & 1902 & 138 & 146 & 140 & 360 & 368 & \textbf{0.40} & 1.10 \\
Six-link, trips, N1 & $\times1$ & 5 & 120 & 165 & 54.0 & 54.7 & 55.5 & 67.1 & 68.9 & \textbf{0.83} & 1.06 \\
 & $\times2$ & 10 & 60 & 323 & 33.9 & 32.7 & 31.1 & 144 & 145 & \textbf{0.22} & 0.93 \\
 & $\times4$ & 20 & 60 & 1560 & 113 & 123 & 117 & 375 & 368 & \textbf{0.33} & \textbf{1.11} \\
Pelican, S0 & $\times1$ & 5 & 120 & 1.20 & 0.113 & 0.0487 & 0.0489 & 1.03 & 6.31 & \textbf{0.047} & \textbf{0.43} \\
 & $\times2$ & 10 & 240 & 6.68 & 0.190 & 0.286 & 0.291 & 3.82 & 27.0 & \textbf{0.075} & \textbf{1.53} \\
 & $\times4$ & 20 & 240 & 35.4 & 0.804 & 2.41 & 2.41 & 49.7 & 67.3 & \textbf{0.048} & \textbf{2.93} \\
Pelican, trips, S0 & $\times1$ & 5 & 60 & 1.13 & 0.297 & 0.119 & 0.125 & 0.945 & 6.28 & \textbf{0.13} & \textbf{0.40} \\
 & $\times2$ & 10 & 60 & 6.48 & 1.32 & 0.660 & 0.646 & 3.48 & 26.9 & \textbf{0.19} & \textbf{0.50} \\
 & $\times4$ & 20 & 60 & 31.5 & 5.17 & 3.69 & 3.79 & 49.3 & 65.0 & \textbf{0.075} & \textbf{0.73} \\
PUMA 560, S0 & $\times1$ & 5 & 60 & 0.270 & 0.111 & 0.122 & 0.121 & 0.616 & 5.31 & \textbf{0.20} & \textbf{1.11} \\
 & $\times2$ & 10 & 60 & 1.04 & 0.230 & 0.309 & 0.301 & 1.25 & 5.02 & \textbf{0.25} & \textbf{1.37} \\
 & $\times4$ & 20 & 60 & 8.19 & 0.942 & 0.906 & 0.904 & 4.57 & 19.6 & \textbf{0.20} & 0.98 \\
PUMA 560, trips, S0 & $\times1$ & 5 & 60 & 0.262 & 0.106 & 0.133 & 0.133 & 0.653 & 4.96 & \textbf{0.20} & \textbf{1.23} \\
 & $\times2$ & 10 & 60 & 0.618 & 0.257 & 0.339 & 0.328 & 1.18 & 4.70 & \textbf{0.28} & \textbf{1.32} \\
 & $\times4$ & 20 & 60 & 6.56 & 0.936 & 0.896 & 0.924 & 4.35 & 18.4 & \textbf{0.21} & 0.97 \\
\bottomrule
\end{tabular}
\end{table*}
\space

\begin{table*}[!t]\centering\scriptsize
\caption{The sampling-rate study, the sensitivity to the period: for every seed, the final error at the period $T_s$ over that of the same controller and seed at the default period.  The entries are the medians over the seeds.  The last two columns present the growth of the ELSTR over that of the LSTR and of classical ILC, the medians of the paired ratios over the seeds.  A ratio is above 1 where the ELSTR grew more and in bold where the paired signed-rank test yields $p < 0.05$ (uncorrected for the number of rows).  The feedback alone shows what the slower loop itself loses.}
\label{app:res-tab-ratesens}
\setlength{\tabcolsep}{2.5pt}
\begin{tabular}{@{}llrrrrrrrrr@{}}
\toprule
Setup & & $T_s$ & STR & LSTR & ELSTR & H-ELSTR & ILC & Feedback & ELSTR & ELSTR \\
 & & [ms] & \multicolumn{6}{c}{Final error over that at the default period} & over LSTR & over ILC \\
\midrule
Six-link, N1 & $\times2$ & 10 & 2.46 & 0.66 & 0.56 & 0.59 & 2.15 & 2.05 & \textbf{0.84} & \textbf{0.25} \\
 & $\times4$ & 20 & 13.46 & 2.56 & 2.58 & 2.92 & 5.33 & 5.25 & 1.04 & \textbf{0.50} \\
Six-link, trips, N1 & $\times2$ & 10 & 1.95 & 0.64 & 0.55 & 0.55 & 2.15 & 2.09 & 0.90 & \textbf{0.27} \\
 & $\times4$ & 20 & 9.80 & 2.19 & 2.23 & 2.15 & 5.58 & 5.39 & 1.08 & \textbf{0.40} \\
Pelican, S0 & $\times2$ & 10 & 5.51 & 1.64 & 5.90 & 5.96 & 3.72 & 4.27 & \textbf{3.54} & \textbf{1.59} \\
 & $\times4$ & 20 & 30.00 & 7.38 & 49.10 & 50.14 & 48.42 & 10.66 & \textbf{6.64} & 1.02 \\
Pelican, trips, S0 & $\times2$ & 10 & 5.46 & 4.53 & 5.21 & 5.20 & 3.70 & 4.29 & \textbf{1.16} & \textbf{1.41} \\
 & $\times4$ & 20 & 27.25 & 16.76 & 31.08 & 30.49 & 52.01 & 10.37 & \textbf{1.82} & \textbf{0.59} \\
PUMA 560, S0 & $\times2$ & 10 & 3.78 & 2.03 & 2.55 & 2.55 & 2.03 & 0.94 & \textbf{1.25} & \textbf{1.26} \\
 & $\times4$ & 20 & 28.49 & 8.54 & 7.50 & 7.39 & 7.41 & 3.70 & \textbf{0.87} & 1.01 \\
PUMA 560, trips, S0 & $\times2$ & 10 & 2.59 & 2.43 & 2.50 & 2.42 & 1.78 & 0.95 & 1.02 & \textbf{1.40} \\
 & $\times4$ & 20 & 23.96 & 8.90 & 6.94 & 6.92 & 6.51 & 3.72 & \textbf{0.80} & \textbf{1.04} \\
\bottomrule
\end{tabular}
\end{table*}
\space

\begin{table*}[!t]\centering\scriptsize
\caption{The sampling-rate study, stage B: the period of control kept at its default and one node of the lattice for every $m$ samples.  Each node is updated with all the measurements of its block or with only the last.  Both are compared with one node per sample ($m = 1$, Table~\ref{app:res-tab-rates}).  The table lists the final error (mrad) and the ratio of the error of the ELSTR to that of the ELSTR at $m = 1$, the median of the per-seed ratios.  A ratio is below 1 where the coarser lattice tracks better and in bold where the paired signed-rank test yields $p < 0.05$ (uncorrected for the number of rows).  $R_f$ is that of the row, and its reference at $m = 1$ can have another, which can favor the one run longer.  A dash: not run.}
\label{app:res-tab-blk}
\setlength{\tabcolsep}{3pt}
\begin{tabular}{@{}llrrrrrrr@{}}
\toprule
Setup & Nodes & $R_f$ & STR & LSTR & ELSTR & LSTR, $m = 1$ & ELSTR, $m = 1$ & ELSTR/ELSTR$_1$ \\
\midrule
Six-link, N1 & one per 2, all & 60 & -- & 49.7 & 55.8 & 50.8 & 53.9 & 1.01 \\
 & one per 2, last & 60 & 185 & 76.2 & 57.6 & 50.8 & 53.9 & \textbf{1.20} \\
 & one per 4, all & 60 & -- & 48.0 & 59.7 & 50.8 & 53.9 & 1.04 \\
 & one per 4, last & 60 & 290 & 84.1 & 55.7 & 50.8 & 53.9 & 1.07 \\
Six-link, trips, N1 & one per 2, all & 60 & -- & 52.3 & 51.9 & 54.0 & 54.7 & 0.99 \\
 & one per 2, last & 120 & 203 & 56.0 & 53.9 & 54.0 & 54.7 & 0.93 \\
 & one per 4, all & 60 & -- & 49.1 & 56.7 & 54.0 & 54.7 & 1.03 \\
 & one per 4, last & 60 & 253 & 76.2 & 62.0 & 54.0 & 54.7 & 1.02 \\
Pelican, S0 & one per 2, all & 120 & -- & 0.0945 & 0.0492 & 0.113 & 0.0487 & \textbf{1.02} \\
 & one per 2, last & 240 & 3.71 & 0.0656 & 0.160 & 0.113 & 0.0487 & \textbf{3.29} \\
 & one per 4, all & 120 & -- & 0.0876 & 0.0673 & 0.113 & 0.0487 & \textbf{1.41} \\
 & one per 4, last & 120 & 2.64 & 0.166 & 0.193 & 0.113 & 0.0487 & \textbf{3.91} \\
Pelican, trips, S0 & one per 2, all & 60 & -- & 0.220 & 0.0976 & 0.297 & 0.119 & \textbf{0.82} \\
 & one per 2, last & 60 & 3.25 & 0.381 & 0.294 & 0.297 & 0.119 & \textbf{2.20} \\
 & one per 4, all & 60 & -- & 0.184 & 0.102 & 0.297 & 0.119 & \textbf{0.87} \\
 & one per 4, last & 60 & 3.25 & 0.402 & 0.269 & 0.297 & 0.119 & \textbf{2.20} \\
PUMA 560, S0 & one per 2, all & 60 & -- & 0.117 & 0.145 & 0.111 & 0.122 & \textbf{1.20} \\
 & one per 2, last & 60 & 13.7 & 0.102 & 0.166 & 0.111 & 0.122 & \textbf{1.38} \\
 & one per 4, all & 60 & -- & 0.124 & 0.177 & 0.111 & 0.122 & \textbf{1.47} \\
 & one per 4, last & 60 & 579 & 0.193 & 0.180 & 0.111 & 0.122 & \textbf{1.47} \\
PUMA 560, trips, S0 & one per 2, all & 60 & -- & 0.104 & 0.139 & 0.106 & 0.133 & \textbf{1.04} \\
 & one per 2, last & 60 & 6.97 & 0.109 & 0.158 & 0.106 & 0.133 & \textbf{1.20} \\
 & one per 4, all & 60 & -- & 0.109 & 0.137 & 0.106 & 0.133 & 1.03 \\
 & one per 4, last & 60 & 311 & 0.111 & 0.161 & 0.106 & 0.133 & \textbf{1.20} \\
\bottomrule
\end{tabular}
\end{table*}
\space

\begin{table}[!t]\centering\scriptsize
\caption{The order study: the final error (mrad) of the STR, the LSTR, and the ELSTR at the orders $n_a$ and $n_b$ of the velocity model.  The damping $\varepsilon$ is commissioned again for every order.  The table also lists the ratio of the error of the ELSTR to that of the ELSTR at $n_a = n_b = 2$, the order of the campaign, the median of the per-seed ratios.  A ratio is below 1 where the other order tracks better and in bold where the paired signed-rank test yields $p < 0.05$ (uncorrected for the number of rows).  On the Pelican S0 the order of the campaign ran to 120 repetitions and the others to 60, which favors the order of the campaign.}
\label{app:res-tab-order}
\setlength{\tabcolsep}{3pt}
\begin{tabular}{@{}llrrrrrr@{}}
\toprule
Setup & $n_a$, $n_b$ & $\varepsilon$ & $R_f$ & STR & LSTR & ELSTR & ELSTR/ELSTR$_{2,2}$ \\
\midrule
Pelican, S0 & 2, 2 & $10^{-4}$ & 120 & 1.20 & 0.113 & 0.0487 & -- \\
 & 2, 3 & $10^{-3}$ & 60 & 0.483 & 0.0389 & 0.0452 & \textbf{0.92} \\
 & 2, 4 & $10^{-4}$ & 60 & 0.589 & 0.0401 & 0.0434 & \textbf{0.89} \\
 & 3, 4 & $10^{-3}$ & 60 & 0.586 & 0.0386 & 0.0459 & \textbf{0.95} \\
Pelican, T0 & 2, 2 & $10^{-3}$ & 60 & 0.178 & 0.0896 & 0.0963 & -- \\
 & 2, 3 & $10^{-3}$ & 60 & 0.213 & 0.0892 & 0.0928 & \textbf{0.96} \\
 & 3, 3 & $10^{-3}$ & 60 & 0.230 & 0.0877 & 0.0955 & 1.002 \\
PUMA 560, S0 & 2, 2 & $10^{-1}$ & 60 & 0.270 & 0.111 & 0.122 & -- \\
 & 2, 3 & $10^{-1}$ & 60 & 0.260 & 0.0952 & 0.0962 & \textbf{0.79} \\
 & 2, 4 & $10^{-1}$ & 60 & 0.364 & 0.103 & 0.0927 & \textbf{0.77} \\
 & 3, 4 & $10^{-1}$ & 60 & 0.402 & 0.128 & 0.102 & \textbf{0.83} \\
\bottomrule
\end{tabular}
\end{table}
\space
The tests of its tables are uncorrected for the number of their rows.

{\it The sampling rate:}
The ELSTR learns along time as well as across the repetitions, and a slower sampling makes successive samples differ more, which strengthens the excitation along time (Section~\ref{sec:bounds}).
The study runs the period of control and observation at 1, 2, and 4 times its default, on the repeated task and on the changing trips (Table~\ref{app:res-tab-rates}).  The plant is integrated as finely as at the default, and the noise of the sensors is computed at the new period.  The damping and classical ILC are commissioned again at every period.  %
The ELSTR tracked better than classical ILC at every period on every setup, 18 of 18, with ratios from 0.05 to 0.83.  %
Table~\ref{app:res-tab-ratesens} divides the final error of every seed at the longer periods by that of the same controller and seed at the default period.  The size of the error of a controller thus does not enter.
On the six-link chain the error of the ELSTR fell to 0.56 and 0.55 of its default as the period doubled, while that of classical ILC and that of its feedback alone doubled.  At four times the period the ELSTR grew 2.2 to 2.6 times against 5.3 to 5.6 times for classical ILC.  %
On the Pelican every controller but the LSTR on the repeated task grew 3.7 to 6.0 times as the period doubled.  At four times the period classical ILC grew about 50 times, the ELSTR 31 to 49 times, and the LSTR 7 to 17 times.  The ELSTR thus kept 0.05 to 0.19 of the error of classical ILC at every period.  %
On the PUMA 560, whose feedback alone barely changed at twice the period, classical ILC grew 1.8 to 2.0 times against 2.5 for the ELSTR.  At four times the period both grew about 7 times, so that classical ILC still had about 5 times the error of the ELSTR.  %
Against the LSTR, the slower sampling helped the ELSTR on the six-link chain at twice the period, by 16\% on the repeated task.  It also helped the ELSTR on the PUMA 560 at four times the period, by 13\% and 20\%.  It cost the ELSTR 25\% on the repeated task of the PUMA 560 at twice the period and 1.2 to 6.6 times on the Pelican.  %
On the repeated task of the Pelican the ELSTR ended 1.5 and 2.9 times above the LSTR at the longer periods.  On the trips it stayed below the LSTR at every period, at 0.40 to 0.73 of its error.  %
The excitation along time thus helped the ELSTR where the chain has many parameters per point and the default period yields little change from sample to sample, but not on the Pelican.

{\it One node for several samples:}
A second stage keeps the period of control and assigns the estimators a coarser time index, one node of the lattice for every $m = 2$ or 4 samples (Table~\ref{app:res-tab-blk}).  Each node is updated either with all the measurements of its block or with only the last, as an estimator that must run slower than the loop would be.
With all the measurements, the error of the ELSTR changed by at most 4\% on the six-link chain and fell by 13\% to 18\% on the trips of the Pelican.  It rose by up to 47\% on the repeated tasks of the PUMA 560 and the Pelican.  %
With only the last measurement of every four samples, the error of the STR grew 1.5 to 2100 times, to 579 mrad on the PUMA 560.  The LSTR and the ELSTR, which carry their models across the repetitions, stayed within 1.8 and 4 times their errors at one node per sample.  %
On the six-link chain the ELSTR stayed within 7\% of its error at one node per sample, while that of the LSTR grew from 50.8 to 84.1 mrad and from 54.0 to 76.2 mrad.  On the Pelican, however, the ELSTR grew 2.2 to 3.9 times.  %
Both learning regulators thus tolerate an estimator that runs slower than the loop, which the STR does not.

{\it The order of the model:}
The velocity model of the campaign has the orders $n_a = n_b = 2$ everywhere.  The order study runs the STR, the LSTR, and the ELSTR at higher orders, with the damping commissioned again for every order (Table~\ref{app:res-tab-order}).
With differenced velocities, the higher orders lowered the error of the ELSTR by 5\% to 11\% on the Pelican and by 17\% to 23\% on the PUMA 560.  With the velocity sensor of the Pelican they changed it by at most 4\%.  %
With differenced velocities every higher order that was tried lowered the error of the ELSTR, so the order may be worth choosing once per robot and sensor at commissioning, as the damping is.

\section{The Black-Box Protocol against the Tuning of Every Condition}
\label{app:res-protocols}

This appendix compares the black-box protocol of Section~\ref{sec:protocol} with the protocol it replaced.

\begin{table*}[!t]\centering\scriptsize
\caption{The two protocols on the conditions of this paper that were run under both.  The table lists the number of conditions in which the ELSTR and the best member of the family have a smaller error than classical ILC.  The best member is the one of the LSTR, the ELSTR, and the H-ELSTR with the smallest error.  The table also lists the median over the conditions of the ratio of the medians of their errors, below 1 where the regulator is better.  The tuning of every condition tunes every controller at every condition and measures repetitions 21 to 30 of 30.  The black box commissions the damping once per robot and sensor, lets the regulators set their own gain, runs to convergence, and compares with classical ILC commissioned on the identically repeated task.  The counts are of medians and are not tests.}
\label{app:res-tab-protocols}
\setlength{\tabcolsep}{2.4pt}
\begin{tabular}{@{}lrrrrrrrrr@{}}
\toprule
 & & \multicolumn{4}{c}{Tuning of every condition} & \multicolumn{4}{c}{Black box} \\
\cmidrule(lr){3-6}\cmidrule(l){7-10}
 & & \multicolumn{2}{c}{ELSTR} & \multicolumn{2}{c}{Best} & \multicolumn{2}{c}{ELSTR} & \multicolumn{2}{c}{Best} \\
Group & $n$ & Better & Ratio & Better & Ratio & Better & Ratio & Better & Ratio \\
\midrule
Six-link chains, N0 and N1 & 4 & 3 & 0.60 & 3 & 0.54 & 4 & 0.59 & 4 & 0.56 \\
Pelican and PUMA 560, grade 0 & 6 & 6 & 0.33 & 6 & 0.27 & 6 & 0.25 & 6 & 0.23 \\
Delta robot, 1 and 2 ms & 4 & 3 & 0.64 & 3 & 0.64 & 3 & 0.78 & 4 & 0.71 \\
Changing trips & 14 & 14 & 0.38 & 14 & 0.35 & 14 & 0.32 & 14 & 0.31 \\
Size of the change, Delta 2 ms & 3 & 3 & 0.75 & 3 & 0.75 & 3 & 0.75 & 3 & 0.64 \\
\midrule
All & 31 & 29 & 0.45 & 29 & 0.38 & 30 & 0.40 & 31 & 0.37 \\
\bottomrule
\end{tabular}
\end{table*}
\space
Before it, every controller was tuned at every condition, that is, at every robot, task, and noise level or sensing grade.  The tuning used the tuning seeds and the measure that is reported, so that each method was compared at its best.  %
The STR, the LSTR, and the ELSTR searched their position gain $c$ over $\{0.002, 0.005, 0.01, 0.02, 0.05, 0.1, 0.2, 0.5\}$ on the six-link chains and over $\{0.2, 0.35, 0.5, 0.7, 1\}$ on the realistic robots.  They searched the weight $\rho$ over $\{0.3, 1\}$ with differenced velocities, and the damping $\varepsilon$ over $\{10^{-5}, 10^{-4}, 10^{-3}, 10^{-2}\}$.  Each grid was extended past its edges while the best setting lay there.  The H-ELSTR took the setting of the ELSTR.  %
Classical ILC was tuned over the natural frequency of its feedback, its learning gain, its phase lead, and its cutoff, and on the realistic robots over its feedback, PD or PD+.  %
Every learning controller was measured after 30 repetitions, as the mean of repetitions 21 to 30, and not at convergence.  %
At every condition a regulator searched 20 to 40 settings and classical ILC 48 to 81, 2,400 to 5,760 and 5,760 to 14,580 repetitions of the task.  A machine would have to repeat these searches whenever the sensor, the load, or the task changed.  %

Table~\ref{app:res-tab-protocols} compares the two protocols on the 31 conditions that were run under both, 24 of them among the 48 of Table~\ref{tab:pA_main}.  It compares them by the ratio of the medians of the errors to that of classical ILC and by the number of conditions in which the regulator has the smaller median.  %
Under the black-box protocol the best of the LSTR, the ELSTR, and the H-ELSTR had the smaller error in 31 of them, against 29 under the tuning of every condition.  The median ratios were 0.37 and 0.38.  The ELSTR had the smaller error in 30 against 29, while its median ratio fell from 0.45 to 0.40.  %
The Delta robot moved the other way, the median ratio of the ELSTR rising from 0.64 to 0.78 and that of the best member from 0.64 to 0.71.  %
The table does not separate the tuning from two other differences.  The black-box results are converged, while the tuning of every condition was measured after 30 repetitions.  The classical ILC of Table~\ref{app:res-tab-protocols}, commissioned on the repeated task, is not retuned for every changing trip, as it could not be on a machine.  %
It shows that letting the regulators set their own gain, with one damping commissioned per robot and sensor, did not cost the family its standing against classical ILC.

\section{The Further Baselines and Ablations in Full}
\label{app:res-further}

{\it Purpose:} This appendix presents four of the five further runs of Section~\ref{sec:res_ablations}, all but the H-LSTR.  They appear by group in Table~\ref{app:res-tab-ablsum} and condition by condition in Table~\ref{app:res-tab-ablcond} (W+ref in Table~\ref{tab:pA_main_b}), with Holm's correction over the 48 conditions, as in Table~\ref{tab:pA_main}.  The task-flexible ILC of Section~\ref{sec:disc} appears in Table~\ref{app:res-tab-basis}.  %

\begin{table*}[!t]\centering\scriptsize
\caption{The further baselines and the ablations on the 48 conditions of this paper, by group.  The table lists the wins, losses, and ties (W/L/T) of the first controller of a row against the second, and the median over the conditions of the ratio of their errors.  A ratio X/Y is the median over the seeds of the per-seed ratio of the final error of X to that of Y on the same seed.  Below 1, X tracked better (0.50 is half the error).  W, L, T: the first significantly better, significantly worse, or level, by the paired signed-rank test with $p < 0.05$ after Holm\textquoteright s correction over the 48 conditions, one test set per comparison, as in Table~\ref{tab:pA_main}.  The strongest classical ILC is that of Table~\ref{tab:pA_main}, and the stronger of the two ILCs adds classical ILC tuned on its converged error.  L/E/H: the best of the LSTR, the ELSTR, and the H-ELSTR in the condition, chosen after the runs, which favors it.  The conditions are in Table~\ref{app:res-tab-ablcond}.}
\label{app:res-tab-ablsum}
\setlength{\tabcolsep}{3pt}
\begin{tabular}{@{}lrrrrrrrrr@{}}
\toprule
 & \multicolumn{2}{c}{Changing trips} & \multicolumn{2}{c}{Families and repeated} & \multicolumn{2}{c}{Payload and drift} & \multicolumn{3}{c}{All} \\
\cmidrule(lr){2-3}\cmidrule(lr){4-5}\cmidrule(lr){6-7}\cmidrule(l){8-10}
Comparison & W/L/T & Ratio & W/L/T & Ratio & W/L/T & Ratio & $n$ & W/L/T & Ratio \\
\midrule
ILC tuned on its converged error vs.\ the strongest classical ILC & 1/9/4 & 1.29 & 4/10/4 & 1.22 & 5/0/11 & 0.992 & 48 & 10/19/19 & 1.000 \\
ELSTR vs.\ the stronger of the two ILCs & 13/0/1 & 0.52 & 16/0/2 & 0.71 & 14/0/2 & 0.31 & 48 & 43/0/5 & 0.48 \\
L/E/H vs.\ the stronger of the two ILCs & 13/0/1 & 0.48 & 17/0/1 & 0.59 & 14/0/2 & 0.28 & 48 & 44/0/4 & 0.44 \\
W+ref vs.\ the strongest classical ILC & 12/1/1 & 0.48 & 15/2/1 & 0.66 & 14/2/0 & 0.26 & 48 & 41/5/2 & 0.46 \\
ELSTR vs.\ W+ref & 6/5/3 & 1.04 & 11/6/1 & 0.87 & 7/6/3 & 0.98 & 48 & 24/17/7 & 0.96 \\
L/E/H vs.\ W+ref & 9/3/2 & 0.88 & 13/4/1 & 0.80 & 10/4/2 & 0.89 & 48 & 32/11/5 & 0.86 \\
ELSTR with $\pi_{\mathrm{T}} = 0.2$ fixed vs.\ the ELSTR & 7/1/6 & 0.98 & 9/3/6 & 0.95 & 10/0/6 & 0.92 & 48 & 26/4/18 & 0.94 \\
ELSTR with $\pi_{\mathrm{T}} = 0.5$ fixed vs.\ the ELSTR & 5/1/8 & 0.996 & 8/2/8 & 0.997 & 5/0/11 & 0.990 & 48 & 18/3/27 & 0.994 \\
ELSTR with $\pi_{\mathrm{T}} = 0.8$ fixed vs.\ the ELSTR & 2/7/5 & 1.06 & 5/13/0 & 1.09 & 2/9/5 & 1.06 & 48 & 9/29/10 & 1.07 \\
LSTR with directional forgetting vs.\ the LSTR & 3/6/5 & 1.004 & 6/10/2 & 1.02 & 4/6/6 & 1.002 & 48 & 13/22/13 & 1.007 \\
\bottomrule
\end{tabular}
\end{table*}
\space

\begin{table*}[!p]\centering\scriptsize
\caption{The further baselines and the ablations, condition by condition.  The table lists the error (mrad) of the strongest classical ILC (ILC) and of classical ILC with its learning gain, phase lead, and cutoff chosen on its converged error (ILC conv.).  It also lists the error of the ELSTR, of the ELSTR with its fusion weight $\pi_{\mathrm{T}}$ fixed at the value of the column head, of the LSTR, and of the LSTR with directional forgetting (DF).  E/ILC$_2$ compares the ELSTR with the stronger of the two classical ILCs.  Every controller of a condition runs to the same converged number of repetitions $R_f$, and its error is the median over the seeds of the mean of its final 5\% of them (mrad).  A ratio X/Y is the median over the seeds of the per-seed ratio of the final error of X to that of Y on the same seed.  Below 1, X tracked better (0.50 is half the error).  An asterisk marks $p < 0.05$ in the paired signed-rank test on the per-seed errors after Holm's correction over the 48 conditions of this paper, one test set per comparison, as in Table~\ref{tab:pA_main}.  W+ref and the best member are in Table~\ref{tab:pA_main}.}
\label{app:res-tab-ablcond}
\setlength{\tabcolsep}{2.4pt}
\setlength{\extrarowheight}{0.4pt}
\begin{tabular}{@{}lrrrrrrrrrrrrrr@{}}
\toprule
Condition & ILC & ILC conv. & conv./ILC & E/ILC$_2$ & ELSTR & $0.2$ & $0.5$ & $0.8$ & $0.2$/E & $0.5$/E & $0.8$/E & LSTR & DF & DF/L \\
\midrule
\multicolumn{15}{@{}l}{\it Changing trips} \\
Six-link N0 & 43.7 & 55.0 & 1.29$^{*}$ & 0.98 & 44.5 & 48.6 & 49.1 & 41.5 & 1.10 & 1.05 & 0.95 & 44.4 & 42.6 & 0.97$^{*}$ \\
Six-link N1 & 67.9 & 66.4 & 1.007 & 0.84$^{*}$ & 54.7 & 55.1 & 55.8 & 47.5 & 1.006 & 1.02 & 0.86$^{*}$ & 54.0 & 57.4 & 1.08$^{*}$ \\
Six-link abs. N0 & 23.2 & 69.5 & 3.09$^{*}$ & 0.18$^{*}$ & 4.07 & 4.17 & 3.85 & 4.50 & 1.03 & 0.93 & 1.11$^{*}$ & 4.34 & 4.79 & 1.09$^{*}$ \\
Six-link abs. N1 & 23.7 & 61.0 & 2.57$^{*}$ & 0.78$^{*}$ & 18.8 & 19.3 & 19.1 & 17.4 & 1.03 & 1.009 & 0.91 & 19.9 & 20.1 & 1.03$^{*}$ \\
Pelican S0 & 0.945 & 0.941 & 0.996$^{*}$ & 0.13$^{*}$ & 0.119 & 0.159 & 0.125 & 0.128 & 1.30$^{*}$ & 1.05$^{*}$ & 1.05 & 0.297 & 0.341 & 1.13$^{*}$ \\
Pelican T0 & 0.132 & 0.167 & 1.29$^{*}$ & 0.83$^{*}$ & 0.111 & 0.102 & 0.109 & 0.120 & 0.92$^{*}$ & 0.99$^{*}$ & 1.10$^{*}$ & 0.098 & 0.100 & 1.02$^{*}$ \\
Pelican G0 & 0.083 & 0.168 & 2.04$^{*}$ & 0.80$^{*}$ & 0.067 & 0.065 & 0.066 & 0.074 & 0.96$^{*}$ & 0.99$^{*}$ & 1.12$^{*}$ & 0.063 & 0.065 & 1.03$^{*}$ \\
PUMA 560 S0 & 0.653 & 1.85 & 2.78$^{*}$ & 0.20$^{*}$ & 0.133 & 0.106 & 0.128 & 0.153 & 0.81$^{*}$ & 0.99 & 1.12$^{*}$ & 0.106 & 0.105 & 0.999 \\
PUMA 560 T0 & 0.167 & 0.490 & 2.98$^{*}$ & 0.40$^{*}$ & 0.068 & 0.063 & 0.067 & 0.073 & 0.92$^{*}$ & 0.98$^{*}$ & 1.08$^{*}$ & 0.062 & 0.062 & 0.999 \\
PUMA 560 G0 & 0.179 & 0.541 & 2.88$^{*}$ & 0.24$^{*}$ & 0.043 & 0.042 & 0.043 & 0.044 & 0.99 & 1.002 & 1.02 & 0.043 & 0.043 & 0.996 \\
Delta S0 & 0.342 & 0.338 & 0.97 & 0.27$^{*}$ & 0.089 & 0.089 & 0.089 & 0.087 & 0.998 & 0.998 & 0.98$^{*}$ & 0.088 & 0.088 & 1.002 \\
Delta T0 & 0.026 & 0.028 & 1.03$^{*}$ & 0.61$^{*}$ & 0.016 & 0.015 & 0.016 & 0.017 & 0.93$^{*}$ & 0.990$^{*}$ & 1.09$^{*}$ & 0.014 & 0.013 & 0.99$^{*}$ \\
Delta 2 ms S0 & 0.631 & 0.631 & 1.000 & 0.53$^{*}$ & 0.328 & 0.318 & 0.328 & 0.330 & 0.97$^{*}$ & 0.999 & 1.000 & 0.337 & 0.336 & 1.005 \\
Delta 2 ms T0 & 0.084 & 0.089 & 1.04 & 0.52$^{*}$ & 0.045 & 0.042 & 0.044 & 0.048 & 0.94$^{*}$ & 0.994$^{*}$ & 1.07$^{*}$ & 0.038 & 0.038 & 0.99$^{*}$ \\
\multicolumn{15}{@{}l}{\it Task families} \\
Six-link N1 & 71.4 & 70.4 & 1.01 & 0.87 & 62.6 & 58.8 & 63.5 & 50.1 & 0.95 & 1.002 & 0.83$^{*}$ & 59.0 & 62.4 & 1.04$^{*}$ \\
Six-link abs. N1 & 13.8 & 43.4 & 3.09$^{*}$ & 0.84$^{*}$ & 11.9 & 11.5 & 11.9 & 13.4 & 0.99 & 1.005 & 1.13$^{*}$ & 12.7 & 14.2 & 1.15$^{*}$ \\
Pelican S0 & 0.911 & 0.907 & 0.996$^{*}$ & 0.11$^{*}$ & 0.097 & 0.146 & 0.106 & 0.119 & 1.54$^{*}$ & 1.12$^{*}$ & 1.19$^{*}$ & 0.302 & 0.346 & 1.15$^{*}$ \\
Pelican T0 & 0.145 & 0.174 & 1.19$^{*}$ & 0.68$^{*}$ & 0.102 & 0.093 & 0.101 & 0.116 & 0.91$^{*}$ & 0.98$^{*}$ & 1.13$^{*}$ & 0.091 & 0.094 & 1.02$^{*}$ \\
PUMA 560 S0 & 0.653 & 1.69 & 2.62$^{*}$ & 0.18$^{*}$ & 0.119 & 0.121 & 0.119 & 0.121 & 1.02 & 1.009 & 1.02$^{*}$ & 0.114 & 0.103 & 0.90$^{*}$ \\
PUMA 560 T0 & 0.168 & 0.507 & 2.99$^{*}$ & 0.39$^{*}$ & 0.066 & 0.061 & 0.065 & 0.073 & 0.93$^{*}$ & 0.98$^{*}$ & 1.09$^{*}$ & 0.061 & 0.061 & 1.001 \\
Delta S0 & 0.215 & 0.304 & 1.43$^{*}$ & 0.41$^{*}$ & 0.087 & 0.085 & 0.087 & 0.084 & 0.993 & 0.998 & 0.97$^{*}$ & 0.085 & 0.085 & 1.006 \\
Delta T0 & 0.017 & 0.025 & 1.46$^{*}$ & 0.91$^{*}$ & 0.016 & 0.015 & 0.016 & 0.017 & 0.93$^{*}$ & 0.991$^{*}$ & 1.09$^{*}$ & 0.013 & 0.013 & 0.99$^{*}$ \\
\multicolumn{15}{@{}l}{\it Identical repetition} \\
Six-link N0 & 42.8 & 54.3 & 1.26$^{*}$ & 1.02 & 44.0 & 48.2 & 47.6 & 37.3 & 1.10$^{*}$ & 1.08$^{*}$ & 0.84$^{*}$ & 45.3 & 44.4 & 0.98$^{*}$ \\
Six-link N1 & 69.2 & 68.3 & 0.993 & 0.85$^{*}$ & 57.2 & 55.4 & 56.5 & 53.0 & 0.96 & 0.996 & 0.90$^{*}$ & 54.7 & 57.8 & 1.05$^{*}$ \\
Six-link abs. N0 & 19.8 & 4.38 & 0.22$^{*}$ & 0.73$^{*}$ & 3.21 & 2.03 & 2.27 & 4.33 & 0.63$^{*}$ & 0.72$^{*}$ & 1.34$^{*}$ & 2.40 & 3.38 & 1.39$^{*}$ \\
Six-link abs. N1 & 24.2 & 10.7 & 0.43$^{*}$ & 0.87$^{*}$ & 9.30 & 7.88 & 9.34 & 12.8 & 0.85$^{*}$ & 1.002 & 1.38$^{*}$ & 8.18 & 9.68 & 1.16$^{*}$ \\
Pelican S0 & 1.03 & 1.02 & 0.997$^{*}$ & 0.047$^{*}$ & 0.048 & 0.049 & 0.048 & 0.070 & 1.03$^{*}$ & 1.006 & 1.45$^{*}$ & 0.115 & 0.156 & 1.34$^{*}$ \\
Pelican T0 & 0.133 & 0.165 & 1.26$^{*}$ & 0.73$^{*}$ & 0.097 & 0.092 & 0.096 & 0.109 & 0.95$^{*}$ & 0.994$^{*}$ & 1.12$^{*}$ & 0.089 & 0.092 & 1.03$^{*}$ \\
PUMA 560 S0 & 0.617 & 1.12 & 1.82$^{*}$ & 0.20$^{*}$ & 0.121 & 0.101 & 0.117 & 0.182 & 0.84$^{*}$ & 0.96$^{*}$ & 1.52$^{*}$ & 0.111 & 0.107 & 0.96$^{*}$ \\
PUMA 560 T0 & 0.117 & 0.181 & 1.54$^{*}$ & 0.55$^{*}$ & 0.065 & 0.060 & 0.064 & 0.070 & 0.93$^{*}$ & 0.990$^{*}$ & 1.09$^{*}$ & 0.058 & 0.058 & 0.993$^{*}$ \\
Delta S0 & 0.226 & 0.226 & 1.000 & 0.43$^{*}$ & 0.097 & 0.097 & 0.096 & 0.091 & 1.01 & 1.001 & 0.95$^{*}$ & 0.093 & 0.094 & 1.01$^{*}$ \\
Delta T0 & 0.017 & 0.017 & 1.000 & 0.92$^{*}$ & 0.016 & 0.014 & 0.015 & 0.017 & 0.93$^{*}$ & 0.99$^{*}$ & 1.07$^{*}$ & 0.013 & 0.013 & 0.98$^{*}$ \\
\multicolumn{15}{@{}l}{\it Changing payload} \\
Six-link N1 & 68.0 & 67.8 & 0.993 & 0.80 & 55.1 & 52.4 & 54.7 & 49.8 & 0.92 & 0.994 & 0.86 & 51.5 & 54.6 & 1.07$^{*}$ \\
Six-link abs. N1 & 22.9 & 11.1 & 0.48$^{*}$ & 0.84$^{*}$ & 9.37 & 7.80 & 9.36 & 12.7 & 0.84$^{*}$ & 1.002 & 1.37$^{*}$ & 8.17 & 9.50 & 1.16$^{*}$ \\
Pelican S0 & 1.53 & 1.47 & 0.95$^{*}$ & 0.27$^{*}$ & 0.478 & 0.437 & 0.458 & 0.458 & 1.08 & 1.03 & 0.95 & 0.360 & 0.384 & 1.07$^{*}$ \\
Pelican T0 & 1.24 & 1.24 & 1.000 & 0.20$^{*}$ & 0.209 & 0.194 & 0.219 & 0.204 & 0.84 & 1.02 & 0.93 & 0.203 & 0.202 & 0.97 \\
PUMA 560 S0 & 2.92 & 2.92 & 1.000 & 0.048$^{*}$ & 0.143 & 0.116 & 0.142 & 0.189 & 0.80$^{*}$ & 0.97$^{*}$ & 1.34$^{*}$ & 0.114 & 0.108 & 0.97 \\
PUMA 560 T0 & 3.06 & 2.72 & 0.93 & 0.028$^{*}$ & 0.077 & 0.071 & 0.076 & 0.082 & 0.92$^{*}$ & 0.99$^{*}$ & 1.06$^{*}$ & 0.067 & 0.066 & 0.99$^{*}$ \\
Delta S0 & 0.246 & 0.230 & 0.93$^{*}$ & 0.45$^{*}$ & 0.103 & 0.0998 & 0.103 & 0.101 & 0.97$^{*}$ & 0.993 & 1.003 & 0.099 & 0.099 & 0.991 \\
Delta T0 & 0.018 & 0.018 & 0.993$^{*}$ & 0.88$^{*}$ & 0.016 & 0.015 & 0.015 & 0.017 & 0.93$^{*}$ & 0.99$^{*}$ & 1.06$^{*}$ & 0.013 & 0.013 & 0.98$^{*}$ \\
\multicolumn{15}{@{}l}{\it Drifting friction} \\
Six-link N1 & 65.6 & 65.0 & 0.995 & 0.87 & 56.0 & 51.3 & 54.2 & 49.3 & 0.94 & 0.96 & 0.87$^{*}$ & 51.1 & 57.0 & 1.06$^{*}$ \\
Six-link abs. N1 & 39.3 & 35.8 & 0.99 & 0.34$^{*}$ & 12.5 & 11.1 & 12.4 & 12.4 & 0.88$^{*}$ & 1.01 & 1.01 & 14.4 & 15.2 & 1.08$^{*}$ \\
Pelican S0 & 1.17 & 1.16 & 0.992 & 0.14$^{*}$ & 0.164 & 0.167 & 0.162 & 0.173 & 1.05 & 1.01 & 1.08$^{*}$ & 0.665 & 0.683 & 1.09 \\
Pelican T0 & 0.522 & 0.522 & 1.000 & 0.21$^{*}$ & 0.112 & 0.098 & 0.109 & 0.136 & 0.88$^{*}$ & 0.98$^{*}$ & 1.20$^{*}$ & 0.095 & 0.097 & 1.02$^{*}$ \\
PUMA 560 S0 & 1.47 & 1.47 & 1.000 & 0.083$^{*}$ & 0.127 & 0.108 & 0.122 & 0.178 & 0.86$^{*}$ & 0.97 & 1.38$^{*}$ & 0.134 & 0.138 & 1.008 \\
PUMA 560 T0 & 1.03 & 0.888 & 0.94 & 0.078$^{*}$ & 0.069 & 0.065 & 0.068 & 0.076 & 0.93$^{*}$ & 0.99 & 1.08$^{*}$ & 0.071 & 0.070 & 0.997 \\
Delta S0 & 0.249 & 0.232 & 0.93$^{*}$ & 0.44$^{*}$ & 0.102 & 0.104 & 0.102 & 0.097 & 1.03 & 1.004 & 0.96$^{*}$ & 0.110 & 0.107 & 0.96$^{*}$ \\
Delta T0 & 0.018 & 0.018 & 0.997 & 0.87$^{*}$ & 0.016 & 0.015 & 0.016 & 0.017 & 0.93$^{*}$ & 0.99$^{*}$ & 1.07$^{*}$ & 0.014 & 0.014 & 0.99$^{*}$ \\
\bottomrule
\end{tabular}
\end{table*}
\space

\begin{table*}[!t]\centering\scriptsize
\caption{The task-flexible ILC on the 22 changing trips and task families.  The table lists the error (mrad) of the strongest classical ILC of the condition (ILC) and of the task-flexible ILC with the functions of the reference (Basis).  It also lists the error of the task-flexible ILC with the smoothed Coulomb term added (Basis+C), of the LSTR, and of the ELSTR.  Every controller of a condition runs to the same number of repetitions $R_f$, set by the rule of convergence, which did not check the task-flexible ILC (Appendix~\ref{app:res-setup}).  Its error is the median over the seeds of the mean of its final 5\% of them (mrad).  E and L: the ELSTR and the LSTR.  A ratio X/Y is the median over the seeds of the per-seed ratio of the final error of X to that of Y on the same seed.  Below 1, X tracked better (0.50 is half the error).  An asterisk marks $p < 0.05$ in the paired signed-rank test on the per-seed errors after Holm\textquoteright s correction over these 22 conditions, one test set per comparison.}
\label{app:res-tab-basis}
\setlength{\tabcolsep}{3pt}
\begin{tabular}{@{}lrrrrrrrrr@{}}
\toprule
Condition & ILC & Basis & Basis+C & LSTR & ELSTR & Basis+C/ILC & E/Basis & E/Basis+C & L/Basis+C \\
\midrule
\multicolumn{10}{@{}l}{\it Changing trips} \\
Six-link N0 & 43.7 & 56.2 & 56.5 & 44.4 & 44.5 & 1.29$^{*}$ & 0.81$^{*}$ & 0.76$^{*}$ & 0.80$^{*}$ \\
Six-link N1 & 67.9 & 67.7 & 67.5 & 54.0 & 54.7 & 1.007 & 0.84$^{*}$ & 0.83$^{*}$ & 0.76$^{*}$ \\
Six-link abs. N0 & 23.2 & 153 & 197 & 4.34 & 4.07 & 8.51$^{*}$ & 0.027$^{*}$ & 0.020$^{*}$ & 0.022$^{*}$ \\
Six-link abs. N1 & 23.7 & 149 & 177 & 19.9 & 18.8 & 7.65$^{*}$ & 0.12$^{*}$ & 0.10$^{*}$ & 0.11$^{*}$ \\
Pelican S0 & 0.945 & 2.67 & 0.951 & 0.297 & 0.119 & 1.006$^{*}$ & 0.045$^{*}$ & 0.13$^{*}$ & 0.31$^{*}$ \\
Pelican T0 & 0.132 & 2.50 & 0.204 & 0.098 & 0.111 & 1.55$^{*}$ & 0.044$^{*}$ & 0.54$^{*}$ & 0.48$^{*}$ \\
Pelican G0 & 0.083 & 2.49 & 0.206 & 0.063 & 0.067 & 2.48$^{*}$ & 0.027$^{*}$ & 0.32$^{*}$ & 0.30$^{*}$ \\
PUMA 560 S0 & 0.653 & 4.50 & 4.00 & 0.106 & 0.133 & 6.02$^{*}$ & 0.029$^{*}$ & 0.033$^{*}$ & 0.026$^{*}$ \\
PUMA 560 T0 & 0.167 & 2.30 & 0.201 & 0.062 & 0.068 & 1.21$^{*}$ & 0.029$^{*}$ & 0.34$^{*}$ & 0.31$^{*}$ \\
PUMA 560 G0 & 0.179 & 2.32 & 0.289 & 0.043 & 0.043 & 1.65$^{*}$ & 0.019$^{*}$ & 0.15$^{*}$ & 0.15$^{*}$ \\
Delta S0 & 0.342 & 0.440 & 0.397 & 0.088 & 0.089 & 1.15$^{*}$ & 0.20$^{*}$ & 0.22$^{*}$ & 0.22$^{*}$ \\
Delta T0 & 0.026 & 0.018 & 0.017 & 0.014 & 0.016 & 0.64$^{*}$ & 0.87$^{*}$ & 0.96$^{*}$ & 0.80$^{*}$ \\
Delta 2 ms S0 & 0.631 & 0.961 & 0.972 & 0.337 & 0.328 & 1.54$^{*}$ & 0.34$^{*}$ & 0.34$^{*}$ & 0.35$^{*}$ \\
Delta 2 ms T0 & 0.084 & 0.054 & 0.046 & 0.038 & 0.045 & 0.55$^{*}$ & 0.83$^{*}$ & 0.96$^{*}$ & 0.81$^{*}$ \\
\multicolumn{10}{@{}l}{\it Task families} \\
Six-link N1 & 71.4 & 73.6 & 73.8 & 59.0 & 62.6 & 1.02 & 0.86 & 0.85$^{*}$ & 0.79$^{*}$ \\
Six-link abs. N1 & 13.8 & 138 & 185 & 12.7 & 11.9 & 13.5$^{*}$ & 0.086$^{*}$ & 0.064$^{*}$ & 0.069$^{*}$ \\
Pelican S0 & 0.911 & 2.65 & 0.917 & 0.302 & 0.097 & 1.007$^{*}$ & 0.037$^{*}$ & 0.11$^{*}$ & 0.33$^{*}$ \\
Pelican T0 & 0.145 & 2.50 & 0.207 & 0.091 & 0.102 & 1.43$^{*}$ & 0.041$^{*}$ & 0.49$^{*}$ & 0.44$^{*}$ \\
PUMA 560 S0 & 0.653 & 4.41 & 3.92 & 0.114 & 0.119 & 5.94$^{*}$ & 0.027$^{*}$ & 0.030$^{*}$ & 0.028$^{*}$ \\
PUMA 560 T0 & 0.168 & 2.31 & 0.201 & 0.061 & 0.066 & 1.16$^{*}$ & 0.029$^{*}$ & 0.33$^{*}$ & 0.30$^{*}$ \\
Delta S0 & 0.215 & 0.424 & 0.380 & 0.085 & 0.087 & 1.78$^{*}$ & 0.21$^{*}$ & 0.23$^{*}$ & 0.22$^{*}$ \\
Delta T0 & 0.017 & 0.018 & 0.017 & 0.013 & 0.016 & 0.97$^{*}$ & 0.87$^{*}$ & 0.94$^{*}$ & 0.79$^{*}$ \\
\bottomrule
\end{tabular}
\end{table*}
\space

\begin{table*}[!t]\centering\scriptsize
\caption{Which part of the ELSTR learns faster and keeps the worst repetition lower, on the conditions of this paper whose plant or task changes.  Early: the error summed over the first 20 repetitions.  Worst: the largest error of any repetition after the first.  For each, the table lists the median over the seeds of the per-seed ratio of the value of the regulator of the row to that of the ELSTR.  A ratio is above 1 where the ELSTR is better (1.50: the regulator of the row is 50\% worse).  The table also lists the number of conditions whose ratio is above 1.}
\label{app:res-tab-transient}
\setlength{\tabcolsep}{3pt}
\begin{tabular}{@{}lrrrrrrrr@{}}
\toprule
 & \multicolumn{4}{c}{Changing plant (payload, drift)} & \multicolumn{4}{c}{Changing task (trips, families)} \\
\cmidrule(lr){2-5}\cmidrule(l){6-9}
Regulator & \multicolumn{2}{c}{Early} & \multicolumn{2}{c}{Worst} & \multicolumn{2}{c}{Early} & \multicolumn{2}{c}{Worst} \\
 & ELSTR better & Ratio & ELSTR better & Ratio & ELSTR better & Ratio & ELSTR better & Ratio \\
\midrule
LSTR (1990) & 12 of 16 & 1.23 & 13 of 16 & 1.24 & 22 of 22 & 1.55 & 22 of 22 & 3.49 \\
LSTR, directional forgetting & 12 of 16 & 1.19 & 12 of 16 & 1.32 & 22 of 22 & 1.55 & 22 of 22 & 3.48 \\
ELSTR, $\pi_{\rm T} = 0.2$ & 11 of 16 & 1.04 & 10 of 16 & 1.05 & 19 of 22 & 1.05 & 21 of 22 & 1.36 \\
ELSTR, $\pi_{\rm T} = 0.5$ & 11 of 16 & 1.005 & 6 of 16 & 0.998 & 19 of 22 & 1.02 & 22 of 22 & 1.05 \\
ELSTR, $\pi_{\rm T} = 0.8$ & 9 of 16 & 1.01 & 9 of 16 & 1.02 & 13 of 22 & 1.02 & 9 of 22 & 0.98 \\
H-ELSTR & 9 of 16 & 1.001 & 10 of 16 & 1.02 & 8 of 22 & 0.99 & 9 of 22 & 0.96 \\
\bottomrule
\end{tabular}
\end{table*}
\space %

\begin{table*}[!t]\centering\scriptsize
\caption{The LSTR with directional forgetting in the long runs of Table~\ref{tab:pA_longrun}, against the LSTR as in 1990 and the ELSTR.  The long runs have 600 repetitions of the identically repeated task, with and without a payload of 30\% of the mass of the last link from repetition 300 onward.  Final: the median over the seeds of the mean of the last 50 repetitions.  Drift: the median over the seeds of the mean of the last 50 repetitions over that of repetitions 51 to 100, above 1 where the error grew.  Worst: the median over the seeds of the largest error after repetition 100.  Peak: the peak of repetitions 300 to 320 over the error of repetitions 290 to 299.  $>2\times$: the repetitions after the step whose error exceeds twice that error (medians over the seeds).  L, DF, E: the LSTR, the LSTR with directional forgetting, the ELSTR.}
\label{app:res-tab-dflong}
\setlength{\tabcolsep}{2.4pt}
\begin{tabular}{@{}lrrrrrrrrrrrr@{}}
\toprule
 & \multicolumn{3}{c}{Final [mrad]} & \multicolumn{3}{c}{Drift} & \multicolumn{3}{c}{Worst [mrad]} & \multicolumn{2}{c}{Peak at the step} & $>2\times$ \\
\cmidrule(lr){2-4}\cmidrule(lr){5-7}\cmidrule(lr){8-10}\cmidrule(lr){11-12}\cmidrule(l){13-13}
Setup & L & DF & E & L & DF & E & L & DF & E & L/DF/E & & L/DF/E \\
\midrule
Six-link N0 & 52.2 & 48.6 & 32.0 & 1.07 & 1.02 & 0.70 & 55.3 & 50.8 & 47.7 &  &  &  \\
Six-link N0, step & 48.7 & 48.5 & 29.9 & 1.003 & 1.01 & 0.67 & 53.0 & 50.8 & 47.4 & 1.0/1.0/1.1 &  & 0/0/0 \\
Six-link N1 & 50.2 & 50.2 & 60.9 & 0.94 & 0.91 & 1.04 & 54.0 & 58.1 & 85.2 &  &  &  \\
Six-link N1, step & 48.4 & 50.1 & 57.1 & 0.89 & 0.91 & 1.03 & 52.7 & 58.1 & 81.0 & 1.1/1.0/1.1 &  & 0/0/0 \\
Pelican S0 & 0.030 & 0.069 & 0.047 & 0.15 & 0.31 & 0.87 & 0.146 & 0.181 & 0.061 &  &  &  \\
Pelican S0, step & 0.016 & 0.046 & 0.021 & 0.085 & 0.21 & 0.40 & 828 & 2.70 & 2.39 & 22375/32.0/51.5 &  & 96/100/3 \\
PUMA 560 S0 & 0.314 & 0.126 & 0.174 & 2.70 & 1.17 & 1.31 & 0.326 & 0.127 & 0.205 &  &  &  \\
PUMA 560 S0, step & 0.287 & 0.141 & 0.168 & 2.43 & 1.30 & 1.26 & 1.11 & 0.344 & 0.430 & 4.5/3.0/2.5 &  & 6/7/2 \\
\bottomrule
\end{tabular}
\end{table*}
\space

{\it Classical ILC tuned on its converged error:}
Its learning gain, phase lead, and cutoff were chosen again on every nominal setup, over the grid of Appendix~\ref{app:th-comm} at the nominal feedback, by the mean error of repetitions 51 to 60 of 60.  Every classical ILC of every condition ran again with them.  %
On 7 of the 12 nominal setups the converged measure chose a smaller learning gain than the early one.  %
Of its 10 wins over the strongest classical ILC, 8 were on the repeated tasks and under the payload and the drift.  These were by at most 7\% except on the absolute six-link chain, where its ratios were 0.22 to 0.48.  The other 2 were on the changing trips and the task family of the Pelican with differenced velocities, with ratios that round to 1.00.  %
It lost 9 of the 14 changing trips, where the strongest classical ILC is mostly the one commissioned on the trips themselves.  It also lost 10 of the 18 task families and repeated tasks, and none of the 16 conditions under the payload or the drift.  %
The five ties of the ELSTR against the stronger of the two classical ILCs are all on the serial six-link chain.  They are on its changing trips and its repeated task at N0 and on its task family, payload, and drift at N1, where classical ILC ended within 4\% of its feedback alone.  %

{\it The task-flexible ILC:}
Table~\ref{app:res-tab-basis} lists the 22 conditions.
The smoothed Coulomb term helped it.  The variant with the term tracked better than the one without in 15 of the 22 conditions and worse in 4, with a median ratio of 0.89.  It tracked better by up to 12 times on the Pelican with a velocity sensor or a gyro.  %
Against the strongest classical ILC, the variant with the term won 3 conditions, all on the Delta robot with a velocity sensor.  It lost 17 and tied 2, on the serial six-link chain at N1, with a median ratio of 1.36.  The variant without the term won 2 and lost 18, with a median of 4.6.  %
The LSTR tracked better than either variant in all 22, with median ratios of 0.31 and 0.11.  %

{\it The fusion weight:}
At convergence, the weight that the ELSTR sets itself had a lower median error than the weight held at 0.5 in the four conditions that follow.  On the changing trips of the serial six-link chain at N0 it had 44.5 against 49.1 mrad, level by the test.  On the changing trips and the task family of the Pelican with differenced velocities it had 0.119 and 0.097 against 0.125 and 0.106 mrad, significantly.  On the repeated task of the serial six-link chain at N0 it had 44.0 against 47.6 mrad, significantly.  %
Table~\ref{app:res-tab-transient} lists the first repetitions and the worst repetition of every fixed weight, by the kind of change.

{\it The LSTR with directional forgetting:}
Directional forgetting~\cite{r-m:kulhavy-1984,r-m:bittanti-1990,r-m:cao-2000} forgets only the information along the regressor of each update, at the same factor, so that a direction that is not excited keeps its information.
In the form of the covariance, with the regressor $\bm{\psi}$ of an update and the covariance $\bm{\Sigma}$ of the node before it, the prior of the LSTR becomes $\bm{\Sigma} + ((1-\bar{\lambda}_{\mathrm{r}})/\bar{\lambda}_{\mathrm{r}})\, \bm{\psi}\bm{\psi}^T / (\bm{\psi}^T\bm{\Sigma}^{-1}\bm{\psi})$ in place of $\bm{\Sigma}/\bar{\lambda}_{\mathrm{r}}$.  %
Table~\ref{app:res-tab-dflong} lists its long runs.
On the PUMA 560 with differenced velocities it stopped the drift of the LSTR, from 2.70 to 1.17 times the error of repetitions 51 to 100.  It ended at 0.126 mrad, below the 0.174 mrad of the ELSTR.  After the payload step it peaked at 3.0 times its error before the step, against 4.5 for the LSTR and 2.5 for the ELSTR.  %
On the Pelican with differenced velocities it ended the long run with the step at 0.046 mrad, against 0.021 for the ELSTR and 0.016 for the LSTR of 1990.  %
Against the LSTR, the ELSTR learned faster in 12 of the 16 conditions with a changing plant and in all 22 with a changing task.  The median ratios of the LSTR to the ELSTR were 1.23 and 1.55 (Table~\ref{app:res-tab-transient}).  Against the LSTR with directional forgetting the counts were the same, so an anti-windup does not provide the LSTR with the faster learning of the ELSTR.  %

\clearpage   %
\space %

\makeatletter\global\@colroom\@colht\global\vsize\@colht\makeatother   %
\raggedbottom   %
\section*{Acknowledgment}
The original research, the conception of the ideas, the derivations, the implementation, and the draft were done by the author without AI tools.  Claude Opus 5.5 (Anthropic)~\cite{r-m:anthropic-2026} was used, under the author's direction, for extending simulations, experiments, graphics, literature search, and editing part of the text.  The author reviewed and revised all of its output and takes full responsibility for the content of the paper.

\IEEEtriggeratref{90}   %
\bibliographystyle{IEEEtranDOI}
\bibliography{references}

\end{document}